\documentclass[a4paper,12pt,oneside]{CityUHKThesis}
\usepackage{enumitem}
\setlist[enumerate,itemize,description]{topsep=0em}

\RequirePackage[labelsep=period,tableposition=top,labelfont=bf]{caption}
\usepackage{subfigure}
\usepackage{booktabs}
\usepackage{multirow}
\usepackage{array}
\usepackage{diagbox}
\usepackage{bm}
\usepackage{tikz}
\usetikzlibrary{positioning, shapes.geometric, arrows.meta, decorations.pathreplacing, calc}
\usepackage[flushleft]{threeparttable}

\usepackage[
  style=ACM-Reference-Format,
  citestyle=numeric-comp,
  backend=biber,
  sorting=none,
  sortcites=true,
  backref=false,
  doi=false,
  isbn=false,
  url=true,
  eprint=false,
  maxbibnames=99,
  maxcitenames=2,
  giveninits=true
]{biblatex}

\appto{\bibsetup}{\sloppy}
\DeclareFieldFormat{postnote}{#1}
\DeclareFieldFormat{multipostnote}{#1}

\usepackage{breakcites}

\usepackage{placeins}  
\usepackage{microtype}

\usepackage{amsmath}
\usepackage{amssymb}
\usepackage{amsthm}
\usepackage{dsfont}  
\providecommand{\mathbbm}{\mathds}
\theoremstyle{definition}
\newtheorem{definition}{Definition}[chapter]

\theoremstyle{plain}
\newtheorem{theorem}[definition]{Theorem}
\newtheorem{lemma}[definition]{Lemma}

\newtheorem{proposition}[definition]{Proposition}

\usepackage{algorithm}
\usepackage{algorithmicx}
\usepackage{algpseudocode}

\algnewcommand\REQUIRE{\State \textbf{Require:}}
\algnewcommand\ENSURE{\State \textbf{Ensure:}}
\algdef{SE}[FOR]{FOR}{ENDFOR}[1]{\algorithmicfor\ #1\ \algorithmicdo}{\algorithmicend\ \algorithmicfor}
\algdef{SE}[WHILE]{WHILE}{ENDWHILE}[1]{\algorithmicwhile\ #1\ \algorithmicdo}{\algorithmicend\ \algorithmicwhile}
\algdef{SE}[UPPERREPEAT]{REPEAT}{UNTIL}{\algorithmicrepeat}[1]{\algorithmicuntil\ #1}
\algdef{SE}[IF]{IF}{ENDIF}[1]{\algorithmicif\ #1\ \algorithmicthen}{\algorithmicend\ \algorithmicif}
\algdef{S}[STATE]{STATE}{\State}

\graphicspath{
  {FrontMatter/figures/}
  {Chapters/paperone/figures/}
  {Chapters/papertwo/figure/}
  {Chapters/papertwo/figures/}
  {Chapters/paperthree/figures/}
}

\title{Robust Collaborative Perception for Smart Cities and Low-Altitude Economy}
\titlezh{面向智慧城市與低空經濟的魯棒協同感知}

\author{Fang Zhengru}
\authorzh{方政儒}

\university{City University of Hong Kong}
\universityzh{香港城市大學}
\universityabbr{CityU}

\dept{Department of Computer Science}
\deptzh{計算機科學系}

\degreetitle{Doctor of Philosophy} 
\degreetitlezh{哲學博士學位} 
\degreetitleabbr{PhD} 

\degreedate{April 2026} 
\degreedatezh{二零二六年四月}

\subject{Ph.D. Thesis}

\begin{document}

\frontmatter

\maketitle
\cleardoublepageempty

\begin{dedication}

To my supervisor, my family, my friends, and Grace, who supported me throughout this journey.

\end{dedication}

\begin{abstract}

Collaborative perception enables autonomous vehicles and mobile robots to share multi-view sensing data for more complete environmental understanding. However, practical deployment faces critical challenges: limited bandwidth, high transmission costs, time-varying wireless channels, and constrained edge resources. Existing methods rely on task-agnostic compression that wastes bandwidth on perception-irrelevant details, proving inefficient and insufficiently robust for safety-critical scenarios.

This thesis develops a task-oriented communication framework for collaborative perception at the wireless edge. Rather than optimizing bit-level reconstruction fidelity, we answer three fundamental resource allocation questions: who should collaborate, what data should be transmitted, and when should transmission occur. The proposed frameworks maintain perception performance under strict resource constraints, validated through extensive hardware testbed deployments.

First, we present the Priority-Aware Collaborative Perception (PACP) framework that addresses the collaborator selection problem in connected autonomous driving. PACP introduces a BEV-match metric to quantify viewpoint correlation and identify complementary observations. It jointly optimizes priority-aware bandwidth allocation, submodular collaborator selection, and adaptive compression tailored to channel states. Experiments demonstrate up to 41.5\% improvement in perception accuracy while reducing communication costs.

Second, we develop the Prioritized Information Bottleneck (PIB) framework that determines what each camera should transmit. PIB embeds priority weights—derived from sensing coverage and channel quality—directly into the information bottleneck objective, enabling important cameras to preserve higher-fidelity features while aggressively compressing redundant views. A distributed online learning scheme enables adaptive edge server selection. Hardware evaluations demonstrate an 82\% reduction in communication costs and 17.8\% accuracy gains over standard codecs.

Third, we propose the Robust Adaptive Collaborative Perception (R-ACP) framework, which addresses the when-to-transmit dimension by unifying data freshness, calibration drift, and channel reliability. R-ACP introduces the Age of Perceived Targets (AoPT) metric that captures both temporal staleness and sensing quality to prioritize transmissions. A channel-aware Re-ID-based self-calibration method mitigates mobility-induced misalignment, achieving 89.4\% improvement in calibration accuracy. Priority-aware fusion networks filter corrupted features to maintain robustness under packet loss. Results show 25.5\% accuracy improvement and 51.4\% reduction in communication costs under harsh channel conditions.

Finally, we extend task-oriented communication to GPS-denied aerial navigation within the Low-Altitude Economy, where extreme bandwidth constraints (sub-100 kbps) and limited onboard computation pose unique challenges. The proposed Orthogonally-constrained Variational Information Bottleneck (O-VIB) addresses the what-to-transmit question for multi-camera UAVs through automatic relevance determination and orthogonality constraints that eliminate cross-view redundancy. A split computing architecture balances lightweight encoding on UAVs with heavyweight localization at edge servers. UAV experiments achieve sub-10-meter localization at bandwidths below 10 KB/s, yielding 42.1\% error reduction over vanilla VIB, 62.6\% over WebP, and 95\% lower latency.

Overall, this thesis presents a unified task-oriented communication framework that systematically addresses who collaborates, what is transmitted, and when transmission occurs across diverse collaborative perception scenarios. Hardware validation spanning connected vehicles, multi-camera edge systems, mobile robots, and UAVs demonstrates that the proposed approaches enable robust, real-time collaborative perception for Smart City infrastructure and the Low-Altitude Economy while satisfying stringent resource constraints.
\end{abstract}

\begin{panel}

\begin{tabular}{p{50mm}p{70mm}}
\textbf{Surname}: & FANG\tabularnewline
\textbf{First Name}: & Zhengru\tabularnewline
\textbf{Degree}: & Doctor of Philosophy\tabularnewline
\textbf{College/Department}: & Department of Computer Science
\end{tabular}

\vspace{2em}

\textbf{The Qualifying Panel of the above student is composed of:
}
\vspace{1em}

\begin{tabular}{p{70mm}p{90mm}}
{\textbf{Supervisor(s):}} & \tabularnewline
Prof. FANG Yuguang 	 & Department of Computer Science\tabularnewline
 & City University of Hong Kong\\[1em]\tabularnewline
 \vspace{-2em}

{\textbf{Qualifying Panel Member(s):}} & \tabularnewline

 Prof. WU Dapeng	 & Department of Computer Science\tabularnewline
 & City University of Hong Kong\\[.2em]\tabularnewline
 \vspace{-2em}

 {\textbf{External Qualifying Panel Member(s):}} & \tabularnewline
  Prof. CHEN Xianhao	 & Department of Electrical and Electronic Engineering\tabularnewline
 & The University of Hong Kong\\[.2em]\tabularnewline
\end{tabular}

\vspace{-1em}

\textbf{This thesis has been examined and approved by the following \mbox{examiners:}}

\begin{tabular}{p{50mm}p{90mm}}
Prof. ZHANG Qingfu 	 & Department of Computer Science\tabularnewline
 & City University of Hong Kong\\[.2em]\tabularnewline
 \vspace{-2em}

Prof. FANG Yuguang 	 & Department of Computer Science\tabularnewline
 & City University of Hong Kong\\[1em]\tabularnewline
 \vspace{-2em}
 
 Prof. WU Dapeng	 & Department of Computer Science\tabularnewline
 & City University of Hong Kong\\[.2em]\tabularnewline
  \vspace{-2em}

Prof. LETAIEF Khaled B. 	 & Department of Electronic and Computer Engineering\tabularnewline
 & Hong Kong University of Science and Technology\\[.2em]\tabularnewline

\end{tabular}

\end{panel}
\chapter*{Acknowledgments}

I would like to express my sincere gratitude to all who have supported me during my PhD study.

First, I am deeply grateful to my supervisor, Prof. Yuguang ``Michael'' Fang, for his constant guidance, patience, and encouragement. His broad vision and insightful advice have shaped my research and made this dissertation possible.

I would also like to thank my thesis committee members, Prof. Qingfu Zhang, Prof. Dapeng Wu, and Prof. Khaled B. Letaief. Their careful comments and constructive suggestions have greatly improved the quality of this work.

I appreciate the support from my mentors and collaborators. I thank Prof. Xianhao Chen and Prof. Jingjing Wang for many helpful discussions on optimization. I am indebted to Prof. Xin Zhang, Prof. Guowen Xu, and Dr. Minjie Tang for their valuable suggestions on both research and life. I am also grateful to Dr. Fei Liu for his strong support throughout my PhD study and during my postdoctoral application process. I thank Dr. Hangcheng Cao, Dr. Longzhi Yuan, and Dr. Yiqin Deng for their help in building the hardware demonstration. I am thankful to Yu Guo for his assistance with coding, figures, and writing. I also cherish the discussions with my friends and colleagues, including Senkang Hu, Haonan An, Yuang Zhang, Fan Yang, Zhenghao Liu, Junhui Gao, Yihang Tao, Yanan Ma, Guanqiao Qu, Wei Wei, Zihan Fang, Zheng Lin, Can Jin, Qingxiao Huang, Xinyuan Qian, Qianru Wang, Alex, and many others. Their support and companionship made this journey rewarding.

I am deeply thankful to my family for their steady support and encouragement. Their trust and understanding have been a constant source of strength.

Last but certainly not least, I reserve my most heartfelt thanks for my girlfriend, Grace. Her unwavering support, endless patience, and loving companionship have been my anchor through the challenges of doctoral life. She brings light and meaning to my world, and without her, this journey would not have been as bright and fulfilling. She is my greatest blessing.

\tableofcontents
\listoffigures
\listoftables

\mainmatter

\chapter{Introduction}
\label{chapter:introduction}

The proliferation of intelligent systems across transportation, logistics, and aerial monitoring has reshaped how autonomous agents perceive and interact with their environments. Modern intelligent systems increasingly depend on sophisticated sensing to make safe, timely decisions, yet individual agents operating in isolation face inherent limitations: occlusions obscure critical objects, restricted fields of view miss important events, and sensor noise degrades perception accuracy. These constraints become particularly acute in safety-critical applications where perception errors can lead to catastrophic consequences~\cite{fang2024pacp,hu2024fullscenedomaingeneralizationmultiagent}.

Collaborative perception has emerged as a transformative paradigm to overcome these limitations, allowing multiple agents to share and fuse complementary sensory evidence. Expanded spatial coverage eliminates blind spots, diverse viewpoints mitigate occlusions, and information fusion enhances detection reliability, enabling situational awareness beyond any single agent's capability~\cite{chen2023vehicle,hu2023adaptive,10976336}. The same principle now underpins vehicular perception networks preventing collisions~\cite{fang2024pacp}, multi-robot coordination for logistics and disaster response~\cite{wu2024ilcas}, asynchronous multi-modal data fusion for maritime surveillance~\cite{guo2023asynchronous}, and aerial-ground monitoring of critical infrastructure and environmental assets~\cite{wang2024uav,wang2024aoi}.

\textbf{Smart Cities and the Low-Altitude Economy as driving applications.} These collaborative perception capabilities underpin two application domains that motivate this dissertation. \textit{Smart Cities} leverage networked infrastructure—connected vehicles, roadside sensors, and multi-camera surveillance—to enable intelligent traffic management, collision avoidance, and autonomous mobility at scale~\cite{chen2023vehicle,fang2024pacp,wu2024ilcas}. The \textit{Low-Altitude Economy} integrates unmanned aerial vehicles (UAVs) into urban airspace below 500~meters for cargo delivery, infrastructure inspection, emergency response, and environmental monitoring~\cite{deng2024uav,wang2024uav,wang2024aoi}. Both domains share critical requirements: autonomous agents must operate safely in dynamic, GPS-uncertain, and communication-constrained environments where collaborative perception transitions from optional enhancement to \textit{mission-critical necessity}. A connected vehicle navigating an occluded intersection depends on neighboring vehicles' viewpoints to detect hidden pedestrians; a delivery drone in a GPS-denied urban canyon relies on ground cameras to maintain precise localization. Yet deploying collaborative perception in these real-world settings introduces fundamental challenges that existing solutions fail to address comprehensively.

Despite these gains, practical collaborative perception at the wireless edge remains constrained by three intertwined hurdles: bandwidth-hungry multi-camera communication, fragile robustness under calibration drift and wireless impairments, and GPS-denied low-altitude navigation for resource-constrained aerial vehicles. These challenges are fundamentally coupled---bandwidth scarcity forces selective transmission that must respect data quality and freshness, while aerial platforms encounter all three constraints simultaneously at extreme levels. These communication challenges are compounded by compute and storage bottlenecks on embedded platforms that struggle to execute deep models in real time or archive historical context~\cite{xu2024unleashing,padmanabhan2023gemel}, motivating efficient spatial memory representations through predictive coding~\cite{fang2025sharedspatialmemorypredictive}. This dissertation establishes task-oriented communication as the organizing framework that addresses these challenges by prioritizing perception success rather than bit-level fidelity.

\section{Communication Bottlenecks in Multi-Camera Collaborative Perception}

Dense multi-camera deployments in smart city infrastructure promise comprehensive situational awareness for traffic management, surveillance, and navigation, yet the data volumes they generate quickly overwhelm shared wireless channels. A single 1080p/30 fps stream already yields roughly 1.5~Gbps of raw data; after standard compression it still consumes several megabits per second, so even moderate-size networks exceed the sustainable capacity of vehicular or WiFi infrastructure and render time-sensitive perception stale as latency accumulates~\cite{corneo2021much,fang2024pacp}.

Blindly relaying every view also ignores two dominant forms of redundancy~\cite{he2020multi,YANG2023103982}. Overlapping viewpoints create spatial duplication, while successive frames differ little temporally; conventional codecs operate on each stream independently and optimize pixel fidelity metrics such as PSNR or SSIM~\cite{wallace1992jpeg,han2021technical,shao2023task}. They therefore devote bitrate to textures and color gradients valued by human viewers instead of the semantic edges, object identities, and occupancy cues that actually determine detection accuracy~\cite{yang2022traffic,liu2023efficient}. Prior semantic and task-oriented communication frameworks—spanning metaverse sensing~\cite{10007890}, cross-system compression via constrained policy optimization~\cite{meng2024taskoriented,10422886}, UAV-focused saliency encoders~\cite{kang2022task}, federated semantic learning~\cite{wei2023federated}, and adaptive edge scheduling such as RECL~\cite{khani2023recl}—highlight the promise of transmitting task-specific features. However, most assume single-camera inputs and static priority assignments, leaving multi-camera redundancy and dynamic channel conditions unaddressed. The result is a fundamental inefficiency: bandwidth is spent on perception-irrelevant detail while task-critical signals remain under-represented for downstream fusion.

Mobility exacerbates the issue because wireless capacity fluctuates across time and across cameras. Static bitrate allocations cannot react to fading or interference, and treating all cameras equally wastes scarce transmission opportunities when only a few sensors capture occlusion-free evidence. Recent advances in learning to remove obstructions~\cite{li2025instruct2seelearningremoveobstructions} and composite degradation restoration~\cite{guo2024onerestore} demonstrate the potential for improving perceptual quality, yet they primarily address single-camera processing rather than multi-agent collaboration. Edge computing platforms must therefore decide which sources deserve airtime under tight budgets~\cite{padmanabhan2023gemel,li2023esmo,wu2024ilcas}. This \textit{collaborator selection problem} requires ranking agents by viewpoint novelty, occlusion coverage, and instantaneous channel reliability~\cite{liu2020when2com,kim2019schednet}. Simple strategies based on distance~\cite{adil2021enhanced}, signal strength~\cite{9849675}, or fairness indices~\cite{yu2019deep,9681261} disregard these perception-aware factors, forcing the ego system to ingest low-quality or redundant data while starving informative collaborators~\cite{lyu2022distributed,liao2024bat,10262233}.

\begin{figure}[t]
  \centering
  \includegraphics[width=0.7\textwidth]{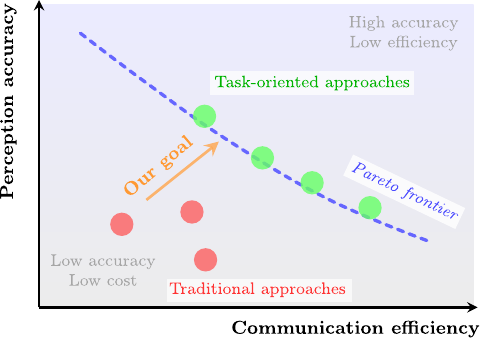}
  \caption{Task-oriented collaborative perception achieves better accuracy--efficiency trade-offs by prioritizing perception-relevant information over bit-level fidelity. Our frameworks move toward the Pareto frontier by jointly optimizing who collaborates, what to transmit, and when to transmit.}
  \label{fig:tradeoff}
  \vspace{-3mm}
\end{figure}

\textbf{Addressing the communication bottleneck.} Scaling collaborative perception therefore hinges on eliminating cross-view redundancy and prioritizing transmissions that deliver maximal task gain per bit. Information-theoretic formulations~\cite{tishby2000information,alemi2017deep,hu2024survey} provide the right abstraction by explicitly trading bitrate against task utility. As 
illustrated in Figure~\ref{fig:tradeoff}, traditional approaches either waste 
bandwidth on perception-irrelevant details (high cost, low accuracy) or 
sacrifice accuracy through indiscriminate compression (low cost, low accuracy). 
Task-oriented collaborative perception moves toward the Pareto frontier by 
jointly optimizing who collaborates, what to transmit, and when to transmit. The Priority-Aware Collaborative Perception framework in Chapter~\ref{chapter:pacp} addresses collaborator selection and adaptive compression for connected vehicles, while the Prioritized Information Bottleneck framework in Chapter~\ref{chapter:pib} generalizes these principles to multi-camera edge analytics by embedding sensing- and channel-aware priority weights into the bottleneck objective~\cite{fang2025ton}. Together they enable adaptive compression and scheduling policies that preserve collaborative BEV accuracy while staying within multi-camera bandwidth envelopes envisioned for future smart-city deployments~\cite{chen2023vehicle}.

\section{Robustness Challenges in Mobile Collaborative Perception Systems}

Real deployments must withstand mechanical shocks, time-varying channels, and rapidly changing scenes, making robustness as critical as bandwidth efficiency. Three recurring failure modes—calibration drift, wireless impairments, and information staleness—capture how physical and communication dynamics can cascade into perception errors if ignored.

\textbf{Calibration drift.} Mobile agents constantly jostle cameras and LiDAR sensors, perturbing extrinsic parameters that align each view to a shared frame~\cite{yang2024robust,qiu20223d,yuan2021pixel}. Traditional checkerboard-style recalibration~\cite{tabb2019calibration} or manual surveying~\cite{ozuysal2004manual} is infeasible mid-mission, motion-based estimators~\cite{su2023online} accumulate noise, and semantic self-calibration via Re-ID-based matching~\cite{Xu_2021_CVPR} still requires sizeable feature exchanges. The challenge is to maintain geometric consistency without consuming bandwidth that should carry perception evidence.

\textbf{Wireless impairments.} Multirobot systems must tolerate packet loss, fading, and heterogeneous link qualities well beyond the assumptions made by channel-agnostic task-oriented codecs~\cite{shao2023task,kang2022personalized}. Retransmission-based reliability control adds tens of milliseconds of delay—already too late for collision avoidance—and corrupted feature maps can mislead fusion when all packets are weighted equally~\cite{pensia2020extracting}. Robust collaborative perception therefore needs channel-aware compression and fusion strategies that recognize and down-weight unreliable contributions rather than naively queueing ever more retries.

\textbf{Information staleness.} Even intact packets become useless once dynamic targets move past the sensed location. Classical Age-of-Information formulations~\cite{yang2022mixed,abedi2024safety} treat all sources symmetrically, yet collaborative perception depends on viewpoint-specific coverage: a slightly older but unobstructed observation may outweigh a fresh but heavily occluded one~\cite{he2020multi,fangAgeInformationEnergy2022}. Prioritizing transmissions must therefore consider both freshness and semantic value to prevent fusing outdated trajectories.

These robustness gaps motivate the Robust Adaptive Collaborative Perception framework in Chapter~\ref{chapter:racp}, which jointly reasons about calibration, channel reliability, and freshness when deciding what to transmit and fuse.

\section{Collaborative Perception for the Low-Altitude Economy: GPS-Denied Navigation Challenges}

Urban low-altitude corridors envisioned for aerial logistics and inspection demand precise navigation even when GPS signals are blocked, jammed, or distorted~\cite{deng2024uav,wang2024uav,sathaye2022experimental}. Multi-camera visual localization is the most scalable fallback because urban environments provide rich visual landmarks~\cite{wang2023uavnav,zhang2022cvids}, yet lightweight UAV platforms confront far harsher constraints than ground vehicles. Recent advances in UAV trajectory planning with reconfigurable intelligent surfaces~\cite{HuangTMC2025} and game-theoretic approaches for heterogeneous vehicle networks~\cite{DingIPCCC2025} address complementary aspects of UAV communication infrastructure, but the core challenge of bandwidth-efficient visual encoding remains.

\textbf{Extreme bandwidth limits.} Power- and spectrum-constrained radios often share congested ISM bands, leaving well under a megabit per second for all cameras combined while control loops still expect 10--30~Hz updates~\cite{wang2024aoi}. Off-the-shelf codecs tuned for human viewing consume this budget even for a single stream and incur encoding delays incompatible with agile flight~\cite{wallace1992jpeg,H264,bossen2012hevc}. UAV navigation therefore needs task-oriented compression that preserves landmarks and geometric cues with orders-of-magnitude less data, as early semantic encoders for aerial sensing only hint at~\cite{kang2022task,yuan2024split}.

\textbf{Cross-view redundancy.} Forward, downward, and lateral cameras frequently capture overlapping structures, yet most task-oriented codecs operate on each view independently~\cite{kang2022task,wang2020learning}. Variational Information Bottleneck formulations~\cite{alemi2017deep,wang2023selfsuper} maximize task relevance per view but still waste bits re-encoding repeated facades or road markings when no mechanism enforces inter-view independence. Eliminating redundancy across perspectives is essential before compression can meet aerial bandwidth envelopes, especially for collaborative visual-inertial SLAM pipelines~\cite{wang2023uavnav,zhang2022cvids}.

\textbf{Severe onboard computation constraints.} Embedded flight controllers lack the headroom to run heavy neural encoders at video rate, forcing split computing pipelines that offload localization to edge servers~\cite{deng2024uav,qu2025mobile}. However, aggressive neural compression inflates encoder latency on the UAV, whereas lightweight encoders flood the link and increase transmission delay~\cite{yuan2024split,furutanpey2024frankensplit}. Balancing compute load and bitrate is therefore a joint optimization problem, not an afterthought, and motivates orthogonally constrained VIB designs that integrate automatic relevance determination and cross-view diversity enforcement—capabilities beyond classical formulations~\cite{alemi2017deep}.

Chapter~\ref{chapter:paperthree} introduces the Orthogonally-constrained Variational Information Bottleneck (O-VIB), which prunes non-informative latent dimensions, enforces cross-view diversity, and partitions computation between UAV and edge nodes to meet these GPS-denied navigation requirements.

\section{Thesis Contributions}

This dissertation makes four principal contributions that systematically address the fundamental questions of collaborative perception—\textit{who} should collaborate, \textit{what} data to transmit, and \textit{when} to transmit—establishing task-oriented communication as a comprehensive framework across diverse application domains:

\textbf{First}, the Priority-Aware Collaborative Perception (PACP) framework~\cite{fang2024pacp} answers the \textit{collaborator selection problem} (the ``who-to-collaborate'' question) for connected vehicles. BEV-match quantifies viewpoint correlation, producing priority weights that feed a two-stage optimization combining rate allocation and submodular link selection, while adaptive autoencoders tailor compression to each collaborator’s priority and channel state.

\textbf{Second}, the Prioritized Information Bottleneck (PIB) framework~\cite{fang2025ton,fang2024pib} determines \textit{what} each camera should transmit. By generalizing PACP's priority weights and embedding them directly into the information bottleneck objective, PIB aggressively removes spatial and temporal redundancy, couples compression with resource allocation, and learns distributed scheduling policies via combinatorial bandits~\cite{xiong2023reinforcement} to stay responsive to edge dynamics~\cite{wallace1992jpeg,H264,bossen2012hevc,han2021technical}.

\textbf{Third}, Robust Adaptive Collaborative Perception (R-ACP) completes the \textit{when-to-transmit} dimension by unifying data freshness, calibration, and channel reliability. The Age of Perceived Targets metric~\cite{fangAgeInformationEnergy2022} ranks transmissions based on both recency and viewpoint quality, channel-aware self-calibration~\cite{Xu_2021_CVPR,yang2022traffic} preserves geometric consistency, and priority-aware fusion filters unreliable packets so perception degrades gracefully under loss.

\textbf{Fourth}, Orthogonally constrained Variational Information Bottleneck (O-VIB) extends the ``what-to-transmit'' question to GPS-denied edge-aerial visual navigation~\cite{wang2023uavnav,zhang2022cvids}. Automatic relevance determination~\cite{molchanov2017variational} and orthogonality constraints prune redundant latent dimensions, while a split computing design divides lightweight encoders on UAVs from heavyweight localization at the edge to satisfy Low-Altitude Economy constraints~\cite{deng2024uav,wallace1992jpeg,li2024webp}.

\begin{figure}[t]
  \centering
  \includegraphics[width=\textwidth]{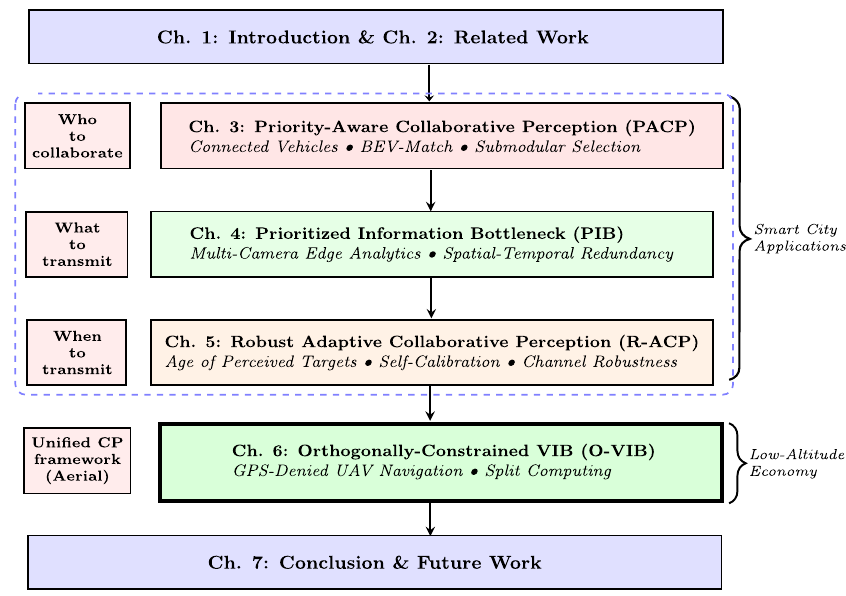}
  \caption{Organization of this dissertation. Chapters \ref{chapter:pacp}--\ref{chapter:racp} develop foundational 
task-oriented methods addressing who collaborates, what to transmit, and when 
to transmit for Smart City applications (connected vehicles, multi-camera edge 
analytics, mobile robotics). Chapter \ref{chapter:paperthree} synthesizes and extends these principles 
into a unified framework for GPS-denied aerial navigation in the Low-Altitude 
Economy, where all three challenges manifest simultaneously under extreme 
resource constraints.}
  \label{fig:organization} 
  \vspace{-3mm}
\end{figure}

Collectively, PACP, PIB, R-ACP, and O-VIB form a coherent who-what-when framework 
that scales task-oriented communication from Smart City road networks to GPS-denied 
air corridors in the Low-Altitude Economy. Figure~\ref{fig:organization} 
illustrates the organization of this dissertation: Chapters \ref{chapter:pacp}--\ref{chapter:racp} develop 
foundational methods for vehicular and multi-camera edge systems, while Chapter~\ref{chapter:paperthree} extends these principles to GPS-denied aerial navigation in the Low-Altitude Economy, where all three challenges manifest simultaneously under extreme resource constraints.

\section{Thesis Outline}

\begin{itemize}[leftmargin=*]
    \item \textbf{Chapter~\ref{chap:related-work}} surveys collaborative perception, multi-view learning, information bottlenecks, and wireless scheduling to motivate the proposed frameworks.
    \item \textbf{Chapter~\ref{chapter:pacp}} details PACP for connected vehicles, introducing BEV-match priorities and priority-aware bandwidth allocation.
    \item \textbf{Chapter~\ref{chapter:pib}} generalizes these priorities through PIB, coupling information bottlenecks with distributed scheduling for multi-camera edge analytics.
    \item \textbf{Chapter~\ref{chapter:racp}} presents R-ACP, which unifies freshness, calibration, and packet-loss robustness via the Age of Perceived Targets.
    \item \textbf{Chapter~\ref{chapter:paperthree}} develops O-VIB for GPS-denied UAV navigation, balancing cross-view compression with edge-aerial split computing.
    \item \textbf{Chapter~\ref{chapter:conclusion}} summarizes key takeaways and outlines future extensions of task-oriented communications.
\end{itemize}

\cleardoublepage
\chapter{Related Work}
\label{chap:related-work}

This chapter provides a comprehensive review of existing research relevant to the three core challenges addressed in this dissertation: communication efficiency in multi-camera collaborative perception, robustness of mobile collaborative systems, and edge-aerial collaboration for GPS-denied navigation. We position our contributions within the broader research landscape, identifying key gaps that motivate the proposed frameworks. Unlike the Introduction, which articulates the challenges and their significance, this chapter critically examines prior solutions, their limitations, and how our work advances beyond the current state-of-the-art.

\section{Communication-Efficient Collaborative Perception at the Edge}
\label{sec: Communication-Efficient Collaborative Perception at the Edge}

Collaborative perception systems at the wireless edge have attracted increasing attention as a solution to overcome the limitations of single-agent perception. However, the massive data volumes generated by modern sensors create fundamental communication bottlenecks. This section reviews existing approaches to address bandwidth constraints in edge-based collaborative perception, providing context for our Prioritized Information Bottleneck framework.

\subsection{Task-Oriented and Semantic Communications}

Task-oriented and semantic communications shift the goal of wireless transmission from pixel fidelity to downstream task accuracy~\cite{shao2023task,shao2024theory}. By extracting compact features tailored to detection or tracking, they demonstrate that semantic correctness—not PSNR—should guide rate allocation for edge perception.

Shao~\textit{et~al.}~\cite{shao2023task} exemplify this shift through learned encoders that jointly compress and schedule edge video analytics streams, but their single-camera design leaves cross-view redundancy untouched. Broader semantic frameworks illustrate this versatility through diverse applications: metaverse sensing~\cite{10007890}, cross-system policy optimization~\cite{meng2024taskoriented,10422886}, system surveys~\cite{zhang2024intellicise}, UAV saliency transmission~\cite{kang2022personalized}, federated semantic learning and vehicular crowdsensing~\cite{wei2023federated,ma2026sense4fl}, retrieval-augmented agentic reasoning with semantic information gain~\cite{hu2026optimizing}, real-time intelligent healthcare via federated digital twins with Age-of-Information optimization~\cite{WuMNET2025}, and lightweight distributed training for swarms~\cite{hou2025lightweight,hou2025distributed}.

Despite this momentum, most approaches assume homogeneous data sources or static importance across views. Multi-camera collaborative perception must juggle heterogeneous viewpoints, overlapping coverage, and fluctuating channel quality; treating every latent equally wastes bandwidth and ignores perception value gradients.

Empirical studies on lossy collaborative perception confirm that compression artifacts and channel impairments can severely distort detection confidence~\cite{li2023learning}, motivating the priority-aware, multi-camera designs developed in Chapters~\ref{chapter:pacp} and~\ref{chapter:pib}, which explicitly couple compression fidelity with viewpoint utility and channel state.

\subsection{Information Bottleneck Theory and Applications}

The Information Bottleneck (IB) principle~\cite{tishby2000information} formalizes the trade-off between compression and task relevance by learning representations that retain only what is predictive for downstream targets. Variational Information Bottleneck (VIB)~\cite{alemi2017deep} makes this idea practical for deep networks, spawning a rich literature surveyed by Hu~\textit{et~al.}~\cite{hu2024survey}.

Extensions strengthen VIB against adversaries~\cite{pensia2020extracting}, adapt it to multi-view clustering~\cite{wang2023selfsuper}, and even guide multi-agent communication protocols in reinforcement learning~\cite{wang2020learning}, illustrating IB's breadth.

Yet these formulations typically treat every view uniformly. Collaborative perception demands IB objectives that weight sensing viewpoints by coverage, occlusion, and channel quality; integrating such priorities directly into the bottleneck remains unexplored and motivates the Prioritized Information Bottleneck in Chapter~\ref{chapter:pib}.

\subsection{Edge Video Analytics Systems}

Edge computing processes visual streams near the sensors to meet real-time, privacy-sensitive requirements in urban analytics and autonomy~\cite{padmanabhan2023gemel,dai2022respire,corneo2021much,Ponemon2021}. Moving inference from distant clouds to roadside or on-premise nodes trims latency and reduces exposure of raw footage.

System designers tackle the accuracy–resource trade-off through joint scheduling and model management: ESMO balances frame selection and model caching~\cite{li2023esmo}, RECL reuses and retrains scene-specific models~\cite{khani2023recl}, Shuoyao adapts frame resolution via reinforcement learning~\cite{wang2023shuoyao}, and Gemel merges specialized models to fit limited memory footprints~\cite{padmanabhan2023gemel}.

\textbf{Cross-camera coordination.} Cross-camera analytics magnify the scheduling challenge because redundancy now spans both time and space. ILCAS~\cite{wu2024ilcas} and Yang~\textit{et~al.}~\cite{YANG2023103982} exploit camera cooperation for traffic surveillance, yet still treat compression independently per stream and overlook redundancy across overlapping views, leading to wasted bandwidth when networks densify.

Edge-assisted driving frameworks such as F-Cooper~\cite{chen2019f} and throughput-driven RSU schedulers~\cite{an2024throughput,9718315} offload fusion but continue to push high-dimensional voxel features over congested links. Even lossy-aware V2V schemes~\cite{li2023learning} decouple compression from scheduling, leaving a gap for feature-level, priority-aware compression that exploits spatial-temporal correlations before transmission.

\subsection{Collaborator Selection and the Who-to-Collaborate Problem}

The collaborator selection problem—choosing which agents should transmit when bandwidth is scarce—remains the linchpin of multi-camera collaborative perception because sensing value varies dramatically across viewpoints. Yet most systems still rely on heuristics or fairness policies that ignore perception utility and consequently waste spectrum on low-impact collaborators.

Learned schedulers partially address the issue: When2com uses attention-based handshakes to decide who talks~\cite{liu2020when2com}, SchedNet~\cite{kim2019schednet} and FlowComm~\cite{du2021flowcomm} limit broadcasts via centralized policies, and GA-Comm~\cite{liu2020gacomm} plus MAGIC~\cite{niu2021multi} introduce distributed graph-based coordination. However, these methods target discrete-action MARL settings and rarely account for lossy wireless channels or redundant BEV coverage.

Fairness-driven vehicular schemes~\cite{yu2019deep,9681261,lyu2022distributed,9204672} maintain connectivity but treat all collaborators symmetrically, allowing redundant or ``poisonous'' streams to occupy bandwidth better spent on unobstructed views.

Priority-aware schedulers begin to differentiate collaborators—behavior-aware trajectory weighting~\cite{liao2024bat}, latency-aware queueing~\cite{10262233}, edge-assisted SLAM assignments~\cite{10327699}, and throughput-oriented CAV gating~\cite{an2024throughput}—yet they each address a single aspect—trajectory prediction, latency, SLAM accuracy, or throughput—and stop short of coupling BEV correlation, communication costs, and compression fidelity.

Consequently, most resource allocation pipelines still decouple compression from selection: features are encoded first, then scheduling decisions operate on fixed representations. Chapter~\ref{chapter:pacp} closes this gap by jointly optimizing who transmits and at what fidelity via priority-aware compression and submodular scheduling.

\subsection{V2V Communication Optimization}

Distributed graph algorithms, cooperative relays, NFV-enabled multicast schemes~\cite{lyu2022distributed,9204672,8812911}, and interest-aware BEV multicasting~\cite{ma2026birdcast} enhance V2V throughput at the network layer, while Jain-index scheduling~\cite{9681261} enforces fairness. However, these MAC/routing optimizers remain agnostic to perception semantics, implicitly assuming every vehicle should transmit—an assumption that collapses in dense urban corridors where many views are redundant or low quality~\cite{chen2023vehicle}. Without perception-aware ranking, spectral gains still collapse under the sheer number of potential collaborators.

Compression-aware designs face similar shortcomings: early encoders such as V2VNet~\cite{wang2020v2vnet} and classical JPEG/MPEG pipelines~\cite{skodras2001jpeg,8945224} operate oblivious to channel dynamics, whereas more recent modulated autoencoders~\cite{yang2020variable} and queue-aware schedulers~\cite{luo2022learning,li2023learning} treat bitrate control separately from collaborator selection. Chapter~\ref{chapter:pacp} bridges this gap by coupling priority assignment, V2V link selection, and adaptive compression within a single optimization.

Taken together, Section~\ref{sec: Communication-Efficient Collaborative Perception at the Edge} shows that existing systems optimize either who, what, or when in isolation. Chapters~\ref{chapter:pacp} and~\ref{chapter:pib} therefore introduce priority-aware collaborative perception that intertwines these decisions through BEV-based utility and information bottleneck compression.

\section{Robust Collaborative Perception for Mobile Systems}
\label{sec: Robust Collaborative Perception for Mobile Systems}

Mobile collaborative perception systems face robustness challenges fundamentally different from stationary deployments. Sensor mobility introduces calibration drift, wireless channels exhibit time-varying impairments, and information freshness critically impacts fusion quality. This section reviews existing approaches to these challenges, motivating our Robust Adaptive Collaborative Perception framework.

\subsection{Robust Multi-Sensor Fusion}

Multi-sensor fusion has long mitigated blind spots by combining complementary observations~\cite{10557621}, but classical Kalman-style filters~\cite{khodarahmi2023review} assume pristine calibration and tractable noise models that rarely hold in mobile collaborative settings.

Modern multi-camera pipelines tackle occlusion through graph-based association~\cite{he2020multi}, Siamese tracking~\cite{liu2023efficient}, multi-layer projection~\cite{qiu20223d}, and mutual-view information graphs for adaptive adversarial collaborative perception~\cite{tao2026learning}. Recent work extends robust fusion to challenging domains including universal maritime object detection through active cross-domain generation~\cite{guo2025neptune-x}, asynchronous multimodal data fusion for vessel traffic surveillance~\cite{guo2023asynchronous}, and composite degradation handling~\cite{guo2024onerestore}. Yet these fusion networks still presuppose that each view is spatially aligned and reliably delivered.

Once calibration drifts or wireless impairments corrupt features, these fusion networks lack mechanisms to detect misalignment or down-weight unreliable inputs, motivating R-ACP's design in Chapter~\ref{chapter:racp}, which integrates channel-aware self-calibration and reliability-weighted fusion to handle misalignment and packet corruption jointly.

\subsection{Online Extrinsic Calibration}

Extrinsic calibration aligns each camera to a shared frame, yet traditional pattern-based, manual, or feature-matching methods~\cite{yang2024robust,tabb2019calibration,ozuysal2004manual,yuan2021pixel} assume controlled setups and cannot keep pace with mounting perturbations on mobile robots.

Motion- or semantics-driven alternatives—such as high-speed orientation tracking~\cite{su2023online}, edge-alignment for LiDAR-camera rigs~\cite{yin2023automatic}, and Re-ID-based cues for wide baselines~\cite{Xu_2021_CVPR}—remove calibration targets but depend on reliable odometry and heavy feature exchanges.

Across these approaches, bandwidth usage and channel quality remain afterthoughts; calibration updates often flood the same links that carry perception features, and no prior work adapts calibration frequency based on wireless conditions. R-ACP therefore couples channel-aware self-calibration with adaptive compression so accuracy and communication efficiency co-evolve rather than compete.

\subsection{Wireless Channel Robustness}

Fading, interference, and multi-user contention routinely corrupt V2X packets, while ARQ/FEC protections~\cite{feng2023evaluating} either introduce intolerable delay or waste redundancy uniformly across packets even though time-critical perception updates~\cite{yang2022mixed,abedi2024safety} deserve preferential treatment. Recent advances in vehicular platooning with wireless federated learning~\cite{WuTON2025} demonstrate the importance of resource-aware control under dynamic channel conditions, yet primarily target control-loop optimization rather than perception feature delivery.

Existing robustness efforts emphasize sensor redundancy or hardware faults~\cite{yang2024robust} and often assume channels deliver encoded features intact~\cite{shao2023task,kang2022personalized,wei2023federated}. Consequently, bandwidth-hungry perception streams~\cite{fang2024pacp} enter lossy links without any notion of feature importance, so a single corrupted tensor can derail fusion downstream.

Graceful degradation demands joint channel- and perception-aware strategies: important features should receive stronger protection, and fusion networks must recognize and down-weight unreliable packets. R-ACP addresses this through joint priority-aware channel coding and reliability-weighted fusion that recognizes per-packet importance.

\subsection{Information Freshness and Age of Information}
\label{sec: Information Freshness and Age of Information}

The Age of Information (AoI) framework~\cite{fang2021aoi,fangAgeInformationEnergy2022} measures how stale sensor updates become; minimizing it has proven effective for correlated camera networks~\cite{he2018minimizing} and broader status-update systems spanning energy-harvesting massive access, UAV-assisted sensing, and URLLC transmission~\cite{feng2023age,wang2024aoi}.

Extensions incorporate task semantics and safety—e.g., mixed game-theoretic scheduling for pandemic monitoring~\cite{yang2022mixed}, safety-aware platooning~\cite{abedi2024safety}, and Age of Incorrect Information that accounts for accuracy~\cite{maatouk2020age}. Recent studies further generalize freshness into AI-driven multi-dimensional ``X of Information'' metrics for networked systems~\cite{Wu2026COMST} and couple it with sensitivity-aware federated unlearning in mobile edge computing~\cite{Ding2026ICDCS}.

Yet these formulations still treat each source symmetrically. Collaborative perception depends on heterogeneous viewpoints where a slightly stale but unobstructed observation can outweigh a fresh occluded view. Capturing freshness jointly with sensing quality motivates the Age of Perceived Targets metric that R-ACP introduces.

Consequently, the robustness literature in Section~\ref{sec: Robust Collaborative Perception for Mobile Systems} leaves calibration, channel protection, and freshness loosely coupled. Chapter~\ref{chapter:racp} responds with R-ACP, which co-designs self-calibration, priority-aware coding, and AoPT scheduling to keep fusion reliable under mobility.

\section{Edge-Aerial Collaboration for GPS-Denied Visual Navigation}
\label{sec: Edge-Aerial Collaboration for GPS-Denied Visual Navigation}

The Low-Altitude Economy envisions widespread unmanned aerial vehicle deployment in diverse applications such as cargo delivery, traffic monitoring, and disaster relief~\cite{deng2024uav,wang2024uav}, demanding reliable and precise localization. Such deployments build on cooperative distributed UAV networks~\cite{wang2017taking}, space-air-ground integrated IoT with joint hovering altitude and power control~\cite{wang2019joint}, and multi-layer low-altitude economy network architectures enabled by reinforcement learning~\cite{Wang2026DeployableLAE}. While global navigation satellite systems (GNSS) remain a common localization method, their susceptibility to interference and spoofing significantly undermines reliability~\cite{sathaye2022experimental}. This vulnerability becomes particularly acute in dense urban areas where buildings create ``urban canyons'' that block satellite signals, multipath effects corrupt ranging measurements, and intentional jamming or spoofing attacks compromise navigation integrity. This section reviews existing solutions for visual navigation in GPS-denied scenarios, providing context for our Orthogonally-constrained Variational Information Bottleneck framework.

\subsection{Visual Localization in GPS-Denied Environments}
\label{sec: Visual Localization in GPS-Denied Environments}

Visual SLAM and VO provide GNSS-free localization by tracking features across frames~\cite{zhang2022cvids}, sometimes aided by fiducials for infrastructure inspection~\cite{wang2023uavnav}. These systems validate the feasibility of multi-agent visual-inertial fusion but often assume markers, dense databases, or copious bandwidth for sharing descriptors. Related efforts also adapt vision models directly on movable agents without manual labeling~\cite{malearning}, but they emphasize deployment-time model adaptation rather than bandwidth-efficient multi-view localization. Continual learning at the edge pursues a similar goal of adapting models on resource-limited devices~\cite{Wu2026TNSE}, and federated multimodal continual learning further exposes how distributed agents forget across modalities~\cite{Wu2026TMM}. These efforts likewise leave the communication cost of sharing localization features unaddressed.

Most pipelines are tuned for ground robots or AR devices with ample compute and connectivity, leaving UAV-specific concerns—multi-camera redundancy, severe bitrate limits, and lightweight inference—largely untouched. This gap motivates the O-VIB framework, which tailors visual localization to edge-aerial constraints.

\subsection{Edge-Aerial Collaboration Architectures}
\label{sec: Edge-Aerial Collaboration Architectures}

Edge-aerial frameworks exploit ground compute to compensate for UAV resource limits, spanning MEC resource pooling~\cite{deng2024uav}, surveys of mobile edge intelligence~\cite{qu2025mobile,qu2024trimcaching,hou2022edge}, and secure multi-UAV coordination via consensus or blockchain primitives~\cite{wang2024uav,wang2024blockchain,wang2025lightweight,chen2024joint,feng2023evaluating}. Related studies on coordinated unmanned networks and resource-aware information collection—including stochastic optimization in IoUT~\cite{9451536}, heterogeneous multi-AUV cooperation~\cite{fang2021heterogeneous}, cooperative UAV-USV-UUV target hunting~\cite{wei20233u}, differential game-based deep reinforcement learning for underwater target hunting~\cite{wei2023differential}, and local frame-enhanced deep reinforcement learning for multiagent pursuit-evasion games~\cite{Wang2026LocalFrame}—likewise underscore the importance of jointly designing communication, coordination, and sensing in resource-constrained multi-agent systems. Recent work addresses trajectory planning in RIS-assisted systems with accelerated federated learning~\cite{HuangTMC2025}, game-theoretic collaborative learning in UAV-assisted heterogeneous networks~\cite{DingIPCCC2025}, and multi-agent reinforcement learning for security in mobile edge computing~\cite{DingICNC2025}. At the networking layer, UAV studies address mobility-aware adaptive routing~\cite{Wang2026EDP}, fixed-time topology reconfiguration with disturbance rejection~\cite{Zhang2026FixedTimeUAV}, integrated satellite-UAV physical layer security~\cite{Li2026SecuringSky}, and privacy-preserving federated or split learning for integrated sensing, computation, and communication~\cite{Chen2026DPFedAS,hou2025splitfederated}. Task-oriented transmission further reduces communication overhead by transmitting only features relevant to localization~\cite{kang2022task}, highlighting the promise of split computing for perception.

Yet these systems generally target resource allocation, throughput optimization, or consensus protocols rather than the geometry-preserving compression and latency-compute trade-offs required for visual navigation. The core trade-off—heavy encoders that compress well but exceed onboard compute, versus lightweight encoders that flood the uplink~\cite{wang2024aoi}—remains unresolved, motivating the split design of O-VIB.

\subsection{Task-Oriented Compression for Navigation}
\label{sec: Task-Oriented Compression for Navigation}

Task-oriented compression pipelines already show promise for UAV analytics: saliency-aware encoders~\cite{kang2022task} and split-computing schemes such as scalable feature compression~\cite{yuan2024split} or FrankenSplit's shallow bottlenecks~\cite{furutanpey2024frankensplit} tailor bitrates to available bandwidth. Application-aware twin-in-the-loop planning extends this idea to federated split learning over wireless edge networks~\cite{Ding2026JSAC}.

However, these methods are largely single-camera and therefore ignore overlapping views. Even VIB-based formulations~\cite{alemi2017deep} allocate capacity per camera independently, causing redundant landmark features to be encoded repeatedly—a critical inefficiency for bandwidth-starved UAVs where forward and downward cameras capture the same building facades from different angles. O-VIB tackles this by enforcing cross-view diversity during compression.

\subsection{Multi-View Redundancy and Feature Independence}

Multi-view learning already encourages complementary and shared representations~\cite{wang2023selfsuper}, while Automatic Relevance Determination prunes redundant latent dimensions through variational dropout~\cite{molchanov2017variational}.

Yet these tools primarily serve representation learning, not ultra-low-bitrate communication. No prior work integrates ARD-style pruning and orthogonality constraints within VIB to guarantee cross-view independence while meeting localization accuracy—the gap that O-VIB addresses in Chapter~\ref{chapter:paperthree} through joint dimension pruning and diversity enforcement.

Section~\ref{sec: Edge-Aerial Collaboration for GPS-Denied Visual Navigation} therefore motivates Chapter~\ref{chapter:paperthree}, where O-VIB couples cross-view compression with edge-aerial split computing to satisfy GPS-denied navigation demands.

\section{Summary}

This chapter systematically identified gaps across three dimensions of collaborative perception spanning Smart City infrastructure and Low-Altitude Economy deployments. In communication-efficient perception (Section~\ref{sec: Communication-Efficient Collaborative Perception at the Edge}), existing work optimizes isolated components—compression, scheduling, or collaborator selection—without jointly reasoning over redundancy, channel variability, and collaborator value, limiting scalability for dense Smart City camera networks. In robustness (Section~\ref{sec: Robust Collaborative Perception for Mobile Systems}), calibration, channel protection, and freshness remain loosely coupled despite their interdependence in mobile vehicular and robotic fleets. In edge-aerial navigation (Section~\ref{sec: Edge-Aerial Collaboration for GPS-Denied Visual Navigation}), localization-focused split computing and multi-view compression are absent despite extreme resource constraints in Low-Altitude Economy operations.

The following chapters address these gaps through a unified task-oriented framework tailored to these application domains. Chapters~\ref{chapter:pacp} and~\ref{chapter:pib} answer who collaborates and what to transmit for Smart City vehicular and multi-camera networks via priority-aware compression and bottleneck objectives. Chapter~\ref{chapter:racp} determines when to transmit by jointly reasoning about calibration, reliability, and freshness in mobile collaborative systems. Chapter~\ref{chapter:paperthree} extends this framework to the Low-Altitude Economy through cross-view diversity enforcement and split computing for GPS-denied UAV navigation.

\cleardoublepage
\chapter{Priority-Aware Collaborative Perception for Connected Autonomous Vehicles}
\label{chapter:pacp}

This chapter presents the Priority-Aware Collaborative Perception (PACP) framework, addressing communication and computing bottlenecks in connected and autonomous vehicle (CAV) networks through the first application of priority-based resource allocation to collaborative perception. As introduced in Chapter~\ref{chapter:introduction}, CAVs rely on exchanging perception data through vehicle-to-vehicle (V2V) communications to overcome inherent limitations of single-vehicle sensing, including occlusions, blind spots, and restricted fields of view. However, the Bird's Eye View (BEV) perception paradigm, while providing comprehensive spatial awareness, generates massive data volumes that quickly saturate wireless channels. Existing fairness-based transmission schemes that treat all vehicles equally fail to account for the varying importance of different perception sources, leading to inefficient bandwidth allocation where critical information from well-positioned vehicles competes equally with redundant or corrupted data from poorly-situated collaborators.

The key innovation of this work lies in introducing the BEV-match mechanism that quantifies the correlation between nearby CAVs and the ego vehicle based on perception overlap and channel quality, establishing priority weights that guide differentiated resource allocation. Unlike the general multi-camera edge analytics framework developed in Chapter~\ref{chapter:pib}, PACP addresses CAV-specific challenges including highly dynamic V2V channel conditions, vehicular mobility patterns, and the unique geometry of BEV-based perception. By formulating collaborative perception as a two-stage optimization problem combining nonlinear programming for transmission rate and compression ratio with submodular optimization for link establishment, PACP achieves near-optimal solutions with theoretical guarantees. The framework integrates a deep learning-based adaptive autoencoder that adjusts compression quality based on priority weights and channel states, enabling graceful degradation under bandwidth constraints. Extensive simulations on the CARLA platform with the OPV2V dataset demonstrate that PACP improves utility value by 8.27\% and Average Precision at Intersection over Union (AP@IoU) by 13.60\% compared to state-of-the-art schemes while reducing communication overhead.

The remainder of this chapter is organized as follows. Section~\ref{sec:pacp-system-model} presents the V2X-aided system model including V2V channel modeling and IoU-based performance metrics. Section~\ref{sec:Priority-Aware Perception Scheme} introduces the priority-aware collaborative perception framework with the BEV-match mechanism and utility maximization formulation. Section~\ref{sec:A Two-Stage Optimization Framework for Utility Maximization} develops the two-stage optimization approach combining nonlinear programming and submodular optimization with deep learning-based adaptive compression. Section~\ref{sec:Simulation Results And Discussions} provides comprehensive performance evaluation results. Finally, Section~\ref{sec:PACP-Conclusion} concludes the chapter and establishes connections to subsequent work on generalized prioritized information bottleneck theory in Chapter~\ref{chapter:pib}.
\section{System Model}
\label{sec:pacp-system-model}

\begin{table}[t]
  \caption{{\color{black}Summary of Key Notations}}
  \label{table:notation}
  \begin{center}
  \renewcommand{\arraystretch}{1.5}
  \begin{tabular}{c  l }
  \hline
  \textbf{{\color{black}Notation}} & \textbf{{\color{black}Definition}} \\
  \hline
  \( K \) & The number of orthogonal sub-channels \\
  \( N \) & The total number of nodes or vehicles in the network \\
  \( C_{ij} \) & The channel capacity between the \(i\)th transmitter and the \(j\)th receiver \\
  \( \mathcal{D} \) & The matrix of transmission rates, \( \mathcal{D} = \{d_{ij}\}_{N \times N} \) \\
  \( r_{ij} \) & The adaptive compression ratio for data transmission between CAVs \(i\) and \(j\) \\
  \( E_{ij}^t \) & The energy consumption bounds for data transmission between CAVs \(i\) and \(j\) \\
  \( E_{j}^c \) & The energy consumption bounds for computation at CAV \(j\) \\
  \( \mathcal{P}_{ij} \) & The priority weight between the ego vehicle \(j\) and nearby CAV \(i\) \\
  \( \mathcal{I}(\mathcal{S}_i) \) & The total area covered by the union of perceptual regions of vehicles \\
  \( \mathcal{U}_{\mathrm{sum}} \) & The weighted utility function for the network \\
  \( \mathcal{U}_{\mathrm{r}} \) & The sub-utility function for perception quality \\
  \( \mathcal{U}_{\mathrm{p}} \) & The sub-utility function for the perceptual regions \\
  \( \omega_1, \omega_2 \) & Weights for perception quality and perceptual region, respectively \\
  \hline
  \end{tabular}
  \end{center}
\end{table}

In this section, we present a V2X-aided collaborative perception system with CAVs, including the system's structure, channel modeling, the constraints of computational capacity and energy, and background information on IoU. The key notations are listed in Table \ref{table:notation}.
\subsection{System Overview}
\label{sec:System Overview}
\begin{figure}[t]
  \centering
  \includegraphics[width=1.0\textwidth]{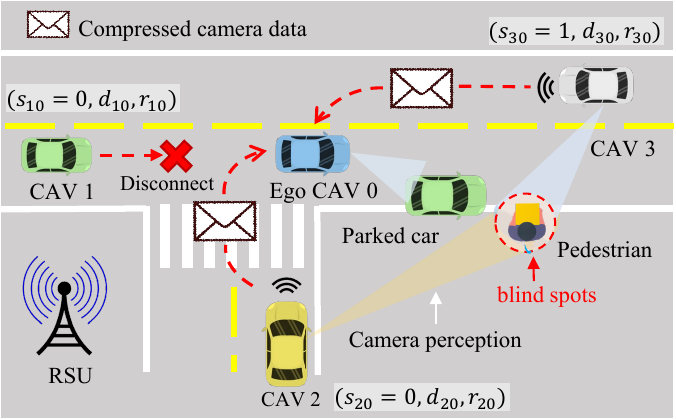}
  \caption{Overview of V2X-aided collaborative perception system. }
  \label{fig:system model}
\end{figure}

We consider a V2X-aided collaborative perception system with multiple CAVs and RSUs, which is shown in Fig. \ref{fig:system model}. In our scenario, CAVs can be divided into two types. The first type is the nearby CAVs (indexes 1-3), which monitor the surrounding traffic with cameras and share their perception results with other CAVs. The second type is the ego CAV (index $0$), which fuses the camera data from the nearby CAVs with its own perception results. As shown in Fig. \ref{fig:system model}, the ego CAV $0$ is covered with the parked car that the ego CAV’s own camera cannot observe the incoming pedestrian from the blind spot. Through the collaborative perception scheme, the ego CAV merges compressed data from CAVs 2 and 3, i.e., $s_{20}=s_{30}=1$, which catch the existence of the pedestrian. However, it is unnecessary to connect all CAVs together since the bandwidth and subchannel resources are limited. Therefore, the ego CAV can determine the importance of each nearby CAV by the priority-aware mechanism, depending on CAVs' positions and channel states. For example, the ego CAV is disconnected from CAV 1, because it fails to provide enough environmental perception information, i.e., $s_{10}=0$. For the sake of maximizing AP@IoU, the ego CAV obtains the near-optimal solution in terms of the transmission rate $d_{ij}$ and the compression ratio $r_{ij}$ at each time slot. Additionally, we deploy several RSUs to achieve a fine-tuning compression strategy, which is detailed in Sec. \ref{sec:Deep Learning-Based Adaptive Compression}.
\subsection{Channel Modeling and System Constraints}
\label{sec:Channel Modeling}
Consider the V2V communication graph \(G=(\mathcal V,\mathcal E)\), where \(\mathcal V=\{v_1,v_2,\ldots,v_N\}\) denotes the set of \(N\) CAVs, and \(\mathcal E\subseteq \mathcal V\times \mathcal V\) denotes the set of candidate directed V2V links. Let \(K\) denote the number of orthogonal sub-channels. Following the 3GPP 5G C-V2X specification~\cite{8891313}, the total bandwidth \(W\) is equally divided into these \(K\) sub-channels. 
Each sub-channel capacity is $C_{i j}=\frac{W}{K} \log_{2}\left(1+\frac{P_{t} h_{i j}}{N_{0}\frac{W}{K}}\right)$, where $P_t$ represents the transmit power, $h_{ij}$ denotes the channel gain from the $i$th transmitter to the $j$th receiver, and $N_0$ is the noise power spectral density. 

For each candidate link \((i,j)\in\mathcal E\), let \(s_{ij}\in\{0,1\}\) be the link-establishment indicator, where \(s_{ij}=1\) means that the directed link from CAV \(i\) to CAV \(j\) is activated, and \(s_{ij}=0\) otherwise. Accordingly, we define the active-link set as $\mathcal S=\{(i,j)\in\mathcal E:\; s_{ij}=1\}$, which is a selected subgraph of the candidate edge set \(\mathcal E\).

When \(s_{ij} = 1\), CAV \(v_{i}\) is capable of sharing data with the ego CAV \(v_{j}\). Conversely, if \(s_{ij} = 0\), it implies the disconnected mode of the link \((i, j)\). However, the number of directed links potentially increase at a rate of \(N^2\) with the number of CAVs, possibly exhausting the limited communication spectrum resources. Therefore, the upper bound of the number of connections is given by:
\begin{equation}\label{eq:subchannel}
  \begin{aligned}
    \sum_{i=1, i\ne j}^N{\sum_{j=1}^N{s_{ij}}}\le K.
  \end{aligned}
\end{equation}
Let $\mathcal{D}=[d_{ij}]_{N\times N}$ denote the transmission-rate matrix, where $d_{ij}\ge 0$ for all $(i,j)\in \mathbf{E}$, and $d_{ij}=0$ for $(i,j)\notin \mathbf{E}$. Each element $d_{ij}$ represents the data rate from vehicle $v_i$ to vehicle $v_j$ and is subsequently processed by $v_j$. It is noteworthy that $d_{ij}$ satisfies:
\begin{equation}\label{eq:transmission rate}
\begin{aligned}
{r}_{ij}d_{ij} \le \min(C_{ij}, A_i),
\end{aligned}
\end{equation}
Here, ${r}_{ij} \in (0,1]$ denotes the adaptive compression ratio, obtained by the compression algorithm outlined in Sec. \ref{sec:Deep Learning-Based Adaptive Compression}. $A_i$ signifies the amount of local perception data at $v_i$ per second, i.e., perception data generation rate at the location of $v_i$. This constraint implies that the value of $d_{ij}$ must be limited either by the achievable data rate or by the rate of perception of the local data present at vehicle $v_i$. Furthermore, it is observed that an inadequate compression ratio results in a diminution in the accuracy of perception data, while an excessively high compression ratio results in suboptimal throughput maximization. Consequently, the constraint for the compression ratio is defined as follows:
\begin{equation}\label{eq:the constraint of the compression ratio}
  \begin{aligned}
    r_{j,\min}\mathbf{1}\preceq \mathcal{R}_j \preceq r_{j,\max}\mathbf{1},
  \end{aligned}
\end{equation}
where $ \mathcal{R} _j=\left[ \mathrm{{r}}_{{1j}},\mathrm{{r}}_{2{j}},...,\mathrm{{r}}_{{Nj}} \right] ^{\top}$, \textbf{${\mathcal{R}}$} $=\left[ \mathcal{R} _1,\mathcal{R} _2,...,\mathcal{R} _{{N}} \right]$. 
Given the surrounding data obtained through collaborative perception, perception data from closer vehicles are more important for perceptional detection, which has a higher level of accuracy. Therefore, we assume that the adaptive compression ratio for the link $(i,j)$ yields:
\begin{equation}\label{eq:the constraint of the compression ratio 2}
  \begin{aligned}
    {r} _{ij}e^{L_{ij}}\geqslant \eta,
\end{aligned}
\end{equation}
where $L_{ij}$ denotes the normalized distance between $v_i$ and $v_j$, and $\eta \in (0,1]$. It is noted that we use an exponential relationship in terms of normalized distance, because the compression ratio of the remote area should decrease rapidly, reducing communication overhead.
Moreover, the link establishment and data transmission rate should satisfy the bounds of energy consumption as follows:
\begin{equation}\label{eq:transmission power}
  \begin{aligned}
    E_{ij}^{t}=\tau _{j}^{t}P_t s_{ij}, 
  \end{aligned}
\end{equation}
where $\tau_{j}^{t}$ denotes the allocated time span, and $P_{t}$ signifies the transmission power. We define $F_{j}$ as the computational capability of vehicle $v_{j}$. The data processed by $v_{j}$, which includes its local data $A_{j}$ and the data received from neighboring nodes, should satisfy the following constraint:
\begin{equation}\label{eq:computing power constraint}
  \begin{aligned}
    A_j+\sum_{i=1,i\ne j}^N{{r} _{ij}s_{ij}d_{ij}}\leqslant F_j/\beta, 
  \end{aligned}
\end{equation}
where $F_j/\beta$ represents the aggregate size of data processed per second. Additionally, $\beta$ is tunable parameter depending on the architecture of the neural networks employed in these contexts, like the self-supervised autoencoder. The energy consumption for computation by $v_j$ can be determined as follows:
\begin{equation}\label{eq:computing power}
  \begin{aligned}
    E_{j}^{c}=\left( A_j+\sum_{i=1,i\ne j}^N r_{ij}s_{ij}d_{ij} \right)\epsilon_j\tau_j^{c},
  \end{aligned}
\end{equation}
where $\epsilon_{j}$ denotes the energy cost per unit of input data processed by $v_{j}$'s processing unit. $\tau_{j}^{c}$ represents the duration allocated for data processing. By imposing constraints on the overall energy consumption, a suitable trade-off between computing and communication can be made, facilitating optimal operation and extending the operational longevity of CAVs. Intuitively, the cumulative energy consumption in our CAV system must satisfy the following constraint:
\begin{equation}\label{eq:power constraint}
  \begin{aligned}
    \sum_{i=1,i\ne j}^N E_{ij}^{t}+E_j^{c}\le E_j^{T}, \quad (j=1,2,\cdots,N).
  \end{aligned},
\end{equation}
where $E^{T}_j$ symbolizes the energy consumption threshold for the $j$th CAV group, including its nearby CAVs.

{\color{black}
\subsection{The Background Information on IoU}
Intersection over Union (IoU) is an effective metric in computer vision, especially in object detection, used to quantify the overlap between two areas. Though IoU fundamentally informs the design of our priority weight system in subsequent sections, it is directly applied as a validation tool in our experimental setup to assess the accuracy of perception overlaps among Connected Autonomous Vehicles (CAVs).

\begin{figure}
    \centering
    \subfigure[The intersection of $G$ and $P$.]{
        \includegraphics[width=0.4\textwidth]{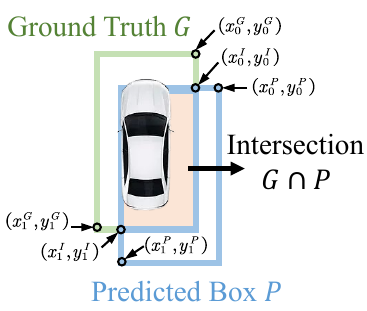}\label{fig:intersection}
    }
    \subfigure[The union of $G$ and $P$.]{
        \includegraphics[width=0.4\textwidth]{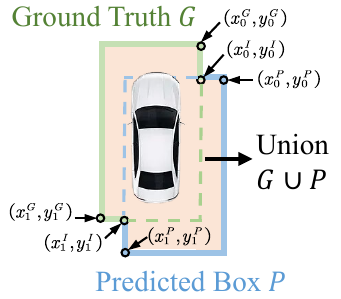}\label{fig:Union}
    }
    \caption{Illustration of Intersection over Union (IoU) using a ground truth bounding box $G$ and a predicted bounding box $P$.}
    \label{fig: iou}
\end{figure}

As shown in Fig. \ref{fig: iou}, IoU is calculated between a ground truth bounding box \(G\) and a predicted bounding box \(P\), which represent the actual and camera-based perceived locations, respectively. The coordinates for \(G\) (\((x_0^G, y_0^G)\) and \((x_1^G, y_1^G)\)) and \(P\) (\((x_0^P, y_0^P)\) and \((x_1^P, y_1^P)\)) denote their respective top-left and bottom-right corners.

The respective areas of \(G\) and \(P\) are defined as follows:
\begin{equation}
\begin{aligned}
S_G &= |(x_0^G - x_1^G) \times (y_0^G - y_1^G)|, \\
S_P &= |(x_0^P - x_1^P) \times (y_0^P - y_1^P)|.
\end{aligned}
\end{equation}

The area of overlap, critical for the IoU calculation, is derived from the extremities of the overlapping coordinates:
\begin{equation}
S_{G\cap P} = \left| (x_0^I - x_1^I) \times (y_0^I - y_1^I) \right|
\end{equation}

The union area, combining both bounding boxes minus their intersection, is given by:
\begin{equation}
S_{G \cup P} = S_G + S_P - S_{G \cap P}
\end{equation}

IoU is thus calculated as:
\begin{equation}
\mathrm{IoU}(G, P) = \frac{S_{G\cap P}}{S_{G\cup P}} = \frac{\left| (x_0^I - x_1^I) \times (y_0^I - y_1^I) \right|}{S_G + S_P - S_{G\cap P}}.
\end{equation}

The performance of IoU is heavily influenced by the quality of the communication channel. Superior channel quality enhances the transmission of camera data, leading to more precise and synchronized data fusion among CAVs. This synchronization reduces latency in data exchanges, directly improving the alignment of perceived and actual locations, thus boosting IoU performance. Conversely, poor channel conditions can decrease overlap accuracy between predicted and ground truth boxes, thereby reducing IoU scores. This emphasizes the critical role of robust channel quality in achieving optimal perception system performance in CAV networks.
}
\section{Priority-Aware Collaborative Perception Architecture}
\label{sec:Priority-Aware Perception Scheme}
While BEV offers a top-down view aiding CAVs in learning relative positioning, not all data is of equal importance or relevance\cite{9779322}. Some CAV data can be unreliable due to perception qualities, necessitating differential prioritization in data fusion. This section proposes a priority-aware perception scheme by BEV match mechanism.
\subsection{Selection of Priority Weights}
\label{sec:priority_weights}
There exist many ways to define priority weights, such as distance\cite{adil2021enhanced}, channel state\cite{9849675}, and information redundancy\cite{10158439}. However, as CoBEVT is the backbone for RGB data fusion\cite{xu2022cobevt}, our priority weight definition is based on the IoU of BEV features between adjacent CAVs. CoBEVT's local attention aids in pixel-to-pixel correspondence during object detection fusion. IoU of the BEV features reveals the consistency in environmental perception between CAVs. Factors like channel interference and network congestion may cause inconsistencies. As consistency is crucial in fusion data, inconsistencies can lead to data misrepresentations. Hence, we design a BEV-match mechanism by relying on IoU analysis in the next subsection, giving preference to CAVs with closely aligned perceptions to the ego CAV.

\subsection{Procedure of Obtaining Priority Weights}
\label{sec:obtaining_priority_weights}
\begin{figure*}[t]
  \centering
  \includegraphics[width=\textwidth]{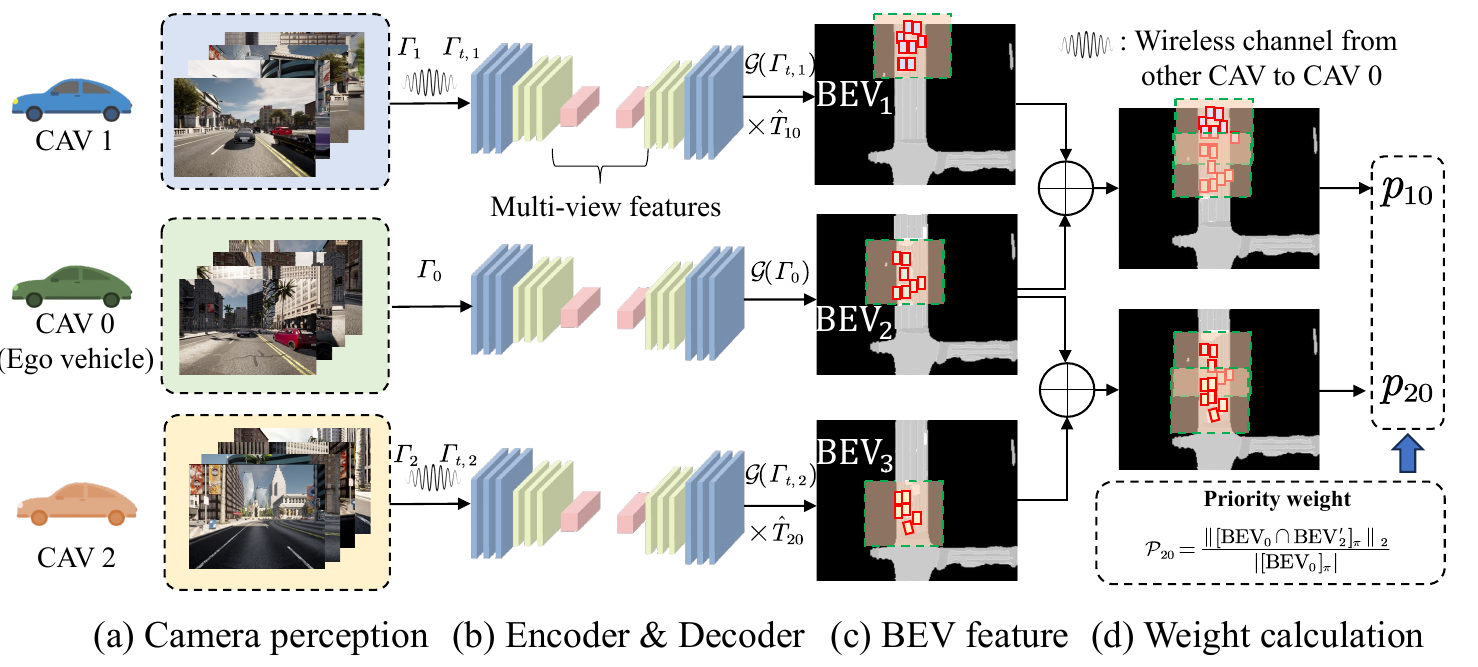}
  \caption{Procedure for priority weight calculation. Fig. \ref{fig:pacs}(a): CAVs observe surroundings with 4 cameras; CAVs 1-2 relay RGB data to CAV 0. Figs. \ref{fig:pacs}(b)-(c): BEV feature generation in CAV 0. Fig. \ref{fig:pacs}(d): BEV-match mechanism determines priority weights.}
  \label{fig:pacs}
  \vspace{-4mm}
\end{figure*}

The procedure of calculating priority weights can be divided into three steps as follows:

\textbf{(1) Camera perception:} As shown in Fig. \ref{fig:pacs}(a), the nearby CAVs capture raw camera data \( \varGamma \) using its four cameras. This perception data \( \varGamma   \) is then transmitted to the ego CAV by communication units through wireless channel. Let $\varGamma _t = \mathcal{F}(\varGamma )$ denote the perception data received by the ego CAV, where \( \mathcal{F} \) represents the function of data transmission over the network. In reality, different data processing strategies result in different impacts on $\varGamma _t$, such as compression and transmission latency. 

\textbf{(2) Encoder \& Decoder:} Fig. \ref{fig:pacs}(b) illustrates that upon reception, the ego CAV uses a SinBEVT-based neural network to process the single-vehicle's RGB data\cite{xu2022cobevt}. This data is transformed through an encoding-decoding process to extract BEV features. The BEV feature transformation is denoted by $\text{BEV} = \mathcal{G}(\varGamma _t)$, where \( \mathcal{G} \) captures SinBEVT's processing essence. In Fig. \ref{fig:pacs}(c), the BEV feature depicts the traffic scenario from a single vehicle's perspective, with the green dashed box marking the range of perceived moving vehicles, and the red box indicating surrounding vehicles to the ego CAV. In fact, SinBEVT and CoBEVT achieve real-time performance of over 70 fps with five CAVs\cite{xu2022cobevt}.

\textbf{(3) Priority weight calculation:} As shown in Fig. \ref{fig:pacs}(d), we take the ego CAV and CAV 1 as an example. Along with their corresponding BEV perceptions \( \text{BEV}_0 \) and \( \text{BEV}_1 \), let the coordinates and orientation angle of both the Ego CAV and CAV 1 be represented as \( (x_0,y_0,\theta_0) \) and \( (x_1,y_1,\theta_1) \), respectively. Firstly, we can derive the translational displacement between Ego CAV and CAV 1: $\Delta x = x_0 - x_1 $, $\Delta y = y_0 - y_1$ and $\Delta \theta = \theta_0 - \theta_1$. Accordingly, the translation matrix \( T \) and the rotation matrix $\varTheta$\footnote{We assume that the rotation matrix provided is based on the counter-clockwise rotation convention.} are articulated as:
\begin{equation}\label{eq:translation_matrix}
T_{10}=\left[ \begin{matrix}
	1&		0&		\Delta x\\
	0&		1&		\Delta y\\
	0&		0&		1\\
\end{matrix} \right] , \varTheta_{10}=\left[ \begin{matrix}
	\cos\mathrm{(}\Delta \theta )&		-\sin\mathrm{(}\Delta \theta )&		0\\
	\sin\mathrm{(}\Delta \theta )&		\cos\mathrm{(}\Delta \theta )&		0\\
	0&		0&		1\\
\end{matrix} \right] ,
\end{equation}
where $\hat{T}_{10} = T_{10} \times \varTheta_{10}$ remap coordinates from \( \text{BEV}_1 \) to \( \text{BEV}_0 \). Let \( \hat{\varGamma}  \) be a point of the BEV feature of CAV 1. Furthermore, the transformation of a point \( \hat{\varGamma}  \) from the BEV perception \( \text{BEV}_1 \) to \( \text{BEV}_0 \) is denoted by \( \hat{\varGamma} ' = \hat{T}_{10} \times \hat{\varGamma}  \). \( \hat{\varGamma} ' \) represents the transformed coordinate in \( \text{BEV}_0 \) and the point \( \hat{\varGamma}  \) is articulated in homogeneous coordinates, i.e., \( \hat{\varGamma}  = [x, y, 1]^T \). 

{\color{black}
Inspired by IoU, the metric for perceptual quality depends on the intersection of the ground truth and other predicted results. As we are mainly concerned with the impact of an unstable channel on perceptual quality, we can assume that the ego vehicle ($\text{CAV 0}$ in Fig. \ref{fig:priority}) can obtain highly accurate locations of nearby objects, which can serve as the ground truth. For each nearby CAV within communication range, $\text{CAV 0}$ can calculate priority weights only using overlapping perceptual objects, i.e., we only calculate priority weights based on BEV features (boxes) about objects $\pi_0,\pi_1,\pi_2,$ and $\pi_3$. Specifically, the priority weight $\mathcal{P}_{10}$ is formulated as follows:
\begin{equation}\label{eq:bev iou}
  \begin{aligned}
     \mathcal{P}_{10} =\frac{\| [ \mathrm{BEV}_0 \cap \mathrm{BEV}_{1}^{\prime} ]_\pi\|_2}{| [ \mathrm{BEV}_0 ]_\pi |} ,
  \end{aligned}
\end{equation}
where \( \text{BEV}_{\text{0}} \) denote the ego CAV's BEV features and \( \text{BEV}_1^{\prime}=\hat{T}_{10}\times \text{BEV}_1 \) signifies the transformed BEV, the operation \( [ \cdot ]_\pi \) zeroes out pixels outside the overlapping perceptual objects of the fused BEV's non-zero region, \( \| \cdot \|_2 \) measures the square root of squared pixel values, \( | \cdot | \) sums all pixel values in an image, and the numerator in Eq. (\ref{eq:bev iou}) quantifies perception similarity between data from CAVs 1 and 0, with the denominator providing normalization. The term $\mathcal{P}$ in fact captures two characteristics between the view of the ego CAV and the transformed view of the assisting CAV for data fusion. If two views are very close, the intersection will be similar, the numerator in Eq. (\ref{eq:bev iou}) will be very high, thus ${\mathcal{P}}_{10}$ will be very high, which implies that the view from CAV 1 will accurate enough to enhance the perception  quality, meaning that the view from CAV 1 can be assigned high priority. If the view from CAV 1 is too dissimilar, the intersection will be close to empty, implying that the numerator in Eq. (\ref{eq:bev iou}) will be close to 0, meaning that the view from CAV 1 may be more misleading and should be assigned lower priority.
\begin{figure}[t]
  \centering
  \includegraphics[width=\textwidth]{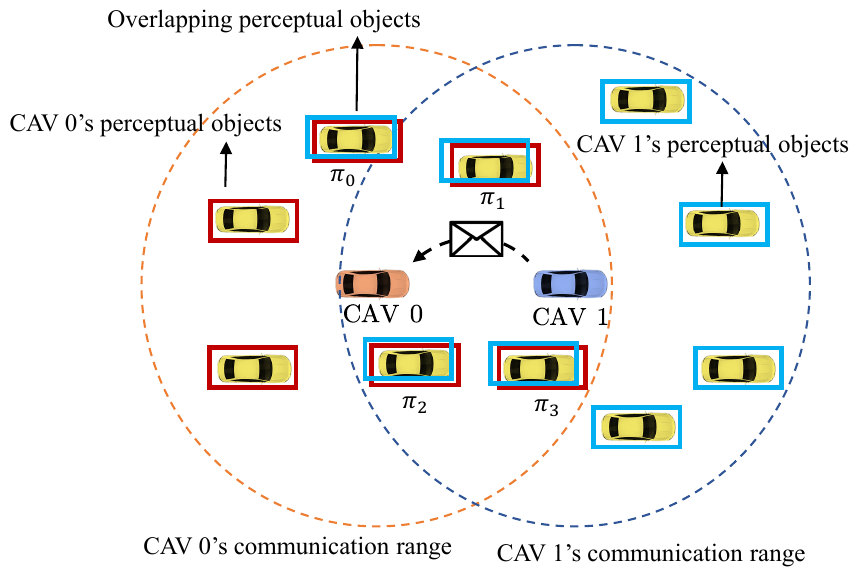}
  \caption{{\color{black}The example of calculating priority weight $\mathcal{P}_{10}$.} }
  \label{fig:priority}
\end{figure}

Moreover, our system incorporates a gate mechanism that effectively filters out data from CAVs whose priority weights fall below a certain threshold. This gating process prevents low-quality data from influencing the overall perception quality, thereby maintaining the integrity and accuracy of the collaborative perception system despite the inherent instabilities in vehicular network conditions.
}
\subsection{Utilization Maximization in Collaborative Perception}
\label{sec:Utilization maximization in collaborative perception}
The performance of collaborative perception relies on the quality of the V2V communication network. Hence, our aim is to maximize the amount of perception data transmitted under the constraints of communication resources, such as power and bandwidth. However, given the varying contributions of nearby CAVs, it is unwise to directly optimize the total throughput of the V2V networks. Instead, we employ the aforementioned priority weight to adjust the resources allocated to each CAV. 
{\color{black}Moreover, one group of CAVs might have overlapping perceptual regions. To handle this, we leverage the union-style perception region set $G_i$, defined as:$G_i = \bigcup_{j \in J_i} \mathcal{G}_j $, where $\mathcal{G}_j$ represents the perception region of the $j$th CAV, and $J_i = \{j | s_{ji} = 1\}$. Here, $\mathcal{I}(\mathcal{S}_i)$ represents the total area covered by the union of perceptual regions of vehicles in set $J_i$, which is mathematically expressed as:
\begin{equation}\label{eq:union}
\mathcal{I}(\mathcal{S}_i) = \mathcal{A} \left( \bigcup_{j \in J_i} \mathcal{G}_j \right)
\end{equation}
where $\mathcal{A}(X)$ denotes the area of a region $X$. The utilization of the union of regions inherently introduces a submodular property in the coverage function. Submodularity\footnote{The definition of submodularity can be found in Definition \ref{def:Submodularity}.} in this context means that adding an additional CAV to a group of vehicles with significantly overlapping regions provides diminishing marginal gains in covered area. This property naturally discourages the system from including excessive overlaps in the set of actively transmitting vehicles. Specifically, we exploit this submodular property by formulating the sub-utility function for perception quality as $\mathcal{U}_{\mathrm{r}} = \sum_i \sum_{j = 1, j \ne i} \mathcal{P}_{ji} s_{ji} d_{ji}$, which reflects the accuracy and robustness of surrounding perception. Concurrently, the sub-utility function for the perceptual regions of CAVs is defined as $\mathcal{U}_{\mathrm{p}} = \sum_i \mathcal{I}(\mathcal{S}_i) $, which represents the amount of information collected by data fusion. }To maximize both utilities at the same time, the weighted utility function is formulated as:
\begin{equation}\label{eq:utility}
  \begin{aligned}
    \mathcal{U} _{\mathrm{sum}}(\mathcal{S},\mathcal{D}) &=\mathrm{\omega}_1\mathcal{U} _{\mathrm{r}} +\mathrm{\omega}_2\mathcal{U} _{\mathrm{p}} \\
    &=\mathrm{\omega}_1\underset{\text{Perception quality}}{\underbrace{\sum_{i=1}^N{\sum_{j=1,j\ne i}^N{\mathcal{P} _{ji}s_{ji}d_{ji}}}}}+\mathrm{\omega}_2\underset{\text{Perceptual region}}{\underbrace{\sum_{i=1}^N{\mathcal{I} \left( \mathcal{S} _i \right)}}}
,
  \end{aligned}
\end{equation}
where $\omega_1$ and $\omega_2$ denote the weights of perception quality and perceptual region, respectively. Without loss of generality, we set $\omega_2=1$ and tune only $\omega_1$, since multiplying the objective by a positive constant does not change the optimizer. The optimized variable $\mathcal{D}=\left[d_{ij}\right]_{N\times N}$ is the matrix of data transmission rate. By combining the constraints and objective function Eq. (\ref{eq:utility}), we formulate the utility function maximization problem as:
\begin{equation}\label{OP:P0}
  \begin{aligned}
    \mathbf{P}: \quad \!&\max  \limits_{\mathcal{\mathcal{R}} ,\mathcal{S},\mathcal{D}} \quad \mathcal{U} _{\mathrm{sum}}(\mathcal{S},\mathcal{D})\\
    \textrm{s.t.} \quad
    &(\ref{eq:subchannel}), (\ref{eq:transmission rate}), (\ref{eq:the constraint of the compression ratio}), (\ref{eq:the constraint of the compression ratio 2}), (\ref{eq:computing power constraint}), (\ref{eq:power constraint}),
  \end{aligned}
\end{equation}
where the constraint (\ref{eq:subchannel}) is the upper bound of the number of subchannels; (\ref{eq:transmission rate}) denotes the constraint of transmission rate; (\ref{eq:the constraint of the compression ratio}) and (\ref{eq:the constraint of the compression ratio 2}) are the constraints of the compression ratio; (\ref{eq:computing power constraint}) and (\ref{eq:power constraint}) are the upper bounds of the computing capacity and transmission power, respectively. In Sec. \ref{sec:A Two-Stage Optimization Framework for Utility Maximization}, we prove that the utility function maximization can be decomposed into two problems, i.e., a nonlinear programming problem and submodular optimization problem that can be solved by a greedy algorithm with an approximation guarantee.

\section{Two-Stage Optimization Framework for Utility Maximization}
\label{sec:A Two-Stage Optimization Framework for Utility Maximization}
In this section, we first want to show that the original problem \(\mathbf{P}\) is NP-hard, making it hard to find its optimal solution within latency-sensitive systems. To find a suboptimal solution, we conceive a two-stage optimization framework, which decomposes \(\mathbf{P}\) into two distinct problems: a nonlinear programming (NLP) \(\mathbf{P_1}\), and a submodular optimization \(\mathbf{P_2}\). We ascertain the optimal solution for \(\mathbf{P_1}\) in Sec. \ref{sec:Nonlinear programming problem analysis}, and deduce a $(1 - e^{-1})$-approximation of the optimal value for \(\mathbf{P_2}\) using an iterative algorithm in Sec. \ref{sec:Submodular Analysis and Solutions}.

\subsection{Nonlinear Programming Problem Analysis}
\label{sec:Nonlinear programming problem analysis}
\begin{proposition}
\label{proposition:np-hard}
For fixed $\mathcal{D}^{(n)}$, problem \( \mathbf{P} \) is reducible from Weighted Maximum Coverage Problem (WMCP). When optimizing over matrices \(\mathcal{D}\) and \(\mathcal{R}\), \( \mathbf{P} \) surpasses WMCP's complexity, establishing its NP-hardness.
\end{proposition}

\begin{proof}
Define the Weighted Maximum Coverage Problem (WMCP) with universe \( U \), subset family \( \mathcal{F}=\left\{\hat{S}_{1}, \ldots, \hat{S}_{F}\right\} \), and weight function \( w: U \rightarrow \mathbb{R}_{\geq 0} \). For set \( \hat{S} \subseteq U \) and subset family \( \mathcal{Y} \subseteq \mathcal{F} \):
\[
w(\hat{S}) = \sum_{u \in \hat{S}} w(u),
\]
where $w(\mathcal{Y}) = w\left(\bigcup_{\hat{S} \in \mathcal{Y}} \hat{S}\right)$. WMCP aims to select subsets from \( \mathcal{F} \) to maximize the weight of their elements:
\begin{equation}\label{eq:WMCP}
    \max_{\hat{S}} \sum_{u \in \hat{S}} w(u) \quad \text{s.t.} \quad \left| \hat{S} \right|<K, \hat{S}_f\subseteq U.
\end{equation}
According to the definition of the utility function in Eq. (\ref{eq:utility}), we define the weight function with fixed $\mathcal{D} ^{(n)}$ as follows:
\begin{equation}\label{eq:utility_i}
    \mathcal{U} _i(\mathcal{S} _i,\mathcal{D} ^{(n)})=\mathrm{\omega}_1\sum_{j=1,j\ne i}^N{\mathcal{P} _{ji}s_{ji}d_{ij}^{(n)}}+\mathrm{\omega}_2\mathcal{I} \left( \mathcal{S} _i \right).
\end{equation}
It is noted that each element in \( U \) is a unique link for a CAV in \( \mathbf{P} \). The weight \( w \) in WMCP aligns with the utility \( \mathcal{U} _{i}(\mathcal{S}_i,\mathcal{D}^{(n)}) \) in \( \mathbf{P} \). Hence, with fixed $\mathcal{D} ^{(n)}$, the problem can be seen as WMCP. Considering the optimization over \(\mathcal{D}\) and \(\mathcal{R}\), \(\mathbf{P}\) extends beyond WMCP, introducing complexities from \(\mathcal{D}\) and \(\mathcal{R}\).
Given the inherent NP-hardness of WMCP and the added complexity when including optimization over \(\mathcal{D}\) and \(\mathcal{R}\), we can infer that problem \(\mathbf{P}\) is, at the very least, as hard as the classical WMCP. Hence, problem \(\mathbf{P}\) is NP-hard\cite{feige1998threshold}.
\end{proof}
According to Proposition \ref{proposition:np-hard}, it can be concluded that the problem $\mathbf{P}$ is NP-hard. Besides, it can be observed that as the number of cooperative vehicles $N$ increases, the state space of problem $\mathbf{P}$ exhibits double exponential growth. Specifically, with the state space represented as $2^{\left(N^2\right)}\times \mathcal{D}_n \times \mathcal{R}_n$, the dimensionality increases rapidly with respect to $N$.  For example, let $\mathcal{D}_n$ and $\mathcal{R}_n$ denote the discrete levels for continuous variables $\mathcal{D}$ and $\mathcal{R}$. We can consider a scenario with 10 CAVs (refer to Sec. \ref{sec:simulation_settings}). As for the upper bound of $\mathcal{D}=40$ Mbps, we assume a step size of 1 Mbps with a total of $\mathcal{D}_n = 40$ levels. As for the compression ratio $\mathcal{R}$, there are also $\mathcal{R}_n=20$ levels with an increment of 0.05 per level. Therefore, we can obtain the state space of the problem $\mathbf{P}$ is approximately $1.014\times 10^{33}$.

It is highly challenging to solve the NP-hard problem \(\mathbf{P}\) to global optimality, even for moderately sized V2V networks. Since CAV control and decision making are latency-sensitive, our goal is not to compute the exact optimum of \(\mathbf{P}\) in real time, but rather to design a computationally efficient approximate solver. To this end, we decompose \(\mathbf{P}\) into two subproblems by fixing one subset of optimization variables, which enables tractable real-time updates through linear relaxation and greedy approximation.



Denote the link establishment in the $n$th round as $\mathcal{S}^{(n-1)}$. We then focus on adjusting the matrices for the compression ratio $\mathcal{R}$ and the data rate $\mathcal{D}$. Problem $\mathbf{P}_1$ is expressed as:
\begin{equation}\label{OP:P1}
  \begin{aligned}
    \mathbf{P_1}: \quad \!&\max \limits_{\mathcal{R},\mathcal{D}}\ \  \mathcal{U} _{\mathrm{sum}}\left(\mathcal{S}^{(n-1)}, \mathcal{D}\right)\\
    \textrm{s.t.} \quad
    &(\ref{eq:transmission rate}), (\ref{eq:the constraint of the compression ratio}), (\ref{eq:the constraint of the compression ratio 2}),\\
    &(\ref{OP:P1}\textrm{a}): A_j+\sum_{i=1,i\ne j}^N{{r} _{ij}s_{ij}^{(n-1)} d_{ij}}\leqslant F_j/\beta,\\
    &(\ref{OP:P1}\textrm{b}): \sum_{i=1,i\ne j}^N E_{ij}^{t}\big|_{s_{ij}^{(n-1)}} + E_j^{c}\big|_{s_{ij}^{(n-1)}} \le E_j^{T}.
  \end{aligned}
\end{equation}
For \(j = 1, 2, \ldots, N\), the sub-problem \(\mathbf{P}_1\) is an NLP problem due to the nonlinear constraints given by (\ref{eq:transmission rate}), (\ref{OP:P1}\textrm{a}), and (\ref{OP:P1}\textrm{b})\footnote{This is due to the product of decision variables \( {r} _{ij} \) and \( d_{ij} \).}. While global optimization techniques like branch and bound or genetic algorithms can be used for non-convex problems, they are computationally demanding. Our approach is to linearize the problem. We define \(\mathbf{U} = \mathcal{R} \odot \mathcal{D} = \left[ u_{ij} \right] _{N\times N}\) where \( \odot \) is the Hadamard product and \( u_{ij} = {r} _{ij}d_{ij} \). This linearizes the product term in the constraints. Thus, \(\mathbf{P}_1\) is reformulated as\footnote{For simplicity, we omit $\mathcal{I}\left(\mathcal{S}_i\right)$, $\omega_1$, and $\omega_2$ in the formulation of the first sub-problem, since those terms are independent of $\mathbf{P_{1-1}}$.}:
\begin{equation}\label{OP:P1-2}
  \begin{aligned}
    \mathbf{P}_{1-1}:\quad &\max_{\mathbf{U},\mathcal{D}} \,\,\sum_{j=1}^N{\sum_{i=1,i\ne j}^N{s_{ij}^{(n-1)}\mathcal{P} _{ij}d_{ij}}}\\
    \text{s.t.}\quad
    &(\ref{OP:P1-2}\text{a}): u_{ij} \le \min(C_{ij},A_i), \\
    &(\ref{OP:P1-2}\text{b}): \max({r}_{j,\min},{\eta}{e^{-L_{ij}}}) \le \frac{u_{ij}}{d_{ij}} \le {r}_{j,\max},\\ 
    &(\ref{OP:P1-2}\text{c}): \sum_{i=1,i\ne j}^N{s_{ij}^{(n-1)}u_{ij}} \leqslant \min(\gamma_j ^{(n-1)},\varphi_j),
  \end{aligned}
\end{equation}
where we define \( \gamma_j^{(n-1)} \) as \( \frac{E_j^T}{\epsilon_j\tau_j^c} - \frac{\tau_j^t P_t \sum_{i=1,i\ne j}^N s_{ij}^{(n-1)}}{\epsilon_j\tau_j^c} - A_j \) and \( \varphi_j \) as \( \frac{F_j}{\beta} - A_j \). Moreover, the constraint (\ref{OP:P1-2}\textrm{c}) is derived from both (\ref{OP:P1}\textrm{a}) and (\ref{OP:P1}\textrm{b}). Even though we add a bilinear equality constraint with \( u_{ij} \), constraint (\ref{OP:P1-2}\textrm{b}) remains nonlinear, thereby we cannot obtain the optimal result directly. Given that \( \mathbf{P_{1-1}} \) attempts to optimize \( \sum_{j=1}^N{\sum_{i=1,i\ne j}^N{s_{ij}^{(n-1)}d_{ij}}} \), we have:
\begin{equation}\label{OP:P1-2-inequality}
  \begin{aligned}
    \frac{u_{ij}}{{r} _{j,\max}}\le d_{ij}\le \frac{u_{ij}}{\max \left( {r} _{j,\min},\frac{\eta}{e^{L_{ij}}} \right)},
  \end{aligned}
\end{equation}
which offers an upper bound for the optimal value of \( \mathbf{P_{1-1}} \). {\color{black}To optimize \( d_{ij} \), it is beneficial to focus on maximizing this limit. Therefore, we derive a relaxed problem as follows:
\begin{equation}\label{OP:P1-3}
  \begin{aligned}
    \mathbf{P_{1-2}}: \quad \!&\max \limits_{\mathbf{U}}\ \ \sum_{j=1}^N\sum_{i=1,i\ne j}^N  \frac{s_{ij}^{(n-1)}\mathcal{P} _{ij}u_{ij}}{\max \left( {r} _{j,\min},\frac{\eta}{e^{L_{ij}}} \right)}\\
    \textrm{s.t.} \quad
    &(\ref{OP:P1-2}\textrm{a}) \ \mathrm{and}\ (\ref{OP:P1-2}\textrm{c}),\\
    &u_{ij} = 0 \ \text{if} \ s_{ij}^{(n-1)} = 0.
  \end{aligned}
\end{equation}
\( \mathbf{P_{1-2}} \) is a standard linear programming solvable using techniques like the simplex or interior-point methods. If the optimal outcome of \( \mathbf{P_{1-2}} \) is \( u_{ij}^{(n)} \), the optimal solutions for transmission rate and adaptive compression ratio are \( d_{ij}^{(n)} = {u_{ij}^{(n)}}\left[{{\max \left( {r} _{j,\min},\frac{\eta}{e^{L_{ij}}} \right)}}^{-1} \right]\) and \( {r}_{ij}^{(n)} = {u_{ij}^{(n)}}/{d_{ij}^{(n)}} \), respectively. Considering that \( d_{ij} \) values are at the edges of the feasible region, the optimal solution for \( \mathbf{P_{1-2}} \) matches that of \( \mathbf{P_{1-1}} \). It is noted that \( u_{ij} = 0 \ \text{if} \ s_{ij}^{(n-1)} = 0 \) guarantees that \( u_{ij} \) is explicitly set to zero whenever \( s_{ij}^{(n-1)} = 0 \).}
\subsection{Preliminaries for Submodular Optimization}\label{sec:Preliminaries}

Prior to delving into specific details of the other subproblem \( \mathbf{P_{2}} \), we briefly review the definition and primary characteristics of submodularity as presented in \cite{dobzinski2013communication}. 
\begin{definition}
\label{def:Derivative}
{\bfseries (Set Function Derivative)} Given a set function \( f: 2^{V} \rightarrow \mathbb{R} \), for a subset \( S \) of \( V \) and an element \( e \) in \( V \), the discrete derivative of \( f \) at \( S \) concerning \( e \) is denoted by \( \Delta_{f}(e | S) \) and defined as \( \Delta_{f}(e | S) = f(S \cup \{e\}) - f(S) \). If the context makes the function \( f \) evident, we omit the subscript, expressing it simply as \( \Delta(e | S) \).
\end{definition}

\begin{definition}\label{def:Monotonicity}
{\bfseries (Monotonicity)}
Given a function \(f: 2^{V} \rightarrow \mathbb{R}\), \(f\) is deemed monotone if, for all \(A, B \subseteq V\) with \(A \subseteq B\), the condition \(f(A) \leq f(B)\) holds.
\end{definition}
It should be underscored that the function \(f\) exhibits monotonicity if and only if every discrete derivative maintains a non-negative value. Specifically, for each \(A \subseteq V\) and any \(e \in V\), the relation \(\Delta(e | A) \geq 0\) is satisfied.

\begin{definition}
\label{def:Submodularity}
{\bfseries (Submodularity)} Let \( E \) denote a finite ground set. A set function \( f: 2^{E} \rightarrow \mathbb{R} \) is said to be normalized, non-decreasing, and submodular if it satisfies the following properties:
    \begin{enumerate}
        \item \( f(\emptyset) = 0 \);
        \item \(f\) is monotone as per Definition \ref{def:Monotonicity};
        \item  For any \(A, B \subseteq E\), \( f(A) + f(B) \geq f(A \cup B) + f(A \cap B) \);
        \item  For any \( A \subseteq B \subseteq E \) and an element \( e \in E \setminus B \), $\Delta _f(e|A)\geqslant \Delta _f(e|B)$.
    \end{enumerate}
\end{definition}

In the next subsection, we prove that the objective function possesses submodular properties. As more CAVs share their perception results, the ego CAV tends to add significant new information for view fusion. However, as the number of CAV increases, each additional CAV provides less new information, i.e., \textit{Diminishing Marginal Utility}. This concept is crucial in CAVs' scenarios, ensuring that resources are not wasted by redundant sensors.

\subsection{Submodular Analysis and Solutions}
\label{sec:Submodular Analysis and Solutions}
\begin{algorithm}[t]
    \caption{Greedy Algorithm for submodular function maximization}
    \label{alg:greedy-p2}
    \begin{algorithmic}[1]
      \Require Adaptive compression ratio matrix \( \mathcal{R}^{(n)} \), data transmission rate \( \mathcal{D}^{(n)} \).
      \Ensure Output the optimal link establishment matrix \( \mathcal{S} \).
      
      \State Initialization: \( \mathcal{S} \leftarrow \emptyset \), \( i \leftarrow 1 \);
      \While{$ i \leq N $}
          \State \( s_{ij}^{*} = \arg \max_{s_{ij} \in \mathcal{S}^{n \times n} \backslash \mathcal{S}} \mathcal{U} _{\mathrm{sum}}(\mathcal{S} \cup \{s_{ij} \},\mathcal{D}^{(n)}) \);
          \State \( \mathcal{S} \leftarrow \mathcal{S} \cup \{s_{ij}^{*}\} \);
          \State \( i \leftarrow i+1 \);
      \EndWhile
      \State \Return \( \mathcal{S} \).
    \end{algorithmic}
\end{algorithm}

{\color{black}In this subsection, we first prove that the objective function of the problem $\mathbf{P_2}$ is a submodular function. The objective function $\mathcal{U}_{\mathrm{sum}}(\mathcal{S}, \mathcal{D})$ represents the aggregated utility of the system, incorporating both perception quality and coverage. However, achieving an optimal solution for this objective function is challenging due to its NP-hard nature. As more CAVs share their perception results, the ego CAV gains significant new information for view fusion. However, as the number of CAVs increases, each additional CAV provides less new information, i.e., \textit{Diminishing Marginal Utility}. This concept is crucial in CAV scenarios to ensure resources are not wasted by redundant sensors. To efficiently solve the submodular function maximization problem, we adapt a greedy algorithm. Submodular functions exhibit the diminishing returns property, allowing a greedy algorithm to find a near-optimal solution. Specifically, we show that a greedy algorithm can achieve at least $\left(1 - e^{-1}\right)$ of the optimal value to solve $\mathbf{P_2}$ efficiently.}
\begin{proposition}
\label{proposition:submodular}
Given that $\mathbf{P}_2$ characterizes the link establishment problem and the data rate $\mathcal{D}=\mathcal{D}^{(n)}$ is a constant matrix, the objective function $\mathcal{U}_{\text{sum}}(\mathcal{S},\mathcal{D}^{(n)})$ defined in Eq. (\ref{eq:utility}) exhibits submodularity if $\mathcal{U}_{\text{sum}}(\mathcal{S},\mathcal {D}^{(n)})$ satisfies all the properties outlined in Definition \ref {def:Submodularity} within Sec. \ref{sec:Preliminaries}.
\end{proposition}
\begin{proof}
Refer to four properties from Definition \ref{def:Submodularity} in Sec. \ref {sec:Preliminaries}, we will prove that the objective function of the problem $\mathbf{P}$ satisfies all essential conditions for submodular functions as follows:

\textbf{(1)} To show the first property of Definition \ref{def:Submodularity}, we can obtain $f\left(\emptyset\right)=\mathcal{U} _{\mathrm{sum}}(\mathcal{S},\mathcal{D})=0$ if $\mathcal{S}=\mathbf{0}$, which represents that we do not establish any links so $\mathcal{S}$ is a zero matrix. Therefore, the first property of Definition \ref{def:Submodularity} can be satisfied.

\textbf{(2)} To show the second property of Definition \ref{def:Submodularity}, we 
 assume $\mathbf{B}_1$ and $\mathbf{B}_2$ are link establishment sets, where $\forall \mathbf{B}_1\subseteq \mathbf{B}_2\subseteq \mathbf{E}$. Let $\left\{s_{ij}^{\mathbf{B}_1}\right\}_{N \times N}$ and $\left\{s_{ij}^{\mathbf{B}_2}\right\}_{N \times N}$ denote the associated link establishment matrices. Thus, we have:
\begin{equation}\label{eq:Monotonicity1}
\begin{aligned}
    f\left( \mathbf{B}_1 \right) =\mathcal{U} _{\mathrm{sum}}(\mathbf{B}_1,\mathcal{D} )=\sum_{i=1}^N{\left( \mathrm{\omega}_1\sum_{j=1,j\ne i}^N{\mathcal{P} _{ji}s_{ji}^{\mathbf{B}_1}d_{ij}^{(n)}}+\mathrm{\omega}_2\mathcal{I} \left( \mathbf{B}_1 \right) \right)}.
\end{aligned}
\end{equation}
Similarity, 
\begin{equation}\label{eq:Monotonicity2}
\begin{aligned}
    f\left( \mathbf{B}_2 \right) =\sum_{i=1}^N{\left( \mathrm{\omega}_1\sum_{j=1,j\ne i}^N{\mathcal{P} _{ji}s_{ji}^{\mathbf{B}_2}d_{ij}^{(n)}}+\mathrm{\omega}_2\mathcal{I} \left( \mathbf{B}_2 \right) \right)}.
\end{aligned}
\end{equation}
Then, let $\mathbf{B}_2\backslash\mathbf{B}_1$ represent the set of all elements that are in \( \mathbf{B}_2 \) but not in \( \mathbf{B}_1 \).
Therefore, we can derive the difference between $\mathbf{B}_1$ and $\mathbf{B}_2$ as
\begin{equation}
\begin{aligned}
    f\left( \mathbf{B}_2\backslash \mathbf{B}_1 \right) = \sum_{i=1}^N{\left( \mathrm{\omega}_1\sum_{j=1,j\ne i}^N{\mathcal{P} _{ji}s_{ji}^{\mathbf{B}_2\backslash \mathbf{B}_1}d_{ij}^{(n)}}+\mathrm{\omega}_2\mathcal{I} \left( \mathbf{B}_2\backslash \mathbf{B}_1 \right) \right)}.
\end{aligned}
\end{equation}
Each element of the matrices \( s_{ij}^{\mathbf{B}} \) can only take values of 0 or 1, where 1 signifies a connected link and 0 denotes a broken or non-existent link. Given \( \forall \mathbf{B}_1\subseteq \mathbf{B}_2\subseteq \mathbf{E} \), it is evident that every link connected in \( \mathbf{B}_1 \) is also connected in \( \mathbf{B}_2 \). However, the converse may not be true; there might be links in \( \mathbf{B}_2 \) that are not connected in \( \mathbf{B}_1 \). When \( s_{ij}^{\mathbf{B}_2} = s_{ij}^{\mathbf{B}_1} \), the difference is zero. When \( s_{ij}^{\mathbf{B}_1} \neq s_{ij}^{\mathbf{B}_2} \), the difference is positive. Therefore, the difference $f\left( \mathbf{B}_2\backslash\mathbf{B}_1 \right) \geq 0$, and the objective function $\mathcal{U} _{\mathrm{sum}}(\mathcal{S},\mathcal{D})$ is monotone.

(3) To show the third property of Definition \ref{def:Submodularity}, we have to prove \( f(\mathbf{B}_1) + f(\mathbf{B}_2) \geq f(\mathbf{B}_1 \cup \mathbf{B}_2) + f(\mathbf{B}_1 \cap \mathbf{B}_2) \). According to Eqs. (\ref{eq:union}) and (\ref{eq:Monotonicity1}), we can decompose $f(\mathcal{S}_i)$ into two distinct components as follows:
\begin{equation}\label{eq:submodular4-0}
\begin{aligned}
f(\mathcal{S}_i) = g(\mathcal{S}_i) +h(\mathcal{S}_i) ,
\end{aligned}
\end{equation}
where  \( g(\mathcal{S} _i)=\mathrm{\omega}_1\mathcal{U} _{\mathrm{r}}
\) is a modular function and \( h(\mathcal{S}_i) = \mathrm{\omega}_2  \mathcal{U} _{\mathrm{p}}\) is a submodular function. As for $g(\mathcal{S}_i)$, the modular property ensures that the sum of the values for any two subsets is equal to the sum of their union and intersection: \( g(\mathbf{B}_1) + g(\mathbf{B}_2) = g(\mathbf{B}_1 \cup \mathbf{B}_2) + g(\mathbf{B}_1 \cap \mathbf{B}_2) \). As for \( h(\mathcal{S}_i)\), encapsulates the union of perceptual regions. The inherent property of the union operation ensures diminishing returns; adding more regions results in a lesser incremental gain, thereby making \( h \) submodular. Therefore, for any \( \mathbf{B}_1, \mathbf{B}_2 \subseteq \mathcal{S} \): \(h(\mathbf{B}_1) + h(\mathbf{B}_2) \geq h(\mathbf{B}_1 \cup \mathbf{B}_2)+h(\mathbf{B}_1 \cap \mathbf{B}_2)   \). Combining the modular and submodular components, we have \( f(\mathbf{B}_1) + f(\mathbf{B}_2) \geq f(\mathbf{B}_1 \cup \mathbf{B}_2) + f(\mathbf{B}_1 \cap \mathbf{B}_2) \).

\textbf{(4)} To show the fourth property of Definition \ref{def:Submodularity}, we need to prove
\[
\Delta_f(e \mid \mathbf{B}_1)\geq \Delta_f(e \mid \mathbf{B}_2),
\]
where \( \mathbf{B}_1 \subseteq \mathbf{B}_2 \subseteq \mathbf{E} \) and \( e \in \mathbf{E}\setminus \mathbf{B}_2 \). By Definition \ref{def:Derivative}, this is equivalent to
\begin{equation}\label{eq:submodular4-1}
\begin{aligned}
f(\mathbf{B}_2\cup \{e\})-f(\mathbf{B}_1\cup \{e\})
\leq
f(\mathbf{B}_2)-f(\mathbf{B}_1).
\end{aligned}
\end{equation}
Recall from (\ref{eq:submodular4-0}) that
\[
f(\mathcal{S}) = g(\mathcal{S}) + h(\mathcal{S}),
\]
where \(g\) is modular and \(h\) is submodular. Therefore, the left-hand side of (\ref{eq:submodular4-1}) can be written as
\begin{equation}\label{eq:submodular4-2}
\begin{aligned}
&f(\mathbf{B}_2\cup \{e\})-f(\mathbf{B}_1\cup \{e\}) \\
&=
\bigl[g(\mathbf{B}_2\cup \{e\})-g(\mathbf{B}_1\cup \{e\})\bigr]
+
\bigl[h(\mathbf{B}_2\cup \{e\})-h(\mathbf{B}_1\cup \{e\})\bigr].
\end{aligned}
\end{equation}
Since \(g\) is modular, its marginal gain does not depend on the current set, and hence
\[
g(\mathbf{B}_2\cup \{e\})-g(\mathbf{B}_1\cup \{e\})
=
g(\mathbf{B}_2)-g(\mathbf{B}_1).
\]
Since \(h\) is submodular and \( \mathbf{B}_1 \subseteq \mathbf{B}_2 \), we have
\[
h(\mathbf{B}_2\cup \{e\})-h(\mathbf{B}_2)
\leq
h(\mathbf{B}_1\cup \{e\})-h(\mathbf{B}_1).
\]
Rearranging the above inequality yields
\[
h(\mathbf{B}_2\cup \{e\})-h(\mathbf{B}_1\cup \{e\})
\leq
h(\mathbf{B}_2)-h(\mathbf{B}_1).
\]
Substituting the above two relations into (\ref{eq:submodular4-2}), we obtain
\[
f(\mathbf{B}_2\cup \{e\})-f(\mathbf{B}_1\cup \{e\})
\leq
[g(\mathbf{B}_2)-g(\mathbf{B}_1)]
+
[h(\mathbf{B}_2)-h(\mathbf{B}_1)]
=
f(\mathbf{B}_2)-f(\mathbf{B}_1),
\]
which proves (\ref{eq:submodular4-1}). Therefore,
\[
\Delta_f(e \mid \mathbf{B}_1)\geq \Delta_f(e \mid \mathbf{B}_2),
\]
and the fourth property of Definition \ref{def:Submodularity} holds.
\end{proof}\par

With the adaptive compression ratio matrix \( \mathcal{R}^{(n)}=\left[{r}_{ij}^{(n)}\right]_{N\times N} \) and data transmission rate \( \mathcal{D}^{(n)}=\left[d_{ij}^{(n)}\right]_{N\times N} \), we then formulate the link establishment matrix \( \mathcal{S} \) for \( \mathbf{P}_2 \) as:
\begin{equation}\label{OP:P2}
  \begin{aligned}
    \mathbf{P}_2:\quad \!&\max_{\mathcal{S}} \,\, \sum_{i=1}^N{\left( \mathrm{\omega}_1\sum_{j=1,j\ne i}^N{\mathcal{P} _{ji}s_{ji}d_{ij}^{(n)}}+\mathrm{\omega}_2\mathcal{I} \left( \mathcal{S} _i \right) \right)}\\
    \textrm{s.t.} \quad
    &(\ref{OP:P2}\textrm{a}): \sum_{i=1,i\ne j}^N{\mathrm{\chi}_{ij}^{\left( n \right)} s_{ij}}\le E_{j}^{T}-\tau _{j}^{c}\epsilon _jA_j ,\\
    &(\ref{OP:P2}\textrm{b}): \sum_{i=1,i\ne j}^N{s_{ij} u_{ij}^{(n)}}\leqslant \varphi_j \ \mathrm{and}\  (\ref{eq:subchannel}), 
  \end{aligned}
\end{equation}
where $\mathrm{\chi}_{ij}^{\left( n \right)}=u_{ij}^{\left( n \right)}\epsilon _j\tau _{j}^{c}+\tau _{j}^{t}P_t$ can be obtained by the inequality constraint (\ref{eq:power constraint}). Since the objective function $\mathcal{U} _{\mathrm{sum}}(\mathcal{S},\mathcal{D})$ is a submodular function according to Proposition \ref{proposition:submodular}, $\mathbf{P_{2}}$ is a submodular function maximization problem, which can be solved by a greedy algorithm for near-optimal results. 
\begin{proposition}
\label{proposition:gap}
Given a submodular, non-decreasing set function $\mathcal{U} _{\mathrm{sum}}(\mathcal{S},\mathcal{D}^{(n)})$, which yields \(\mathcal{U} _{\mathrm{sum}}(\emptyset,\mathcal{D}^{(n)})=0\), the greedy algorithm obtains a set \(\mathcal{S}_{G}\) satisfying:
\begin{equation}\label{eq:gap}
  \begin{aligned}
    \mathcal{U} _{\mathrm{sum}}\left( \mathcal{S} _G,\mathcal{D} ^{(n)} \right) \ge \left( 1-e^{-1} \right) \max_{\mathcal{S}} \mathcal{U} _{\mathrm{sum}}\left( \mathcal{S} ,\mathcal{D} ^{(n)} \right). 
  \end{aligned}
\end{equation}
\end{proposition}
\begin{proof}
    Please refer to Sec. II of \cite{krause2014submodular}.
\end{proof}\par%
According to Proposition \ref{proposition:gap}, it can be observed that Algorithm \ref{alg:greedy-p2} can obtain a $(1-e^{-1})$-approximation of the optimal value of $\mathbf{P_{2}}$.
During the \(n\)th round, we update the link establishment \( \mathcal{S}^{(n)} \). If link \( (i,j) \) reduces the throughput, it is removed: \( \mathcal{S}^{(n)}\gets \mathcal{S}^{(n)}\backslash\{s_{ij}\} \). Otherwise, it is added: \( \mathcal{S}^{(n)}\gets \mathcal{S}^{(n)}\cup{\{s_{ij}\}} \). For \( \mathbf{P_{2}} \), we iteratively adjust links until we find an optimal solution meeting all constraints or hit the iteration limit by relying on Algorithm \ref{alg:greedy-p2}.

This greedy approach not only ensures maximization of the objective function \( \mathcal{U}_{\mathrm{sum}}(\mathcal{S},\mathcal{D}^{(n)}) \) but also significantly reduces computational complexity, making it highly advantageous for real-time applications. According to the cardinality constraint $K$ in (\ref{eq:subchannel}), the time-complexity of Algorithm \ref{alg:greedy-p2} is only $\mathcal{O}(K)$.  
Therefore, we can circumvent the complexities typically associated with optimization problems by such a greedy algorithm rather than engaging in exhaustive searches or iterative procedures, which may not always guarantee convergence to the optimal solution.

\subsection{Deep Learning-Based Adaptive Compression}
\label{sec:Deep Learning-Based Adaptive Compression}
\begin{figure}[t]
  \centering
  \includegraphics[width=1.0\textwidth]{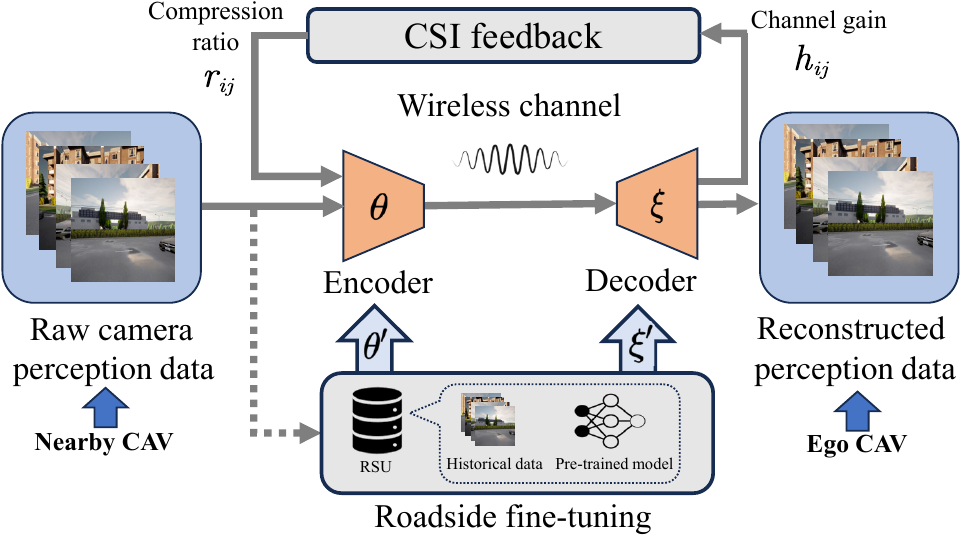}
  \caption{{Overall architecture of adaptive compression.} }
  \label{fig: adaptive compression}
\end{figure}

The compression modules commonly employed in V2V collaborative networks often rely on predefined fixed compression ratios, such as JPEG and JPEG2000\cite{xu2022cobevt}. However, these fixed ratios are inadequate to accommodate the demands of the dynamic channel conditions discussed in Sec. \ref{sec:A Two-Stage Optimization Framework for Utility Maximization}. Moreover, it has been shown that the deep learning-based method generally offers better rate–distortion (R-D) performance compared to the standard compression methods\cite{balle2016end}. In this section, we propose an adaptive compression method that comprises an adaptive R-D mechanism to refine the compression ratio, $\mathcal{R}$, to align with the requirements of dynamic channel conditions. Then, we introduce a fine-tuning strategy to reduce temporal redundancy in V2V transmissions by exploiting the holistic RGB frames. We first present the main procedure of our DL-based compression scheme as follows.

{\color{black}
The Deep Learning-Based Compression (DBC) addresses the challenges by using trainable parameters from training datasets, thus offering adaptability to V2V dynamics. Under DBC architecture, both encoder and decoder utilize convolutional layers. The encoder transforms the input image $\mathbf{x}$ into a latent representation, \( \mathbf{z} = f(\mathbf{x};{\theta}) \), with transformation parameters \( \theta \) learned from training. The decoder uses a distinct parameter set \( \xi \) for reconstruction: \( \tilde{\mathbf{z}} = H(\mathbf{z};{\xi}) \). $\mathbf{\hat{x}}$ is the reconstruction image from the decoder. The training objective is defined as:
\begin{equation}\label{eq:basic R-D equation}
  \mathop{\min}_{\theta, \xi} R\left(\mathbf{\tilde{z}}; \theta\right)+\beta D(\mathbf{x}, \mathbf{\hat{x}}; \theta, \xi),
\end{equation}
where \( R\left(\mathbf{\tilde{z}}; \theta\right) = \mathbb{E} \left[ -\log_2 p_\mathbf{\tilde{z}} \left(\mathbf{\tilde{z}}\right) \right] \) represents the rate function and \( D\left(\mathbf{x}, \mathbf{\hat{x}}; \theta, \xi\right) = \mathbb{E} \left[ \left\|\mathbf{x} - \mathbf{\hat{x}}\right\|^2 \right] \) denotes the distortion function,where the constant \( \beta \) manages the R-D trade-off. Moreover, we formulate the traditional fixed R-D problem as a multi-R-D problem for adaptability:
\begin{equation}\label{eq:trained R-D}
  \mathop{\min}_{\theta,\xi}R(\hat{h};\theta )+\beta D\left(\mathbf{x}, \mathbf{\hat{x}}; \theta, \xi \right).
\end{equation}
It is noted that \( \beta \) can affect reliable decoding and image quality, emphasizing the need to adjust \( \beta \) adaptively. In this context, we introduce a DBC mechanism to dynamically modify \( \beta \) under dynamic channel conditions (As shown in Fig. \ref{fig: adaptive compression}, given the channel state information (CSI) feedback, we can obtain \( \beta \) and compression ratio according to Sec. \ref{sec:Nonlinear programming problem analysis}). Therefore, the revised problem can be formulated as:
\begin{equation}\label{eq:optimized multi R-D}
  \mathop{\min}_{\theta,\xi} R(\hat{h};\theta,{r} )+G({r}) D\left(\mathbf{x}, \mathbf{\hat{x}}; \theta, \xi,{r} \right),  
\end{equation}
where function \( G \) is the R-D mapping function, which utilizes a lookup table and converts the compression ratio to the tradeoff parameter \( \beta \). Therefore, there is no explicit expression for the function \( G \). Moreover, the adaptive compression network is based on a pre-trained model\cite{yang2020variable}, using historical camera data as training dataset to obtain network parameter $\theta,\xi$ by solving the multi-R-D problem in (\ref{eq:optimized multi R-D}).

\textbf{1) Encoder Phase:} The input image $\mathbf{x}$ undergoes transformation to latent representation $\mathbf{z}$. A quantization function ${Q}$ further refines $\mathbf{z}$ into a discrete vector $q\in \mathbb{H}^{D}$, leading to $q = Q(\mathbf{z})$. In V2V scenarios, $q$ is serialized into bitstream $b$, with entropy coding to maximize the bandwidth efficiency. As shown in Fig. \ref{fig:dl_architecture}(a), the encoder compresses the input camera data, reducing its size for transmission while retaining essential information. It comprises the following layers:
\begin{itemize}
    \item Convolutional Layers (Conv): There are three convolutional layers with kernel sizes of \(9 \times 9\), \(5 \times 5\), and \(5 \times 5\), and strides of 4, 2, and 2, respectively. These layers progressively reduce the spatial dimensions of the input data from \([H, W, 3]\) to \([H/16, W/16, F3]\), where \(H\) is the height, \(W\) is the width, and \(F1\), \(F2\), and \(F3\) are the number of filters at each layer.
    \item Generalized Divisive Normalization (GDN) Layers: GDN layers follow each convolutional layer to normalize the feature maps, promoting sparsity and reducing redundancy, which is critical for efficient compression. The output dimensions remain the same as those of the preceding convolutional layers.
    \item Element-wise Modulation: The outputs of the GDN layers are modulated by element-wise multiplication with modulation vectors \(\mathbf{m}(h_{ij}) = (m_1(h_{ij}), m_2(h_{ij}), m_3(h_{ij}))\) generated by the modulation network. This modulation adapts the compression process to the CSI feedback, \(h_{ij}\).
    \item Quantization: The modulated data is then quantized, reducing the precision of the latent representation and enabling efficient encoding into a bitstream.
\end{itemize}

\begin{figure*}
    \centering
    \subfigure[The encoder part.]{
        \includegraphics[width=0.4\textwidth]{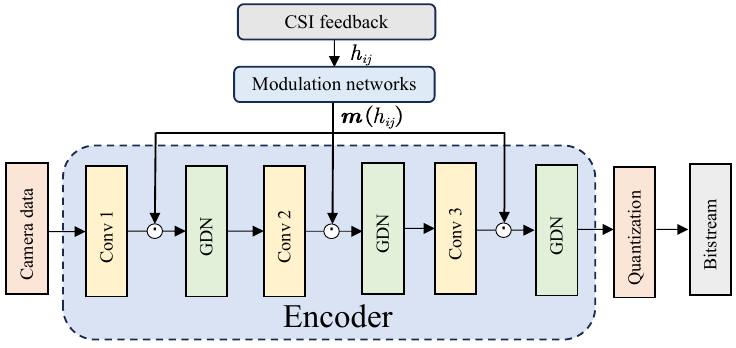}\label{fig:encoder4}
    }
    \subfigure[The decoder part.]{
        \includegraphics[width=0.4\textwidth]{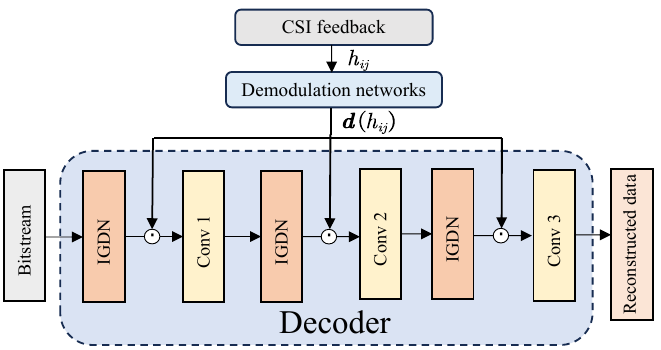}\label{fig:decoder4}
    }
    \caption{{\color{black}The architecture of the deep learning-based adaptive compression.}}
    \label{fig:dl_architecture}
\end{figure*}

\textbf{2) Decoding Phase:} The bitstream $b$ undergoes inverse transformations. This includes dequantization ($\hat{\mathbf{z}} = Q^{-1}(q)$) and a reconstruction function ($\hat{\mathbf{x}} = H({\hat{\mathbf{z}}})$) to retrieve the original image. As shown in Fig. \ref{fig:dl_architecture}(b), the decoder reconstructs the original camera data from the compressed bitstream, ensuring that the essential information is preserved and accurately recovered. It consists of:
\begin{itemize}
    \item Inverse Generalized Divisive Normalization (IGDN) Layers: IGDN layers, which reverse the normalization effect of the GDN layers, are applied to the quantized latent representation. The output dimensions are \([H/16, W/16, F3]\).
    \item Element-wise Demodulation: The outputs of the IGDN layers are demodulated by element-wise multiplication with demodulation vectors \(\mathbf{d}(h_{ij}) = (d_1(h_{ij}), d_2(h_{ij}), d_3(h_{ij}))\) generated by the demodulation network, adapting the reconstruction to the CSI feedback.
    \item Deconvolutional Layers (Deconv): These layers upsample the feature maps to reconstruct the data, with kernel sizes of \(5 \times 5\), \(5 \times 5\), and \(9 \times 9\), and strides of 2, 2, and 4, respectively, restoring the dimensions to \([H, W, 3]\).
\end{itemize}
\begin{figure}[t]
  \centering
  \includegraphics[width=0.8\textwidth]{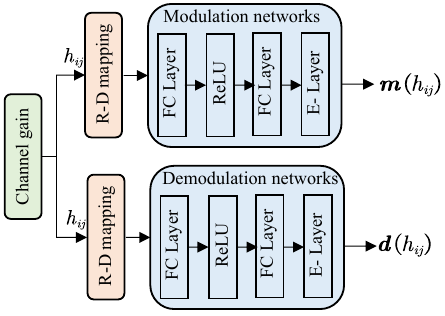}
  \caption{{\color{black}The architecture of modulation/ demodulation networks.}}
  \label{fig:module}
\end{figure}

\textbf{3) Modulation/Demodulation Networks}: As shown in Fig. \ref{fig:module}, the modulation and demodulation networks translate the CSI feedback into adaptive modulation and demodulation vectors, respectively, for the encoder and decoder. They include:
\begin{itemize}
    \item R-D Mapping: Converts the CSI feedback \(h_{ij}\) into rate-distortion lambda parameters.
    \item Fully Connected (FC) Layers: Multiple FC layers with ReLU activations introduce non-linearity and enhance the representation capacity of the network.
    \item Exponential Layer (E-Layer): Ensures that the output vectors are positive, necessary for the subsequent modulation and demodulation processes.
\end{itemize}

\textbf{4) Fine-tuning Phase:} This adaptive approach enables the ego CAV and nearby CAVs to adaptively adjust the data compression ratio according to dynamic channel conditions. As shown in Fig. \ref{fig: adaptive compression}, we introduce a fine-tuning compression strategy to further reduce temporal redundancy between frames. Utilizing a Modulated Autoencoder (MAE), our method first transmits a few uncompressed images to RSU for real-time fine-tuning.

Even though digitization and quantization modules are present in the encoder and decoder, we employ scalar quantization by rounding to the nearest neighbor during inference. During training, this is replaced by additive uniform noise as a proxy, i.e., \( \mathbf{\tilde{z}} = \mathbf{z} + \Delta\mathbf{z} \) with \( \Delta\mathbf{z} \sim \mathcal{U}(-\frac{1}{2}, \frac{1}{2}) \). This approach allows the network to approximate gradients during the backward pass, enabling effective backpropagation through these non-differentiable layers. This technique ensures that the network can be trained end-to-end, despite the presence of quantization layers.}

As for computational cost, the encoder and decoder of MAE require 0.155 MFLOPs/pixel and 0.241 MFLOPs/pixel\footnote{As a metric of computational cost, MFLOPs/pixel denotes the number of million floating point operations performed per pixel for camera perception data.}, respectively\cite{yang2020variable}. Considering Tesla FSD as the computational unit, when three CAVs share their perception results at a rate of 10 fps, the average latencies for encoding and decoding processes are observed to be 40.26 ms and 20.89 ms, respectively.

\begin{algorithm}[t]
    \caption{Priority Aware Collaborative Perception}
    \label{alg:pacs-throughput}
    \begin{algorithmic}[1]
      \Require Multi-CAV data \( \varGamma \), number of vehicles \( N \), channel parameter constraints \( K, C_{ij} \), device parameters \( {r}_{j,\min}, {r}_{j,\max}, \eta, \tau_j^t, \tau_j^c, E_j^T \), etc.
      \Ensure Priority weight \( \mathcal{P} \), near-optimal compression ratio \( \mathcal{R} \), link establishment \( \mathcal{S} \), data rate \( \mathcal{D} \), modulated autoencoder, and BEV prediction.
      \State Calculate priority weight \( \mathcal{P} \) according to Sec. \ref{sec:Priority-Aware Perception Scheme};
      \State Initialize the link establishment decision \( \mathcal{S} ^{(0)} \);
      \For{$ j = 0 $ to $ N-1 $}
        \State Sort column of link establishment decision matrix in descending order and get the indices of the largest $K$ capacity, and set the associated $s_{ij}=1$;
      \EndFor
      \While{Convergence not achieved}
        \State Solve the linear programming problem \( \mathbf{P_{1-2}} \);
        \State Solve the submodular problem \( \mathbf{P_{2}} \) using Algorithm \ref{alg:greedy-p2};
      \EndWhile
      \State Obtain the near-optimal solution for \( \mathcal{R} ,\mathcal{S},\mathcal{D} \);
      \State Determine the trade-off parameter \( \beta^{*} \) based on the channel state;
      \State {\color{black}Train encoders and decoders to compress and reconstruct raw camera data according to Eq.~(\ref{eq:optimized multi R-D})};
      \State Predict BEV feature using the reconstructed camera data. 
    \end{algorithmic}
\end{algorithm}

\section{Simulation Results and Discussions}
\label{sec:Simulation Results And Discussions}
In this section, we evaluate our schemes under various communication settings, which consist of bandwidth, transmission power, the number of CAVs, and the distribution of vehicles. Subsequently, we delve into the comparison of raw data reconstruction performance—both with and without the application of a fine-tuned compression strategy. In the final part of this section, we present the results of BEV along with the associated IoU.

\subsection{Dataset and Baselines}
\label{subsec:Dataset and Baselines}
\textbf{Dataset:} To validate our approach, we employ the CARLA and OpenCOOD simulation platforms, exploiting the OPV2V dataset\cite{xu2022opv2v}. This dataset encompasses 73 varied scenes, a multitude of CAVs, 11,464 frames, and in excess of 232,000 annotated 3D vehicle bounding boxes. All of these have been amassed using the CARLA simulator\cite{dosovitskiy2017carla}.

\textbf{Baseline 1:} the Fairness Transmission Scheme (\textbf{FTS}), which is built on the principles laid out in \cite{9681261}. The cornerstone of this approach is the allocation of subchannels in a manner that resonates with Jain index defined\cite{jain1999throughput}.

\textbf{Baseline 2:} The core of this baseline is the Distributed Multicast Data Dissemination Algorithm (\textbf{DMDDA}), as outlined in \cite{lyu2022distributed}, which seeks to optimize throughput in a decentralized fashion. 

\textbf{Baseline 3:} the \textbf{No Fusion} scheme, which implies the usage of a single ego vehicle for gathering information about its surroundings. It operates without integrating data from the cameras of proximate CAVs.

To ensure a fair comparison, we maintain uniformity in the transmission model and simulation parameters, aligning them to those discussed in Sec. \ref{sec:Channel Modeling}.

\subsection{Simulation Settings}
\label{sec:simulation_settings}
Our simulations are based on the 3GPP standard\cite{8891313}. Specifically, the communication range for vehicles is 150 m. Vehicular speeds, unless otherwise stated, ranging from $0$ to $50$ km/h (typical speed range on city roads), are generated using the CARLA simulator\cite{dosovitskiy2017carla}. 
Additionally, vehicles are uniformly distributed over a six-lane highway of 200 meters, with three lanes allocated for each traveling direction. To simplify, certain frame types, such as cyclic redundancy checks and Reed-Solomon coding, have been omitted from our simulation. Table \ref{table:simulation_parameters} presents the main simulation parameters utilized in our research.
\begin{table}[t]
\centering
\caption{Simulation Parameters}
\begin{tabular}{|c|c|}
\hline
\textbf{Parameter} & \textbf{Value} \\
\hline
\hline
Number of vehicles (\(N\)) & 10 \\
Local data per vehicle (\(A_j\)) & 40 Mbits \\
Number of subchannels (\(K\)) & 4 \\
Computation complexity (\(\beta\)) & 100 Cycles/bit \\
Transmission power (\(P_t\)) & 8 mW \\
CPU capacity (\(F_j\)) & 1 GHz - 3 GHz \\
Bandwidth (\(W\)) & 200 MHz \\
Power threshold (\(E_j^T\)) & 1 kW \\
Weight for perception quality (\(w_1\)) & \(1 \times 10^{-2}\) \\
Weight for perceptual region (\(w_2\)) & \(1 \times 10^{-3}\) \\
Parameter (\(\eta\)) & 1 \\
Compression ratio range (\(r_{\min}, r_{\max}\)) & (0.3, 0.95) \\
\hline
\end{tabular}
\label{table:simulation_parameters}
\end{table}

\subsection{Analysis of Experimental Results}
\label{sec:Experimental Results}
\begin{figure}[t]
  \centering
  \subfigure[IoU vs. Noise level]{
  \includegraphics[width=6.0 cm]{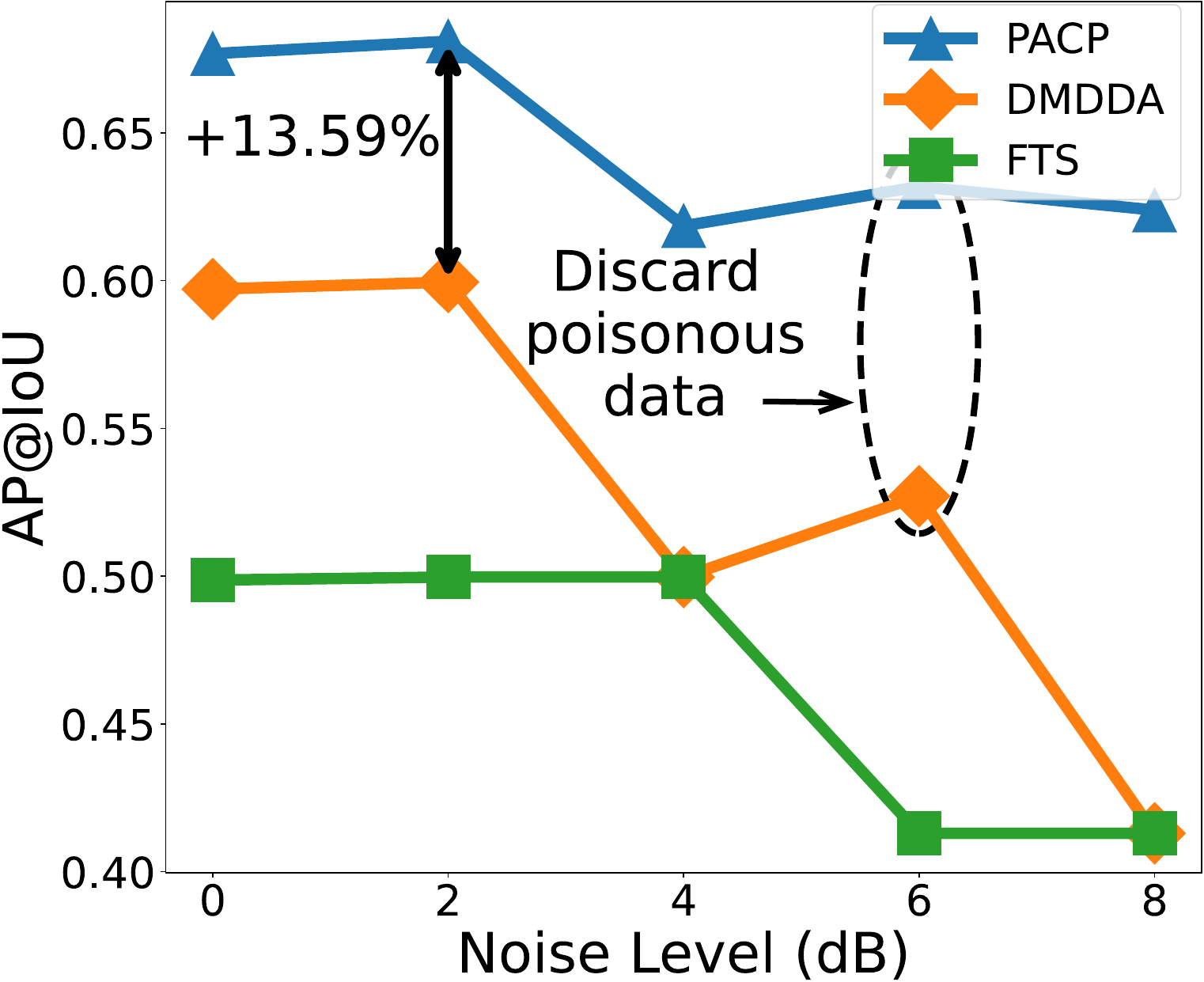}\label{fig:noise-a}
  }
  \subfigure[Utility vs. Noise level]{
  \includegraphics[width=6.0 cm]{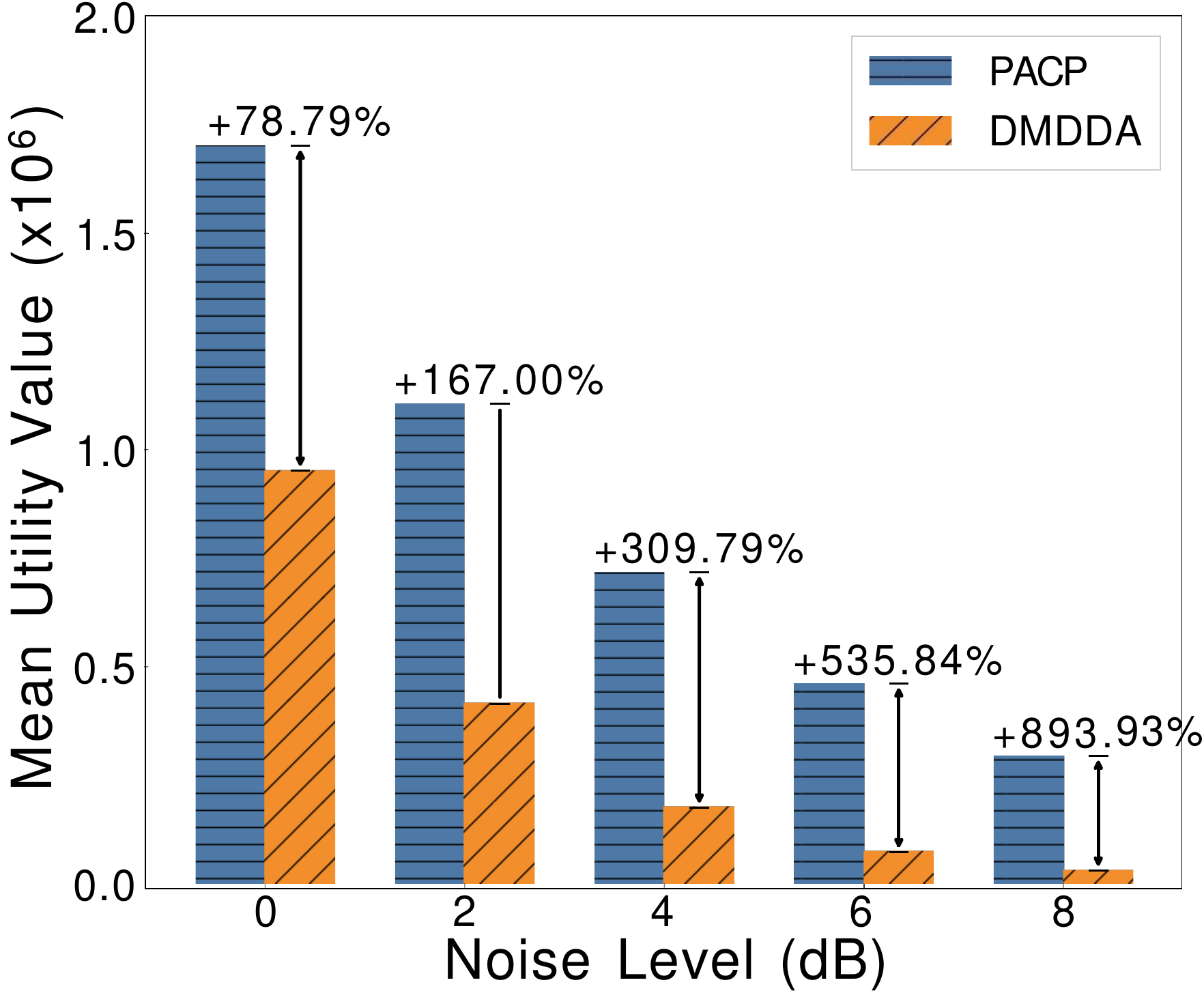}\label{fig:noise-b}
  }
  \caption{AP@IoU and utility value under different noise levels.}
  \label{fig:noise}
\end{figure}
\begin{figure*}[t]
  \centering
  \subfigure[$\mathcal{U} _{\mathrm{sum}}$ vs. Power]{
  \includegraphics[width=5.0cm]{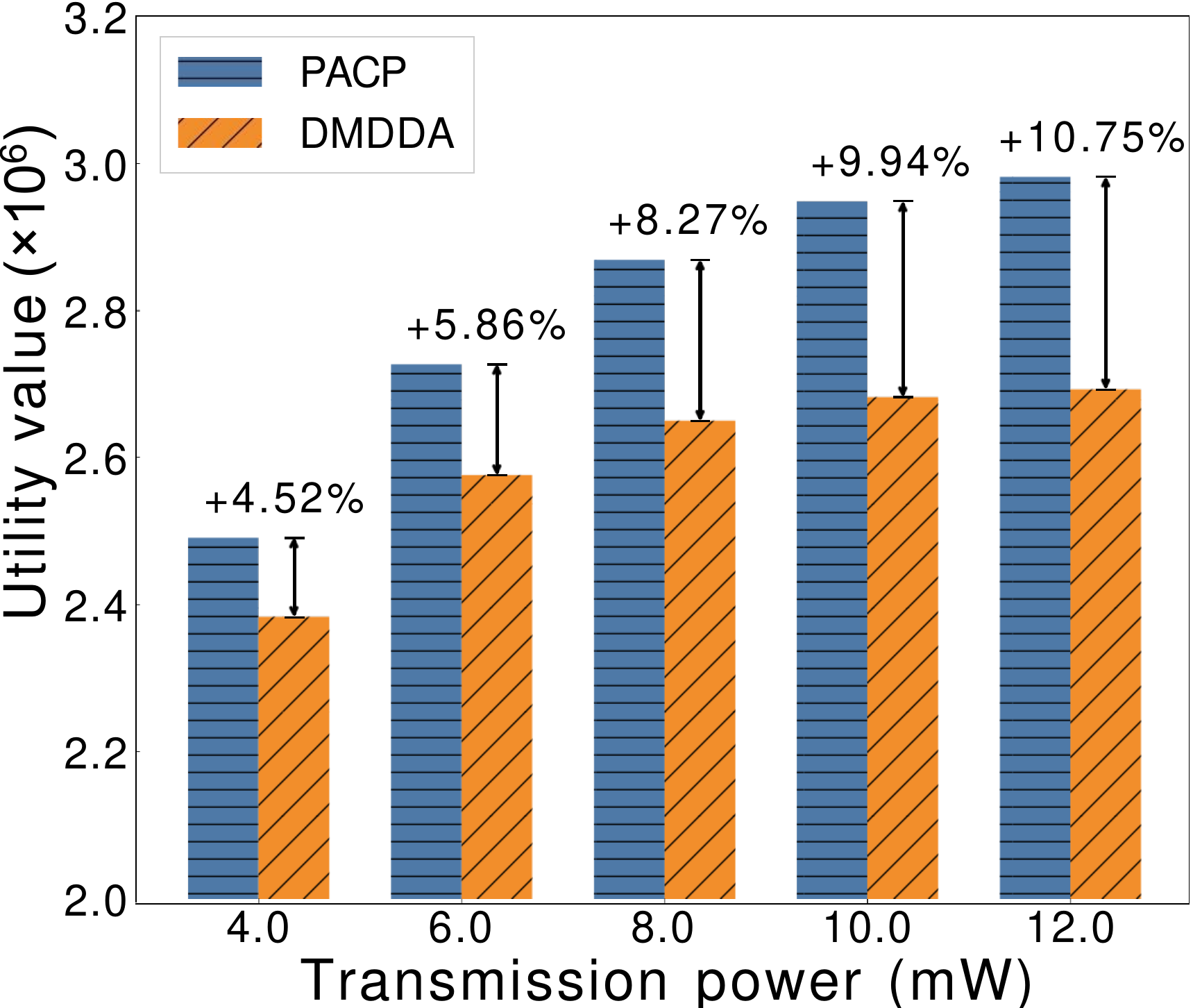}\label{fig:utility_power}
  }
  \subfigure[$\mathcal{U} _{\mathrm{sum}}$ vs. $R_{\max}$]{
  \includegraphics[width=5.0cm]{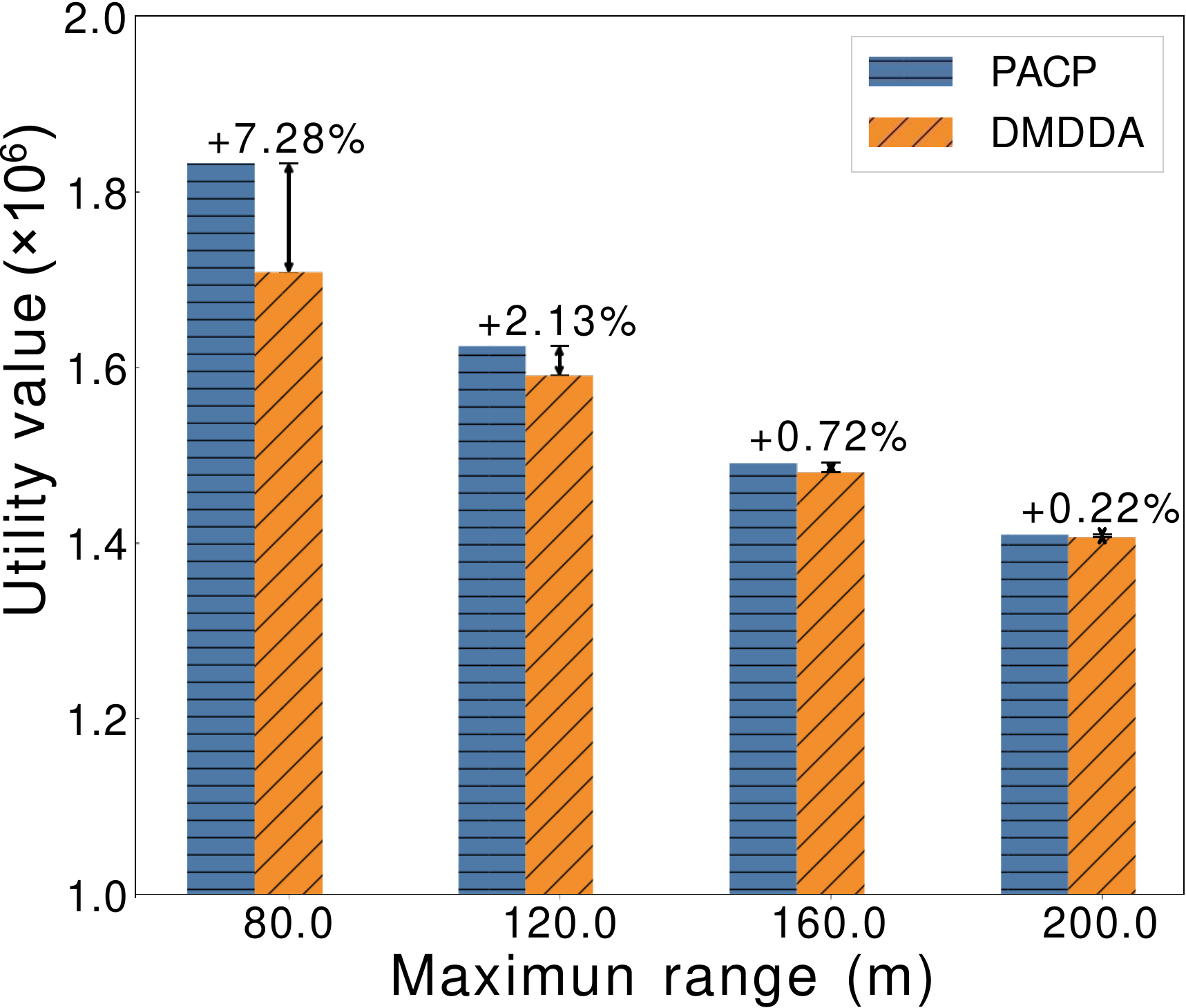}\label{fig:utility_range}
  }
  \subfigure[$\mathcal{U} _{\mathrm{sum}}$ vs. CAV num.]{
  \includegraphics[width=5.0cm]{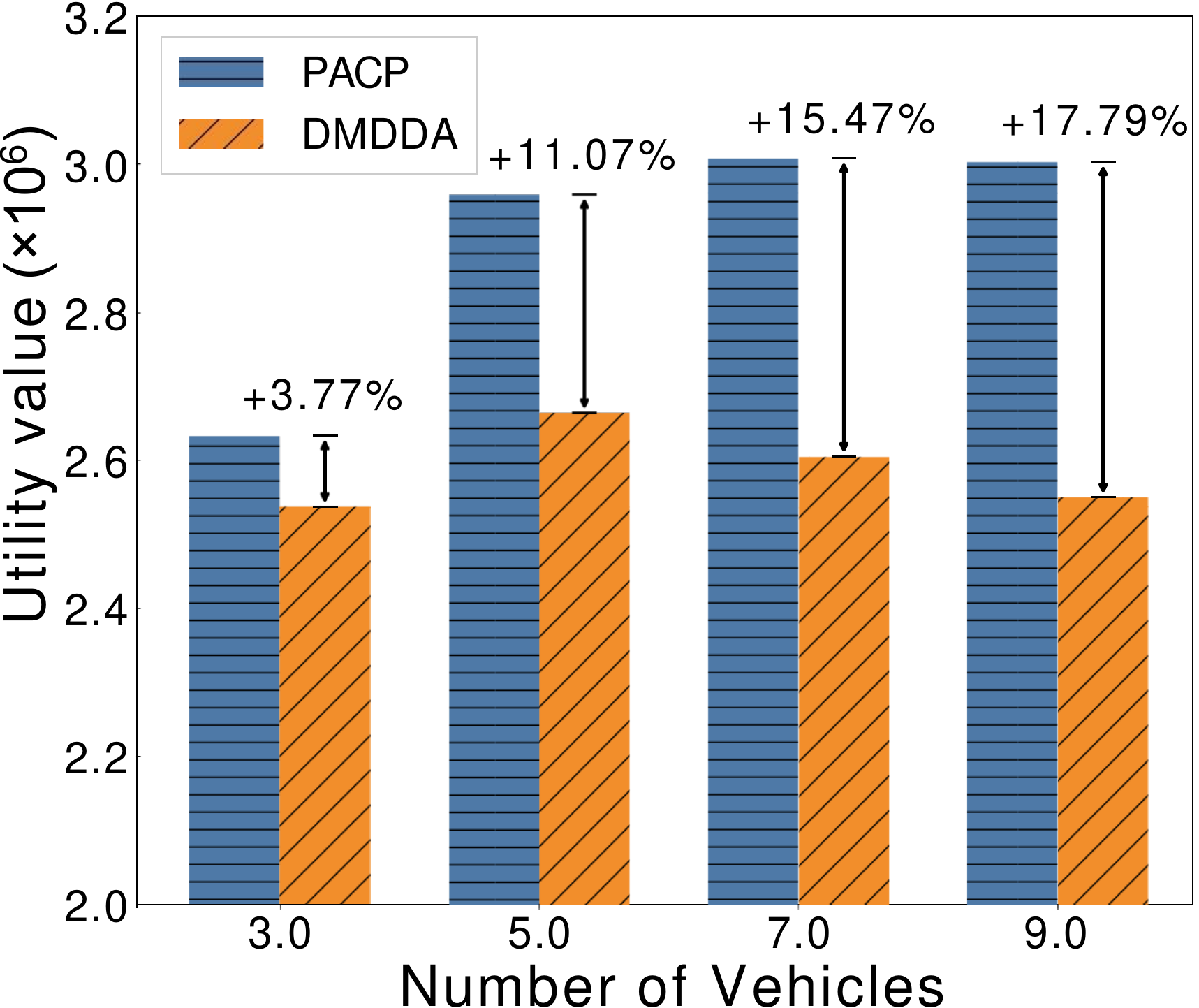}\label{fig:utility_num}
  }
  \subfigure[$\mathcal{U} _{\mathrm{sum}}$ vs. Bandwidth]{
  \includegraphics[width=5.0cm]{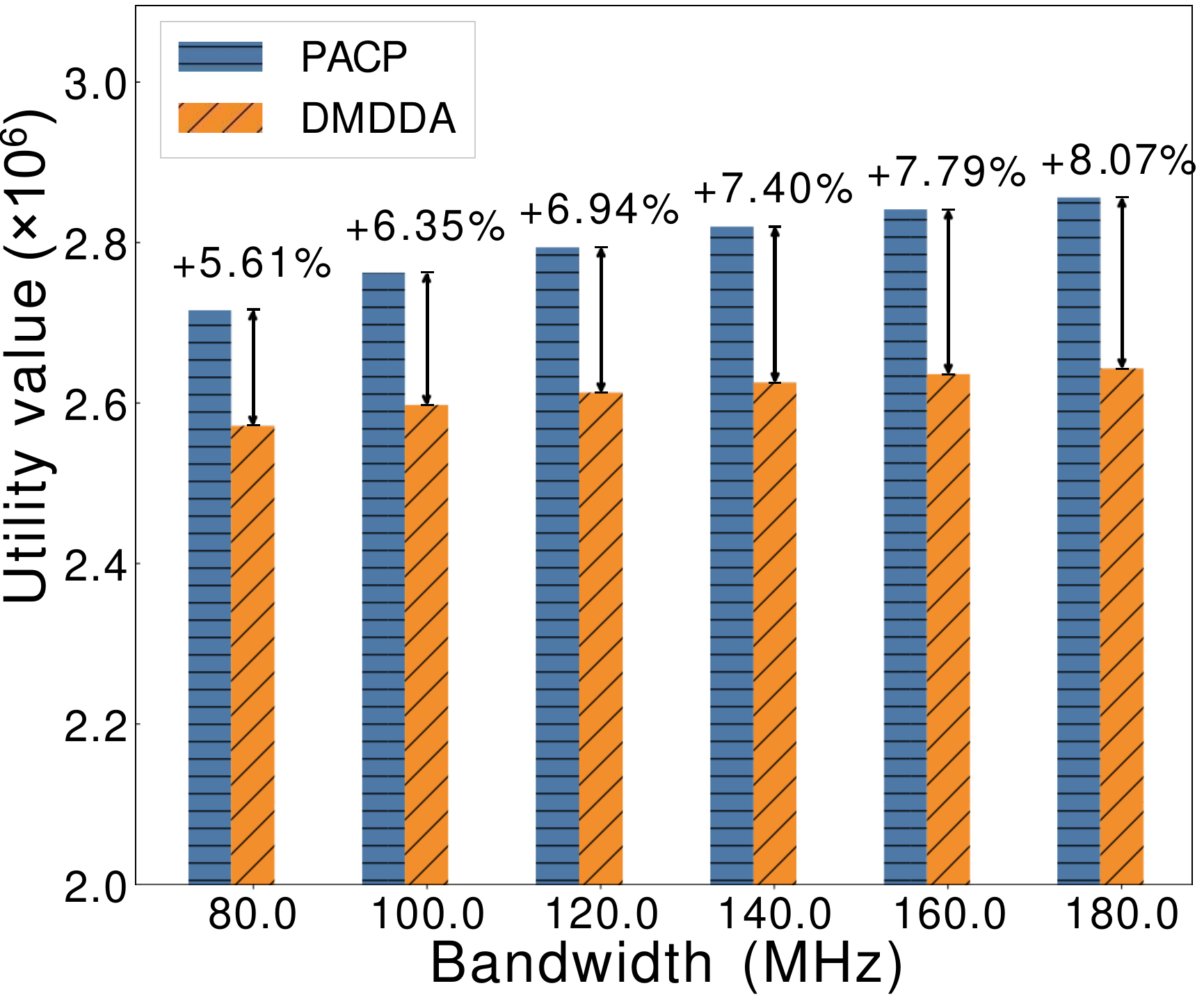}\label{fig:utility_bandwidth}
  }
  \caption{Results on average utility value $\mathcal{U} _{\mathrm{sum}}$ under different communication settings.}
  \label{fig:utility_diff}
\end{figure*}
\begin{figure*}[t]
  \centering
  \subfigure[Throughput vs. Power]{
  \includegraphics[width=5.0cm]{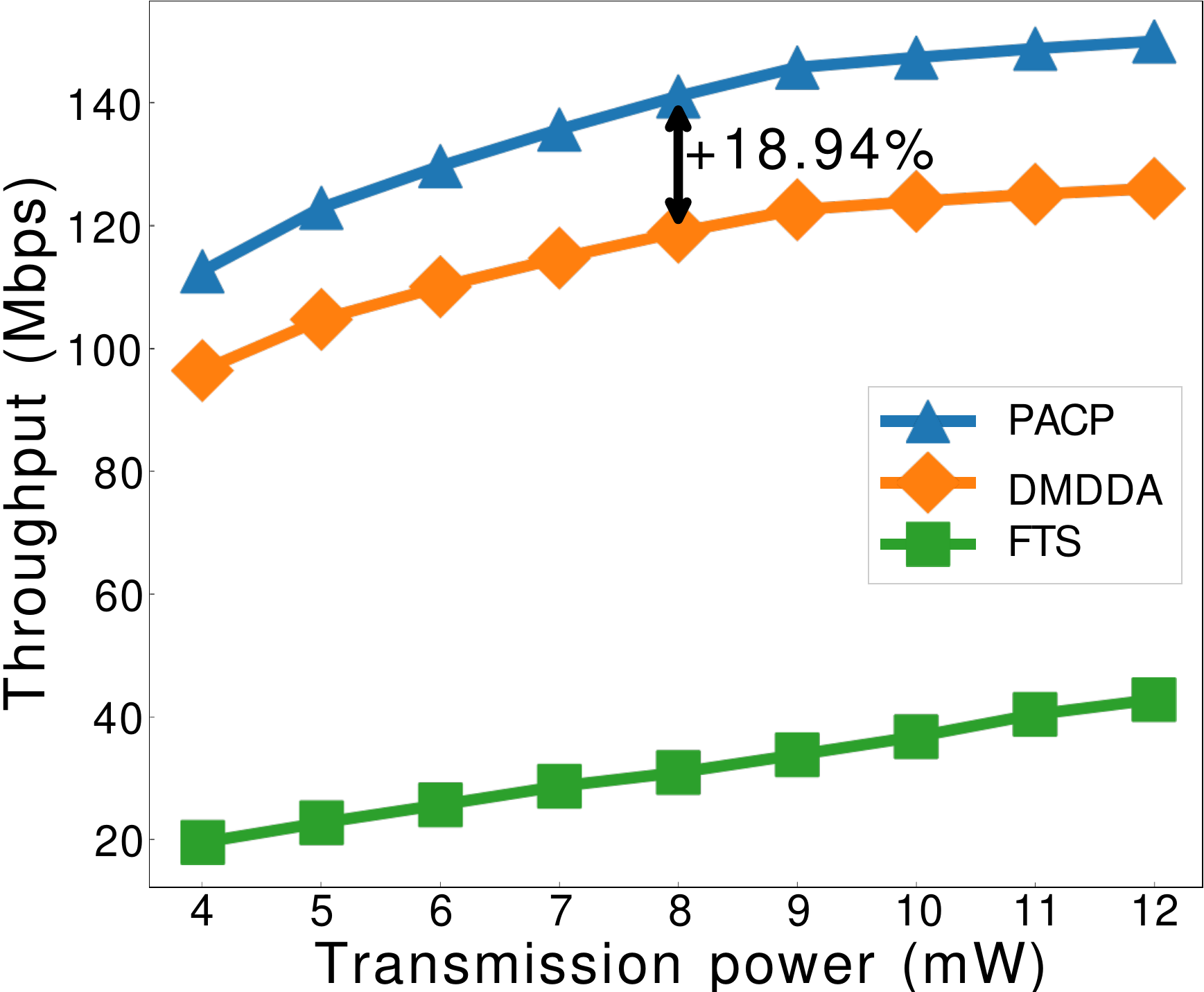}\label{fig:throughput_power}
  }
  \subfigure[Throughput vs. $R_{\max}$]{
  \includegraphics[width=5.0cm]{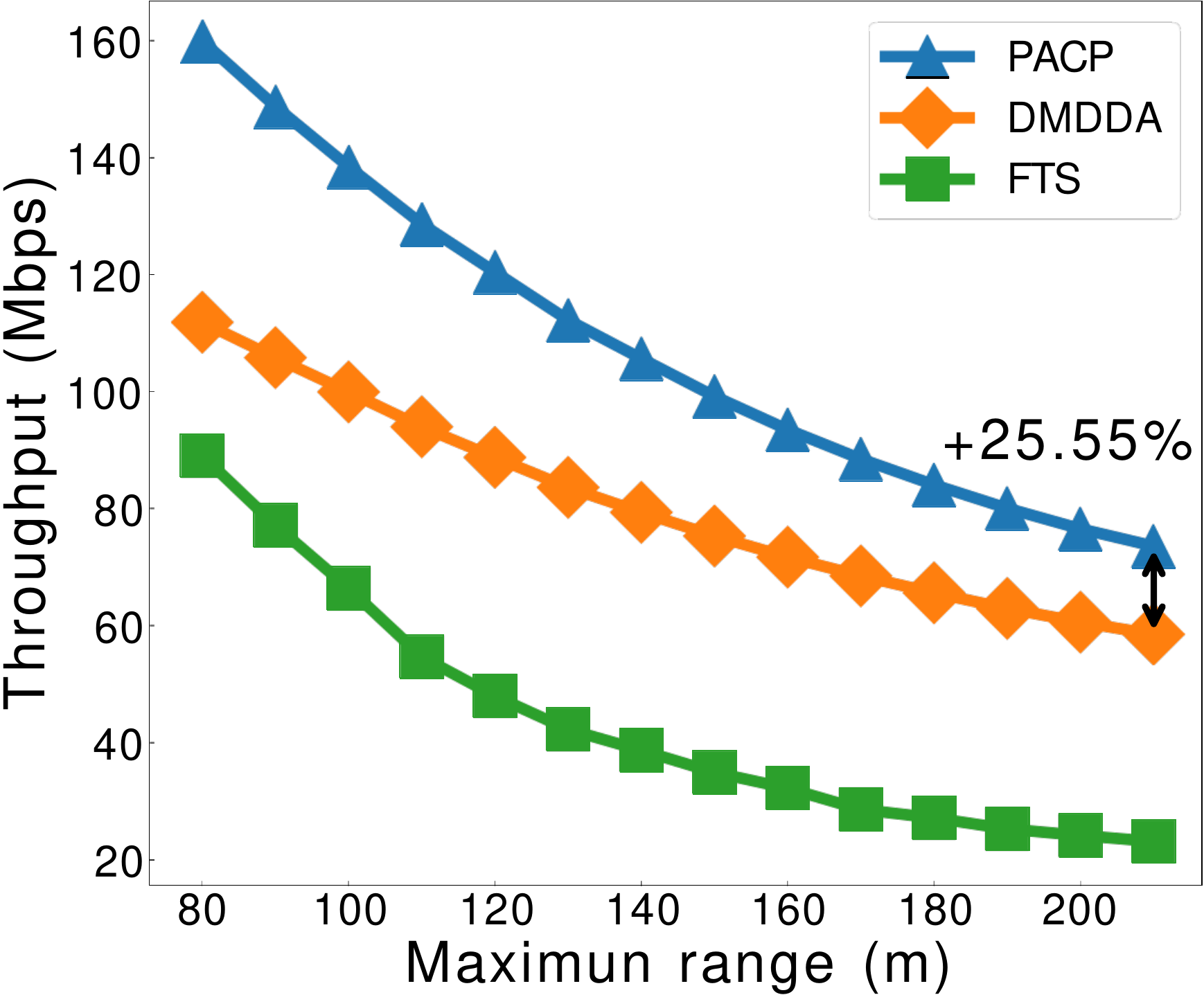}\label{fig:throughput_range}
  }
  \subfigure[Throughput vs. CAV num.]{
  \includegraphics[width=5.0cm]{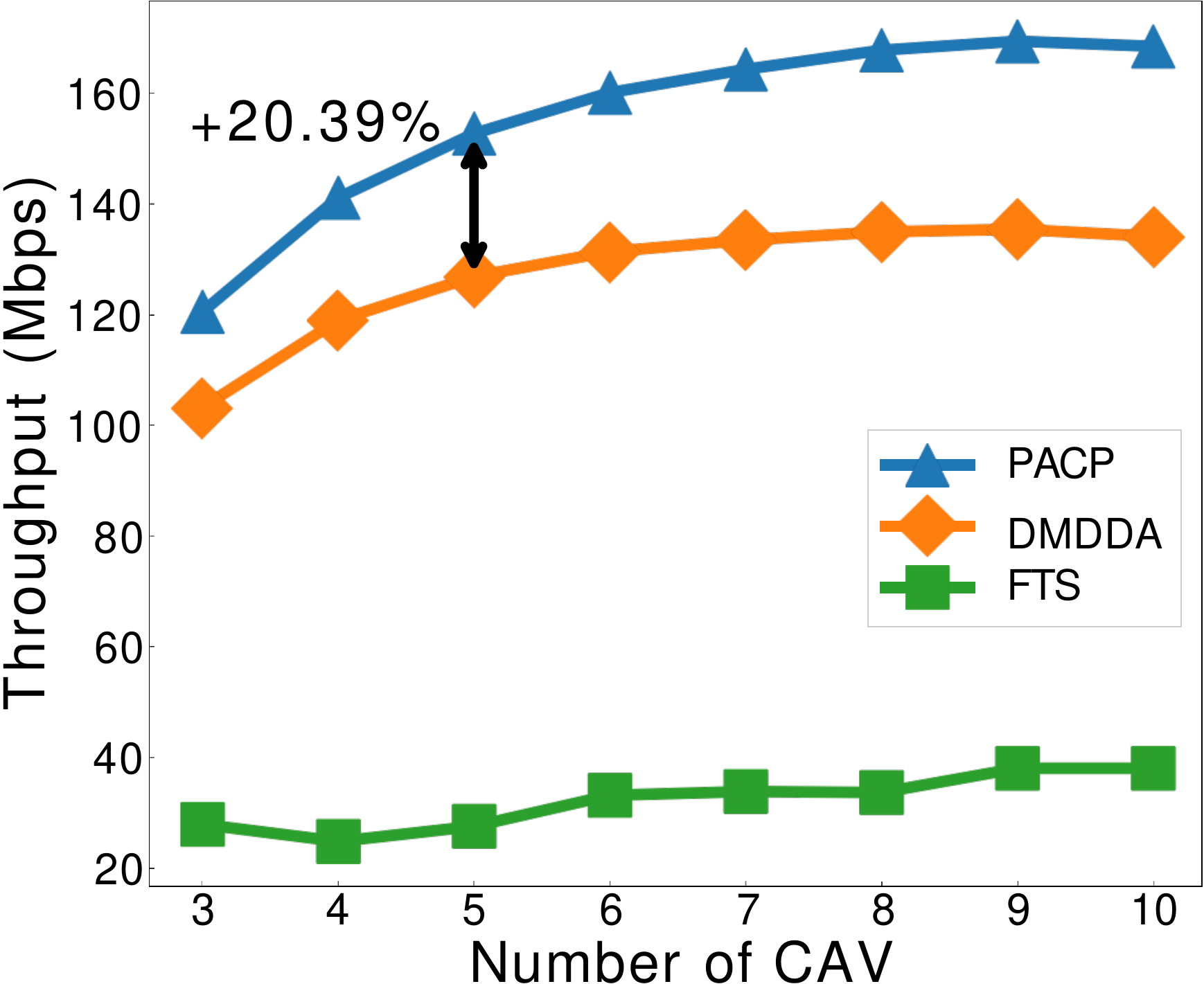}\label{fig:throughput_num}
  }
  \subfigure[Throughput vs. Bandwidth]{
  \includegraphics[width=5.0cm]{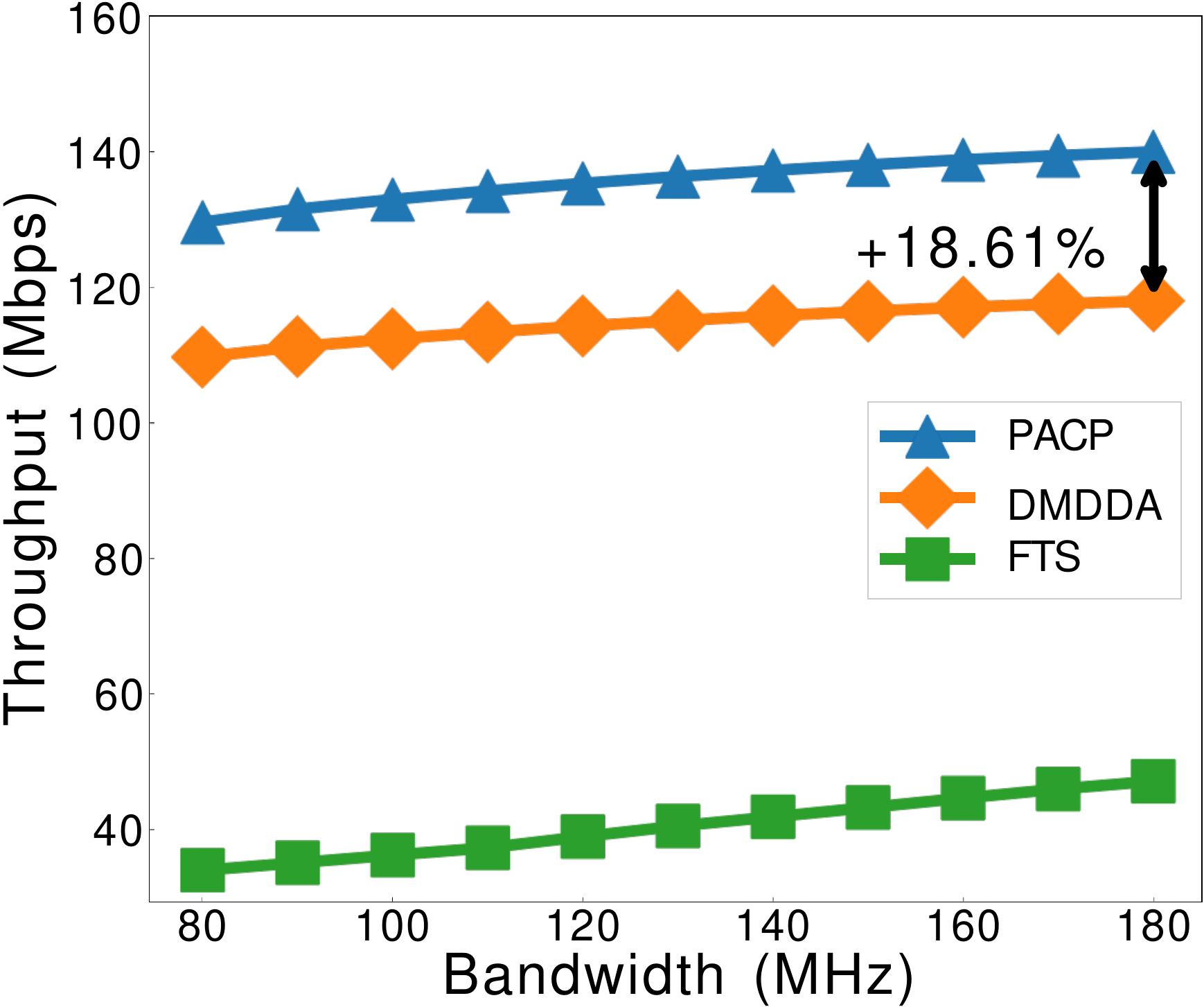}\label{fig:throughput_bandwidth}
  }
  \caption{Results on average network throughput under different communication settings.}
  \label{fig:throughput_comm}
\end{figure*}
In our study, we evaluate the efficacy of the proposed PACP algorithm in maximizing utility value and enhancing perception accuracy (AP@IoU). We benchmark its performance against two established methods: DMDDA\cite{lyu2022distributed} and FTS\cite{9681261}. For fairness, all evaluations are carried out under consistent conditions. Firstly, we conducted experiments to investigate the impact of electromagnetic interference on collaborative perception. The interference levels were classified based on their relative noise floor according to urban environment: 0 dB over -174 dBm/Hz (Low), 4 dB over -174 dBm/Hz (Medium), and 8 dB over -174 dBm/Hz (High). As illustrated in Fig. \ref{fig:noise}, perception accuracy and utility value deteriorate sharply as noise level intensifies. While PACP outperforms both DMDDA and FTS in terms of AP@IoU. Specifically, PACP shows an improvement of 14.04\% over DMDDA and 36.58\% over FTS, because PACP utilizes the adaptive compression to reduce packet loss and latency. In Fig. \ref{fig:noise-a}, due to the priority-aware scheme, PACP effectively discards poisonous data, thereby mitigating interference adverse impact on perception. In Fig. \ref{fig:noise-b}, PACP demonstrates superior performance compared to DMDDA in terms of utility value by increasing over 78.79\%. 

\begin{figure}[t]
  \centering
  \includegraphics[width=0.60\textwidth]{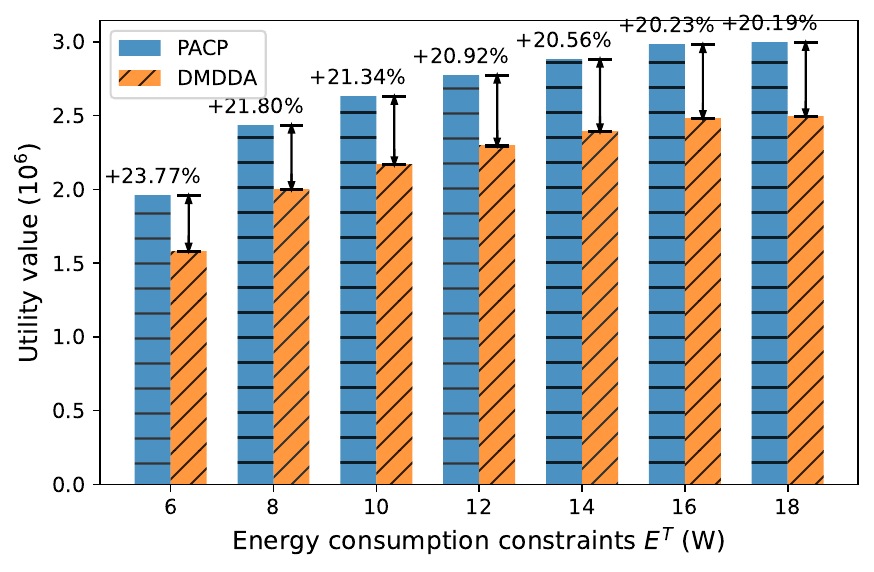}
  \caption{The Utility value vs Energy consumption constraints $E^T$ (W).}
  \label{fig:utility_energy}
\end{figure}

In Eq. (\ref{eq:utility}), the utility value $\mathcal{U} _{\mathrm{sum}}$ denotes the weighted utility function of perception quality and perceptual region. As the priority value is determined by the degree of IoU matching, a larger utility value indicates that more data matching the perception results of the ego CAV have been transmitted. Intuitively, the higher the utility value, the higher the accuracy of the perception results of the ego CAV. Fig. \ref{fig:utility_diff} presents a comprehensive view of how different communication parameters influence the utility value $\mathcal{U}_{\mathrm{sum}}$. In Fig. \ref{fig:utility_power}, as the transmission power increases, both PACP and DMDDA show an improvement in the utility value. However, the utility value of PACP consistently surpasses that of DMDDA. Specifically, at a typical power 8.0 mW, PACP is about 8.27\% better than DMDDA, underlining the efficiency of the proposed PACP approach over the baseline in terms of better prioritized data communication. Fig. \ref{fig:utility_range} indicates that the utility value generally declines as the maximum range increases. Despite this trend, PACP consistently outperforms DMDDA, illustrating its robustness even when the communication range is extended. Fig. \ref{fig:utility_num} reveals that as the number of CAVs increases, the utility value increases. After deploying 9 vehicles, the PACP algorithm outstrips DMDDA by a notable margin of 17.79\%. This accentuates the scalability and efficacy of PACP in larger vehicular networks. From Fig. \ref{fig:utility_bandwidth}, PACP amplifies the utility value by 8.07\% in comparison with DMDDA at a bandwidth of 180 MHz. This suggests that PACP is adept at capitalizing on larger bandwidths to enhance the perception accuracy of the ego CAV. {\color{black}In Fig. \ref{fig:utility_energy}, as the energy consumption constraints \(E^T\) increase, both PACP and DMDDA show an improvement in the utility value. However, the utility value of PACP consistently surpasses that of DMDDA. Specifically, at a typical constraint of 10 W, PACP achieves about 21.34\% higher utility value than DMDDA.}

Intuitively, we can adopt throughput as a metric for cooperative perception. Similar to utility value, a higher throughput often entails a greater amount of valuable information being transmitted. Fig. \ref{fig:throughput_power} shows that larger power enhances throughput. Fig. \ref{fig:throughput_range} depicts an inverse correlation between the vehicle distribution maximum range (80 m - 210 m) and throughput. It is noted that the performance of FTS strategy deteriorates because of balancing communication channels of remote vehicles. Remarkably, with five cooperative CAVs, the PACP algorithm augments the average throughput by 20.39\% compared with DMDDA. Furthermore, Fig. \ref{fig:throughput_bandwidth} underscores the linear affinity between the network's bandwidth (80-180 MHz) and throughput. Specifically, a bandwidth of $W=180$ MHz elevates the average throughput by 18.61\% using the PACP algorithm against other baselines. To sum up, it is evident that a higher throughput results in a richer amount of high-priority data being transmitted according to Figs. \ref{fig:utility_diff}-\ref{fig:throughput_comm}. 

\begin{table*}[t]
\centering
\caption{The comparison of PACP with three baselines under different parameters in terms of perception accuracy.}
\label{tab:table1}
\resizebox{0.9\textwidth}{!}{
\begin{tabular}{|c|ccc|ccc|ccc|}
\hline
\multirow{2}{*}{\diagbox[width=8em]{AP@IoU}{Parameters}} & \multicolumn{3}{c|}{\textbf{Power (mW)}} & \multicolumn{3}{c|}{\textbf{Num. of CAVs}} & \multicolumn{3}{c|}{\textbf{Bandwidth (MHz)}} \\ \cline{2-10}
& \textbf{5} & \textbf{8} & \textbf{11} & \textbf{2} & \textbf{3} & \textbf{4} & \textbf{80} & \textbf{140} & \textbf{200} \\ \hline
\textbf{No Fusion} & 0.408 & 0.408 & 0.408 & 0.408 & 0.408 & 0.408 & 0.408 & 0.408 & 0.408 \\ \hline
\textbf{FTS} & 0.410 & 0.499 & 0.499 & 0.506 & 0.447 & 0.410 & 0.410 & 0.410 & 0.499 \\ \hline
\textbf{DMDDA} & 0.590 & 0.605 & 0.646 & 0.648 & 0.605 & 0.603 & 0.597 & 0.597 & 0.603 \\ \hline
\textbf{PACP} & \textbf{0.662} & \textbf{0.673} & \textbf{0.684} & \textbf{0.685} & \textbf{0.685} & \textbf{0.685} & \textbf{0.672} & \textbf{0.680} & \textbf{0.685} \\ \hline
\textbf{Improvement} & 12.20\% & 11.24\% & 5.88\% & 5.71\% & 13.22\% & 13.60\% & 12.56\% & 13.90\% & 13.60\% \\ \hline
\end{tabular}
}
\end{table*}
\begin{figure*}[t]
  \centering
  \includegraphics[width=1\columnwidth]{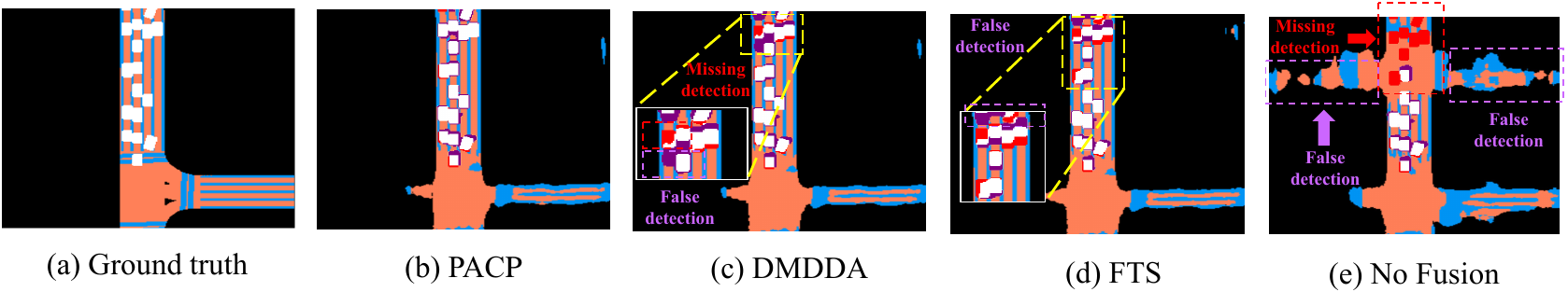}
  \caption{BEV prediction: (a) Ground Truth, (b) PACP, (c) DMDDA, (d) No Fusion. PACP accurately detects dynamic objects, unlike DMDDA, FTS, and No Fusion. White: correct detection; {\textbf{Red}}: missing detection; {\textbf{Purple}}: false detection.}
  \label{fig:bev}
\end{figure*}
To further analyze the performance of perception accuracy, we conduct extensive experiments to verify the performance of PACP. From Table \ref{tab:table1}, it is evident that the proposed PACP method consistently outperforms other techniques under various settings. PACP, underpinned by a priority-aware perception scheme, demonstrates a remarkable increase in perception accuracy, surpassing FTS by a minimum of 35.38\% and DMDDA by 5.71\% in scenarios under varying numbers of CAVs. Given a typical bandwidth 200 MHz, the improvement of adapting PACP achieves up to 13.60\%. Such performance elevation is attributed to PACP's adeptness at channel allocation based on CAVs' significance to the ego vehicle, ensuring optimal transmission of pivotal perception data. Contrarily, fairness-based strategies, as exemplified by FTS's bandwidth-fairness and DMDDA's subchannel-fairness, inadvertently lead to suboptimal resource allocation by treating every CAV with uniform significance. This often results in the situation that vital information receives the same resource allocation as non-essential data, consequently diminishing AP@IoU and increasing the chances of missed detections in a BEV context. Not unexpectedly, as the power, the number of CAVs, and bandwidth increase, the amount of information perceived by the ego CAV expands, leading to a consequent rise in the AP@IoU for all perception strategies. 

Fig. \ref{fig:bev} illustrates the BEV predictions across different schemes, setting an emphasis on the deviations from the Ground truth (GT), depicted in Fig. \ref{fig:bev}(a), which symbolizes the paragon of collaborative perception communication. Observing Fig. \ref{fig:bev}(b), the PACP stands out by registering zero false or missing detections, adhering closely to GT. On the other hand, DMDDA and FTS schemes, represented in Figs. \ref{fig:bev}(c) and (d), manifest a notable number of missing detections, highlighting the inefficacies in their perception algorithms. The most striking deviations are observed in the No Fusion scheme, as portrayed in Fig. \ref{fig:bev}(e). This scheme, relying solely on single vehicle perception, results in an escalated number of both false and missing detections. Such stark disparities accentuate the imperativeness of leveraging multi-view data fusion for optimized perception outcomes and further illuminate the pronounced efficacy of the PACP scheme over its contemporaries.

\section{Conclusions}
\label{sec:PACP-Conclusion}
In this chapter, we have investigated the perception challenges posed by the inherent limitations of the BEV, particularly its blind spots, in ensuring the safety and reliability of connected and autonomous vehicles. We have introduced the novel PACP framework that leverages a unique BEV-match mechanism, discerning priority levels by computing the correlation between the captured information from nearby CAVs and the ego vehicle. By employing a two-stage optimization based on submodular optimization, PACP optimally regulates transmission rates, link connectivity, and compression metrics. A distinguishing feature of PACP is its integration with a deep learning-based adaptive autoencoder, which is further enhanced by fine-tuning mechanisms, ensuring efficient image reconstruction quality under dynamic channel conditions. Evaluations conducted on the CARLA platform with the OPV2V dataset have confirmed the superiority of PACP to existing methodologies. The results have demonstrated that PACP improves the utility value and AP@IoU by \textbf{8.27\%} and \textbf{13.60\%}, respectively, highlighting its potential to set new benchmarks in the realm of collaborative perception for connected and autonomous vehicles.

While PACP successfully addresses the \textit{who-to-collaborate} question through priority-aware collaborator selection and bandwidth allocation, the framework relies on adaptive autoencoders with heuristic compression strategies that lack rigorous information-theoretic foundations. Chapter~\ref{chapter:pib} extends this priority-aware paradigm by systematically addressing the \textit{what-to-transmit} question, establishing a generalized Prioritized Information Bottleneck framework that formalizes compression objectives through mutual information principles for multi-camera edge analytics beyond vehicular scenarios.

\cleardoublepage
\chapter{Prioritized Information Bottleneck for Communication-Efficient Multi-Camera Collaborative Perception}
\label{chapter:pib}

This chapter presents the Prioritized Information Bottleneck (PIB) framework, addressing the first major challenge identified in Chapter~\ref{chapter:introduction}: communication and computing bottlenecks in multi-camera collaborative perception systems. The PIB framework integrates priority-aware resource allocation with information-theoretic compression to enable bandwidth-efficient edge video analytics while maintaining high perception accuracy.

Building upon the priority-aware resource allocation principles established in Chapter~\ref{chapter:pacp} for vehicular collaborative perception, this chapter generalizes and formalizes these concepts through rigorous information-theoretic foundations. While PACP introduced BEV-match-based priority weights to determine \textit{who} should collaborate in connected vehicle networks, PIB systematically addresses \textit{what} each camera should transmit by embedding priority weights derived from sensing coverage and channel quality directly into the information bottleneck objective, extending the framework to general multi-camera edge analytics scenarios beyond vehicular applications.

The key innovation of this work lies in incorporating priority weights derived from sensing coverage and channel quality directly into the information bottleneck objective, enabling differentiated compression across heterogeneous camera sources. By exploiting both spatial redundancy across overlapping camera fields of view and temporal redundancy in video sequences, PIB achieves drastic bandwidth reduction (over 82\%) while simultaneously improving mean object detection accuracy by up to 17.8\% compared to traditional video codecs. Furthermore, we develop a distributed online learning mechanism based on combinatorial multi-armed bandits to dynamically select edge servers adapted to time-varying network conditions.

The remainder of this chapter is organized as follows. Section~\ref{sec:pib-system-model} introduces the system model including the communication model and priority weight formulation. Section~\ref{sec:pib-problem} formulates the optimization problem through prioritized information bottleneck analysis and combinatorial multi-armed bandit problem. Section~\ref{sec:pib-methodology} details our methodology including variational approximation, multi-frame correlation modeling, network loss function derivation, and the gate mechanism based on distributed online learning. Section~\ref{sec:pib-evaluation} presents comprehensive performance evaluation results. Finally, Section~\ref{sec:pib-conclusion} concludes this chapter.

\section{System Model}
\label{sec:pib-system-model}
\begin{figure}[t]
  \centering
  \includegraphics[width=0.85\textwidth]{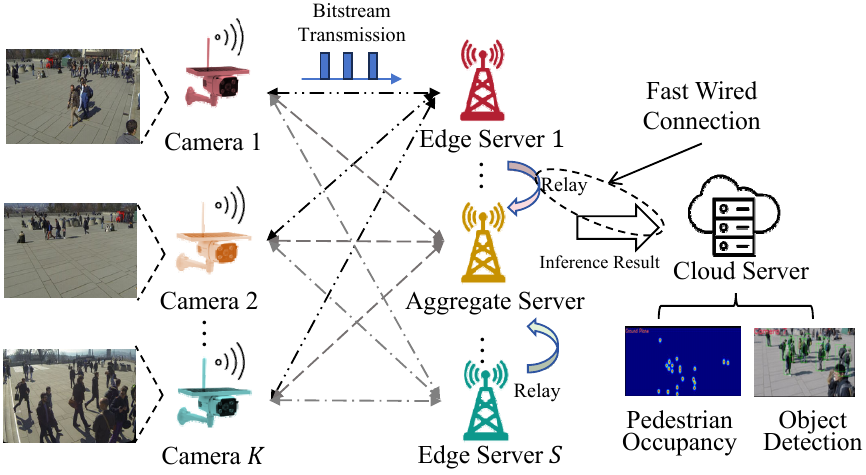}
  \caption{System model for PIB framework.}
  \label{fig:pib-system-model}
\end{figure}

As illustrated in Fig.~\ref{fig:pib-system-model}, our system comprises a set of edge cameras, denoted as \( \mathcal{K} = \{1, 2, \ldots, K\} \), and a set of edge servers, denoted as \( \mathcal{S} = \{1, 2, \ldots, S\} \). Each camera has a specific Field of view (FoV), \( \text{FoV}_k \), covering a subset of the monitored area.

Our goal is to enable collaborative perception for pedestrian occupancy prediction under constrained channel capacity. The backbone of our system employs intermediate collaboration, where only encoded feature representations \(Z\) are transmitted to a central aggregate server for decoding and inference. Other edge servers serve solely as relay nodes, as they do not perform decoding or final inference due to the network structure which does not support task offloading for these operations. The aggregate server is chosen to minimize overall system delay, while the relay-only role of other edge servers ensures streamlined data flow. The key notations are given in Table~\ref{tab:pib-key-notations} for ease of reading.

\begin{table}[ht]
\centering
\caption{Key Notations for PIB Framework}
\label{tab:pib-key-notations}
\renewcommand{\arraystretch}{1.5}
\begin{tabular}{|c|p{0.75\columnwidth}|}
\hline
\multicolumn{1}{|c|}{\textbf{Notation}} & \multicolumn{1}{c|}{\textbf{Description}} \\ \hline
\( C_{k,s} \)                          & Capacity of the link between camera \( k \) and edge server \( s \)        \\ \hline
\( d_{k,s}^T \)                        & Transmission delay from camera \( k \) to edge server \( s \)             \\ \hline
\( d_{k,s_0}^I \)                      & Inference delay at the aggregate edge server \( s_0 \)                     \\ \hline
\( d_{r,s_0}^R \)                      & Relay delay from edge server \( r \) to aggregate server \( s_0 \)         \\ \hline
\( p_k \), \( w_k \)                   & Priority score and weight for camera \( k \)                               \\ \hline
\( X^{(k)} \)                          & Input data from camera \( k \)                                             \\ \hline
\( Z^{(k)} \)                          & Feature extracted from camera \( k \)                                      \\ \hline
\( Y \)                                & Random variable of the output                                              \\ \hline
\( \mathcal{E}_{k,s}^{c \rightarrow e} \) & Connection between camera \( k \) and edge server \( s \)                 \\ \hline
\( \mathcal{E}_{s}^{e \rightarrow e_0} \) & Connection between edge server \( s \) and aggregate server \( s_0 \)      \\ \hline
\( \mathcal{K} \)                      & Set of cameras selected at time \( t \)                                    \\ \hline
\( \Psi^F_s \)                         & Computational cost at edge server \( s \)                                  \\ \hline
\( \Psi^T_s \)                         & Computational cost of forwarding features                                  \\ \hline
\( \Psi^R_k \)                         & Remaining computing capacity of edge server \( k \)                        \\ \hline
\( \mathcal{T}_{k,s}^{c \rightarrow e} \) & Latency from camera \( k \) to edge server \( s \)                        \\ \hline
\( \mathcal{T}_{s}^{e \rightarrow e} \)   & Latency between edge server \( s \) and aggregate server \( s_0 \)         \\ \hline
\end{tabular}
\end{table}

\subsection{Communication Model}

We use Frequency Division Multiple Access (FDMA) to manage communication among cameras, defining the capacity \( C_{k,s} \) for each camera \( k \) and edge server \( s \) combination using the SNR-based Shannon capacity:
\begin{equation}
C_{k,s} = B_{k,s} \log_2 \left(1 + \text{SNR}_{k,s}\right),
\end{equation}
where \( B_{k,s} \) is the bandwidth allocated to the link between camera \( k \) and edge server \( s \), and \( \text{SNR}_{k,s} \) is the signal-to-noise ratio of this link. The transmission delay \( d_{k,s}^T \) is given by:
\begin{equation}
d_{k,s}^T = \frac{D}{C_{k,s}},
\end{equation}
where \( D \) is the data packet size. Each camera \( k \) decides whether to transmit data directly to its aggregate server or via a relay edge server based on channel quality: 1) If the channel quality is good, the camera transmits directly to the aggregate server $s_0$. The total delay is $d_{k,s}^{\text{total}} = d_{k,s_0}^T + d_{k,s_0}^I$, where \( d_{k,s_0}^I \) is the inference delay at the aggregate server. 2) If the channel quality is poor, the camera first transmits to a relay edge server \( r \), which then forwards the data to the aggregate server. The total delay in this case is $d_{k,s}^{\text{total}} = d_{k,r}^T + d_{r,s_0}^R + d_{k,s_0}^I$, where \( d_{r,s_0}^R \) is the relay delay. By dynamically choosing between relay and direct transmission, the system adapts to varying channel conditions, ensuring minimal delays and efficient use of network resources.

\subsection{Priority Weight Formulation}
\label{sec:pib-priority-weight}

Dynamic priority weighting is essential for optimizing network resource allocation, as various data sources require different levels of attention. Inspired by our previous work~\cite{fang2024pacp}, we employ a dual-layer Multilayer Perceptron (MLP) to compute priority weights based on normalized delay and the number of perceived objects (\( \chi_k \)).
\begin{equation}
p_k = \text{MLP}({d}_{\text{norm}, k}, {\chi}_{\text{norm}, k}; {\Theta_{M}}),
\end{equation}
where \( p_k \) denotes the computed priority score for camera \( k \), and \( {\Theta_{M}} \) represents the trainable parameters of MLP. The architecture of this MLP, featuring two layers, allows it to effectively model the interactions between delay and the number of perceived moving objects. Specifically, \( {d}_{\text{norm}, k} = \frac{{d}_k}{{d}_{\max}} \) and \( {\chi}_{\text{norm}, k} = \frac{{\chi}_k - {\chi}_L}{{{\chi}_U - {\chi}_L}} \). To account for the dynamic nature of the system, we periodically update \( d_{\max} \). Specifically, we define \( d_{\max} \) as \(d_{\max} = \max_k (d_k) + \Delta\), where \( d_k \) is the delay for camera \( k \) and \( \Delta \) is a predefined threshold. This dynamic computation ensures that the normalized delay \( d_{\text{norm}, k} = \frac{d_k}{d_{\max}} \) remains within a reasonable range, preventing resource overcommitment. \( {\chi}_k \) represents the number of moving objects perceived by camera \( k \), while \( {\chi}_{U} \) and \( {\chi}_{L} \) denote the upper and lower bounds of the number of moving objects that any edge camera should perceive, respectively.

To transform the raw priority scores into a usable format within the system, we apply a softmax function, which normalizes these scores into a set of weights summed to one:
\begin{equation}
w_k = \frac{e^{p_k}}{\sum_{j=1}^{K} e^{p_j}},
\end{equation}
where \( w_k \) signifies the priority weight for camera \(k\). This method ensures that cameras which are more critical, either due to high coverage or due to lower delays, are given priority, thereby enhancing the decision-making capabilities and responsiveness of the edge analytics system.

\section{Problem Formulation}
\label{sec:pib-problem}
In this section, we establish the theoretical foundation for our PIB framework. We begin by detailing the IB analysis to determine the optimal balance between data compression and relevant information retention. Following this, we formulate the combinatorial multi-armed bandit (CMAB) problem to model the decision-making process of cameras in a distributed environment.

\subsection{Prioritized Information Bottleneck Analysis}
\label{sec:pib-prioritized-ib}
In the context of information theory, the IB method seeks an optimal trade-off between the compression of an input variable $X$ and the preservation of relevant information about an output variable $Y$\cite{tishby2000information}. Throughout this chapter, upper-case letters (e.g., \( X \), \( Y \), and \( Z \)) represent random variables, while lower-case letters (e.g., \( x \), \( y \), and \( z \)) denote their realizations. We formalize the input data from camera \( k \) as \( X^{(k)} \), and the target prediction as \( Y \), corresponding to the population in the dataset \( \mathcal{D} \). The goal is to encode \( X^{(k)} \) into a meaningful and concise representation \( Z^{(k)} \), which aligns with the hidden representation \( z^{(k)} \) that captures task-relevant features of multi-view content for prediction tasks. The classical IB problem can be formulated as the following constrained optimization:
\begin{equation}
\begin{aligned}
\max_{\Theta} \quad & \sum_{k=1}^{K} I\left(Z^{(k)};Y\right)\\
\text{s.t.} \quad  & I\left(X^{(k)};Z^{(k)}\right) \leq I_c,\quad k=1,2,\cdots,K,
\end{aligned}
\end{equation}
where \(I(Z^{(k)};Y)\) denotes the mutual information between \(Z^{(k)}\) and \(Y\), and \(\Theta\) represents the set of all learnable parameters in the PIB framework, including \(\Theta_M\) and the variational modules introduced later. The quantity \(I_c\) is the maximum permissible mutual information that \(Z^{(k)}\) can retain about \(X^{(k)}\). The above constrained formulation expresses the goal that \(Z^{(k)}\) should preserve information relevant to predicting \(Y\) while remaining concise. 
Directly solving the above constrained IB formulation is generally intractable in our multi-camera setting. Therefore, instead of enforcing the communication constraints in a hard manner, we adopt a penalty-based relaxation that introduces a soft penalty on the compression term associated with each camera. This yields a tractable objective that balances task-relevant information retention and communication cost.

In general, different cameras may require different penalty strengths. In this chapter, for tractability and to emphasize a shared global trade-off between task-relevant information and communication cost, we adopt a common penalty coefficient \(\lambda > 0\) for all cameras, while the camera-dependent heterogeneity is captured by the priority weights \(w_k\). Accordingly, the prioritized IB objective used in this chapter is
\begin{equation}\label{eq:pib-ib}
\min_{\Theta} \quad \sum_{k=1}^{K} \left[ - I_w\left(Z^{(k)};Y\right) + \lambda I_w\left(X^{(k)};Z^{(k)}\right) \right].
\end{equation}
This objective should be interpreted as a priority-aware penalty-based relaxation of the original constrained IB problem, rather than as an exact solution of the constrained problem itself.
The weighted mutual information terms are defined as follows:
\begin{equation}
\begin{cases}
	I_w\left(Z^{(k)};Y\right)=w_k\cdot I\left(Z^{(k)};Y\right),\\
	I_w\left(X^{(k)};Z^{(k)}\right)=e^{w^0-w_k}\cdot I\left(X^{(k)};Z^{(k)}\right),\\
\end{cases}
\end{equation}
where the non-negative value \( w^0 \) represents the maximum allowable weight for \( w_k \). The first term with linear weights \( I_w\left(Z^{(k)};Y\right) = w_k I\left(Z^{(k)};Y\right) \) is the weighted mutual information between the compressed representation \( Z^{(k)} \) from camera \( k \) and the target \( Y \). This term can also be used to capture the semantic compression in raw data. The linear weighting with \( w_k \) ensures the influence of each camera is proportional to its priority weight. Higher \( w_k \) values increase the weight given to \( I\left(Z^{(k)};Y\right) \) in the objective function, emphasizing cameras that provide high-quality data for accurate target prediction.

{\color{black}{The second term with negative exponential weights \( I_w\left(X^{(k)};Z^{(k)}\right) = e^{(w^0-w_k)} \cdot I\left(X^{(k)};Z^{(k)}\right) \) denotes the mutual information between the original data \( X^{(k)} \) and its compressed form \( Z^{(k)} \), scaled by a negative exponential function of \( w_k \). This ensures an exponential decay in the influence of \( I\left(X^{(k)};Z^{(k)}\right) \) as \( w_k \) increases. Cameras with lower priority weights (lower \( w_k \)) undergo more aggressive data compression (as \( e^{w^0-w_k} \) is greater for smaller \( w_k \) values), optimizing bandwidth and storage usage without significantly affecting overall performance. In this chapter, we use this type of weighting for the proof of concept study and will investigate more general weighting in the future.}}

\subsection{Combinatorial Multi-armed Bandit (CMAB) Problem}
\label{sec:pib-cmab}
In dynamic environments with varying channel states and regions of interest (ROIs), ensuring high inference accuracy is challenging. The system must adaptively determine whether each camera should transmit its features and decide which edge server to use for transmission. Moreover, due to the edge server's limited bandwidth and computing capacity, each camera must decide if it should transmit directly to an edge server or use another edge server as a relay node before data fusion at the final edge server.

Accordingly, the problem can be formulated as a combinatorial multi-armed bandit (CMAB) problem. Each camera's connection establishment and edge server's connection establishment are base arms, and the collective actions of all agents constitute a super arm. Let \( a_k(t)\in \left\{ \mathcal{E}_{k,{s}}^{c\rightarrow e},\mathcal{E}_{{s}}^{e\rightarrow e_0} \right\} \) represent the action taken by camera \( k \) at time \( t \), where \(\mathcal{E}_{k,s}^{c \rightarrow e}\) denotes the connection between the \(k\)-th camera and the \(s\)-th edge server, and \(\mathcal{E}_{{s}}^{e \rightarrow e_0}\) denotes the connection between the \({s}\)-th edge server and the \({s}_0\)-th edge server for data fusion. The super arm is a subset of arms selected for the decision to transmit (the \(s\)-th edge server) and data fusion (the \(s_0\)-th edge server)\footnote{We omit ``$(t)$'' for simplicity in the definition of connection establishment.}. Dynamic channel state and ROI impact inference accuracy. This metric can be defined using the change in Multiple Object Detection Accuracy (MODA). MODA is calculated as \(M = 1 - \frac{FN + FP}{TP + FN}\), where \(TP\) denotes the number of correctly detected objects, \(FN\) means the number of missed detections, and \(FP\) is the number of false detections. Specifically, the gain in MODA from adding the \(k\)-th camera's feature to the ego camera's\footnote{The ego edge camera is the reference camera selected for data fusion. It typically has the highest number of detected moving objects (\(\chi_k\)) to provide the most comprehensive feature set for accurate object detection.} feature can be expressed as:
\begin{equation}
\label{eq:pib-gain-moda}
\Delta M_k = M_{\mathcal{C}_a \cup \{k\}} - M_{\mathcal{C}_a},
\end{equation}
where \(\mathcal{C}_a\) represents the set of cameras already selected, and \(M_{\mathcal{C}_a \cup \{k\}}\) represents the MODA score when the \(k\)-th camera is added to the set \(\mathcal{K}\).
To incorporate submodularity\footnote{The submodularity of $r_{a}(t)$ can be proven in Appendix C of \cite{fang2024pacp}.}, the reward function needs to reflect the diminishing returns property. Therefore, we define the reward function \(r_{\mathcal{K}}(t)\) as:
\begin{equation}
\label{eq:pib-reward}
r_{a}(t) = \sum_{k \in \mathcal{K}} \Delta M_k,
\end{equation}
where \(\Delta M_k = M_{\mathcal{K} \cup \{k\}} - M_{\mathcal{K}}\), and \(\mathcal{K}\) is the set of cameras selected at time \(t\). The computational cost of multi-camera fusion and inference at the edge server \(s\) is denoted as \(\Psi^F_s\). The computational cost of simply forwarding features from one edge server to another is denoted as \(\Psi^T_s\). The remaining computing capacity of the \(k\)-th edge server is \(\Psi^R_k\). \(\mathcal{T}_{k,s}^{c \rightarrow e}\) denotes the latency of the transmission between the \(k\)-th camera and the \(s\)-th edge server, and \(\mathcal{T}_{{s}, {s}_0}^{e \rightarrow e}\) denotes the latency of the transmission between the aggregate node and the \(s\)-th edge server. Therefore, the CMAB problem can be formulated as:
\begin{small}
\begin{equation}
\label{eq:pib-optimization}
\begin{aligned}
&\underset{a_k(t)}{\max}\quad \sum_{t=1}^T{\mathbb{E}}[r_{a} (t)] \\
\quad \text{s.t.} \quad &(\ref{eq:pib-optimization}\textrm{a}): \quad {K}_{\min}\leq|\mathcal{K}|\leq{K}_{\max},\\
&(\ref{eq:pib-optimization}\textrm{b}): \quad \Psi^F\leq \Psi^R_{s_0},\\
&(\ref{eq:pib-optimization}\textrm{c}): \quad \sum_{s\in \mathcal{S}}{\mathcal{E}_{k,s}^{c\rightarrow e}}\cdot \mathcal{E}_{s,s_0}^{e\rightarrow e}=1, \forall k \in \mathcal{K},\\
&(\ref{eq:pib-optimization}\textrm{d}): \quad 0 \leq  \sum_{k \in \mathcal{K}} \mathcal{E}_{k, {s}}^{c \rightarrow e} \leq \mathcal{E}_{\max}^{c \rightarrow e},\forall s \in \mathcal{S},\\
&(\ref{eq:pib-optimization}\textrm{e}): \quad  \mathcal{E}_{k, {s}}^{c \rightarrow e} \mathcal{E}_{{s}}^{e \rightarrow e_0} \left( \mathcal{T}_{k, {s}}^{c \rightarrow e} + \mathcal{T}_{{s}, {s}_0}^{e \rightarrow e} \right) \leq \mathcal{T}^U, \forall k \in \mathcal{K},
\end{aligned}
\end{equation}
\end{small}
where (\ref{eq:pib-optimization}\textrm{a}) ensures the number of selected cameras falls within the specified range and $|\mathcal{K}|=\sum_{k\in \mathcal{K}}{\mathcal{E}_{k,s}^{c\rightarrow e}}$, (\ref{eq:pib-optimization}\textrm{b}) ensures that the remaining computing capacity of the aggregate server ($s_0$) chosen for inference is no less than the required capacity for fusion, (\ref{eq:pib-optimization}\textrm{c}) ensures that each camera uses a unique transmission connection, (\ref{eq:pib-optimization}\textrm{d}) ensures that the number of connections established by a single edge server does not exceed the maximum allowable connections, and (\ref{eq:pib-optimization}\textrm{e}) ensures that the total latency for any transmission path is within the allowable time limit $\mathcal{T}^U$ for all edge servers ${s} \in \mathcal{S}$.

Solving the CMAB problem in multi-camera collaborative perception is challenging for traditional optimization methods due to: 1) \textbf{Dynamic environment}: Constantly changing channel states and ROIs make real-time adaptation difficult. 2) \textbf{Computational complexity}: The problem's combinatorial nature creates a massive solution space. 3) \textbf{Decentralized decision}: Independent yet collaborative decisions by multiple cameras and edge servers require a decentralized approach. Therefore, we employ distributed online learning techniques to address the CMAB problem in Sec. \ref{sec:pib-gate}, allowing the system to learn and adapt dynamically, solve efficiently, and make decentralized decisions.

\section{Methodology}
\label{sec:pib-methodology}
In this section, we first introduce the overview of the proposed encoder/decoder architecture. Then, we propose the variational approximation method to reduce the computational complexity of estimating the mutual information during the minimization of Eq. (\ref{eq:pib-ib}) in Sec. \ref{sec:pib-variational}. In Sec. \ref{sec:pib-mfcm}, we design a multi-frame correlation model that utilizes variational approximation to capture the temporal correlation in video sequences. In Sec. \ref{sec:pib-loss}, we derive the loss functions for the PIB-based encoder and decoder. Sec. \ref{sec:pib-gate} proposes a gate mechanism based on distributed online learning to address the CMAB problem.

\subsection{Architecture Summary}
\begin{figure*}[t]
  \centering
  \begin{minipage}{0.48\textwidth}
    \centering
    \includegraphics[width=\textwidth]{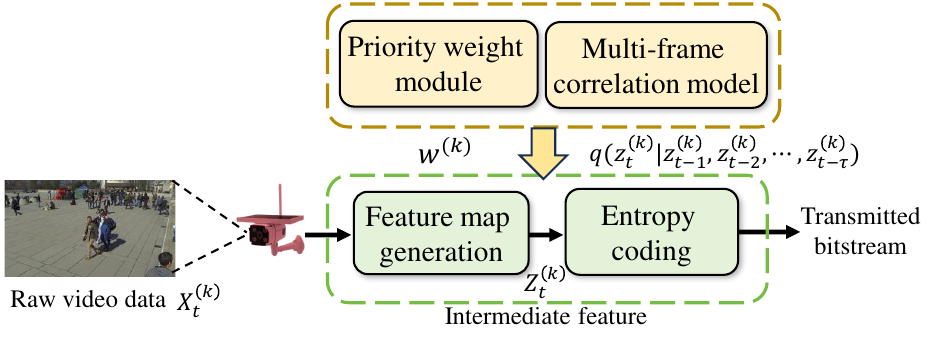}
    \caption{The procedure of video encoding.}
    \label{fig:pib-encoder}
  \end{minipage}
  \hfill
  \begin{minipage}{0.48\textwidth}
    \centering
    \includegraphics[width=\textwidth]{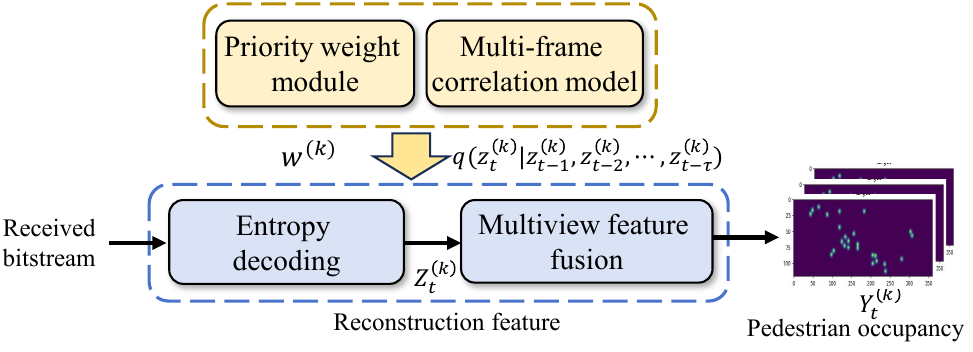}
    \caption{The procedure of video decoding.}
    \label{fig:pib-decoder}
  \end{minipage}
\end{figure*}

In this subsection, we outline the workflow of our PIB framework, designed for collaborative edge video analytics. As depicted in Fig. \ref{fig:pib-encoder}, the process starts with each edge camera (denoted by $k$) capturing raw video data $X_t^{(k)}$ and extracting feature maps. These cameras utilize priority weights $w_k$ to optimize the balance between communication costs and perception accuracy, adapting to varying channel conditions. The extracted features are then compressed using entropy coding and sent as a bitstream to the edge server for further processing. On the server (see Fig. \ref{fig:pib-decoder}), the video features are reconstructed using the shared parameters such as weights $w_k$ and the variational model parameters $q(Z_t^{(k)}|Z_{t-1}^{(k)}, ..., Z_{t-\tau}^{(k)})$. The server integrates these multi-view features to estimate $Y_t$, such as pedestrian occupancy and object detection. This approach leverages historical frame correlations through a multi-frame correlation model to enhance prediction accuracy. {\color{black}{The DNN architecture of the PIB framework is detailed in Appendix \ref{appendix:pib-architecture}.}}

\subsection{Variational Approximation Method}
\label{sec:pib-variational}
The objective function in Eq. (\ref{eq:pib-ib}) can be divided into two parts. The first part is
$-\sum_{k=1}^K w_k\cdot I\left(Z^{(k)};Y\right)$, which encourages the latent representation to preserve task-relevant information for predicting \(Y\). The second part is
$\lambda \sum_{k=1}^{K} e^{w^0-w_k}\cdot I\left(X^{(k)};Z^{(k)}\right)$, which penalizes communication/compression cost in feature extraction. As it has been shown in the way a decoder works, $p\left(Y|Z^{\left(k\right)}\right)$ can be any valid type of conditional distributions, but most often it is not feasible enough for straightforward calculation. Because of this complexity, it is highly challenging to directly compute the two mutual information components in Eq. (\ref{eq:pib-ib}).

As for the first part, we adopt the variational approach\cite{alemi2017deep}. This approach suggests that the decoder is part of a simpler group of distributions called $Q$. We then search for a distribution $q\left(Y|Z^{\left(k\right)};\Theta _{d}^{(k)}\right)$ within this group that is most similar to the best possible decoder distribution, using the KL-divergence to measure the closeness. $\Theta _{d}^{(k)}$ is a learnable parameter. Because computing the high-dimensional integrals in the posterior is infeasible, we substitute the optimal inference model with a variational approximation. Thus, we obtain the lower bound of $I_w\left( Z^{\left( k \right)};Y^{\left( k \right)} \right) =w_k\cdot I\left( Z^{\left( k \right)};Y^{\left( k \right)} \right) \geq w_k\left\{\mathbb{E}_{p\left( Y,Z \right)}\left[ \log q\left( Y^{\left( k \right)}|Z^{\left( k \right)};\Theta _{d}^{\left( k \right)} \right) \right] +H\left( Y^{\left( k \right)} \right)\right\}$, as established in Proposition \ref{proposition:pib-lower-bound}.

\begin{proposition}
\label{proposition:pib-lower-bound}
The probabilistic model of decoder \( p(Y|Z) \) maps a representation \( Z \in \mathbb{Z} \) into task inference \( Y \in \mathbb{Y} \). Let \( q(Y|Z) \) denote the variational approximation of decoder \( p(Y|Z) \). We can obtain
\begin{equation}\label{ineq:pib-lower-bound}
I(Z;Y) \geq \mathbb{E}_{p(Y,Z)}[\log q(Y|Z)] + H(Y).
\end{equation}
\end{proposition}

\begin{proof}
We start with the standard definition of mutual information:
\begin{equation}
\begin{aligned}
I(Z;Y) = \mathbb{E}_{p(Y,Z)} \left[ \log \frac{p(Y,Z)}{p(Y)p(Z)} \right] = \mathbb{E}_{p(Y,Z)} \left[ \log \frac{p(Y|Z)}{p(Y)} \right],
\end{aligned}
\end{equation}
which utilizes the relationship \( p(Y, Z) = p(Y|Z)p(Z) \) to express the mutual information in terms of the ratio of the conditional probability to the marginal probability of \( Y \).

Introducing the Kullback-Leibler (KL) divergence, which measures how the distribution \( q(Y|Z) \) approximates the true distribution \( p(Y|Z) \), we have:
\begin{equation}
\label{eq:pib-kl}
D_{KL} \left[ p(Y|Z) \parallel q(Y|Z) \right] = \mathbb{E}_{p(Y|Z)} \left[ \log \frac{p(Y|Z)}{q(Y|Z)} \right] \geq 0,
\end{equation}
where the KL divergence is always non-negative. This leads to:
\begin{equation}
\mathbb{E}_{p(Y|Z)} \left[ \log p(Y|Z) \right] \geq \mathbb{E}_{p(Y|Z)} \left[ \log q(Y|Z) \right],
\end{equation}
which can be simplified to:
\begin{equation}
\mathbb{E}_{p(Y,Z)} \left[ \log p(Y|Z) \right] \geq \mathbb{E}_{p(Y,Z)} \left[ \log q(Y|Z) \right].
\end{equation}

Therefore, we can derive the lower bound for the mutual information as follows:
\begin{equation}
\begin{aligned}\label{eq:pib-izy}
I(Z;Y) &= \mathbb{E}_{p(Y,Z)} \left[ \log \frac{p(Y|Z)}{p(Y)} \right] \\
       &\geq \mathbb{E}_{p(Y,Z)} [\log q(Y|Z)] - \mathbb{E}_{p(Y)} [\log p(Y)] \\
       &= \mathbb{E}_{p(Y,Z)} [\log q(Y|Z)] + H(Y),
\end{aligned}
\end{equation}
where \( H(Y) \) is the entropy of \( Y \), a constant that reflects the inherent uncertainty in \( Y \) independent of \( Z \).

\end{proof}

To establish an upper bound for the term \(\lambda \sum_{k=1}^{K} e^{w_0-w_k} \cdot I(X^{(k)}; Z^{(k)})\) in the context of the complexity in directly minimizing it, we proceed as follows. Recognizing that \(H(Z^{(k)} | X^{(k)}) \ge 0\) from the properties of entropy, we obtain the inequality:
\begin{equation}
\begin{aligned}\label{eq:pib-hz}
&\lambda \sum_{k=1}^K{I_w}\left( X^{(k)};Z^{(k)} \right) =\lambda \sum_{k=1}^K{\left[ \frac{H\left( Z^{(k)} \right) -H\left( Z^{(k)}|X^{(k)} \right)}{e^{w_k-w_0}} \right]} \\
&\le \lambda \sum_{k=1}^K{\frac{H\left( Z^{(k)} \right)}{e^{w_k-w_0}}}\le \lambda \sum_{k=1}^K{\frac{H\left( Z^{(k)}, V^{(k)} \right)}{e^{w_k-w_0}}},
\end{aligned}
\end{equation}
where we use the latent variables \(V^{(k)}\) as the side information to encode the quantized feature and we have used \(H(Z^{(k)}, V^{(k)}) \geq H(Z^{(k)})\). The joint entropy \(H(Z^{(k)}, V^{(k)})\) represents the communication cost, which is minimized when the joint entropy is minimized.

\begin{proposition}
\label{proposition:pib-upper-bound}
The upper bound for the mutual information term in Eq. \ref{eq:pib-ib} is given by:
\begin{equation}
\begin{aligned}\label{ineq:pib-upper-bound}
I_w\left(X^{(k)};Z^{(k)}\right) \leq & \ \mathbb{E}_{p(Z^{(k)}, V^{(k)})} \left[ -\log q\left(Z^{(k)}|V^{(k)}; \Theta_{con}^{(k)}\right) \right. \\
& \left. \times q(V^{(k)}; \Theta_{l}^{(k)}) \right] e^{w_0-w_k},
\end{aligned}
\end{equation}
where \(q\left(Z^{(k)}|V^{(k)}; \Theta_{con}^{(k)}\right)\) is the variational distribution conditioned on the latent variables \(V^{(k)}\) with parameters \(\Theta_{con}^{(k)}\), and \(q(V^{(k)}; \Theta_{l}^{(k)})\) is the marginal variational distribution with parameters \(\Theta_{l}^{(k)}\).
\end{proposition}
\begin{proof}
The proof begins by recognizing that the joint entropy \(H(Z^{(k)}, V^{(k)})\) represents the communication cost, which is minimized when the joint entropy is minimized. The joint entropy can be expressed as the expectation over the logarithm of the ratio of the true joint distribution \(p(Z^{(k)}, V^{(k)})\) to the variational distribution \(q(Z^{(k)}|V^{(k)}; \Theta_{con}^{(k)}) \cdot q(V^{(k)}; \Theta_{l}^{(k)})\), where \(\Theta_{con}^{(k)}\) represents the learnable parameter:
\begin{equation}
\begin{aligned}\label{eq:pib-joint-entropy}
H(Z^{(k)}, V^{(k)}) = &\mathbb{E}_{p(Z^{(k)}, V^{(k)})} \left[ -\log q(Z^{(k)}|V^{(k)}; \Theta_{con}^{(k)}) \right. \\
& \left. -\log q(V^{(k)}; \Theta_{l}^{(k)}) \right] - D_{KL}(p||{q}),
\end{aligned}
\end{equation}
where \(D_{KL}(p||{q})\) is the KL-divergence between the distribution of \(p = p(Z^{(k)}, V^{(k)})\) and \({q} = q(Z^{(k)},V^{(k)})\). The KL-divergence is non-negative, thus we have:
\begin{equation}
\begin{aligned}\label{eq:pib-dkl}
D_{KL}\left[ p\left( Z^{(k)},V^{(k)} \right) \parallel q\left( Z^{(k)}|V^{(k)}; \Theta_{con}^{(k)} \right) q\left( V^{(k)}; \Theta_{l}^{(k)} \right) \right] \ge 0,
\end{aligned}
\end{equation}
Combining the joint entropy equation (\ref{eq:pib-joint-entropy}) with inequality (\ref{eq:pib-dkl}), we obtain:
\begin{equation}
\begin{aligned}
H(Z^{(k)}, V^{(k)}) \leq & \ \mathbb{E}_{p(Z^{(k)}, V^{(k)})} \left[ -\log (q(Z^{(k)}|V^{(k)}; \Theta_{con}^{(k)}) \right. \\
& \left. \times q\left(V^{(k)}; \Theta_{l}^{(k)}\right)) \right].
\end{aligned}
\end{equation}
Thus, we can substitute Ineq. (\ref{eq:pib-dkl}) into Ineq. (\ref{eq:pib-hz}) to obtain the result in Ineq. (\ref{ineq:pib-upper-bound}).

\end{proof}

It should be noted that the lower bound in Ineq. (\ref{eq:pib-izy}) and upper bound in Ineq. (\ref{ineq:pib-upper-bound}) enables us to establish an upper limit on the objective function in minimization problem in (\ref{eq:pib-ib}). This makes it easier to minimize with the corresponding loss function during network training, as discussed in \mbox{Sec. \ref{sec:pib-loss}}.

\subsection{Multi-Frame Correlation Model}
\label{sec:pib-mfcm}
Inspired by the previous work \cite{shao2023task}, PIB framework utilizes a multi-frame correlation model to leverage variational approximation to capture the temporal dynamics in video sequences. This approach utilizes the temporal redundancy across contiguous frames to model the conditional probability distribution effectively. Our model approximates the next feature in the sequence by considering the variational distribution \( q(Z_{t}^{(k)} | Z_{t-1}^{(k)}, ..., Z_{t-\tau}^{(k)}; \Theta_{\tau}^{(k)}) \), which can be modeled as a Gaussian distribution aimed at mimicking the true conditional distribution of the subsequent frame given the previous frames:
\begin{equation*}
q\left(Z_{t}^{(k)}|Z_{t-1}^{(k)},...,Z_{t-\tau}^{(k)};\Theta _{\tau}^{(k)}\right)=\mathcal{N} \left( \mu \left( \Theta _{\tau}^{(k)} \right) ,\sigma ^2\left(\Theta _{\tau}^{(k)} \right) \right) ,
\end{equation*}
where \( \mu \) and \( \sigma^2 \) are parametric functions of the preceding frames, encapsulating the temporal dependencies. These functions are modeled using a deep neural network with parameters \( \Theta_{\tau}^{(k)} \) learned from data. By optimizing the variational parameters, our model aims to closely match the true distribution, thus encoding the features more efficiently.

\subsection{Network Loss Functions Derivation}
\label{sec:pib-loss}

In this subsection, we formulate our network loss functions to enhance the information transmission in a multi-camera scenario based on the priority-driven mechanism and the IB principle as discussed in Sec. \ref{sec:pib-priority-weight} and Sec. \ref{sec:pib-prioritized-ib}.

Given the variability in channel quality and the occurrence of delays, we introduce the first loss function, \(\mathcal{L}^{(k)}_1\), designed to minimize the impact of unreliable data sources while maximizing inference accuracy. We also consider improving the number of perceived moving objects (\({\chi}_{\text{norm}}\)). Thus, the loss function of the MLP network in Sec. \ref{sec:pib-priority-weight} is:
\begin{equation}\label{eq:pib-l1}
\mathcal{L} _1=\sum_{k=1}^K{\left[ 1_{d_{\mathrm{norm},k}<\epsilon}\frac{\left( w_k-W_{\mathrm{target}} \right)^2}{\chi _{\mathrm{norm},k}}+1_{d_{\mathrm{norm},k}>\epsilon}\left( w_{k}^{2} \right) \right]},
\end{equation}
where \(\epsilon\) denotes a permissible delay that cannot result in errors in multi-view fusion, and  \(W_{\mathrm{target}}\) represents the target weight for a camera without excessive delay.

The second loss function \(\mathcal{L}_2\) aims to minimize the upper bound of the mutual information, following the inequalities derived in (\ref{eq:pib-izy}) and (\ref{ineq:pib-upper-bound}). \(\mathcal{L}_2\) ensures efficient encoding while preserving essential information for accurate prediction:
\begin{equation}
\begin{aligned}\label{eq:pib-l2}
\mathcal{L}_2 =& \sum_{k=1}^K{\underset{\mathrm{The}\ \mathrm{upper} \ \mathrm{bound} \ \mathrm{of} \ -I_w\left( Z^{(k)};Y \right)}{\underbrace{\mathbb{E} [-w_k\log q(Y|Z^{(k)} ;\Theta _{d}^{\left( k \right)})]}}} + \lambda  \cdot \min \bigg\{ R_{max}, \\
& \underset{\mathrm{The} \ \mathrm{upper} \ \mathrm{bound} \ \mathrm{of} \ I_w\left( X^{(k)};Z^{(k)} \right)}{\underbrace{\mathbb{E} \left[ -\log q(Z^{(k)}|V^{(k)};\Theta _{con}^{(k)})\cdot q(V^{(k)};\Theta _{l}^{(k)}) \right]e^{(w^0-w_k)} }} \bigg\}.
\end{aligned}
\end{equation}
The first term of $\mathcal{L}_2$ ignores $H(Y)$ in Ineq. (\ref{ineq:pib-lower-bound}) because it is a constant. $R_{max}$ represents the penalty for the excessive communication cost of the variation approximation $q(Z^{(k)}|V^{(k)}; \Theta_{con}^{(k)}) \cdot q(V^{(k)}; \Theta_{l}^{(k)})$, which captures the degradation of training decoder $p(Y|Z^{(k)})$. In Sec. \ref{sec:pib-mfcm}, the Multi-Frame Correlation Model leverages temporal dynamics, which is critical for sequential data processing in video analytics. The third loss function, \(\mathcal{L}^{(k)}_2\), is needed to minimize the KL divergence between the true distribution of frame sequences and the modeled variational distribution:
\begin{equation}\label{eq:pib-l3}
\mathcal{L}_3 =  \sum_{k=1}^{K} D_{KL}\left[p(Z_t^{(k)} | Z_{<t}^{(k)}) || q(Z_t^{(k)} | Z_{<t}^{(k)};\Theta _{\tau}^{(k)})\right],
\end{equation}
where $Z_{<t}^{(k)}=(Z_{t-1}^{(k)},...,Z_{t-\tau}^{(k)})$. These loss functions collectively aim to optimize the trade-off between data transmission costs and perceptual accuracy, crucial for enhancing the performance of edge analytics in multi-camera systems. \mbox{Algorithm \ref{alg:pib-variational}} introduces the detailed procedure of feature extraction and variational approximation.

\begin{algorithm}[t]
\caption{Training Procedures of the Feature Extraction and Variational Approximation}
\label{alg:pib-variational}
\begin{algorithmic}[1]
\Require Training dataset, initialized parameters $\Theta_{d}^{(k)}$, $\Theta_{e}^{(k)}$, $\Theta_{con}^{(k)}$, $\Theta_{l}^{(k)}$, $\Theta_{\tau}^{(k)}$ for $k \in 1:K$, $\Theta_{M}$, $w^0$.
\Ensure Optimized parameters $\Theta_{e}^{(k)}$, $\Theta_{d}^{(k)}$, $\Theta_{con}^{(k)}$, $\Theta_{l}^{(k)}$ for $k \in 1:K$, and $\Theta_{M}$.
\Repeat
\State Calculate the priority weights based on latency and sensing coverage of all cameras with parameter $\Theta_{M}$.
\For{$k = 1$ to $K$}
\State Extract the features by the feature extractor of camera $k$ with parameter $\Theta_{e}^{(k)}$.
\State Compress the features based on the PIB framework with parameters $\Theta_{d}^{(k)}$, $\Theta_{e}^{(k)}$, $\Theta_{con}^{(k)}$, $\Theta_{l}^{(k)}$.
\EndFor
\State Compute the loss functions $\mathcal{L}_1$ and $\mathcal{L}_2$ in \mbox{Eqs. (\ref{eq:pib-l1})-(\ref{eq:pib-l2})}, respectively.
\State Update parameters $\Theta_{d}^{(k)}$, $\Theta_{e}^{(k)}$, $\Theta_{con}^{(k)}$, $\Theta_{l}^{(k)}$ for $k \in 1:K$, and $\Theta_{M}$ through backpropagation.
\Until{Convergence of parameters $\Theta_{d}^{(k)}$, $\Theta_{e}^{(k)}$, $\Theta_{con}^{(k)}$, $\Theta_{l}^{(k)}$ for $k \in 1:K$, and $\Theta_{M}$.}
\Repeat
\For{$k = 1$ to $K$}
\State Extract the features by the feature extractor of device $k$ with parameter $\Theta_{e}^{(k)}$.
\State Compress the features based on the multi-frame correlation model with parameters $\Theta_{\tau}^{(k)}$.
\State Compute the empirical estimation of the loss function $\mathcal{L}_3^{(k)}$ in Eq. (\ref{eq:pib-l3}).
\State Update parameters $\Theta_{\tau}^{(k)}$ through backpropagation.
\EndFor
\Until{Convergence of parameters $\Theta_{\tau}^{(k)}$ for $k \in 1:K$.}
\end{algorithmic}
\end{algorithm}

\subsection{Gate Mechanism Based on Distributed Online Learning}
\label{sec:pib-gate}
The gate mechanism based on distributed online learning is designed to solve the CMAB problem (\ref{eq:pib-optimization}) formulated in Sec. \ref{sec:pib-cmab}. In this subsection, we first introduce the intuitive ideas of gate mechanism. Then, we provide the details and explanation of the pseudocode. Finally, the evaluation of regret performance and communication cost for distributed execution is analyzed mathematically.

\subsubsection{Distributed Online Learning for CMAB Problem}
\label{sec:pib-dol-cmab}
Firstly, we propose a distributed Upper Confidence Bound (UCB) algorithm to address this problem, leveraging the independence of each camera agent to learn the optimal transmission strategy. This approach is particularly effective for managing the dynamic nature of the multi-camera network, where real-time channel quality and server load can significantly impact the overall system performance. Specifically, we assume that each arm represents the connection establishment between a camera and an edge server. The super arm $(\mathcal{E} _{k,{s}}^{c\rightarrow e},\mathcal{E} _{{s} ,{s} _0}^{e\rightarrow e_0})$ is the combination of these connections. The reward is defined based on the gain in MODA by adding the \(k\)-th camera's feature to the ego camera in \mbox{Eq. (\ref{eq:pib-gain-moda}).}

The intuitive idea behind using distributed UCB is to manage dynamic CSI and ROI efficiently. Each camera agent independently explores and exploits available edge servers based on local observations, making the system robust to changing network conditions. The algorithm has two phases: \textbf{exploration} and \textbf{exploitation}. In the exploration phase, each agent gathers information on potential rewards. In the exploitation phase, the agent selects the best action based on the UCB value, balancing exploration and exploitation under uncertainty. The UCB value for edge server \(s\) at time \(t\) is $\text{UCB}_{k,{s}}(t) = \hat{\mu}_{k,{s}}(t) + \alpha \sqrt{\frac{2 \ln t}{N_{k,{s}}(t)}}$, where \(\hat{\mu}_{k,{s}}(t)\) is the estimated reward, driving exploitation. The second term (\(\alpha \sqrt{\frac{2 \ln t}{N_{k,{s}}(t)}}\)) accounts for uncertainty, encouraging exploration. The key intuition is that actions that have been selected fewer times carry more uncertainty, so they are given a higher bonus to encourage exploration. Conversely, as an action is selected more often and its reward estimate becomes more reliable, the bonus decreases, leading to more exploitation of that action. The parameter \(\alpha\) balances how aggressively the algorithm explores uncertain actions versus exploiting known rewards. The square root component diminishes as more information is gathered, while the logarithmic term ensures the exploration bonus decreases slowly, encouraging exploration of less frequently chosen actions. Algorithm \ref{alg:pib-gate} provides the pseudocode for the proposed gate mechanism with distributed online learning.

\begin{algorithm}[t]
\caption{Gate Mechanism with Distributed Online Learning (DOL)}
\label{alg:pib-gate}
\begin{algorithmic}[1]
\State Initialize parameters: $\alpha$, $\beta$, $\gamma$
\For{each Camera $k = 1$ to $K$}
\State Initialize reward estimates $\hat{\mu}_{k,{s}}(0) = 0$, action counts $N_{k,{s}}(0) = 0$, cumulative rewards $R_{k,{s}}(0) = 0$
\EndFor
\For{each time step $t = 1$ to $T$}
\For{each Camera $k = 1$ to $K$}
\State Update channel state $\text{CSI}_{k,{s}}(t)$ and edge server load $l_{{s}}(t)$ \label{alg-line:pib-state}
\State Select edge server ${s}$ for fusion based on current state \label{alg-line:pib-select}
\State Compute UCB value for each edge server ${s}$: \label{alg-line:pib-ucb}
\[
\text{UCB}_{k,{s}}(t) = \hat{\mu}_{k,{s}}(t) + \alpha \sqrt{\frac{2 \ln t}{N_{k,{s}}(t)}}
\]
\State Select action $a_k(t) = \left\{ \mathcal{E} _{k,{s}}^{c\rightarrow e}, \mathcal{E} _{{s} ,{s} _0}^{e\rightarrow e_0} \right\}$ that maximizes UCB value
\State Execute action $a_k(t)$ and observe reward $r_{k}(t)$ \label{alg-line:pib-execute}
\If {constraints (\ref{eq:pib-optimization}\textrm{a}) or (\ref{eq:pib-optimization}\textrm{b}) or (\ref{eq:pib-optimization}\textrm{c}) or (\ref{eq:pib-optimization}\textrm{d}) or (\ref{eq:pib-optimization}\textrm{e}) are violated}
\State Set $r_{k}(t) = 0$ \label{alg-line:pib-reward}
\EndIf
\State Update action counts $N_{k,{s}}(t) = N_{k,{s}}(t-1) + 1$ \label{alg-line:pib-update1}
\State Update cumulative rewards $R_{k,{s}}(t) = R_{k,{s}}(t-1) + r_{k}(t)$
\State Update reward estimates $\hat{\mu}_{k,{s}}(t) = \frac{R_{k,{s}}(t)}{N_{k,{s}}(t)}$ \label{alg-line:pib-update3}
\EndFor
\If {Communication round is started} \label{alg-line:pib-comm-start}
\For{each Camera $k = 1$ to $K$}
\State Aggregate rewards and action counts across agents
\State Update global reward estimates $\hat{\mu}_{k,{s}}(t)$ for all edge servers ${s}$ \label{alg-line:pib-comm-end}
\EndFor
\EndIf
\EndFor
\end{algorithmic}
\end{algorithm}

{\color{black}In Algorithm \ref{alg:pib-gate}, each camera agent independently updates its observed channel state and edge server load (Line \ref{alg-line:pib-state}). This enables decentralized learning of the optimal transmission strategy without centralized control. Specifically, in Lines \ref{alg-line:pib-ucb}-\ref{alg-line:pib-execute}, each agent computes the UCB value $\text{UCB}_{k,{s}}(t) = \hat{\mu}_{k,{s}}(t) + \alpha \sqrt{\frac{2 \ln t}{N_{k,{s}}(t)}}$ for each edge server \(s\), where \( \hat{\mu}_{k,{s}}(t) \) is the estimated reward and \( \alpha \) is used to adjust the balance between exploration and exploitation. By selecting the action with the highest UCB value, the agent optimally balances exploring the underutilized connections and exploiting the high-reward connections based on its local observations, guiding the system towards an optimal transmission strategy. Lines \ref{alg-line:pib-update1}-\ref{alg-line:pib-update3} handle updates to action counts, cumulative rewards, and reward estimates, refining the UCB values. Periodic communication rounds (Line \ref{alg-line:pib-comm-start}) ensure consistency across agents by allowing each to share local reward estimates with a central server, which aggregates these data and updates global estimates for synchronization (Lines \ref{alg-line:pib-comm-start}-\ref{alg-line:pib-comm-end}). This process maintains synchronization across the distributed network while supporting scalability and adaptability.}

\subsubsection{Regret Analysis}
\label{sec:pib-regret}
The regret analysis reflects the efficiency and adaptability of the algorithm in optimizing network performance. A lower regret bound indicates that the algorithm performs close to the optimal strategy, ensuring high inference accuracy and efficient resource utilization despite the dynamic environment and varying network conditions. In the context of a multi-camera sensing network, the choices between different cameras and edge servers are interdependent. Furthermore, the connections between different cameras and edge servers exhibit heterogeneity, with each super arm having different distribution parameters. Therefore, we consider a CMAB problem with a non-identically distributed (non-i.i.d.) assumption and derive its regret upper bound in the following section.

The regret \( R_L(T) \) is an important metric to evaluate the performance of the online learning algorithm. The regret over a time horizon \( T \) is defined as the difference between the maximum expected reward obtainable by an optimal strategy and the expected reward obtained by the algorithm:
\begin{equation}
\begin{aligned}
R_L(T) = \sum_{t=1}^{T} \left( \max_{a} \mathbb{E}[r(a)] - \mathbb{E}[r(a_k(t))] \right),
\end{aligned}
\end{equation}
where \( a \) represents an action, and \( \mathbb{E}[r(a)] \) is the expected reward for action \( a \). To derive the regret bounds, we first establish a lemma using Bernstein's inequality in Lemma \ref{lemma:pib-bernstein}.

\begin{lemma}
\label{lemma:pib-bernstein}
(Bernstein's inequality) Let \( X_1, X_2, \ldots, X_T \) be independent random variables such that \( |X_t - \mathbb{E}[X_t]| \leq b \) almost surely. Then, for any \( \epsilon > 0 \),
\begin{equation}
\begin{aligned}
P\left( \left| \sum_{t=1}^{T} (X_t - \mathbb{E}[X_t]) \right| \geq \epsilon \right) \leq 2 \exp \left( -\frac{\epsilon^2}{2\sum_{t=1}^{T} \text{Var}(X_t) + \frac{2}{3}\epsilon} \right).
\end{aligned}
\end{equation}
\end{lemma}
\begin{proof}
Please refer to Sec. 2.8 in \cite{vershynin2018high}. 
\end{proof}

\begin{theorem}
\label{theorem:pib-regret}
In a dynamic environment with non-identically distributed (non-i.i.d) rewards due to network heterogeneity, where the variance of the reward for arm \(k\) is denoted as \(\sigma_{r_k}^2\), the cumulative regret \(R(T)\) over \(T\) rounds of the distributed UCB algorithm is bounded by:
\begin{equation}
\begin{split}
R(T) \leq O\Bigg( & \left( \sqrt{2\sum_{k=1}^{\mathcal{K}^{\text{arm}}}\sigma_{r_k}^2} + 2\mathcal{K}^{\text{arm}}\sqrt{\frac{2}{a_N}} \right)\mathcal{K}^{\text{arm}} \sqrt{T \ln T} \\
& + \frac{2\mathcal{K}^{\text{arm}}}{3}\ln T  \Bigg),
\end{split}
\end{equation}
where \( \mathcal{K}^{\text{arm}}=\sum_{k=K_{\min}}^{K_{\max}}{C_{K}^{k}S^{k+1}} \) represents the maximum number of arms in the optimal super arm, \(\sigma_{r_k}\) is the standard deviation of the reward for arm \(k\), and \(a_N\) is an upper bound on the linear growth rate of the number of times UCB algorithm arms are selected over time\footnote{It indicates that \(N_k(t)\) follows a linear growth trend, i.e., \(N_k(t) \approx a_N t\).}. The non-i.i.d. nature of the rewards represents the heterogeneity in the network where different arms can have different reward distributions due to varying network conditions, processing capabilities, and data qualities.
\end{theorem}

\begin{proof}
We start by defining the reward for camera \(k\) transmitting to edge server \(s\) at time \(t\) as \(r_{k,s}(t)\). The mean reward for this transmission is denoted by \(\mu_{k,s}\), and the variance of the reward is \(\sigma_{k,s}^2\). The total variance in rewards across all camera-edge server pairs is represented by \(\sigma_r^2\), which accounts for variability due to both the dynamic channel state information (CSI) and the edge server load fluctuations. To derive the regret bound, we use Bernstein's inequality to bound the sum of rewards for each camera-edge server pair. For any \(\epsilon > 0\), Bernstein's inequality gives the following probability bound:
\begin{equation}
\begin{aligned}\label{eq:pib-bernstein}
P\left( \left| \sum_{t=1}^{T} (r_{k,s}(t) - \mu_{k,s}) \right| \geq \epsilon \right) \leq 2 \exp\left( -\frac{\epsilon^2}{2 \sum_{t=1}^{T} \sigma_{k,s}^2 + \frac{2}{3}\epsilon} \right).
\end{aligned}
\end{equation}
Now, we set \(\epsilon\) as \(\epsilon = \sqrt{2T\sigma_{k,s}^2 \ln T} + \frac{2}{3}\ln T\) to account for the cumulative uncertainty over time \(T\). Substituting this into the right-hand side of Bernstein's inequality, we get:
\[
2\exp \left[ -\frac{2T\sigma _{k,s}^{2}\ln T+\frac{4}{3}\ln T\cdot \sqrt{2T\sigma _{k,s}^{2}\ln T}+\frac{4}{9}(\ln T)^2}{2T\sigma _{k,s}^{2}+\frac{2}{3}\sqrt{2T\sigma _{k,s}^{2}\ln T}+\frac{4}{9}\ln T} \right].
\]
As \(T\) increases, the dominant terms in the expression are \(2T\sigma_{k,s}^2 \ln T\) in both the numerator and the denominator. Therefore, we approximate the right-hand side as:
\begin{equation}
\begin{aligned}\label{eq:pib-inter-2t}
2 \exp\left( -\frac{\epsilon^2}{2 \sum_{t=1}^{T} \sigma_{k,s}^2 + \frac{2}{3}\epsilon} \right) \approx 2 \exp(-\ln T) = \frac{2}{T}.
\end{aligned}
\end{equation}
Thus, combining Ineq. (\ref{eq:pib-bernstein}) and Eq. (\ref{eq:pib-inter-2t}), we obtain:
\begin{equation}
\begin{aligned}\label{eq:pib-epsilon-bound}
P\left( \left| \sum_{t=1}^{T} (r_{k,s}(t) - \mu_{k,s}) \right| \geq \sqrt{2T\sigma_{k,s}^2 \ln T} + \frac{2}{3}\ln T \right) \leq \frac{2}{T}.
\end{aligned}
\end{equation}
It implies that, with high probability, when \(T\) is sufficiently large, we have:
\begin{equation}
\begin{aligned}\label{eq:pib-high-prob}
\left| \sum_{t=1}^{T} (r_{k,s}(t) - \mu_{k,s}) \right| \leq \sqrt{2T\sigma_{k,s}^2 \ln T} + \frac{2}{3}\ln T.
\end{aligned}
\end{equation}
Therefore, the regret for each camera-edge server pair, denoted by arm \( (k,s) \), can be bounded as:
\begin{equation}
\begin{aligned}\label{eq:pib-regret-arm}
R_{k,s}(T) \leq \sum_{t=1}^{T} (\mu_{k,s}^* - \mu_{k,s}) + \sqrt{2T\sigma_{k,s}^2 \ln T} + \frac{2}{3}\ln T,
\end{aligned}
\end{equation}
where \(\sum_{t=1}^{T} (\mu_{k,s}^* - \mu_{k,s})\) represents the regret due to not always selecting the optimal arm \( (k,s) \), while the term \(\sqrt{2T\sigma_{k,s}^2 \ln T} + \frac{2}{3}\ln T\) captures the uncertainty in reward estimation. Since the UCB algorithm selects the arm \( (k,s) \) that maximizes the UCB value, we have:
\begin{equation}
\begin{aligned}
\mu_{k,s}^* \leq \text{UCB}_{k,s}(t) = \hat{\mu}_{k,s}(t) + \sqrt{\frac{2 \ln t}{N_{k,s}(t)}},
\end{aligned}
\end{equation}
where \(N_{k,s}(t)\) is the number of times the camera-edge server pair \( (k,s) \) has been selected up to time \(t\). This implies that:
\begin{equation}
\begin{aligned}
\mu_{k,s}^* - \mu_{k,s} \leq \left( \hat{\mu}_{k,s}(t) - \mu_{k,s} \right) + \sqrt{\frac{2 \ln t}{N_{k,s}(t)}}.
\end{aligned}
\end{equation}
Therefore, the upper bound on the cumulative loss (i.e., regret) for arm \( (k,s) \) can be expressed as:
\begin{equation}
\begin{aligned}\label{eq:pib-regret-decompose}
\sum_{t=1}^{T} (\mu_{k,s}^* - \mu_{k,s}) \leq \sum_{t=1}^{T} \left( \hat{\mu}_{k,s}(t) - \mu_{k,s} + \sqrt{\frac{2 \ln t}{N_{k,s}(t)}} \right).
\end{aligned}
\end{equation}
Since \(\hat{\mu}_{k,s}(t)\) is an unbiased estimate of \(\mu_{k,s}\), the expected value of \(\hat{\mu}_{k,s}(t) - \mu_{k,s}\) is zero. Thus, the regret is mainly determined by the term \(\sqrt{\frac{2 \ln t}{N_{k,s}(t)}}\). We approximate the cumulative sum of this term by using an integral, given that \(N_{k,s}(t)\) is assumed to grow linearly with time, i.e., \(N_{k,s}(t) \approx a_N t\), where \(a_N\) is a constant. Under this assumption, we have:
\begin{equation}
\begin{aligned}
\int_{1}^{T} \frac{1}{\sqrt{N_{k,s}(t)}} dt \approx \int_{1}^{T} \frac{1}{\sqrt{a_N t}} dt = \frac{2\sqrt{T} - 2}{\sqrt{a_N}}.
\end{aligned}
\end{equation}
Thus, the regret for a single arm \( (k,s) \) can be bounded as:
\begin{equation}
\begin{aligned}
R_{k,s}(T) \leq \sqrt{2T\sigma_{k,s}^2 \ln T} + \frac{2}{3}\ln T + \left( 2\sqrt{T}-2 \right) \sqrt{\frac{2\ln T}{a_N}}.
\end{aligned}
\end{equation}

To obtain the total regret \( R(T) \), we sum the regret over all camera-edge server pairs in the set of arms \( \mathcal{K} \):
\begin{small}
\begin{equation}
\begin{aligned}\label{eq:pib-total-regret}
R(T) \leq \sum_{(k,s) \in \mathcal{K}} \left( \sqrt{2T\sigma_{k,s}^2 \ln T} + \frac{2}{3}\ln T + \left( 2\sqrt{T}-2 \right) \sqrt{\frac{2\ln T}{a_N}} \right).
\end{aligned}
\end{equation}
\end{small}

Then, we sum the bias and variance terms across all arms. For the bias term, we have:
\begin{equation}
\begin{aligned}\label{eq:pib-bias-term}
\sum_{(k,s) \in \mathcal{K}} \sqrt{2T\sigma_{k,s}^2 \ln T} \leq \mathcal{K}^{\text{arm}} \sqrt{2T\sigma_r^2 \ln T},
\end{aligned}
\end{equation}
where \( \mathcal{K}^{\text{arm}} \) is the number of arms in the optimal super arm, and \(\sigma_r^2\) is the maximum variance among all arms. Since $O$ notation represents an asymptotic upper bound, the negative term $- 2\mathcal{K}^{\text{arm}}\sqrt{\frac{2\ln T}{a_N}}$ is omitted to maintain the validity of the bound. Therefore, when \( T \) is sufficiently large, the overall regret bound can be expressed as $R(T)  \leq O\left( \left( \sqrt{2\sigma_r^2} + 2\sqrt{\frac{2}{a_N}} \right)\mathcal{K}^{\text{arm}} \sqrt{T \ln T} + \frac{2\mathcal{K}^{\text{arm}}}{3}\ln T \right).$
Thus, the cumulative regret \(R(T)\) for the distributed UCB algorithm is bounded by the sum of the regret from all camera-edge server pairs, ensuring that the regret grows sub-linearly with respect to \(T\).
\end{proof}

\begin{proposition}
\label{proposition:pib-complexity}
It is assumed that there are $N$ camera agents and $T$ time steps. The computational complexity of the proposed DOL method in Algorithm \ref{alg:pib-gate} for each camera agent at each time step is $O(\mathcal{K}^{\text{arm}}\log \mathcal{K}^{\text{arm}})$. The overall time complexity is $O(TN\mathcal{K}^{\text{arm}}\log \mathcal{K}^{\text{arm}})$.
\end{proposition}
\begin{proof}
Each camera agent \(k\) computes the UCB value for each edge server \({s}\) at each time step \(t\). This involves updating the channel state and edge server load, computing the UCB values, selecting the optimal action, and updating the reward estimates. As for each camera agent, the complexity of updating the channel state and edge server load for each camera agent is \(O(\mathcal{K}^{\text{arm}})\). Moreover, the complexity of computing the UCB value for each edge server is \(O(\mathcal{K}^{\text{arm}})\). The complexity of selecting the action that maximizes the UCB value is \(O(\mathcal{K}^{\text{arm}} \log \mathcal{K}^{\text{arm}})\). Thus, the complexity for each camera agent at each time step is \(O(\mathcal{K}^{\text{arm}} \log \mathcal{K}^{\text{arm}})\). Given that there are \(N\) camera agents and \(T\) time steps, the overall time complexity is $O(TN\mathcal{K}^{\text{arm}}\log \mathcal{K}^{\text{arm}})$.
\end{proof}

\begin{proposition}
\label{proposition:pib-comm-cost}
Assuming there are \(\mathcal{X}\) communication rounds over \(T\) time steps, the total communication cost of Algorithm \ref{alg:pib-gate} is $O\left( \mathcal{X}N\mathcal{K}^{\text{arm}} \right) $.
\end{proposition}
\begin{proof}
Each communication round involves local communication between each camera agent and the central edge server, as well as the global aggregation and update phases. 1) \textit{Local Communication}: Each camera agent \(k\) communicates its local reward estimates \(\hat{\mu}_{k,{s}}(t)\) and action counts \(N_{k,{s}}(t)\) for each edge server \({s}\) to the central edge server. The communication cost for each agent per round is \(O(\mathcal{K}^{\text{arm}})\). Given \(N\) agents, the total local communication cost per round is \(O(N\mathcal{K}^{\text{arm}})\). 2) \textit{Global Aggregation}: The central edge server aggregates the information from all \(N\) camera agents. The complexity of aggregating the information is \(O(N\mathcal{K}^{\text{arm}})\). 3) \textit{Global Update}: The central server then broadcasts the updated global reward estimates to all \(N\) agents. The communication cost for broadcasting is \(O(N\mathcal{K}^{\text{arm}})\). Assuming there are \(\mathcal{X}\) communication rounds over \(T\) time steps, the total communication cost is $O(\mathcal{X}N\mathcal{K}^{\text{arm}})$.
\end{proof}

\section{Performance Evaluation}
\label{sec:pib-evaluation}
\subsection{Simulation Setup}
\begin{figure}[t]
  \centering
  \includegraphics[width=0.85\textwidth]{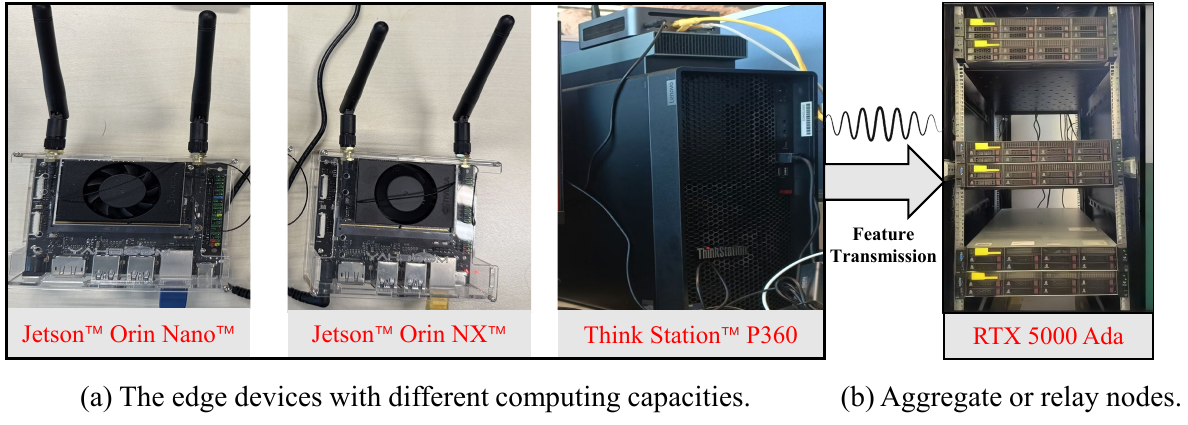}
  \caption{{\color{black}{Real-world Hardware Testbed.}}}
  \label{fig:pib-Hardware}
\end{figure}
We set up simulations to evaluate our PIB framework, aiming at predicting pedestrian occupancy in urban settings using multiple cameras. These simulations replicate a city environment, with variables like signal frequency and device density affecting the outcomes.

Our simulations use a 2.4 GHz operating frequency, a path loss exponent of 3.5, and a shadowing deviation of 8 dB. Devices emit an interference power of 0.1 Watts, with densities ranging from 10 to 100 devices per 100 square meters, allowing us to test different levels of congestion. The bandwidth is set to 2 MHz, with cameras located at about 200 meters from the edge server. We employ the \textit{Wildtrack} dataset from EPFL, which features high-resolution images from seven cameras located in a public area, capturing unscripted pedestrian movements\cite{chavdarova2018wildtrack}. This dataset provides 400 frames per camera at 2 frames per second, documenting over 40,000 bounding boxes that highlight individual movements across more than 300 pedestrians. {\color{black}{As shown in Fig. \ref{fig:pib-Hardware}, our experimental setup features a practical hardware testbed that includes three distinct edge devices: NVIDIA Jetson™ Orin Nano™ 4GB, NVIDIA Jetson™ Orin NX™ 16GB, and ThinkStation™ P360. The edge devices collaboratively interact with edge servers equipped with RTX 5000 Ada GPUs for efficient video decoding.}}
Our code will be made available at \href{https://github.com/fangzr/PIB-Prioritized-Information-Bottleneck-Framework}{github.com/fangzr/PIB-Prioritized-Information-Bottleneck-Framework}.

The primary measure we use is MODA, which assesses the system's ability to accurately detect pedestrians based on missed and false detections. We also look at the rate-performance tradeoff to understand how communication overhead affects system performance. For comparative analysis, we consider five baselines, including video coding and image coding:
\begin{itemize}
    \item \textbf{TOCOM-TEM}\cite{shao2023task}: A task-oriented communication framework utilizing a temporal entropy model for edge video analytics. It employs the deterministic IB principle to extract and transmit compact, task-relevant features, integrating spatial-temporal data on the server for improved inference accuracy.
    \item \textbf{JPEG}\cite{wallace1992jpeg}: A widely used image compression standard employing lossy compression algorithms to reduce image data size, commonly used to decrease communication load in networked camera systems.
    \item \textbf{H.265}\cite{bossen2012hevc}: Also known as High Efficiency Video Coding (HEVC) or MPEG-H Part 2, which offers up to 50\% better data compression than its predecessor H.264 (MPEG-4 Part 10), while maintaining the same video quality, crucial for efficient data transmission in high-density camera networks.
    \item \textbf{H.264}\cite{H264}: Known as Advanced Video Coding (AVC) or MPEG-4 Part 10, which significantly enhances video compression efficiency, allowing high-quality video transmission at lower bit rates.
    \item \textbf{AV1}\cite{han2021technical}: AOMedia Video 1 (AV1) is an open, royalty-free video coding format developed by the Alliance for Open Media (AOMedia), designed to succeed VP9 with improved compression efficiency. AV1 outperforms existing codecs like H.264 and H.265, making it ideal for online video applications.
\end{itemize}

\begin{figure*}[t]
  \centering
  \subfigure[Communication bottleneck vs MODA.]{
    \includegraphics[width=0.31\textwidth]{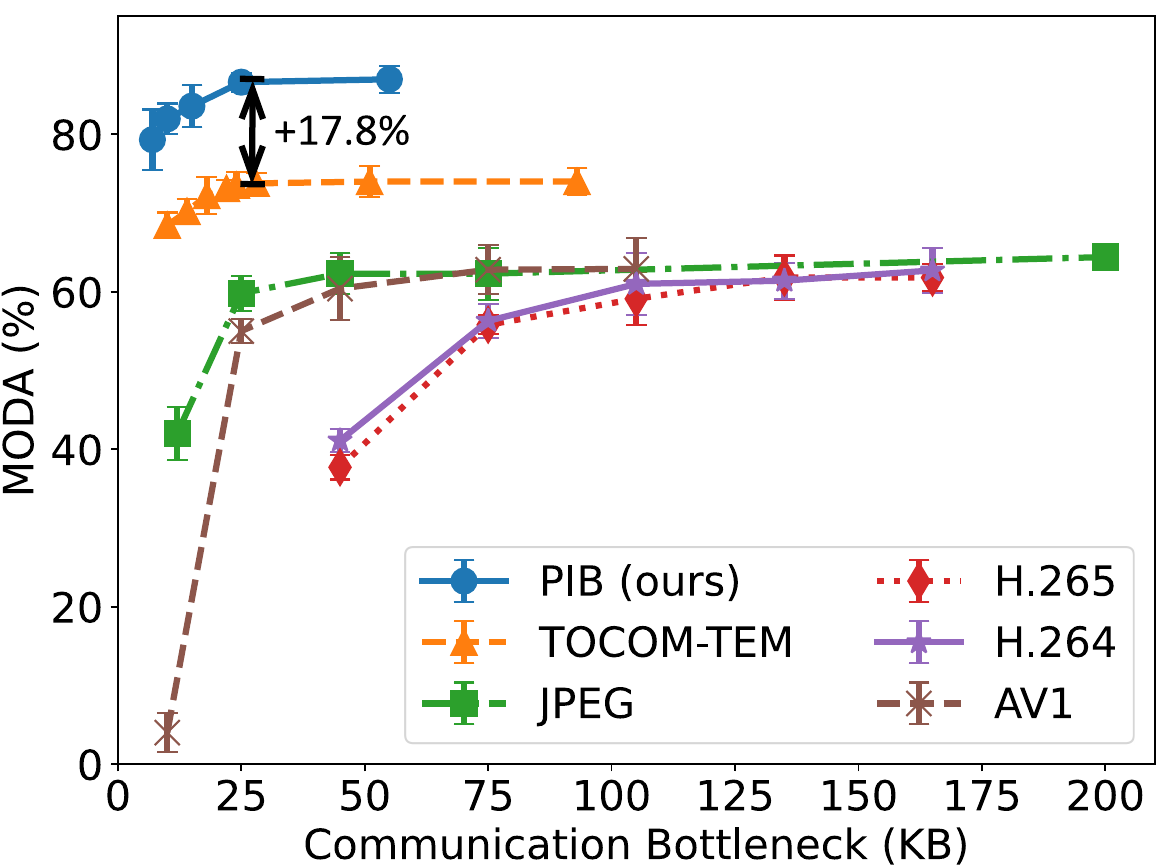}
    \label{fig:pib-CBMA}
  }
  \subfigure[{\color{black}{Communication bottleneck vs MODP.}}]{
    \includegraphics[width=0.31\textwidth]{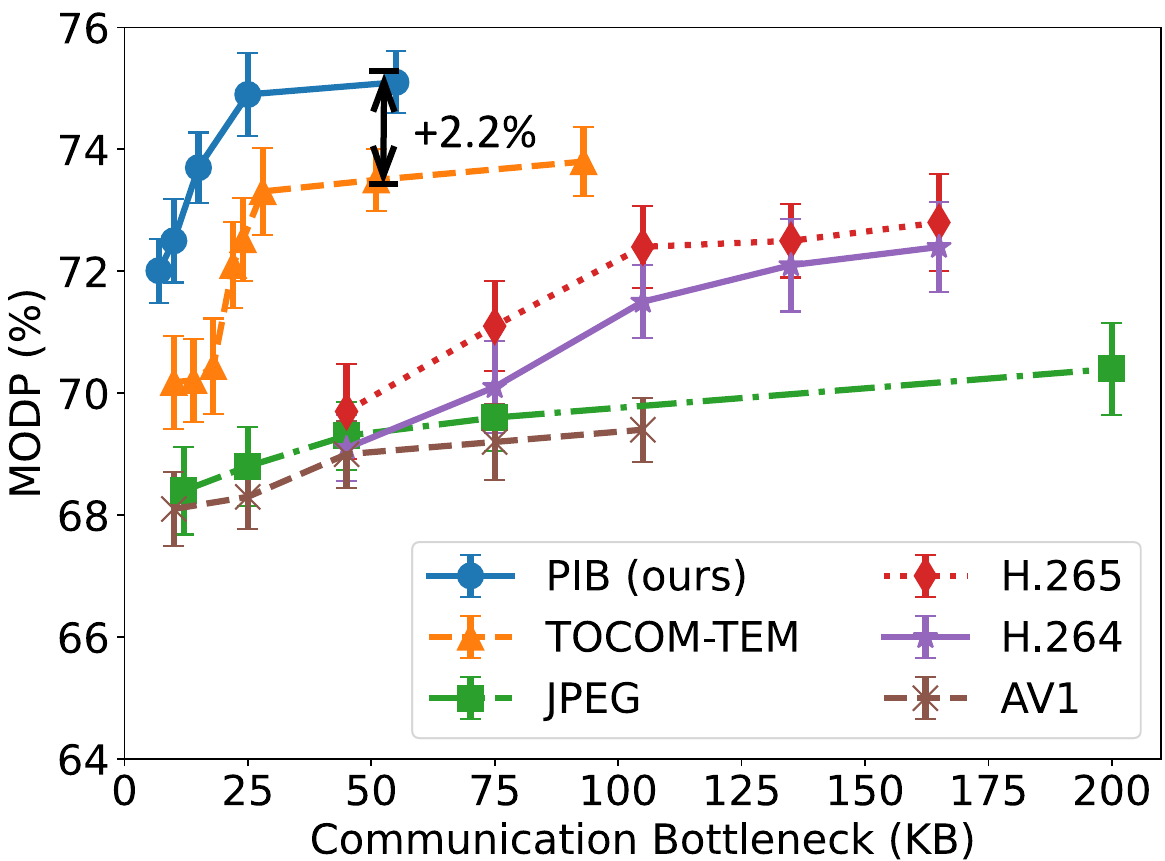}
    \label{fig:pib-CBMP}
  }
  \subfigure[Number of delayed cameras vs MODA.]{
    \includegraphics[width=0.31\textwidth]{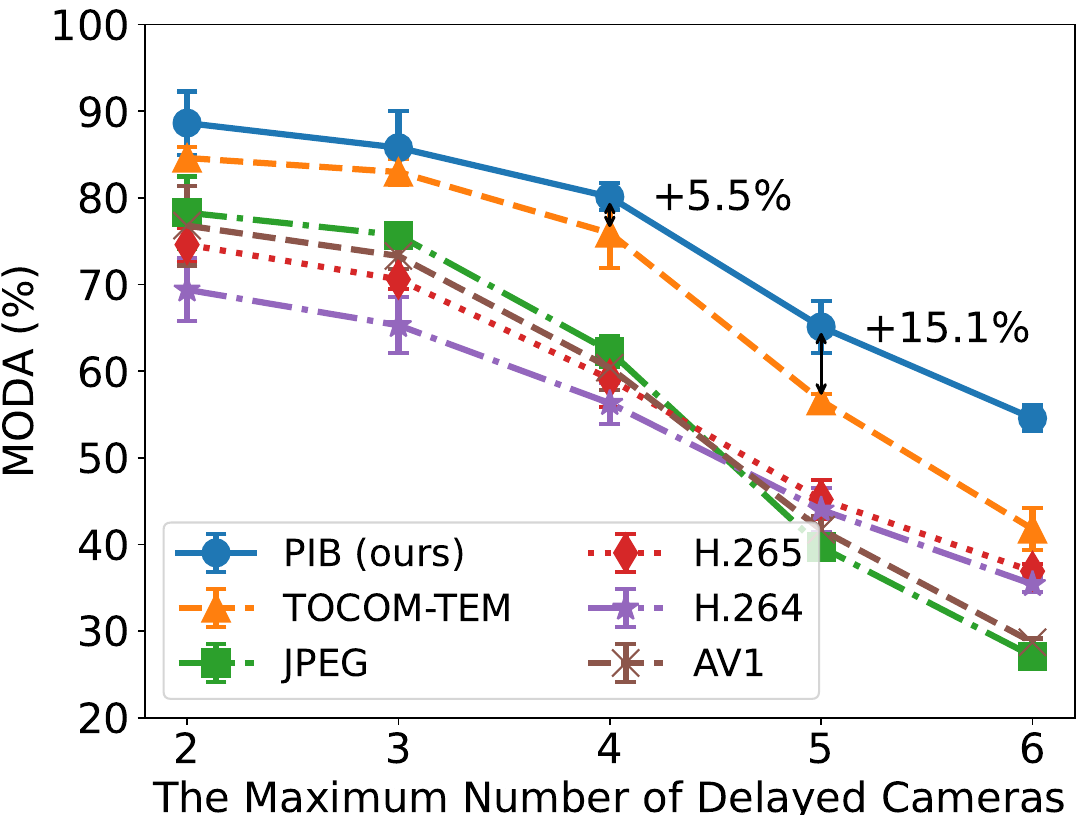}
    \label{fig:pib-num-vs-moda}
  }
  \caption{Impact of communication bottlenecks and delayed cameras on perception accuracy.}
  \label{fig:pib-combined-figure}
  \vspace{-3mm}
\end{figure*}

\begin{figure*}[t]
  \centering
  \includegraphics[width=1.0\textwidth]{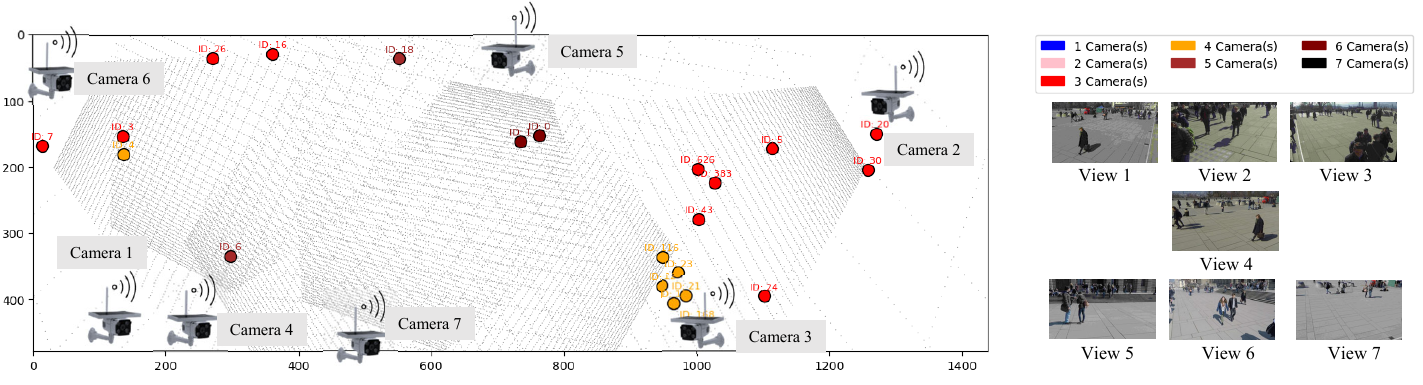}
  \caption{The visualization of the edge video system. \textbf{Left}: We use contour lines to display the perception coverage of different cameras. The small dots in the grid represent pedestrians, with different colors of the dots indicating the number of cameras covering each pedestrian. It can be observed that areas closer to the perception center of cameras are covered by more cameras. \textbf{Right}: The visualization of the raw video data and the legend for different numbers of covered cameras.}
  \label{fig:pib-Sensing-result}
\end{figure*}
\begin{figure}[t]
  \centering
  \subfigure[Pedestrian perception result using only \textbf{single camera}.]{
    \includegraphics[width=0.48\textwidth]{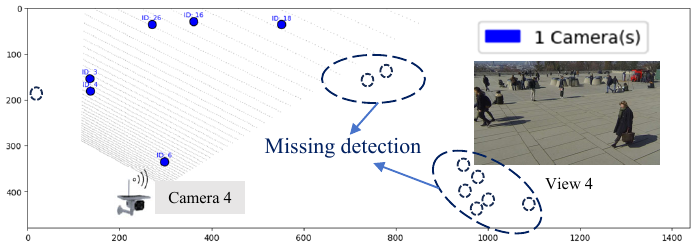}\label{fig:pib-single-perception}
  }
  \subfigure[Pedestrian perception result using \textbf{two collaborative cameras.}]{
    \includegraphics[width=0.48\textwidth]{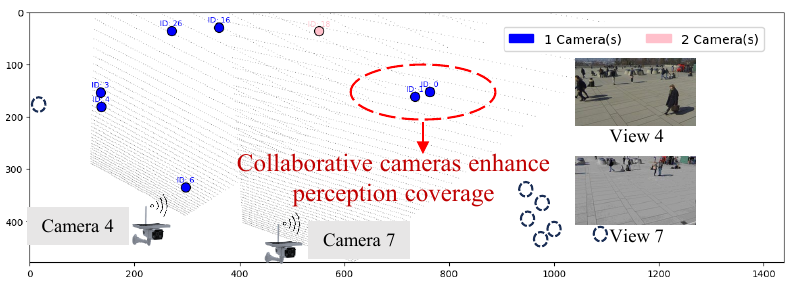}\label{fig:pib-collaborative-perception}
  }
  \caption{Comparison of single and collaborative perception results. Fig. \ref{fig:pib-single-perception} shows the detection using only Camera 4. Fig. \ref{fig:pib-collaborative-perception} demonstrates the enhanced detection capability achieved through the collaboration between Camera 4 and Camera 7.}
  \label{fig:pib-perception-comparison}
  \vspace{-3mm}
\end{figure}

In the simulation study, we examine the effectiveness of multiple camera systems in forecasting pedestrian presence. Unlike a single-camera configuration, this method minimizes obstructions commonly found in crowded locations by integrating perspectives from various angles. Fig. \ref{fig:pib-Sensing-result} demonstrates our experimental setup, where seven wireless edge cameras jointly perceive a 12m×36m area quantized into a 480×1440 grid using a resolution of 2.5 $\text{cm}^2$. We use contour lines to display the camera's perception range and the resolution of coordinates within that range. The denser the lines, the closer the perceived target is to the camera, and the higher the perception accuracy. Additionally, to clearly show the coverage of pedestrians at different positions by edge cameras, different colors represent the number of cameras covering each pedestrian. It can be observed that pedestrians in different locations have different probabilities of being detected, which will also affect the priority selection of cameras. Fig. \ref{fig:pib-single-perception} shows the perception results using a single camera (the 4th edge camera). The dashed circles represent pedestrians that are missing detection. It is evident that the perception range of a single camera is limited to its own angle and coverage area, resulting in numerous missing detections. In Fig. \ref{fig:pib-collaborative-perception}, we let the 4th and 7th edge cameras collaborate with each other. It can be observed that the collaboration enhances perception coverage, though there are still several pedestrians not detected compared to the results from seven edge cameras. This highlights the improved but still limited capability of collaborative perception with only two cameras, indicating the necessity for a higher number of cameras to achieve comprehensive coverage and accurate pedestrian detection\footnote{Our demo is available at the url: \href{https://github.com/fangzr/PIB-Prioritized-Information-Bottleneck-Framework}{github.com/fangzr/PIB-Prioritized-Information-Bottleneck-Framework}}.

To evaluate the impact of communication bottlenecks and delayed cameras on perception accuracy, we present in Fig. \ref{fig:pib-CBMA}--\ref{fig:pib-num-vs-moda} the relationships between communication constraints and the perception accuracy. Nevertheless, the benefit of collaborative perception is accompanied by excessive communication overhead. The communication bottleneck refers to network capacity constraints that prevent real-time data transmission, causing frame latency. This issue is prevalent in UDP-based wireless streaming systems, where high throughput often results in out-of-order or delayed frames due to varying channel quality and jitter. Moreover, different coding schemes cause varying delays under dynamic channel conditions, misaligning data fusion due to channel quality and jitter. Therefore, in order to evaluate how latency differences affect perception accuracy, we set communication bottleneck constraints. In our experiments, we use MODA (Multiple Object Detection Accuracy) and MODP (Multiple Object Detection Precision) to assess coding efficiency and robustness.

In Fig. \ref{fig:pib-CBMA}, PIB exhibits higher MODA across different communication bottlenecks compared to five baselines by more than 17.8\%. This is due to PIB's strategic multi-view feature fusion, informed by channel quality and priority-based ROI selection. PIB prioritizes the shared information to mitigate delays that could degrade multi-camera perception accuracy. Interestingly, JPEG outperforms video coding schemes like H.265 and AV1 in our experiments, due to the low FPS of 2 used for video transmission, which does not leverage motion prediction advantages. AV1 performs well due to its high compression efficiency compared to H.264 and H.265. Fig. \ref{fig:pib-CBMP} shows that PIB achieves higher MODP performance compared to three other baselines. The results indicate that MODP is less affected by latency because it measures the precision of detection without considering missed detections, whereas MODA is more impacted as it accounts for both missed and false detections.

Fig. \ref{fig:pib-num-vs-moda} depicts the performance rates of different compression techniques in a multi-view scenario in terms of the number of delayed cameras. Our proposed PIB method and TOCOM-TEM, both utilizing multi-frame correlation models, effectively reduce redundancy across multiple frames, achieving superior MODA at equivalent compression rates. PIB, in particular, employs a prioritized IB framework, enabling an adaptive balance between compression rate and collaborative sensing accuracy, optimizing MODA across various channel conditions. It is worth noting that the impact on collaborative perception MODA can be ignored in scenarios with fewer delayed cameras (<3). However, as channel conditions worsen and more cameras experience frame delays due to failing to meet communication bottleneck constraints, the performance significantly degrades.

\begin{figure}[t]
  \centering
  \includegraphics[width=0.85\textwidth]{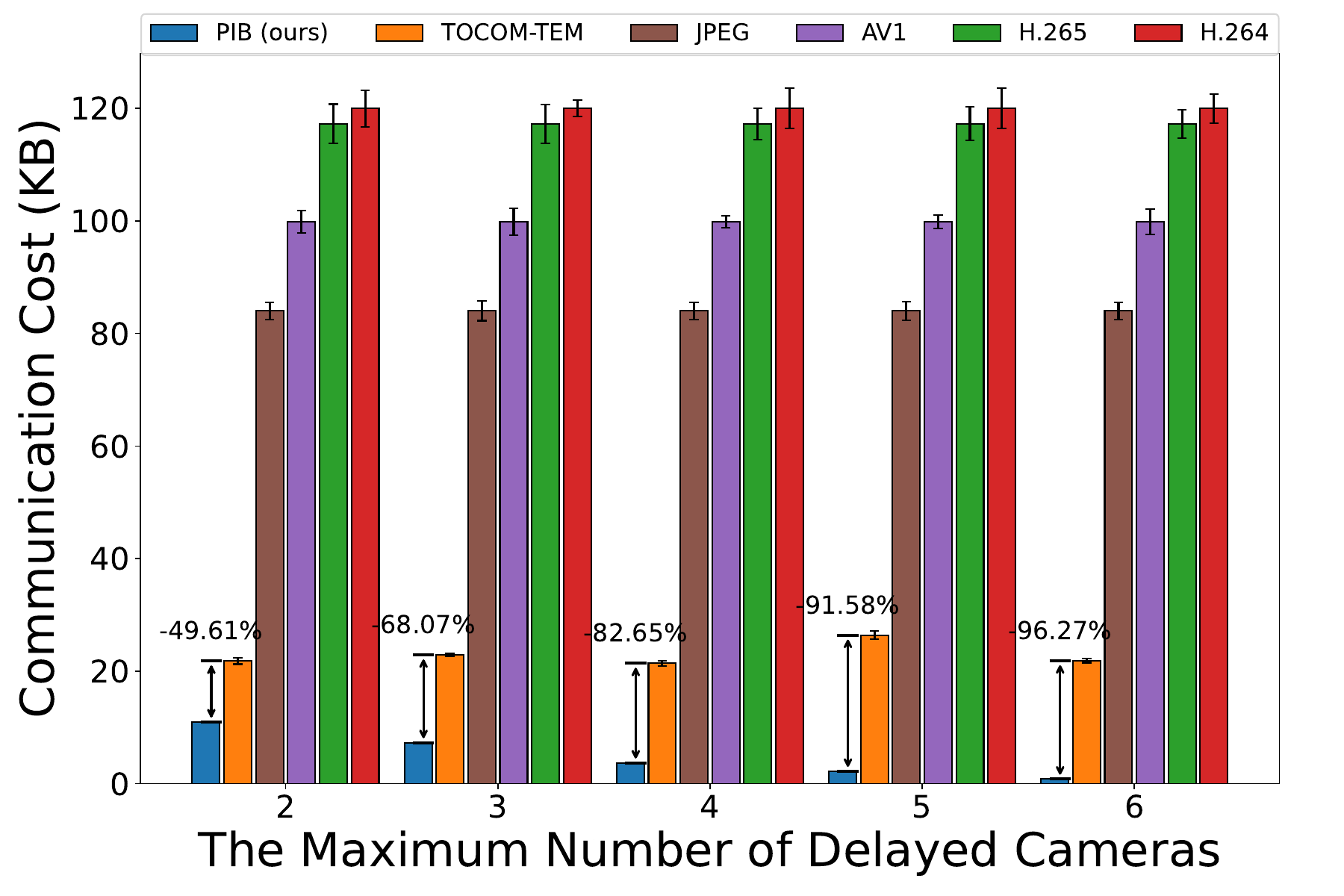}
  \caption{{\color{black}{Delayed cameras vs communication cost.}}}
  \label{fig:pib-num-vs-communication cost}
  \vspace{-3mm}
\end{figure}

In Fig. \ref{fig:pib-num-vs-communication cost}, we analyze the impact of the number of delayed cameras on the communication cost\footnote{The communication cost of a method is the average size of each frame. The instantaneous streaming rate is equal to the communication cost multiplied by the frames per second (fps).} for various algorithms. The PIB algorithm demonstrates a significant reduction in communication costs as the number of delayed cameras increases. When the number of delayed cameras equals 4, PIB, utilizing a gate mechanism based on a distributed UCB algorithm, effectively filters out useless streaming data, greatly reducing communication costs. Compared to TOCOM-TEM, PIB achieves an impressive 82.8\% decrease in communication costs. This efficiency is due to the algorithm's priority mechanism, which adeptly assigns weights and filters out adverse information caused by delays. Consequently, PIB prioritizes the transmission of high-quality features from cameras with more accurate occupancy predictions. For a fair comparison, baselines are selected at their highest MODA with the minimum communication cost data. Due to the use of an information bottleneck framework, PIB extracts only task-related features, resulting in a significantly reduced compression rate compared to five compression baselines.

\begin{figure}[t]
  \centering
  \subfigure[Streaming packet size for PIB and five baselines over time.]{
    \includegraphics[width=0.85\textwidth]{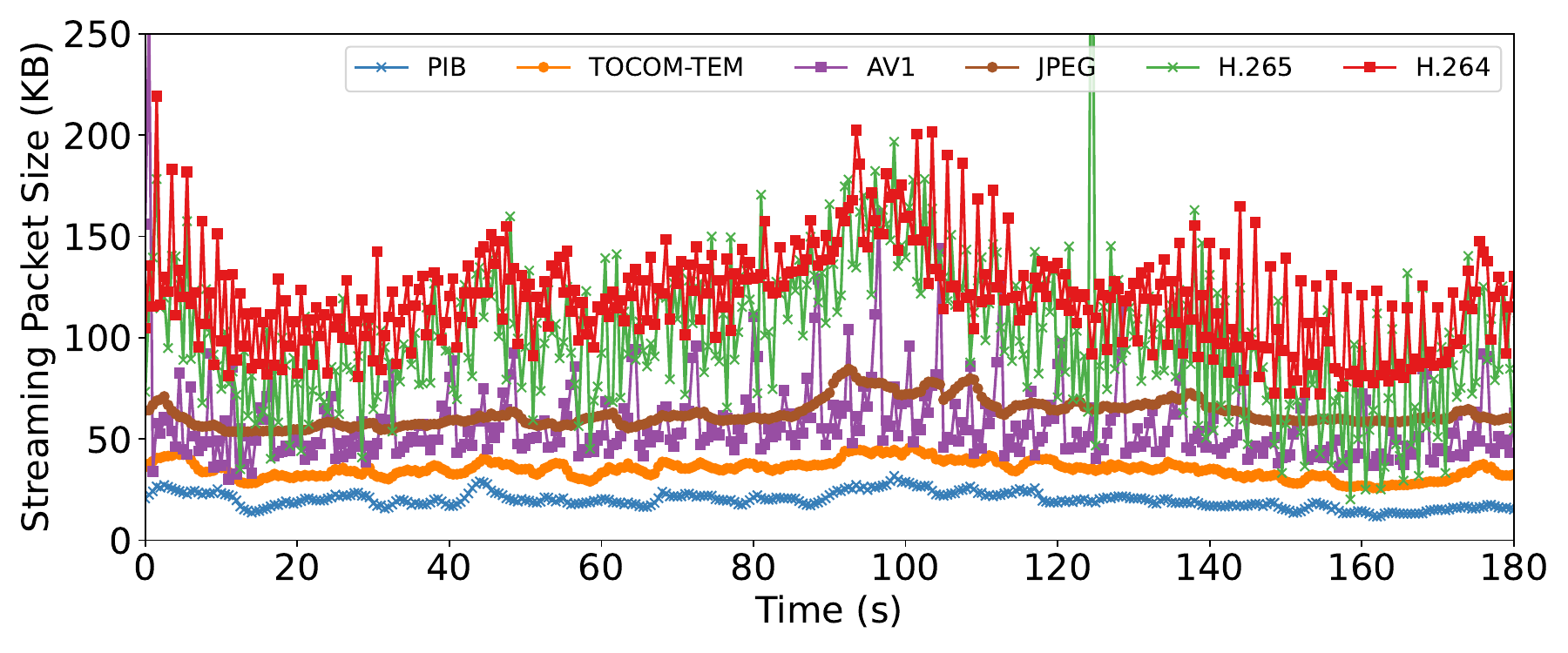}\label{fig:pib-time-vs-bitrate}
  }
  \subfigure[CDF for streaming packet sizes.]{
    \includegraphics[width=0.85\textwidth]{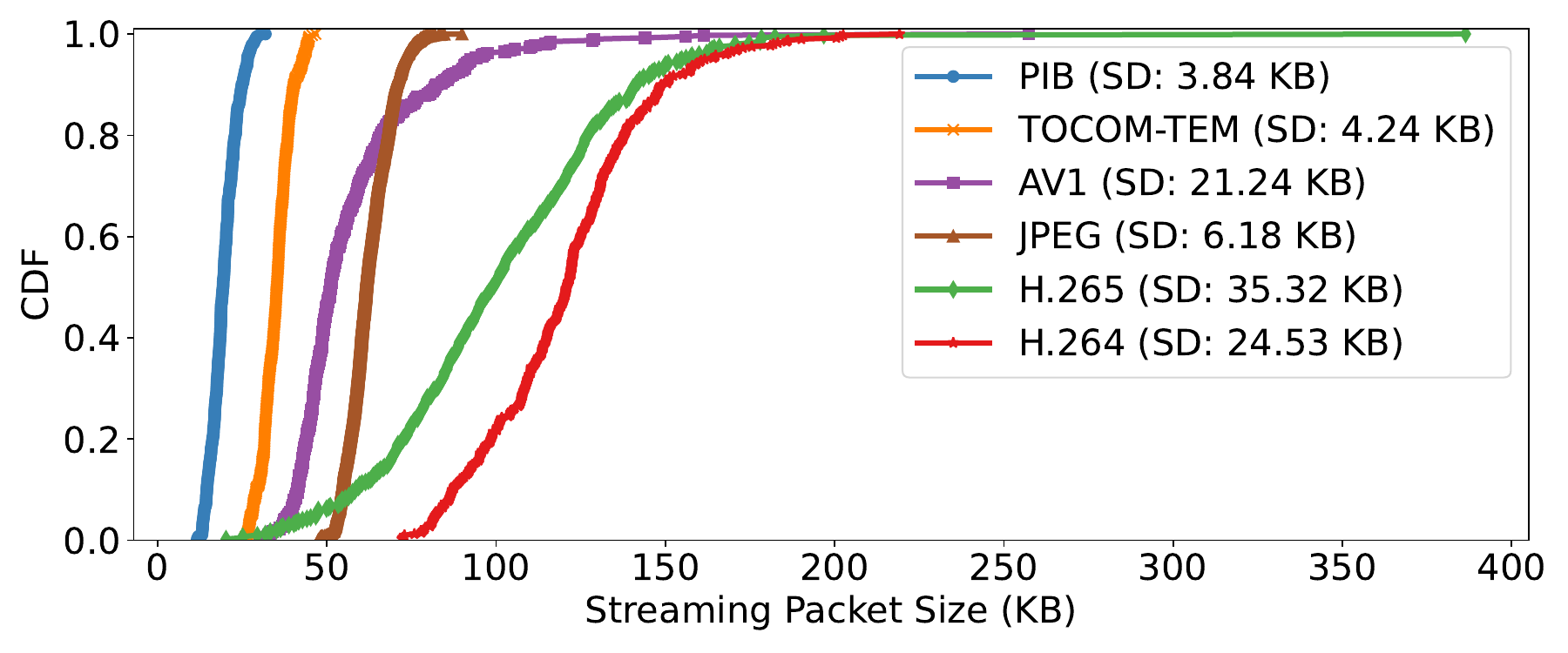}\label{fig:pib-cdf}
  }
  \caption{(a) Streaming packet sizes for various compression algorithms over time slots. (b) Cumulative Distribution Functions (CDF) of the streaming packet sizes for different methods.}
  \label{fig:pib-streaming-packet-size-comparison}
  \vspace{-3mm}
\end{figure}

Fig.~\ref{fig:pib-streaming-packet-size-comparison} presents the streaming packet sizes and their cumulative distribution functions (CDF) for various compression algorithms. Fig.~\ref{fig:pib-time-vs-bitrate} illustrates the streaming packet sizes for PIB, TOCOM-TEM, AV1, JPEG, H.265, and H.264 over a duration of three minutes. All encoding methods were evaluated at their highest MODA with minimal communication costs. PIB consistently exhibits the smallest packet sizes, followed by TOCOM-TEM, indicating superior transmission efficiency. Additionally, PIB and TOCOM-TEM demonstrate less variability in packet sizes compared to AV1, enhancing transmission robustness under adverse channel conditions. JPEG compression yields smaller and more stable packet sizes than H.264 and H.265, likely due to the limited transmission rate of 2 fps restricting the efficiency of video codecs. Fig.~\ref{fig:pib-cdf} shows the CDF of streaming packet sizes for all algorithms. The standard deviation (SD) for each method is calculated as $\text{SD} = \sqrt{\frac{\sum_{i=1}^{n} (\text{Packet Size}_i - \text{Mean})^2}{n}}$. A lower SD indicates improved transmission robustness by reducing jitter and minimizing buffer requirements. PIB has the lowest SD (3.84 KB), followed by TOCOM-TEM (4.24 KB) and JPEG (6.18 KB). The other baseline methods exhibit higher SD values, underscoring PIB's advantage in minimizing both transmission requirements and packet size variability.

\begin{table}[t]
    \centering
    \caption{Impact of the Number of Fusion Cameras on Collaborative Perception Accuracy and Communication Cost.}
    \begin{tabular}{cccc}
        \toprule
        \textbf{Number} & \textbf{Comm. Cost} & \textbf{MODA (\%)} & \textbf{MODP (\%)} \\
        \midrule
        \textbf{1} & 2.19 KB & 65.11 (+17.99\%) & 71.53 (+2.59\%) \\
        \textbf{2} & 3.68 KB & 78.09 (+19.93\%) & 72.71 (+1.65\%) \\
        \textbf{3} & 7.29 KB & 84.99 (+8.85\%) & 72.92 (+0.29\%) \\
        \textbf{4} & 10.98 KB & 88.03 (+3.57\%) & 74.23 (+1.80\%) \\
        \textbf{5} & 15.84 KB & 88.64 (+0.69\%) & 75.15 (+1.24\%) \\
        \textbf{6} & 17.68 KB & 88.76 (+0.14\%) & 75.80 (+0.87\%) \\
        \midrule
        \textbf{No Fusion} & \textbf{0.82 KB} & \textbf{55.17} & \textbf{69.72} \\
        \bottomrule
    \end{tabular}
    \label{tab:pib-fusion-camera}
\end{table}
\begin{figure}[t]
  \centering
  \includegraphics[width=0.85\textwidth]{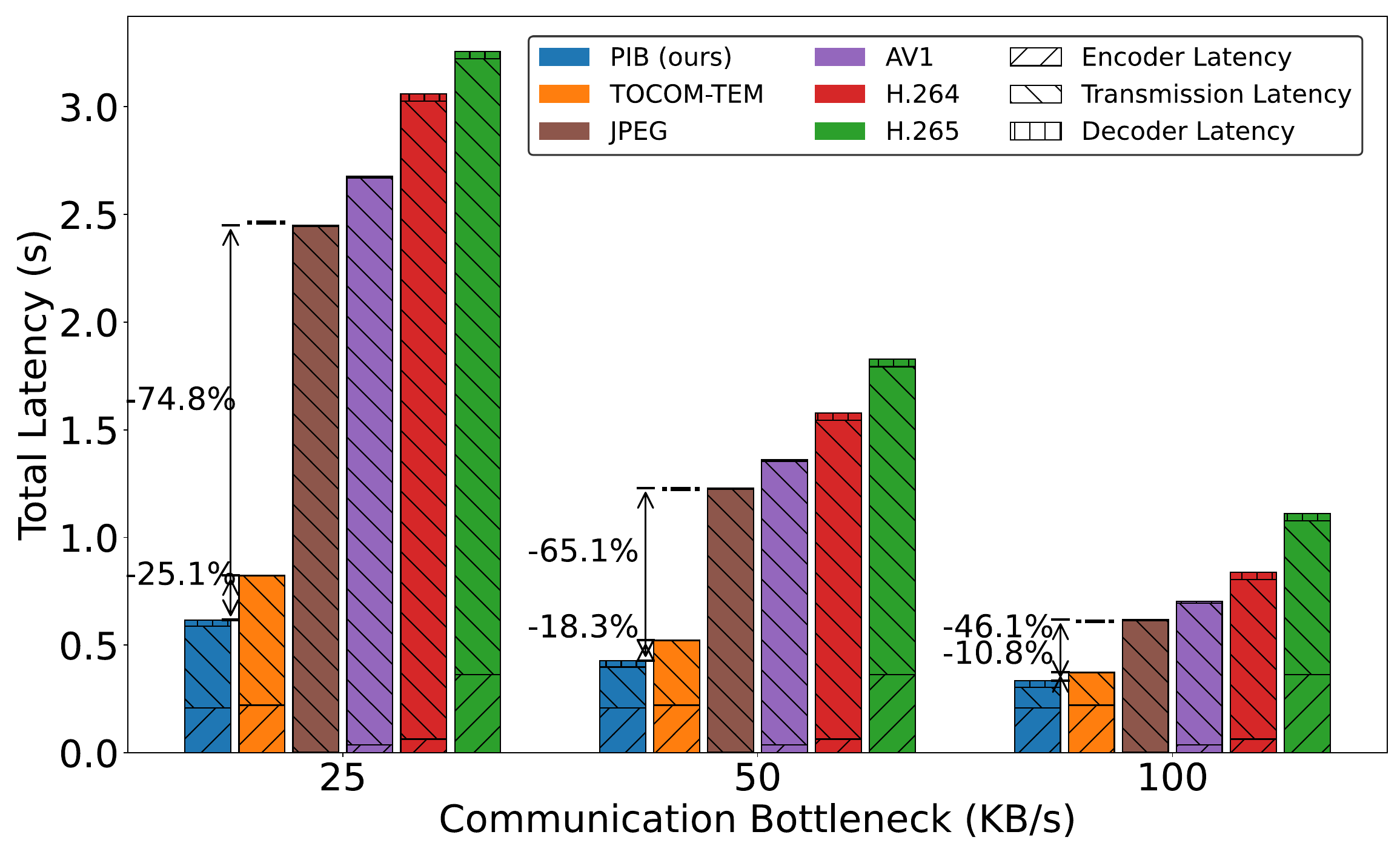}
  \caption{\color{black}{{Communication bottleneck vs latency.}}}
  \label{fig:pib-Communication bottleneck vs latency}
  \vspace{-3mm}
\end{figure}

\begin{table}[t]
\centering
\color{black} 
\caption{\color{black}{Encoder Latency Across Different Platforms.}}
\label{tab:pib-encoding-latency}
\begin{tabular}{|l|c|c|c|}
\hline
\backslashbox{\textbf{Phase}}{\textbf{Platform}} & \textbf{Nano (ms)} & \textbf{Orin NX (ms)} & \textbf{P360 (ms)} \\ \hline
Feature map generation     & 755.32±69.32 & 227.54±2.65 & 37.49±0.90 \\ \hline
Entropy coding      & 10.83±3.51   & 1.79±0.75   & 0.40±0.11  \\ \hline
\textbf{Total encoder latency}      & \textbf{766.15±70.55} & \textbf{229.34±2.67} & \textbf{37.80±0.94} \\ \hline
\end{tabular}
\end{table}

{\color{black}{Our priority-based mechanism selects the camera with the most targets within the RoI for the highest transmission priority. Collaboration priority is thus determined by the target count in each camera's perception area. As shown in Table \ref{tab:pib-fusion-camera}, just 0.82 KB of perception data achieves a MODA accuracy of 55.17\% and MODP of 69.72\%, highlighting significant redundancy among edge cameras. Adding more cameras initially improves perception significantly but offers diminishing returns as communication costs to the edge server increase. In Fig. \ref{fig:pib-Communication bottleneck vs latency}, we show the relationship between communication bottleneck and total latency for different algorithms. By leveraging a priority information bottleneck framework and the UCB algorithm to reduce redundancy, our PIB, despite slightly higher encoding latency than the traditional video codecs, can achieve much lower transmission latency due to its efficient compression. Under a 25 KB/s bottleneck, our PIB reduces latency by 25.1\% over TOCOM-TEM and 74.8\% over JPEG. At 50 KB/s, our PIB outperforms TOCOM-TEM by 18.3\% and JPEG by 65.1\%, respectively. At 100 KB/s, PIB achieves 10.8\% and 46.1\% lower latency than TOCOM-TEM and JPEG, respectively. The encoding latency results of our PIB in different edge devices are presented in Table \ref{tab:pib-encoding-latency}. It can be observed that the feature map generation phase dominates the overall encoding latency, while the entropy coding phase contributes a negligible amount of time. Furthermore, edge devices with higher computing capacity exhibit significantly lower encoding latency.} }

\begin{figure}[t]
  \centering
  \includegraphics[width=0.85\textwidth]{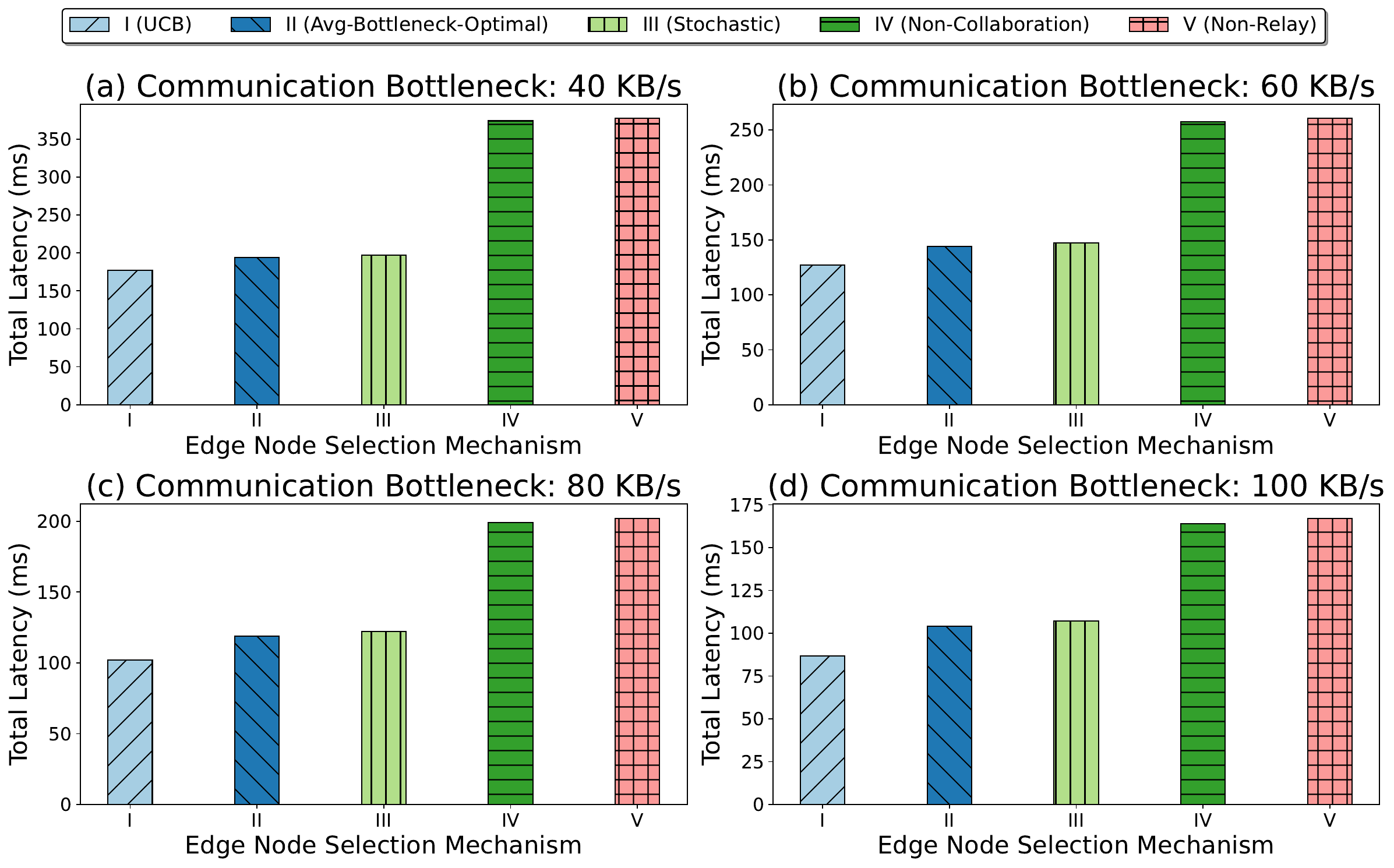}
  \caption{Impact of communication bottleneck on total latency for different edge server selection mechanisms.}
  \label{fig:pib-Communication rate vs latency with diff selection method}
  \vspace{-3mm}
\end{figure}
\begin{figure}[t]
  \centering
  \includegraphics[width=0.85\textwidth]{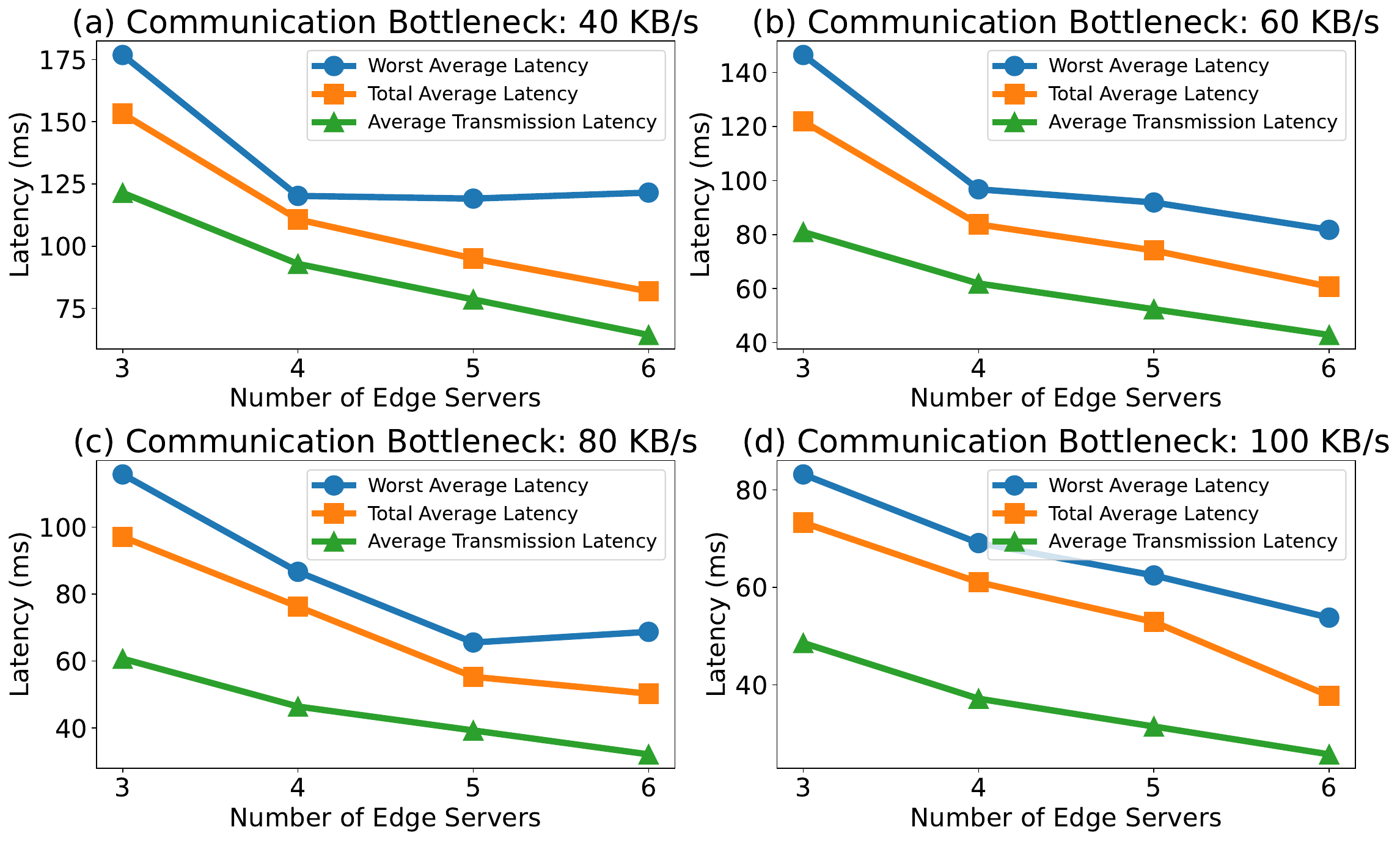}
  \caption{The number of edge servers vs various latencies under different communication bottlenecks.}
  \label{fig:pib-edge-servers-vs-latency}
  \vspace{-3mm}
\end{figure}

Fig. \ref{fig:pib-Communication rate vs latency with diff selection method} demonstrates the effectiveness of the proposed Gate Mechanism Based on Distributed Online Learning (Sec. \ref{sec:pib-gate}). This figure evaluates total latency, defined as the sum of inference, relay, and transmission latency, excluding encoder latency, under different communication bottlenecks for various edge node selection mechanisms. Four baselines are used: \textit{Avg-Bottleneck-Optimal} (exhaustive search for highest average bottleneck), \textit{Stochastic} (random selection of relay and fusion nodes), \textit{Non-Collaboration} (single edge server for fusion), and \textit{Non-Relay} (lowest load edge server). The UCB method consistently achieves the lowest total latency, adapting efficiently to edge server load and channel conditions with minimal overhead, thereby optimizing collaborative selection of edge servers. Fig. \ref{fig:pib-edge-servers-vs-latency} illustrates the impact of different numbers of edge servers on the latency of multi-camera collaborative sensing data transmission and inference under varying communication bottlenecks. The results indicate that as the number of edge servers increases, the overall average latency of the cameras significantly decreases. This is because the communication bottleneck is comparable in magnitude to the size of the intermediate representations transmitted by the cameras. Therefore, increasing the number of edge servers markedly reduces latency, showcasing the effectiveness of adding more edge servers in enhancing system performance.

\section{Conclusion}
\label{sec:pib-conclusion}
In this chapter, we have proposed the Prioritized Information Bottleneck (PIB) framework as a robust solution for collaborative edge video analytics. Our contributions are two-fold. First, we have developed a prioritized inference mechanism to intelligently determine the importance of different cameras' FOVs, effectively addressing the constraints imposed by channel capacity and data redundancy. Second, the PIB framework showcases its effectiveness by notably decreasing communication overhead and improving tracking accuracy without requiring video reconstruction at the edge server. Extensive real-world experiments show that PIB not only surpasses the performance of conventional methods like TOCOM-TEM, JPEG, H.264, H.265, and AV1 with a marked improvement of up to 17.8\% in MODA but also achieves a considerable reduction in communication costs by 82.65\%, while retaining low latency and high-quality multi-view sensory data processing under less favorable channel conditions.

While PIB successfully addresses the \textit{what-to-transmit} question through information-theoretic compression with priority-aware resource allocation, the framework assumes relatively stable operating conditions with stationary cameras and perfect geometric calibration. However, real-world deployments of mobile collaborative perception systems face additional critical challenges: physical perturbations that cause calibration drift, time-varying wireless channels that introduce packet loss, and information staleness from aging observations. Chapter~\ref{chapter:racp} extends the task-oriented communications paradigm to address the \textit{when-to-transmit} dimension, introducing robust adaptive mechanisms that maintain perception accuracy under the dynamic conditions characteristic of mobile multi-agent systems.

\cleardoublepage
\chapter{R-ACP: Real-Time Adaptive Collaborative Perception}
\label{chapter:racp}

This chapter presents our third major contribution: the Real-Time Adaptive Collaborative Perception (R-ACP) framework, which addresses the \textit{when-to-transmit} question and robustness challenges of mobile multi-agent collaborative perception systems under dynamic wireless channels, physical perturbations, and information staleness. 

Building upon the priority-aware resource allocation principles from PACP (Chapter~\ref{chapter:pacp}) and the information-theoretic compression foundations from PIB (Chapter~\ref{chapter:pib}), R-ACP extends task-oriented communications to mobile scenarios where system conditions change continuously. While PACP determined \textit{who} should collaborate through BEV-match priorities and PIB established \textit{what} to transmit through prioritized information bottleneck, these frameworks assume relatively stable environments with stationary platforms and reliable calibration. Mobile unmanned ground vehicles (UGVs) operating in smart cities face fundamentally different challenges that necessitate adaptive mechanisms addressing \textit{when} data should be transmitted and how to maintain robustness under adverse conditions.

Mobile collaborative perception systems encounter three critical challenges that previous frameworks do not address. First, physical perturbations from terrain changes and collisions cause calibration drift, misaligning camera coordinate frames and degrading fusion accuracy. Second, time-varying wireless channels introduce packet loss that corrupts transmitted perception features. Third, information staleness from aging observations reduces tracking accuracy for moving targets. Traditional approaches address these challenges in isolation, failing to capture their interdependencies in mobile collaborative systems.

R-ACP introduces three integrated mechanisms to ensure robust collaborative perception. First, channel-aware self-calibration leverages re-identification features to enable accurate online calibration without predefined targets, adapting compression based on available bandwidth. Second, we propose Age of Perceived Targets (AoPT), a novel metric that captures the joint impact of data freshness and sensing quality for perception-specific resource allocation, moving beyond traditional Age-of-Information formulations that treat all sources symmetrically. Third, priority-aware fusion networks learn to gracefully degrade under packet loss by selectively excluding corrupted features based on importance weights. Extensive simulations and hardware experiments demonstrate that R-ACP improves detection accuracy by 25.49\% and reduces communication costs by 51.36\% under severe channel conditions with 30\% packet loss, compared to traditional video compression methods.

\section{System Model and Preliminaries}
\label{sec:racp-system-model}
\begin{figure}[t]
  \centering
  \includegraphics[width=0.85\textwidth]{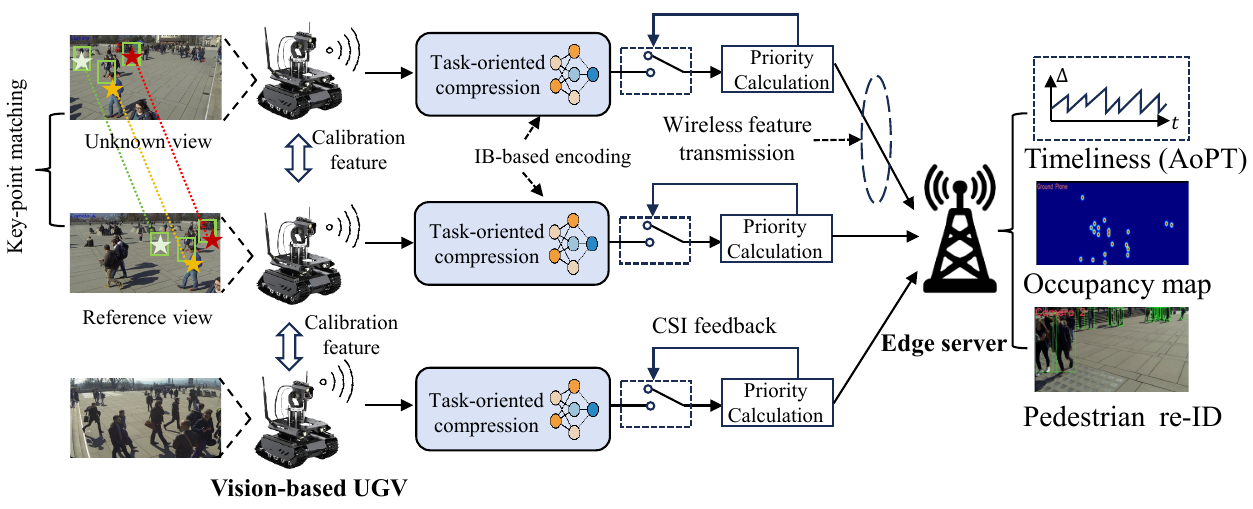}
  \caption{The system consists of several UGVs equipped with cameras, collaboratively tracking pedestrians. }
  \label{fig:racp-system-model}
\end{figure}

\subsection{Scenario Description}
\label{sec:racp-scenario-description}
As illustrated in Fig.~\ref{fig:racp-system-model}, our system consists of multiple vision-based UGVs equipped with edge cameras, denoted as \( \mathcal{K} = \{1, 2, \ldots, K\} \), that collaboratively track mobile targets, such as pedestrians, within their FOVs. The UGVs are responsible for transmitting decoded features to the edge server through a wireless channel, which generates a \textit{pedestrian occupancy map} and conducts \textit{pedestrian re-identification (Re-ID)} tasks. Edge servers have more powerful computing and storage capabilities for DNN-based downstream tasks~\cite{9043503}.
However, UGVs encounter several challenges in dynamic environments. First, unpredictable factors such as terrain changes and obstacles cause sudden variations in camera extrinsic parameters, leading to degraded perception accuracy over time. Traditional methods like Kalman filtering struggle to handle these rapid, non-linear variations due to their reliance on accurate initial states and linearity assumptions. To address this, we introduce a \textit{Re-ID-based collaborative perception} mechanism, where nearby UGVs share perceptual information, allowing real-time calibration of extrinsic parameters without the need for precise initial settings or additional sensors. Another challenge is to ensure the timeliness of the high-quality data being collected, especially in high-mobility scenarios. To address this, we introduce the \textit{Age of Perceived Targets (AoPT)} metric and formulate a new optimization problem. By adjusting the frame rate and applying \textit{Information Bottleneck (IB)-based encoding}, we reduce spatiotemporal redundancy and improve the perceptual data timeliness. The proposed approach is also extensible to other robotic platforms such as UAVs and autonomous robots. Furthermore, unpredictable channel impairments can lead to packet errors or loss during transmission. To mitigate this, we design a priority-aware network, which selectively fuses data from multiple UGVs based on channel conditions, filtering out erroneous information to ensure robust perception performance.

\subsection{Communication Model}
\label{sec:racp-communication-model}
To manage communications between UGVs and an edge server, we adopt a Frequency Division Multiple Access (FDMA) scheme. The transmission capacity \( C_k \) for each UGV \( k \) is determined by the Shannon capacity formula, which depends on the signal-to-noise ratio (SNR) at the receiver:
\begin{equation}\label{eq:racp-c-k}
C_k = B_k \log_2 \left(1 + \text{SNR}_k\right),
\end{equation}
where \( B_k \) is the bandwidth allocated to the link between UGV \( k \) and the edge server, and SNR is given by:
\begin{equation}
\text{SNR}_k = \frac{P_t G_k}{N_0 B_k},
\end{equation}
where \( P_t \) is the transmission power, \( G_k \) is the channel gain for UGV \( k \), \( N_0 \) is the noise power spectral density, and \( B_k \) is the bandwidth allocated to UGV \( k \). Besides, the transmission delay \( d_k^T \) for each camera-server connection is then determined by the amount of data to be transmitted \( D \) and the capacity \( C_k \):
\begin{equation}\label{eq:racp-transmission-delay}
d_{k}^{T}=\frac{D}{C_k}=D\left[ B_k\log _2\left( 1+\frac{P_tG_k}{N_0B_k} \right) \right] ^{-1}.
\end{equation}

Thus, the total delay for each UGV \( k \), which includes the inference delay \( d_k^I \) at the edge server, is given by:
\begin{equation}\label{eq:racp-total-delay}
d_k^{\text{total}} = d_k^T + d_k^I.
\end{equation}

\subsection{Camera Calibration and Multi-view Fusion}
\label{sec:racp-camera-calibration-and-multiview-fusion}
\begin{figure}[t]
  \centering
  \includegraphics[width=0.85\textwidth]{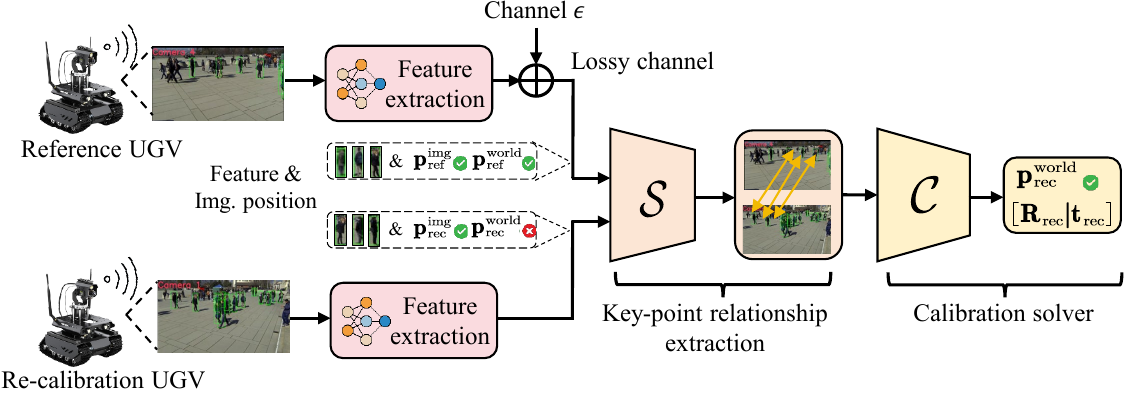}
  \caption{The flow of the self-calibration method using multiview feature sharing. }
  \label{fig:racp-calibration-flow}
\end{figure}
Our multi-UGV collaborative perception system operates in three phases: \textbf{Idle} (Phase 0), \textbf{Calibration} (Phase 1), and \textbf{Streaming} (Phase 2). During Phase 0, UGVs perform object detection without transmitting data. Phase 1 occurs when new UGVs are deployed or when existing UGVs require recalibration to improve tracking accuracy. Phase 2 begins when targets are detected, prompting real-time data transmission to the fusion node $s$.

\textbf{1) Calibration (Phase 1)}: Calibration involves estimating intrinsic and extrinsic parameters for each UGV's camera~\cite{yuan2021pixel}. Intrinsic parameters are defined by the intrinsic matrix \( \mathbf{K} \), which includes focal lengths \( f_x, f_y \) and principal point \( (c_x, c_y) \):
\begin{equation}
  \mathbf{K} = \begin{pmatrix}
  f_x & 0 & c_x \\
  0 & f_y & c_y \\
  0 & 0 & 1
  \end{pmatrix}.
\end{equation}
Extrinsic parameters represent the camera's orientation and position, encapsulated in the rotation matrix \( \mathbf{R} \) and translation vector \( \mathbf{t} \), forming the extrinsic matrix \( [\mathbf{R} | \mathbf{t}] \):
\begin{equation}
  [\mathbf{R} | \mathbf{t}] = \begin{pmatrix}
  r_{11} & r_{12} & r_{13} & t_x \\
  r_{21} & r_{22} & r_{23} & t_y \\
  r_{31} & r_{32} & r_{33} & t_z
  \end{pmatrix}.
\end{equation}
The full perspective transformation matrix is then:
\begin{equation}
\mathbf{P} = \mathbf{K} [\mathbf{R} | \mathbf{t}].
\end{equation}
Given a 3D point \( \mathbf{P}^{\text{world}} = [x, y, z, 1]^T \), its 2D image projection \( \mathbf{p}^{\text{img}} = [u, v, 1]^T \) is calculated by \( \mathbf{p}^{\text{img}} = \mathbf{P} \mathbf{P}^{\text{world}} \). As shown in Fig.~\ref{fig:racp-calibration-flow}, calibration depends on sharing detected feature points between the reference camera and the re-calibration UGV through a wireless channel. When the re-calibration UGV requires external calibration, it broadcasts a request to nearby UGVs, requesting them to share their extracted features along with the corresponding image coordinates \( \mathbf{p}^{\text{img}}_{\text{ref}} \) and world coordinates \( \mathbf{P}^{\text{world}}_{\text{ref}} \). The re-calibration UGV then exploits a Key-point Relationship Extraction (KRE) network \( \mathcal{S} \) to select the UGV with the most matched points as the reference UGV. The reference UGV transmits multi-frame feature and position information through a lossy channel. Finally, the re-calibration UGV uses this data in the Calibration Solver \( \mathcal{C} \) to solve the linear equations and determine its extrinsic parameters \([ \mathbf{R}_{\text{rec}}| \mathbf{t}_{\text{rec}} ]\)\footnote{Intrinsic parameters are relatively simple to calculate, while extrinsic parameters, which define camera position and orientation, require more intricate computations. Hence, we focus on calibrating extrinsic parameters in our multi-camera network.}.

\textbf{2) Streaming (Phase 2)}: For tasks like pedestrian detection, objects are often assumed to lie on the ground plane \( z = 0 \). This assumption simplifies the projection to a 2D-to-2D transformation between views. For a ground plane point expressed in homogeneous coordinates as \( \mathbf{P}_{\text{ground}} = [x, y, 1]^T \), the image projection becomes:
\[
\mathbf{p}^{\text{img}} = \mathbf{P}_0 \mathbf{P}_{\text{ground}},
\]
where \( \mathbf{P}_0 = \mathbf{K}\,[\mathbf{r}_1 \,|\, \mathbf{r}_2 \,|\, \mathbf{t}] \in \mathbb{R}^{3\times 3} \) is the simplified perspective matrix assembled from the intrinsic matrix \( \mathbf{K} \), the first two columns \( \mathbf{r}_1, \mathbf{r}_2 \) of the rotation matrix \( \mathbf{R} \), and the translation vector \( \mathbf{t} \).

To evaluate data timeliness in multi-UGV collaborative perception, we calculate the proportion of time the system spends in Phases 0 (Idle) and 2 (Streaming). We assume target occurrences are independent with a constant rate \(\lambda\), forming a Poisson process. Pedestrian dwell times are modeled as a Log-normal distribution \(S \sim \text{LogNormal}(\mu_S, \sigma_S^2)\)~\cite{peng2009walking}. We adopt the log-normal distribution because pedestrian dwell times are inherently non-negative. It also captures the right-skewed nature of dwell times: most are short, but only some pedestrians stay longer, reflecting real-world behavior. The Exponential distribution's memoryless property is unsuitable since pedestrian leaving probability depends on the time already spent. Since cameras must capture targets before they leave, we consider infinite servers, so each target is served immediately without queuing. Therefore, we model these phases as an \(M/G/\infty\) queue with periodic Calibration (Phase 1), where \(M\) denotes Poisson arrivals, \(G\) is a general service time distribution, and servers are infinite.

Let \( L(t) \) represent the number of active targets in the system (i.e., the number of targets currently being captured by cameras, corresponding to Phase 2). The steady-state distribution of \( L(t) \) is Poisson with mean \( \rho = \lambda \mathbb{E}[S] =\lambda \exp\left(\mu_S + \frac{\sigma_S^2}{2}\right)\). Thus, the probability that there are \( n \) targets being captured (Phase 2) is $P(L = n) = \frac{\rho^n e^{-\rho}}{n!}$,
where \( \rho \) represents the expected number of active targets. Then, the probability that there are no targets being captured (Phase 0, Idle) is $P(L = 0) = e^{-\rho}$. Phase 1 (Calibration) is deterministic, and we assume it occurs with a fixed probability \( p_1 \).
Let \( T^{\text{total}} \) be the total cycle time, including time spent in Phase 1. The average time spent in Phase 1 is \( T_1 = p_1 T^{\text{total}}  \). The remaining time is split between Phase 0 and Phase 2.
If we let \( \pi_0^{(2)} \) and \( \pi_2^{(2)} \) denote the relative time spent in Phases 0 and 2 within the non-calibration portion of the cycle (i.e., after Phase 1), we have $\pi_0^{(2)} = e^{-\rho}$ and $ \pi_2^{(2)} = 1 - e^{-\rho}$. Thus, the steady-state probabilities for the three phases can be given by:
\begin{equation}
    \begin{cases}
    \pi _1 = p_1,\\
	\pi _2=(1-p_1)\cdot \pi _{2}^{(2)}=(1-p_1)\cdot (1-e^{-\rho}),\\
	\pi _0=(1-p_1)\cdot \pi _{0}^{(2)}=(1-p_1)\cdot e^{-\rho}.\\
\end{cases}
\end{equation}
Therefore, the average communication cost $\overline {C}$ can then be calculated as:
\begin{equation}
    \overline {C} = \pi_0 C_0 + \pi_1 C_1 + \pi_2 C_2,
\end{equation}
where \( C_0 \), \( C_1 \), and \( C_2 \) represent the communication costs for the Idle, Calibration, and Streaming phases, respectively. Additionally, the values of the communication costs are determined by different features in associated phases. In Sec.~\ref{sec:Performance Evaluation}, the features can be transmitted successfully only when $\overline {C}$ does not exceed the communication bottleneck.

\subsection{Data Timeliness Analysis}
\label{sec:racp-data-timeliness-analysis}

In this section, we first derive the classical average Age of Information (AoI), which is not sufficient for evaluating the data timeliness of a multi-source system with multiple perceived targets. Therefore, we propose a new metric, namely the Age of Perceived Targets (AoPT), in a multi-camera collaborative perception system.

\textbf{1) Age of Information (AoI) for a single UGV}: Let \( \Delta_k \) be the average sampling interval of the \( k \)th UGV's camera, and \( d_k^{\text{total}} = d_k^T + d_k^I \) be the average total delay, where \( d_k^T \) is the average processing delay and \( d_k^I \) is the average transmission delay. For a multi-source system, the average AoI for the \( k \)th UGV is then given in Proposition~\ref{proposition:racp-individual-aoi}.

\begin{proposition}
\label{proposition:racp-individual-aoi}
The AoI for UGV \( k \) under deterministic sampling and transmission delays is given by:
\begin{equation}
\Delta_{\text{AoI},k}=\frac{\Delta _k}{2}+d_{k}^{T}+d_{k}^{I},
\end{equation}
where \( d_k^T = \frac{D}{C_k} = D \left[ B_k \log_2\left( 1 + \frac{P_t G_k}{N_0 B_k} \right) \right]^{-1} \),\( B_k \) represents the bandwidth allocated to the link between UGV \( k \) and the edge server, \( P_t \) is the transmission power, \( G_k \) is the channel gain for UGV \( k \), \( N_0 \) is the noise power spectral density, and \( D \) is the data packet size.
\end{proposition}

\begin{proof}
The AoI at time \( t \) for UGV \( k \), denoted as \( \Delta_{\text{AoI},k}(t) \), increases linearly between updates and resets to the transmission delay \( d_k^{\text{total}} \) upon each update. Given the average sampling interval \( \Delta_k \), the AoI is \( \Delta_{\text{AoI},k} = \frac{1}{\Delta_k} \int_{t_{n-1}}^{t_n} \Delta_{\text{AoI},k}(t) \, dt \), where \( t_{n-1} \) is the time of the \( (n-1) \)th update, and \( t_n \) is the time of the \( n \)th update. Substituting \( \Delta_{\text{AoI},k}(t) = t - t_{n-1} + d_k^{\text{total}} \), we get:
\begin{equation}\label{eq:racp-aoi-2}
\begin{aligned}
\Delta_{\text{AoI},k} &= \frac{1}{\Delta_k} \int_{t_{n-1}}^{t_n} \left( t - t_{n-1} + d_k^{\text{total}} \right) dt= \frac{1}{\Delta_k} \left[ \frac{\Delta_k^2}{2} + d_k^{\text{total}} \Delta_k \right].
\end{aligned}
\end{equation}
According to Eq.~(\ref{eq:racp-total-delay}), we have $\Delta_{\text{AoI},k} = \frac{\Delta_k}{2}  + d_k^T + d_k^I $, where \( \Delta_k \), \( d_k^T \), and \( d_k^I \) are time-averaged values representing the average sampling interval, average processing delay, and average transmission delay, respectively.
\end{proof}

\begin{table}[t]
\centering
\caption{{Age-related metrics: mathematical definitions and key features captured}}
\label{tab:racp-aoi-aopt-cmp}
\renewcommand{\arraystretch}{1.15}
\begin{tabular}{|c|c|c|}
\hline
{\textbf{Metric}} & {\textbf{Definition}} & {\textbf{Key Feature}}\\
\hline
{AoI} &
{$\displaystyle
\Delta_{\mathrm{AoI},k}
=\frac{\Delta_k}{2}+d_k^{T}+d_k^{I}$} &
{Vanilla freshness} \\
\hline
{AoII} &
{$\displaystyle
\Delta_{\mathrm{AoII},k}
=\bigl(\tfrac{\Delta_k}{2}+d_k^{\text{total}}\bigr)\,
\Pr\{\hat{X}_k\!\neq\!X_k\}$} &
\begin{tabular}[c]{@{}c@{}}{Freshness weighted by}\\ {correctness penalty}\end{tabular} \\
\hline
{AoPT} &
{$\displaystyle
\Delta_{\mathrm{AoPT},k}^{\mathrm{st}}
=\mathbbm{1}_{\{g_k\ge\varepsilon_g\}}\,
g_k\!\bigl(\tfrac{\Delta_k}{2}+d_k^{\text{total}}\bigr)$} &
\begin{tabular}[c]{@{}c@{}}{Freshness weighted by}\\ {target relevance}\end{tabular} \\
\hline
\end{tabular}
\end{table}

{While AoI effectively quantifies data timeliness in traditional sensor networks, it exhibits significant limitations when applied to multi-view collaborative perception systems:}
\begin{itemize}
    \item[1)] {\textbf{AoI assumes uniform sensor contributions and identical fields of view (FoVs).} In multi-UGV systems, each camera covers different areas and contributes unevenly to global perception. Updates from less critical views are treated equally, leading to inefficiencies.}
    \item[2)] {\textbf{AoI neglects perception quality, such as target visibility or occlusions.} A timely but low-quality update may reset AoI while providing little meaningful information.}
\end{itemize}

{Moreover, although the Age of Incorrect Information (AoII)~\cite{maatouk2020age,10143537} extends AoI by penalizing incorrect updates, it still presents limitations in collaborative perception:}
\begin{itemize}
    \item[1)] {\textbf{AoII emphasizes correctness over perceptual value.} It targets estimation errors but cannot distinguish semantically uninformative frames from valuable observations.}
    \item[2)] {\textbf{AoII lacks task-driven prioritization.} It does not account for the number or relevance of perceived targets, which are crucial in multi-view perception.}
\end{itemize}

{To overcome these deficiencies, we propose the \emph{Age of Perceived Targets (AoPT)}, which integrates both freshness and perceptual target relevance by weighting updates according to detected target counts.}
{The differences between AoI, AoII, and AoPT are summarized in Table~\ref{tab:racp-aoi-aopt-cmp}.}

\vspace{2mm}

\begin{figure}[t]
  \centering
  \includegraphics[width=0.85\textwidth]{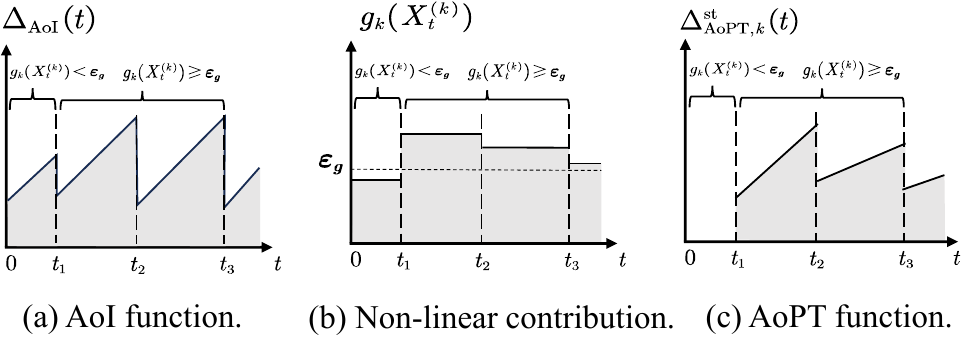}
  \caption{Illustrations of different age-based functions.}
  \label{fig:racp-diff-penalty}
\end{figure}

\textbf{2) Definition of AoPT}: Specifically, the AoPT of the \( k \)th UGV is defined as  $\Delta_{\mathrm{AoPT},k}^{\mathrm{st}} = \mathbbm{1}_{\left\{ g_k \geq \boldsymbol{\varepsilon}_{\boldsymbol{g}} \right\}} \left[ g_k \cdot \left(\frac{ \Delta_k }{2}+ d_k^{\text{total}}\right) \right]$, where \( X_t^{(k)} \) denotes the perception data frame of the \( k \)th UGV at time \( t \), \( g_k(\cdot) \) is the object recognition network outputting the number of objects in a frame\footnote{To minimize computational costs, we calculate \( g_k(\cdot) \) only at regular time intervals since the count of targets remains constant within small time slot $\tau$. Moreover, we assume that $\tau$ is comparatively longer than both $\Delta_k$ and $\Delta_T$.}, \( \Delta_k \) represents the sampling interval, \( d_k^I \) is the inference delay, and \( \boldsymbol{\varepsilon}_{\boldsymbol{g}} \) is a threshold filtering out low-quality data. This equation accounts for both the data freshness and its informational value based on target count. For simplicity, we abbreviate \( g_{{k}} = g_{{k}}\left( X_t^{({k})} \right) \). As illustrated in Fig.~\ref{fig:racp-diff-penalty}(a), the AoI function increases linearly between updates and resets upon receiving new data. Fig.~\ref{fig:racp-diff-penalty}(b) shows how \( g_k \) varies over time. Frames with \( g_k < \boldsymbol{\varepsilon}_{\boldsymbol{g}} \) are discarded, while those with \( g_k \geq \boldsymbol{\varepsilon}_{\boldsymbol{g}} \) are retained, contributing to the AoPT based on target count and motion dynamics, as depicted in Fig.~\ref{fig:racp-diff-penalty}(c). In a multi-UGV collaborative perception system, it is crucial to consider the worst-case AoPT to ensure no UGV significantly lags behind. Therefore, the AoPT during the streaming phase is formulated by taking the supremum over all UGVs:
\begin{equation}\label{eq:racp-aopt1}
\Delta_{\mathrm{AoPT}}^{\mathrm{st}}  = \sup_{k \in \mathcal{K}} \left\{ \mathbbm{1}_{\left\{ g_k \geq \boldsymbol{\varepsilon}_{\boldsymbol{g}} \right\}} \left[ g_k \cdot \left(\frac{ \Delta_k}{2}  + d_k^{\text{total}}\right) \right] \right\} ,
\end{equation}
where \( d_k^{\text{total}} \) includes all delays such as inference and transmission. This expression reflects the system's aim to prioritize the freshest and most informative data by optimizing the worst-case AoPT scenario.

\textbf{3) Impact of Calibration on AoPT}: Calibration introduces delays due to data suspension. With probability \( p_1 \), the system enters the Calibration phase (Phase 1), which increases the AoPT by a fixed duration \( T_1 \). To derive the AoPT during the Calibration phase, \( \Delta_{\mathrm{AoPT}}^{\mathrm{ca}} \), we first compute the average AoI \( \Delta_{k}^{\text{Ca}} \) during this phase. Within one calibration phase at times \( t_{n-1} \) and \( t_n \), the data update interval is the sum of the calibration time \( \Delta_T \) and the total delay \( d_{k}^{\text{total}} \). Therefore, we have $t_n - t_{n-1} = \Delta_T + d_{k}^{\text{total}}$.
The average AoI during the Calibration phase for device \( k \) is calculated as:
\begin{equation}\label{eq:racp-aoi-calibration}
\begin{aligned}
\Delta _{k}^{\mathrm{Ca}}& =\frac{1}{t_n-t_{n-1}}\int_{t_{n-1}}^{t_n}{\left( t-t_{n-1}+d_{k}^{\mathrm{total}} \right)}dt
\\
&= \frac{1}{\Delta _T+d_{k}^{\mathrm{total}}}\left[ \frac{\left( \Delta _T+d_{k}^{\mathrm{total}} \right) ^2}{2}+d_{k}^{\mathrm{total}}\left( \Delta _T+d_{k}^{\mathrm{total}} \right) \right]
\\
&= \frac{\Delta _T+3d_{k}^{\mathrm{total}}}{2}.
\end{aligned}
\end{equation}

Therefore, the AoPT during the Calibration phase is approximated by the dominant UGV identified in the streaming phase, yielding
\begin{equation}\label{eq:racp-aopt-ca}
\Delta_{\mathrm{AoPT}}^{\mathrm{ca}}
\approx \frac{1}{2}  g_{\widehat{k}}\cdot \left( 3d_{\widehat{k}}^{\text{total}} + \Delta_T \right),
\end{equation}
where \( \widehat{k} = \mathop{\arg\max}\limits_{k \in \mathcal{K}} \left\{ \mathbbm{1}_{\left\{ g_k\geqslant \boldsymbol{\varepsilon}_{\boldsymbol{g}} \right\}} \left[ g_k\left( X_t^{(k)} \right) \cdot \left( \frac{ \Delta_k}{2}  + d_k^{\text{total}} \right) \right] \right\} \) denotes the bottleneck UGV in the streaming phase. For notational simplicity, the same index \( \widehat{k} \) is used to approximate the dominant UGV in the calibration phase in the following analysis.

\begin{definition}
\label{definition:racp-calibration-aopt}
Combing Eq.~(\ref{eq:racp-aopt1}) and Eq.~(\ref{eq:racp-aopt-ca}), AoPT over the entire cycle (including three phases) is formulated as :
\begin{equation}\label{eq:racp-aopt-cy}
\begin{aligned}
\Delta_{\mathrm{AoPT}}^{\mathrm{cy}} &= p_1 \Delta_{\mathrm{AoPT}}^{\mathrm{ca}} + (1 - p_1) \Delta_{\mathrm{AoPT}}^{\mathrm{st}}\\
&=\frac{g_{\widehat{k}}}{2}  \left[ p_1 \Delta_T + (1 - p_1) \Delta_{\widehat{k}} + (p_1 + 2) d_{\widehat{k}}^{\text{total}} \right],
\end{aligned}
\end{equation}
where \( p_1 \) is the probability that the system enters the Calibration phase.
\end{definition}

According to Definition~\ref{definition:racp-calibration-aopt}, the AoPT over the entire cycle is a weighted sum of the calibration and non-calibration phases.

\section{Problem Formulation}
\label{sec:racp-problem-formulation}

In this section, real-time multi-UGV system operate in three main phases: Idle (Phase 0), Calibration (Phase 1), and Streaming (Phase 2). The goal of optimizing these networks is to minimize AoPT during the entire cycle, ensuring that the system provides the fresh data for target perception. The objective is to reduce AoPT across all UGVs, which directly affects the real-time accuracy of multi-target detection. The optimization problem can be expressed as follows:
\begin{equation}\label{op:racp-aopt-minimization}
\begin{aligned}
  \mathbf{P}_1:\ & \min_{\left\{ \boldsymbol{B}, \boldsymbol{\Delta}, \Delta_T, \boldsymbol{D}, \bm{\Theta} \right\}} \Delta _{\mathrm{AoPT}}^{\mathrm{cy}} \\
  &(\ref{op:racp-aopt-minimization}\mathrm{a})\quad \gamma_{\mathrm{Ca}}(\bm{\Theta}_{\mathrm{Ca}})\ge\gamma_{\mathrm{Ca},0}, \\
  &(\ref{op:racp-aopt-minimization}\mathrm{b})\quad \gamma_{\mathrm{St}}(\bm{\Theta}_{\mathrm{St}})\ge\gamma_{\mathrm{St},0}, \\
  &(\ref{op:racp-aopt-minimization}\mathrm{c})\quad \boldsymbol{B}_{\min} \preceq \boldsymbol{B} \preceq \boldsymbol{B}_{\max}, \\
  &(\ref{op:racp-aopt-minimization}\mathrm{d})\quad \boldsymbol{\Delta}_{\min} \preceq \boldsymbol{\Delta} \preceq \boldsymbol{\Delta}_{\max}, \\
  &(\ref{op:racp-aopt-minimization}\mathrm{e})\quad \Delta_{T,\min} \le \Delta_T \le \Delta_{T,\max}, \\
  &(\ref{op:racp-aopt-minimization}\mathrm{f})\quad \boldsymbol{D}_{\min} \preceq \boldsymbol{D} \preceq \boldsymbol{D}_{\max}, \\
\end{aligned}
\end{equation}
where \(\boldsymbol{B}\), \(\boldsymbol{\Delta}\), and \(\boldsymbol{D}\) are K-dimensional vectors corresponding to the bandwidth, sampling intervals, and data packet sizes, respectively, for each UGV \(k \in \mathcal{K}\), while \(\Delta_T\) denotes the calibration duration. Let \(\bm{\Theta}=\left[\bm{\Theta}_{\mathrm{Ca}},\bm{\Theta}_{\mathrm{St}}\right]\) be the set of model parameters, where \(\bm{\Theta}_{\mathrm{Ca}}\) represents the model parameters for feature extraction in the calibration phase, and \(\bm{\Theta}_{\mathrm{St}}\) denotes the parameters for task-specific feature extraction in the streaming phase. Ineqs.~(\ref{op:racp-aopt-minimization}a) and (\ref{op:racp-aopt-minimization}b) impose minimum calibration and streaming accuracy requirements, respectively. Ineq.~(\ref{op:racp-aopt-minimization}c) is the bandwidth constraint, while Ineqs.~(\ref{op:racp-aopt-minimization}d), Ineq.~(\ref{op:racp-aopt-minimization}e) and (\ref{op:racp-aopt-minimization}f) are the constraints on the sampling intervals, calibration intervals and data packet size, respectively. According to Proposition~\ref{proposition:racp-decomposition}, the original optimization problem (\ref{op:racp-aopt-minimization}) can be decomposed into two subproblems in
 the following subsections.

\begin{proposition}
\label{proposition:racp-decomposition}
Under phase-specific resource allocation, the original problem of minimizing AoPT $\mathbf{P}_1$ can be decomposed into two subproblems $\mathbf{P}_2$ and $\mathbf{P}_3$, corresponding to the calibration phase and the streaming phase, respectively. In particular, the bandwidth and packet-size variables used in $\mathbf{P}_2$ and $\mathbf{P}_3$ are phase-specific and are not shared across the two phases. For notational simplicity, the variables $B_k$ and $D_k$ in $\mathbf{P}_2$ and $B_{\widehat{k}}$ and $D_{\widehat{k}}$ in $\mathbf{P}_3$ denote phase-specific allocations rather than shared resources across phases.
\end{proposition}

\begin{proof}
According to Eq.~(\ref{eq:racp-aopt-cy}), the original optimization problem $\mathbf{P}_1$ aims to minimize the AoPT over the entire cycle is given by $\Delta_{\mathrm{AoPT}}^{\mathrm{cy}} = p_1 \Delta_{\mathrm{AoPT}}^{\mathrm{ca}} + (1 - p_1) \Delta_{\mathrm{AoPT}}^{\mathrm{st}}$, where
\begin{subequations}\label{eq:racp-aopt-final}
\begin{align}
	\Delta _{\text{AoPT}}^{\text{ca}} &= \frac{1}{2}\,g_{\widehat{k}}\left( \Delta _T + 3d_{\widehat{k}}^{\text{total}} \right), \label{eq:racp-aopt-ca-final}\\
	\Delta _{\text{AoPT}}^{\text{st}} &= g_{\widehat{k}}\left( \frac{\Delta _{\widehat{k}}}{2} + d_{\widehat{k}}^{\text{total}} \right). \label{eq:racp-aopt-st-final}
\end{align}
\end{subequations}
It is noted that $\widehat{k}\;=\;\arg\max_{k\in\mathcal{K}}
        \Bigl\{
            \mathbbm{1}_{\{g_k\ge\varepsilon_g\}}\,
            g_k\Bigl(\tfrac{\Delta_k}{2}+d_k^{\text{total}}\Bigr)
        \Bigr\}$,
which denotes the ``bottleneck'' UGV that dominates the AoPT. By substituting Eqs.~(\ref{eq:racp-aopt-ca-final}) and (\ref{eq:racp-aopt-st-final}) into $\Delta_{\mathrm{AoPT}}^{\mathrm{cy}} $, we obtain:
\begin{small}
\begin{equation}
\begin{aligned}\label{eq:racp-aopt-cy-2}
\Delta_{\mathrm{AoPT}}^{\mathrm{cy}} &= p_1 \left[ \frac{1}{2} \, g_{\widehat{k}} \left( \Delta_T + 3 d_{\widehat{k}}^{\mathrm{total}} \right) \right] + (1 - p_1) \left[ g_{\widehat{k}} \left( \frac{ \Delta_{\widehat{k}} }{2} + d_{\widehat{k}}^{\mathrm{total}} \right) \right] \\
&= g_{\widehat{k}} \left[ \frac{p_1}{2} \Delta_T + \left( \frac{3 p_1}{2} + 1 - p_1 \right) d_{\widehat{k}}^{\mathrm{total}} + \frac{ (1 - p_1) }{2} \Delta_{\widehat{k}} \right] \\
&= g_{\widehat{k}}\Bigg[ \underset{\text{Calibration\ rate}}{\underbrace{\frac{p_1}{2}\Delta _T}}+\underset{\text{Transmission\ performance}}{\underbrace{\left( \frac{p_1}{2}+1 \right) d_{\widehat{k}}^{\text{total}}+\frac{\left( 1-p_1 \right)}{2}\Delta _{\widehat{k}}}} \Bigg] .
\end{aligned}
\end{equation}
\end{small}
Under the phase-specific allocation assumption, the calibration variables and the streaming variables belong to two disjoint decision blocks. Therefore, the calibration-rate term and the transmission-performance term in Eq.~(\ref{eq:racp-aopt-cy-2}) can be optimized independently, and the original problem $\mathbf{P}_1$ is decomposed into two subproblems $\mathbf{P}_2$ and $\mathbf{P}_3$ regarding \textit{calibration rate} and \textit{transmission performance}, respectively.

1) For the calibration phase, we combine the calibration-rate term in Eq.~(\ref{eq:racp-aopt-cy-2}) with the calibration-accuracy requirement in Ineq.~(\ref{op:racp-aopt-minimization}a) using a trade-off coefficient. Therefore, \(\mathbf{P}_2\) is formulated as:
\begin{equation}
\begin{aligned}\label{op:racp-calibration-p2}
&\mathbf{P}_2:\  \min_{\left\{ B_{k},\Delta _T,D_{k},\bm{\Theta }_{\mathrm{Ca}} \right\} } \underset{\text{Calibration rate}}{\underbrace{{p_1}  \cdot \Delta _T}} \ -\ \underset{\text{Calibration accuracy}}{\underbrace{\lambda _{\mathrm{Ca}}\left( \boldsymbol{\gamma }_{\mathrm{Ca,k}}(\bm{\Theta }_{\mathrm{Ca}})-\gamma _{\mathrm{Ca},0} \right) }}, \\
&\text{s.t.} \quad
B_{\min}\leq B_{k}\leq B_{\max}, \quad D_{\min}\leq D_{k}\leq D_{\max}, \\
&\quad \quad \max \left( \Delta _{T,\min},\frac{D_{k}}{C_{k}} \right) \leqslant \Delta _{T} \leqslant \Delta _{T,\max},
\end{aligned}
\end{equation}
where \(\lambda_{\mathrm{Ca}} > 0\) is a trade-off coefficient balancing calibration rate and calibration accuracy, and \(\gamma_{\mathrm{Ca}}(\bm{\Theta}_{\mathrm{Ca}})\) denotes the calibration accuracy metric. {The final constraint in (\ref{op:racp-calibration-p2}) ensures that the calibration interval \(\Delta_T\) is long enough to accommodate both data transmission and feature extraction, while remaining within an upper limit to preserve freshness. Specifically, \(D_k/C_k\) represents the minimal time needed to transmit a calibration packet of size \(D_k\) over a link of capacity \(C_k = B_k \log_2(1+\mathrm{SNR})\), and \(\Delta_{T,\min}\) accounts for the minimum required processing time; thus, the lower bound in (\ref{op:racp-calibration-p2}) reflects the maximum of these two factors. The upper bound \(\Delta_{T,\max}\) prevents excessive delays that would degrade calibration quality and perception freshness. $\mathbf{P}_2$ is solved for each \(k\in\mathcal{K}\); afterwards the worst-case index \(\widehat{k}\) is identified and substituted back into Eq.~(\ref{eq:racp-aopt-cy-2}).} In order to solve the problem $\mathbf{P}_2$, we need to design efficient feature matching algorithm in Sec.~\ref{sec:racp-m-calibration}.

2) For the streaming phase, we condition on the currently identified bottleneck UGV \(\widehat{k}\), and treat both \(p_1\) and \(g_{\widehat{k}}\) as constants with respect to the streaming decision variables. Since \(g_{\widehat{k}}>0\), minimizing the AoPT contribution of the streaming phase is equivalent to minimizing the bracketed transmission-performance term in Eq.~(\ref{eq:racp-aopt-cy-2}). Moreover, the hard streaming-accuracy requirement in Ineq.~(\ref{op:racp-aopt-minimization}b) is incorporated through a soft trade-off penalty with coefficient \(\lambda_{\widehat{k}}>0\). Finally, because one update interval must be long enough to accommodate feature transmission, the sampling interval must satisfy \(\Delta_{\widehat{k}} \ge D_{\widehat{k}}/C_{\widehat{k}}\). Therefore, the streaming-phase surrogate subproblem is formulated as
\begin{equation}
\begin{aligned}\label{op:racp-transmission}
&\mathbf{P}_3:\ \min_{\left\{ B_{\widehat{k}},D_{\widehat{k}},\Delta _{\widehat{k}},\bm{\Theta }_{\mathrm{St}} \right\}} \,\,\underset{\mathrm{Transmission}\ \mathrm{performance}}{\underbrace{\left( \frac{p_1}{2} + 1 \right) d_{\widehat{k}}^{\mathrm{total}} + \frac{1 - p_1}{2}  \Delta_{\widehat{k}}}}\\
& \quad \quad \quad \quad \quad \quad \quad \quad \underset{\mathrm{Inference\ } \mathrm{performance}}{-\underbrace{\lambda_{\widehat{k}}\left( \gamma_{\mathrm{St},\widehat{k}}(\bm{\Theta }_{\mathrm{St}})-\gamma_{\mathrm{St},0} \right)}},\\
  \quad &\text{s.t.} \quad
   B_{\min}\leq B_{\widehat{k}}\leq B_{\max}\ ,
  \ D_{\min}\leq D_{\widehat{k}}\leq D_{\max}, \\
  & \quad \quad \max \left( \Delta _{\min},D_{\widehat{k}}\cdot C_{\widehat{k}}^{-1} \right) \leqslant \Delta _{\widehat{k}}\leqslant \Delta _{\max},
  \end{aligned}
\end{equation}
where \(\lambda_{\widehat{k}} > 0\) is a trade-off coefficient balancing transmission performance and inference performance\footnote{\(\lambda_{\mathrm{Ca}}\) and \(\lambda_{\widehat{k}}\) are manually adapted according to the prevailing channel conditions. Under good channel quality (high \(C_{\widehat{k}}\)), a smaller \(\lambda\) is used to prioritize faster updates, whereas under poor channel quality (low \(C_{\widehat{k}}\)), a larger \(\lambda\) is selected to preserve sufficient task accuracy despite limited transmission resources.}. Since $\mathbf{P}_3$ aims to balance the trade-off between transmission budget and inference performance, we can address this subproblem by utilizing an IB-based theoretical framework, which offers the task-specific feature encoder/decoder as discussed in Section~\ref{sec:racp-task-oriented-encoding-with-information-bottleneck}.
\end{proof}

\section{Methodology}
\label{sec:racp-methodology}
\begin{figure}[t]
  \centering
  \includegraphics[width=0.85\textwidth]{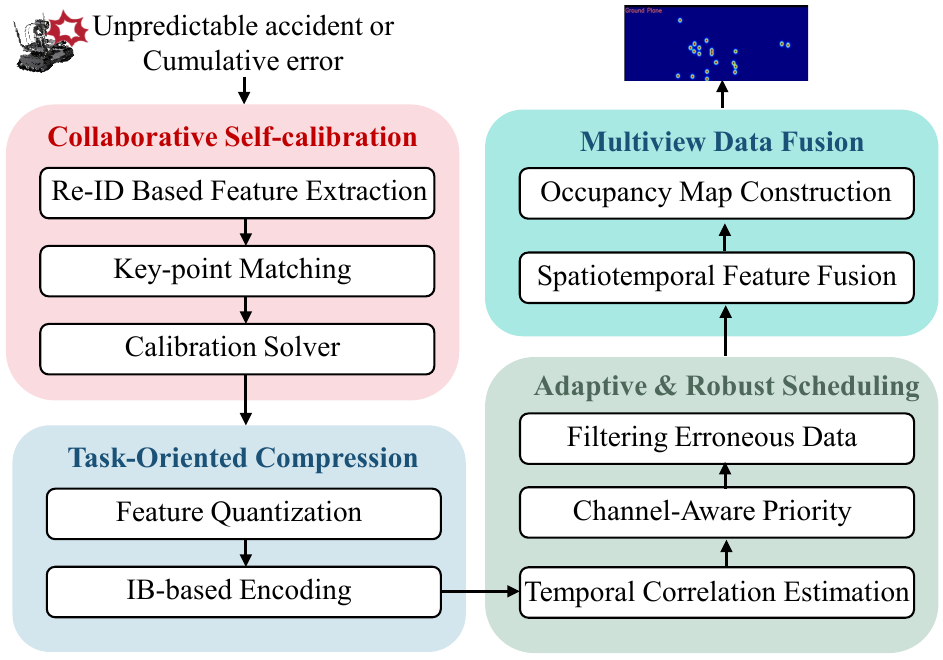}
  \caption{Framework of R-ACP.}
  \label{fig:racp-r-acp-flow}
\end{figure}

This section elaborates R-ACP's design: 1) Collaborative Self-calibration: R-ACP uses Re-ID to share perception data for real-time extrinsic calibration. 2) Task-Oriented Compression: After calibration, visual features are compressed for pedestrian tracking and Re-ID. 3) Adaptive \& Robust Scheduling: Features are further compressed by temporal correlation. Considering the varied packet loss rate, we calculate the channel-aware priorities and filter out erroneous data. 4) Multiview Data Fusion: It generates the occupancy map. The framework of R-ACP is shown in Fig.~\ref{fig:racp-r-acp-flow}.

\subsection{Collaborative Self-calibration}
\label{sec:racp-m-calibration}

This section addresses subproblem \(\mathbf{P}_2\) from Sec.~\ref{sec:racp-problem-formulation}, focusing on minimizing calibration transmission rate while maximizing calibration accuracy through Re-ID based method.
\subsubsection{Comparative Analysis of Various Matching Techniques}

\begin{figure}[t]
  \centering
  \subfigure[Calibration errors using Re-ID.]{
    \includegraphics[width=0.85\textwidth]{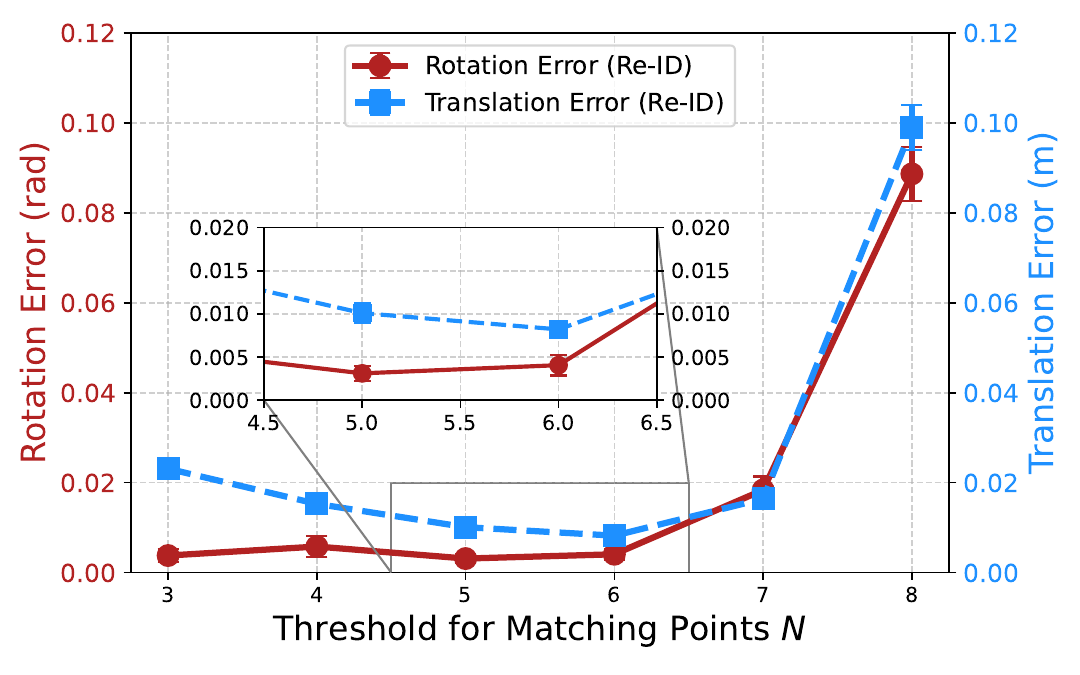}
    \label{fig:racp-reid-errors}
  }
  \hspace{-0.5cm}
  \subfigure[Calibration errors using SIFT.]{
    \includegraphics[width=0.85\textwidth]{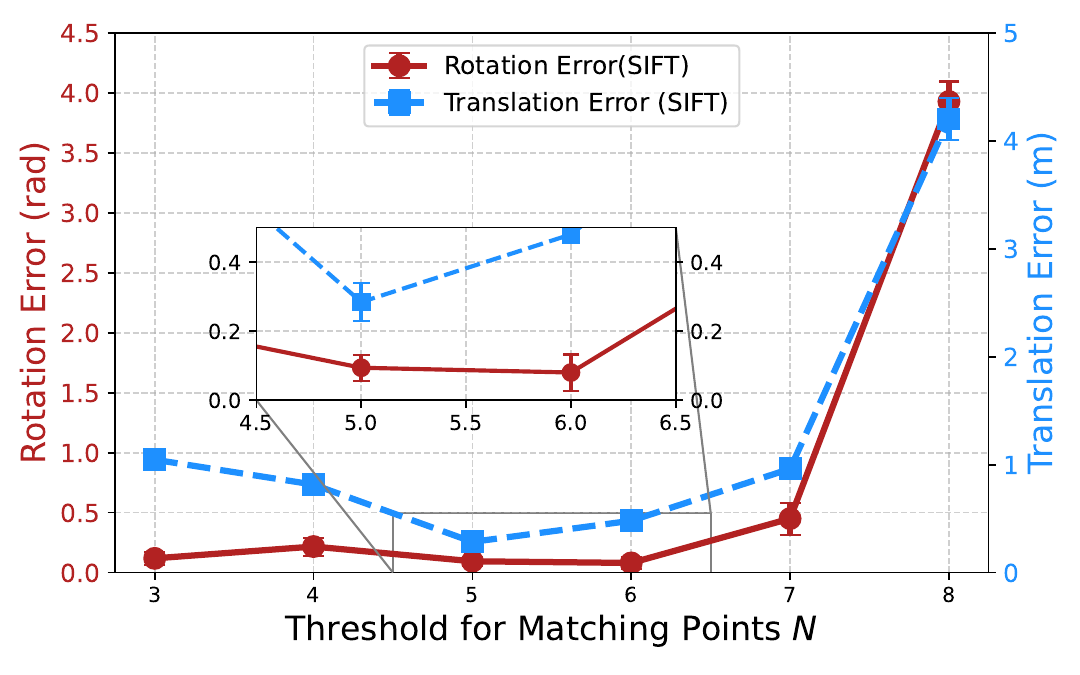}
    \label{fig:racp-sift-errors}
  }
  \caption{Comparison of rotation and translation errors using Re-ID and SIFT methods for different thresholds $N$.}
  \label{fig:racp-rotation-translation-comparison}
\end{figure}

As shown in Fig.~\ref{fig:racp-calibration-flow}, we need to choose a suitable algorithm to obtain the relevant key-points for the calibration solver.
Facial recognition extracts unique features to match individuals across camera views~\cite{du2022elements}. SIFT extracts distinctive, scale- and rotation-invariant key-points suitable for viewpoint matching~\cite{lowe2004distinctive}. Both are common in camera calibration. We compare them with our Re-ID-based approach, evaluating calibration accuracy using the extrinsic error \( e_{\text{extrinsic}} \) between the recalibrated extrinsic matrix \( [\mathbf{R}_{\text{rec}} | \mathbf{t}_{\text{rec}}] \) and the ground truth \( [\mathbf{R}_{\text{gt}} | \mathbf{t}_{\text{gt}}] \) by
$e_{\text{extrinsic}} = \frac{\| [\mathbf{R}_{\text{rec}} | \mathbf{t}_{\text{rec}}] - [\mathbf{R}_{\text{gt}} | \mathbf{t}_{\text{gt}}] \|_F}{\| [\mathbf{R}_{\text{gt}} | \mathbf{t}_{\text{gt}}] \|_F} \times 100\%.$

\begin{figure}[t]
  \centering
  \subfigure[Rotation error vs comm. cost.]{
    \includegraphics[width=0.6\textwidth]{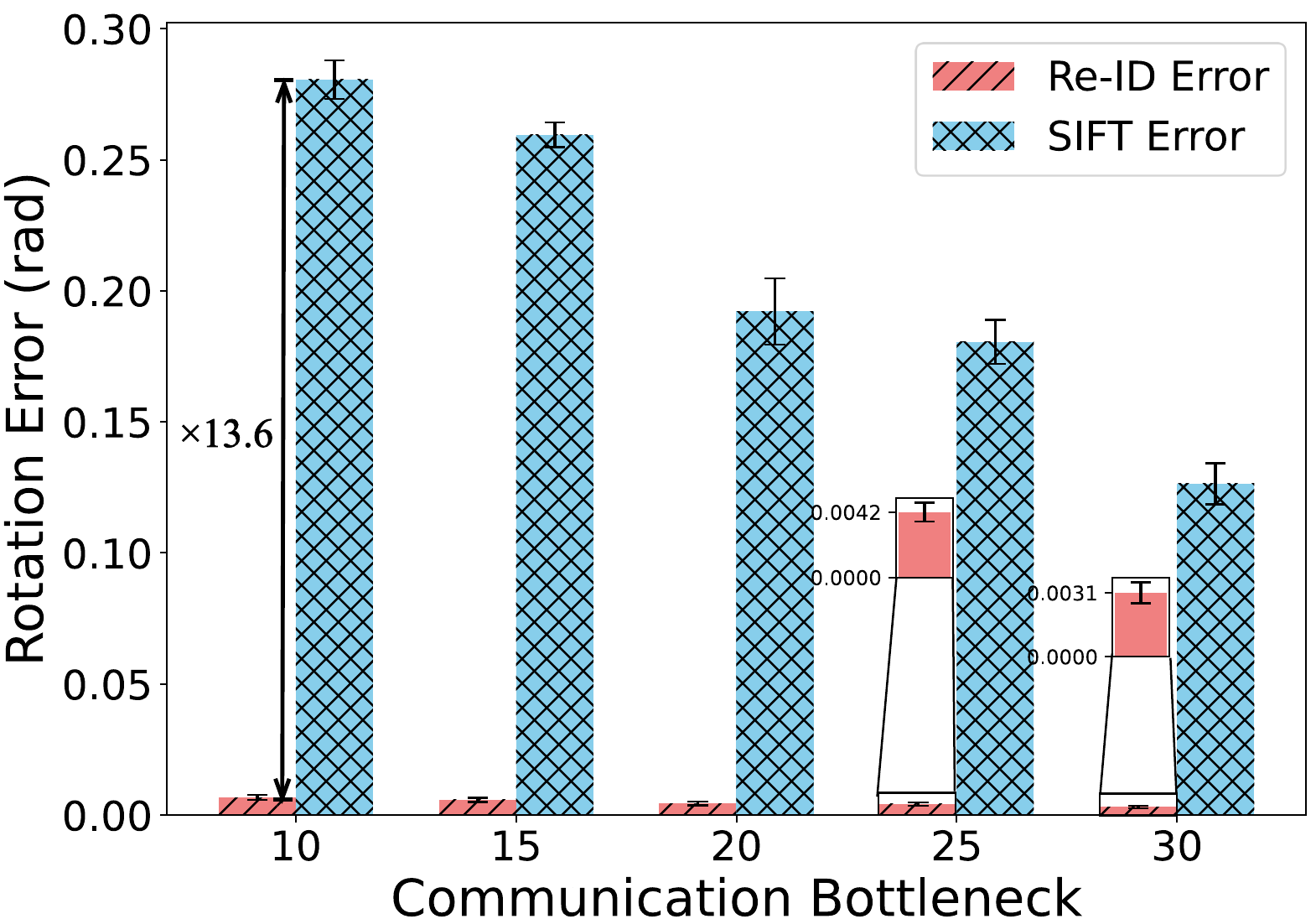}
    \label{fig:racp-rotation-error-vs-cost}
  }
  \hspace{-0.5cm}
  \subfigure[Translation error vs comm. cost.]{
    \includegraphics[width=0.6\textwidth]{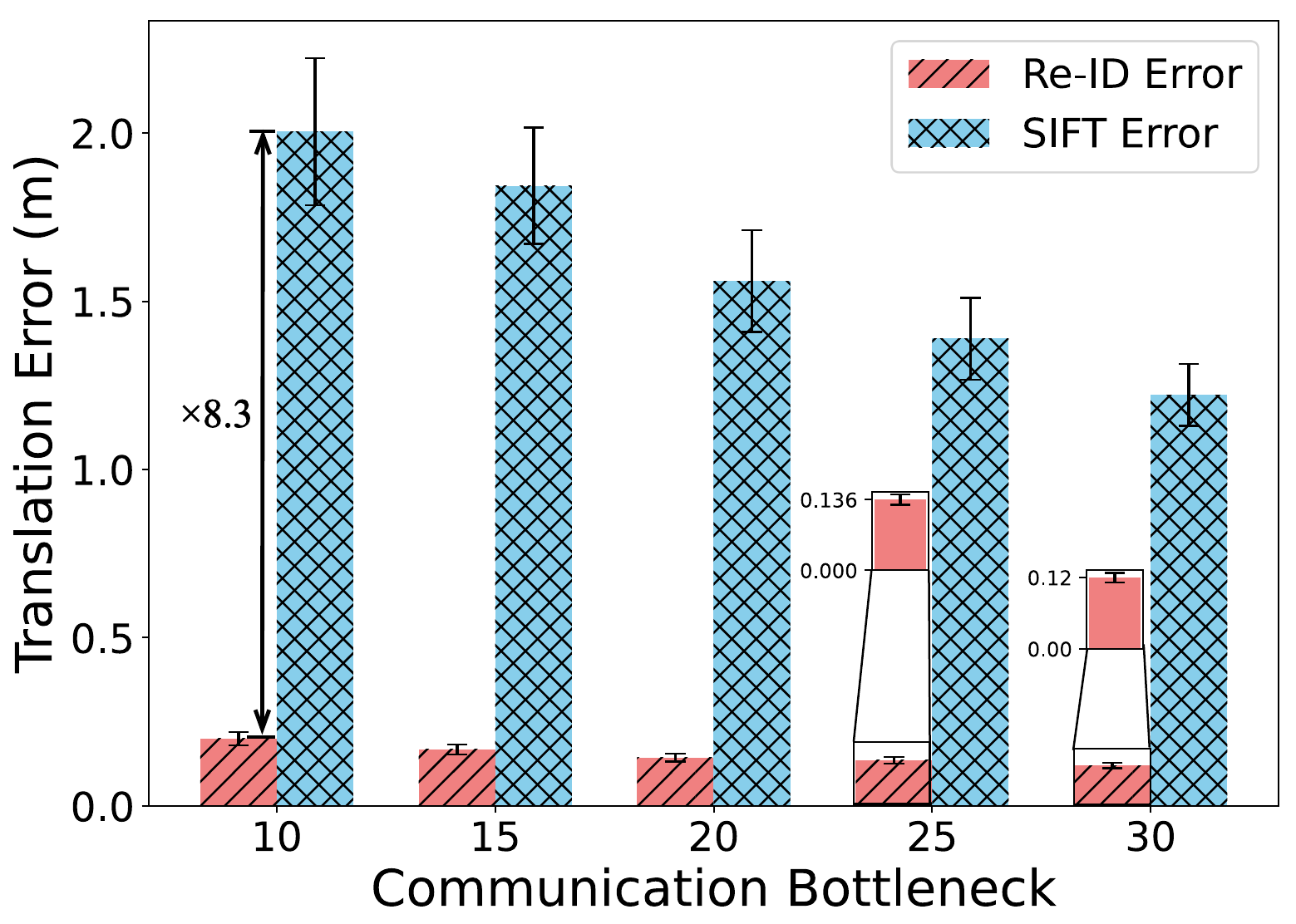}
    \label{fig:racp-translation-error-vs-cost}
  }
  \caption{Calibration accuracy vs communication bottleneck for different errors. Fig.~\ref{fig:racp-rotation-error-vs-cost} shows the rotation error, while \mbox{Fig.~\ref{fig:racp-translation-error-vs-cost}} demonstrates the translation error.}
  \label{fig:racp-calibration-accuracy-vs-communication-bottleneck}
\end{figure}
Experiments show facial recognition performs poorly, with high data transmission (856MB for two matches) and a 24.3\% extrinsic error. SIFT yields more matches but has higher errors (42.5\%). Re-ID, leveraging pedestrian attributes, reduces extrinsic error to under 0.6\%. We evaluate Re-ID and SIFT under varying communication constraints. In Fig.~\ref{fig:racp-calibration-accuracy-vs-communication-bottleneck}, errors decrease as communication constraints ease. Re-ID consistently outperforms SIFT, with rotation error 13.6 times lower and translation error 8.3 times lower. Besides, Fig.~\ref{fig:racp-calibration-accuracy-vs-communication-bottleneck} shows a two-phase trend: error falls sharply while we increase the {number of transmitted matches} and then flattens once {descriptor precision} becomes the limiting factor. Hence, choosing a payload slightly above this knee achieves near-minimal calibration error without wasting bandwidth. Fig.~\ref{fig:racp-rotation-translation-comparison} shows a matching threshold of 5 key-points yields optimal calibration, while incorrect matches reduce performance.

\subsubsection{Feature Extraction and Similarity Matching}
\label{sec:racp-feature-extraction-and-similarity-matching}

To improve the calibration accuracy in \(\mathbf{P}_2\), Re-ID treats pedestrians as key-points. Given bounding boxes \( \mathcal{B}_k = \{b_1, b_2, \dots, b_N\} \) from a pretrained model (YOLOV5~\cite{9780215}), the Re-ID network \( \mathcal{F}(\cdot; \bm{\Theta}) \) extracts feature vectors \( \mathbf{f}_i = \mathcal{F}(b_i; \bm{\Theta}) \in \mathbb{R}^d \). Similarity between features across views \(i\) and \(j\) is computed via Euclidean distance: $d_{\text{sim}}\left(\mathbf{f}_i, \mathbf{f}_j\right) = \| \mathbf{f}_i - \mathbf{f}_j \|_2$. To optimize calibration, distances are ranked, and the top \(N\) matches are selected to minimize matching error:
\begin{equation}
\mathcal{M}_{ij} = \underset{M \subset \mathcal{B}_i \times \mathcal{B}_j}{\mathrm{argmin}} \sum_{(b_i, b_j) \in M} d_{\text{sim}}\left( \mathcal{F}\left(b_i\right), \mathcal{F}\left(b_j\right) \right),
\end{equation}
where $\mathcal{M}_{ij}$ represents key-point matching, focusing on the most similar features to minimize extrinsic error \( e_{\text{extrinsic}} \).

\subsubsection{Quantization and Communication Cost}
\label{sec:racp-quantization}

To reduce calibration rate in \(\mathbf{P}_2\), feature vectors \( \mathbf{f}_i \) are quantized based on channel quality. The communication cost of calibration is $C_{1} = \sum_{i=1}^{N} q_i \cdot d$, where \( q_i \) is the quantization level and \( d \) is dimensionality. Quantization adapts to SNR to meet available capacity \( C_{\text{ava}} \)~\cite{10368103}:
\begin{equation}
q_i = \arg\min_{q_i} \left\{ q_i \cdot d \mid C_{1} \leq C_{\text{ava}} \right\}.
\end{equation}
Higher SNR allows finer quantization; lower SNR uses coarser quantization to reduce overhead. Combining Re-ID and adaptive quantization, we optimize calibration accuracy and rates, efficiently addressing \(\mathbf{P}_2\) in multi-UGV systems.

\subsection{Task-Oriented Compression}
\label{sec:racp-task-oriented-encoding-with-information-bottleneck}
{
The IB principle provides a formal framework for learning a compressed representation of an input variable \(X^{(k)}\) that is maximally informative about a target task variable \(Y^{(k)}\). For each camera, indexed by \(k\), a stochastic encoder, \(p(Z^{(k)}\mid X^{(k)}; \Theta_{\mathrm{enc}}^{(k)})\), is designed to map the high-dimensional input \(X^{(k)}\) to a low-dimensional latent representation \(Z^{(k)}\). Concurrently, a decoder, \(p(Y^{(k)}\mid Z^{(k)}; \Theta_{\mathrm{dec}}^{(k)})\), is designed to perform the downstream task using only this compressed representation. ${\Theta_{\mathrm{enc}}^{(k)}}$ and ${\Theta_{\mathrm{dec}}^{(k)}}$ are the sets of learnable parameters of the stochastic encoder and decoder network for the $k$-th camera\footnote{The low-dimensional latent representation \(Z^{(k)}\) can be implemented with neural networks, and those learnable parameters are the neural network parameters.}, respectively. The trade-off between compression and task performance can be formulated by the IB objective:
\begin{equation}\label{eq:racp-ib-def-k}
\max_{\Theta_{\mathrm{enc}}^{(k)},\Theta_{\mathrm{dec}}^{(k)}} \quad \mathcal{L}_{\mathrm{IB}}^{(k)}
=
I(Z^{(k)};Y^{(k)})
-\lambda\,I(X^{(k)};Z^{(k)}),
\end{equation}
where \(I(Z^{(k)};Y^{(k)})\) is the mutual information between the representation \(Z^{(k)}\) and the task label \(Y^{(k)}\), which quantifies the quality of \(Z^{(k)}\) for the inference task. The term \(I(X^{(k)};Z^{(k)})\) measures the mutual information between the input and the representation, serving as a measure of the bitrate required to transmit \(Z^{(k)}\). The hyperparameter \(\lambda > 0\) is a trade-off coefficient that controls the balance between these two competing objectives. As discussed in Proposition~\ref{proposition:racp-p3-is-ib}, maximizing this objective provides an information-theoretic surrogate for subproblem $\mathbf{P}_3$, capturing the trade-off between the transmission budget and inference performance. For simplicity, a shared coefficient \(\lambda\) is used across all cameras in the implementation.
}

\begin{proposition}
\label{proposition:racp-p3-is-ib}
The Information Bottleneck (IB) problem defined in Eq.~(\ref{eq:racp-ib-def-k}) provides an information-theoretic surrogate for \(\mathbf{P}_3\); specifically, minimizing the communication-related terms is aligned with reducing \(I(X; Z)\), while maximizing inference performance is aligned with increasing \(I(Z; Y)\).
\end{proposition}

\begin{proof}
First, the total delay \(d_{\widehat{k}}^{\text{total}} = d_{\widehat{k}}^T + d_{\widehat{k}}^I\) includes the transmission delay \(d_{\widehat{k}}^T = \frac{D_{\widehat{k}}}{C_{\text{ava}}}\), where \(D_{\widehat{k}}\) is the data packet size and \(C_{\text{ava}}\) is the available channel capacity.
For the stochastic encoder \(p(Z \mid X; \Theta_{\mathrm{enc}})\) defined above, the transmitted packet size satisfies \(D_{\widehat{k}} \gtrsim H(Z)\) under entropy coding, while the mutual information obeys \(I(X;Z)=H(Z)-H(Z\mid X)\le H(Z)\). Hence, reducing the communication cost tends to reduce an upper bound of \(I(X;Z)\). Moreover, since \(\Delta_{\widehat{k}} \ge D_{\widehat{k}}/C_{\text{ava}}\) for fixed available channel capacity \(C_{\text{ava}}\), minimizing the communication-related terms in \(\mathbf{P}_3\) is aligned with reducing \(I(X;Z)\), rather than being exactly equivalent to it.

On the other hand, inference performance depends on how much information \(Z\) retains about \(Y\), quantified by \(I(Z; Y)\). Maximizing inference performance corresponds to maximizing \(I(Z; Y)\).
Therefore, the objective of \(\mathbf{P}_3\) admits an information-theoretic surrogate of the form \(\min \left[ \alpha \cdot I(X; Z) - \beta \cdot I(Z; Y) \right]\), where \(\alpha\) and \(\beta\) are positive constants derived from the weights and coefficients in \(\mathbf{P}_3\), which is consistent with the IB objective in Eq.~(\ref{eq:racp-ib-def-k}). Hence, the IB objective is used here as an information-theoretic surrogate rather than an exact reformulation of \(\mathbf{P}_3\).
\end{proof}

\subsubsection{Variational Approximation for the IB Objective}
\label{sec:racp-variational-approximation-k}

{Directly optimizing the IB objective in Eq.~\eqref{eq:racp-ib-def-k} is intractable, as computing mutual information requires knowledge of the underlying data distributions \(p(Y^{(k)}\mid Z^{(k)})\) and \(p(Z^{(k)})\), which are unknown. To overcome this challenge, variational inference is employed, introducing tractable parameterized distributions that approximate the true, unknown distributions.

Specifically, a variational approximation for the decoder is introduced, denoted as \(q(Y^{(k)}\mid Z^{(k)}; \Theta_{d}^{(k)})\), where $\Theta_{d}^{(k)}$ denotes the associated learnable parameters. To handle the compression term, which is related to the entropy of \(Z^{(k)}\), an auxiliary latent code \(V^{(k)}\) (often considered as side-information) is introduced to define a factorized variational joint distribution:
\[
q(Z^{(k)},V^{(k)}; \Theta_{\mathrm{con}}^{(k)},\Theta_{l}^{(k)})
=\;q(Z^{(k)}\mid V^{(k)}; \Theta_{\mathrm{con}}^{(k)})\,
q(V^{(k)}; \Theta_{l}^{(k)}),
\]
where \(q(\cdot; \Theta_{\mathrm{con}}^{(k)})\) and \(q(\cdot; \Theta_{l}^{(k)})\) are additional variational distributions. ${\Theta_{\mathrm{con}}^{(k)}}$ denotes the learnable parameters of the conditional variational distribution $q(Z^{(k)}|V^{(k)}; \Theta_{\mathrm{con}}^{(k)})$. Besides, ${\Theta_{l}^{(k)}}$ represents the learnable parameters of the marginal variational distribution $q(V^{(k)}; \Theta_{l}^{(k)})$. Using these approximations, a tractable lower bound for \(I(Z^{(k)};Y^{(k)})\) and an upper bound for \(I(X^{(k)};Z^{(k)})\) can be derived~\cite{fang2025ton,fang2024pib}.

\paragraph{Lower Bound for \({I(Z^{(k)};Y^{(k)})}\)}
To create a computable objective, \(I(Z^{(k)};Y^{(k)})\) is replaced with its variational lower bound. The derivation begins with the definition of mutual information, introduces the variational decoder \(q(Y^{(k)}\mid Z^{(k)}; \Theta_{d}^{(k)})\), and leverages the non-negativity of the Kullback-Leibler (KL) divergence.
\begin{small}
\begin{align*}
I(Z^{(k)};Y^{(k)})
&=\:
\mathbb{E}_{p}
\Bigl[
    \log p(Y^{(k)}\mid Z^{(k)})
    -\log p(Y^{(k)})
\Bigr]  \\[2pt]
&=\:
\mathbb{E}_{p}
\Bigl[
    \log q(Y^{(k)}\mid Z^{(k)}; \Theta_d^{(k)})
    -\log p(Y^{(k)})
\Bigr]  \\[-1pt]
&\quad
+\,
\mathbb{E}_{p(Z^{(k)})}
D_{\mathrm{KL}}\bigl(
     p(Y^{(k)}\mid Z^{(k)})
     \,\Vert\,
     q(Y^{(k)}\mid Z^{(k)}; \Theta_d^{(k)})
\bigr)  \\[4pt]
&\ge\:
\mathbb{E}_{p}
\bigl[
    \log q(Y^{(k)}\mid Z^{(k)}; \Theta_d^{(k)})
\bigr]
\;+\;
H(Y^{(k)}),
\end{align*}
\end{small}
where $\mathbb{E}_{p}[\cdot]$ is an abbreviation of $\mathbb{E}_{p(Y^{(k)},Z^{(k)})}[\cdot]$. The second line is an exact identity, and the inequality in the third line holds because the KL divergence term is always non-negative. This yields the final variational lower bound:
\begin{equation}\begin{aligned}\label{eq:racp-zy-lower-bound-k}
I(Z^{(k)};Y^{(k)})
\;\ge\;
\mathbb{E}_{p}\bigl[\log q(Y^{(k)}\mid Z^{(k)}; \Theta_{d}^{(k)})\bigr]
\;+\;H(Y^{(k)}).
\end{aligned}
\end{equation}

\paragraph{Upper Bound for \({I(X^{(k)};Z^{(k)})}\)}
Similarly, \(I(X^{(k)};Z^{(k)})\) is replaced with a tractable variational upper bound. The derivation starts from the property \(I(X^{(k)};Z^{(k)}) \le H(Z^{(k)})\), where \( H(Z^{(k)}) \) is the entropy of the compressed feature \( Z^{(k)} \). To refine this upper bound, we incorporate latent variables \( V^{(k)} \) as side information to encode the quantized features. Thus, we obtain \(H(Z^{(k)}) \le H(Z^{(k)},V^{(k)})\). The joint entropy is then bounded using the factorized variational distribution $H(Z^{(k)},V^{(k)})
\le
-\mathbb{E}_{p(Z^{(k)},V^{(k)})}
\Bigl[\log q(Z^{(k)}\mid V^{(k)}; \Theta_{\mathrm{con}}^{(k)})
+\log q(V^{(k)}; \Theta_{l}^{(k)})\Bigr].$
This inequality follows from the non-negativity of the KL-divergence between the true joint distribution \(p(Z^{(k)},V^{(k)})\) and its variational approximation. Combining these steps gives the final variational upper bound:
\begin{equation}
\begin{aligned}\label{eq:racp-xz-upper-bound-k}
I(X^{(k)};Z^{(k)})
\;\le\;
&\mathbb{E}_{p(Z^{(k)},V^{(k)})}
\Bigl[
-\log q(Z^{(k)}\mid V^{(k)}; \Theta_{\mathrm{con}}^{(k)})\\
&-\log q(V^{(k)}; \Theta_{l}^{(k)})
\Bigr].
\end{aligned}
\end{equation}
}

{
\subsubsection{Objective Function}
\label{sec:racp-objective-function}
The final objective function is constructed to optimize the IB objective by leveraging its tractable variational bounds. Maximizing the IB objective in \eqref{eq:racp-ib-def-k} is achieved by maximizing its variational lower bound, which is equivalent to minimizing its negative. After substituting the bounds from \eqref{eq:racp-zy-lower-bound-k} and \eqref{eq:racp-xz-upper-bound-k} and omitting the constant term \(H(Y^{(k)})\), the total loss function $\mathcal{L}_{1}$ is formulated as the sum over all $K$ cameras:
\begin{equation}
\begin{aligned}\label{eq:racp-l1}
\mathcal{L}_{1} =& \sum_{k=1}^{K} \Biggl( \underbrace{-\mathbb{E}\bigl[\log q(Y^{(k)}\mid Z^{(k)}; \Theta_{d}^{(k)})\bigr]}_{\mathrm{The}\ \mathrm{upper} \ \mathrm{bound} \ \mathrm{of} \ -I\left( Z^{(k)};Y^{(k)} \right)}\\
&+ \lambda \underbrace{\mathbb{E}\Bigl[ -\log q(Z^{(k)}\mid V^{(k)}; \Theta_{\mathrm{con}}^{(k)}) - \log q(V^{(k)}; \Theta_{l}^{(k)}) \Bigr]}_{\mathrm{The} \ \mathrm{upper} \ \mathrm{bound} \ \mathrm{of} \ I\left( X^{(k)};Z^{(k)} \right)} \Biggr).
\end{aligned}
\end{equation}
The minimization of $\mathcal{L}_{1}$ jointly optimizes the system by encouraging two behaviors:
1) The first term (a negative log-likelihood) ensures that the representation \(Z^{(k)}\) is predictive of the task variable \(Y^{(k)}\).
2) The second term (a variational bound on the information rate) regularizes the model, forcing \(Z^{(k)}\) to be compact.
}

\subsection{Adaptive and Robust Streaming Scheduling}
\label{sec:racp-rate-control}

In this section, we develop an adaptive streaming scheduling framework to efficiently manage dynamic packet loss rates in multi-view environments. We first reduce temporal redundancy by estimating correlations across multiple frames and then implement a prioritization strategy for robust feature transmission under varying packet loss conditions.

\subsubsection{Correlation Estimation by Multiple Frames}

To optimize the transmission efficiency, we leverage the temporal dependencies between consecutive frames. The feature representation at time \( t \), denoted by \( \hat{z}_t^{(k)} \), is estimated using the preceding frames as side information. This estimation is modeled by the variational distribution \( q(\hat{z}_t^{(k)} | \hat{z}_{t-1}^{(k)}, \dots, \hat{z}_{t-\tau}^{(k)}; {\Theta}_p^{(k)}) \), where \( {\Theta}_p^{(k)} \) represents the parameters of the network in the $k$th UGV.

We assume that this conditional distribution follows a Gaussian distribution, which can be given by \( q(\hat{z}_t^{(k)} | \hat{z}_{t-1}^{(k)}, \dots, \hat{z}_{t-\tau}^{(k)}; {\Theta}_p^{(k)}) = \mathcal{N}(\mu_t^{(k)}, \sigma_t^{(k)}) \ast \mathcal{U} \). Besides, \( \mu_t^{(k)} \) and \( \sigma_t^{(k)} \) are the predicted mean and variance, respectively, and \( \mathcal{U} \) models the quantization noise added during transmission. By exploiting temporal correlations across frames, this model reduces the entropy of \( \hat{z}_t^{(k)} \), thereby minimizing the required transmission bitrate. To further reduce communication overhead, we align the predicted distribution \( q(\hat{z}_t^{(k)} | \hat{z}_{t-1}^{(k)}, \dots, \hat{z}_{t-\tau}^{(k)}; {\Theta}_p^{(k)}) \) with the true conditional distribution \( p(\hat{z}_t^{(k)} | \hat{z}_{t-1}^{(k)}, \dots, \hat{z}_{t-\tau}^{(k)}) \) by minimizing the KL-divergence between them. The loss function is given by:

\begin{small}
\begin{equation*}
\begin{aligned}\label{eq:racp-l2}
\mathcal{L}_{2} = \sum_{k=1}^{K}\sum_{t=1}^{N} \left( p(\hat{z}_t^{(k)} | \hat{z}_{t-1}^{(k)}, \dots, \hat{z}_{t-\tau}^{(k)}) \log \frac{p(\hat{z}_t^{(k)} | \hat{z}_{t-1}^{(k)}, \dots, \hat{z}_{t-\tau}^{(k)})}{q(\hat{z}_t^{(k)} | \hat{z}_{t-1}^{(k)}, \dots, \hat{z}_{t-\tau}^{(k)}; {\Theta}_p^{(k)})} \right),
\end{aligned}
\end{equation*}
\end{small}
which quantifies the KL divergence between the true distribution and the variational approximation. By minimizing this divergence, we exploit the temporal redundancy, thereby reducing the amount of data that needs to be transmitted.

\subsubsection{Robust Multi-View Fusion under Dynamic Packet Loss}

In multi-UGV sensing systems, fluctuating communication capacity leads to unpredictable packet loss, dropping critical data and harming inference accuracy. We propose a robust multi-view fusion method that adapts to dynamic packet loss by prioritizing important features and assigning potential losses to lower-priority data. Firstly, we compute the priority of each feature map using average pooling. For feature maps \( \hat{z}_{t}^{(k)} \) from camera \( k \) at time \( t \), the priority \( p_{t}^{(k)} \) is calculated as:
\begin{equation}
    p_{t}^{(k)} = \frac{1}{C H W} \sum_{c=1}^C \sum_{h=1}^H \sum_{w=1}^W \hat{z}_{t,c,h,w}^{(k)},
\end{equation}
where \( \hat{z}_{t,c,h,w}^{(k)} \) represents the element value of \( \hat{z}_{t}^{(k)} \) at time $t$, channel \( c \), height \( h \), and width \( w \). Besides, \( C \), \( H \), and \( W \) are the dimensions of the feature map, and \( \hat{z}_{t}^{(k)} \) has dimensions \( T \times C \times H \times W \). Higher average values \( p_{t}^{(k)} \) indicate more important features. Based on the dynamic packet loss rate, we allocate potential losses to features with the lowest priorities. We sort the feature maps \( \hat{z}_{t}^{(k)} \) by their priorities \( p_{t}^{(k)} \) and assign a mask \( m_{t}^{(k)} \in \{0,1\} \), where \( m_{t}^{(k)} = 1 \) if the feature is likely to be received (higher priority) and \( m_{t}^{(k)} = 0 \) otherwise. The masked features are then defined as $\tilde{z}_{t}^{(k)} = m_{t}^{(k)} \hat{z}_{t}^{(k)}$, where \( \tilde{z}_{t}^{(k)} \) represents the masked feature map corresponding to \( \hat{z}_{t}^{(k)} \). The fusion function \( \mathcal{G} \) incorporates both the masked features \( \tilde{z}_{t}^{(k)} \) and the masks \( m_{t}^{(k)} \), allowing the network to adjust for missing data due to packet loss. The fusion is formulated as:
\begin{equation}
    \hat{y}_t = \mathcal{G}\left( \left\{ \tilde{z}_{t}^{(k)},\ m_{t}^{(k)} \right\}_{k=1}^{K};\ {\Theta_r} \right),
\end{equation}
where \( {\Theta_r} \) represents the fusion parameters, and \( \hat{y}_t \) is the fused output (occupancy map) at time \( t \). Since our goal is to minimize the inference error while accounting for dynamic packet loss rates, the total loss function integrates inference accuracy and a penalty for losing important features:
\begin{equation}
    \mathcal{L}_3 = \mathbb{E} \left[ \sum_{t=1}^{N} d\left( y_t, \hat{y}_t \right) \right] + \alpha_d \sum_{t=1}^{N} \sum_{k=1}^{K} \left( 1 - m_{t}^{(k)} \right),
\end{equation}
where \( y_t \) is the ground truth at time \( t \), \( d(\cdot) \) measures inference error, and the second term penalizes the loss of important features. The weight \( \alpha_d \) balances robustness and accuracy. Therefore, the total loss is given by:
\begin{equation}
    \mathcal{L} = \mathcal{L}_1 + \alpha_2 \mathcal{L}_2 + \alpha_3 \mathcal{L}_3,
\end{equation}
where \( \mathcal{L}_1 \) and \( \mathcal{L}_2 \) are other loss terms related to bitrate minimization and inference accuracy, and \( \alpha_2 \) and \( \alpha_3 \) are weights for balancing these components.

\section{Performance Evaluation}
\label{sec:Performance Evaluation}

\begin{figure}[htbp]
  \centering
  \includegraphics[width=0.90\textwidth]{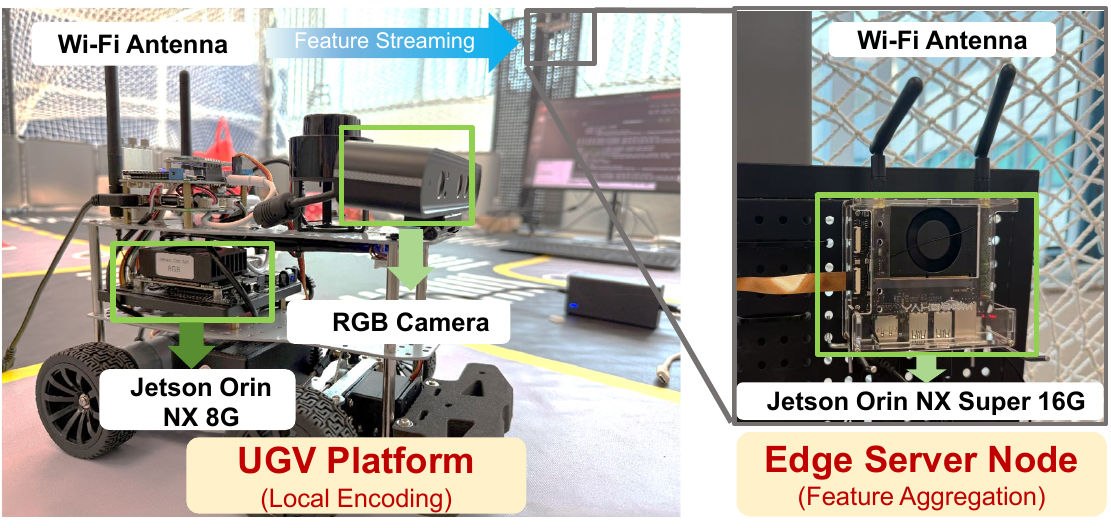}
  \caption{{\color{black}Our algorithm is deployed on a UGV-edge server platform. The UGV node captures RGB images and performs local encoding, transmitting features via Wi-Fi to the edge server node for aggregation and further processing.}}
  \label{fig:hardware_platform}
  \vspace{-3mm}
\end{figure}

\begin{figure}[htbp]
  \centering
  \subfigure[Error vs.\ \protect$\Delta _{{{k}}}^{\text{Ca}}$\protect\ for 10kb.]{
    \includegraphics[width=0.60\textwidth]{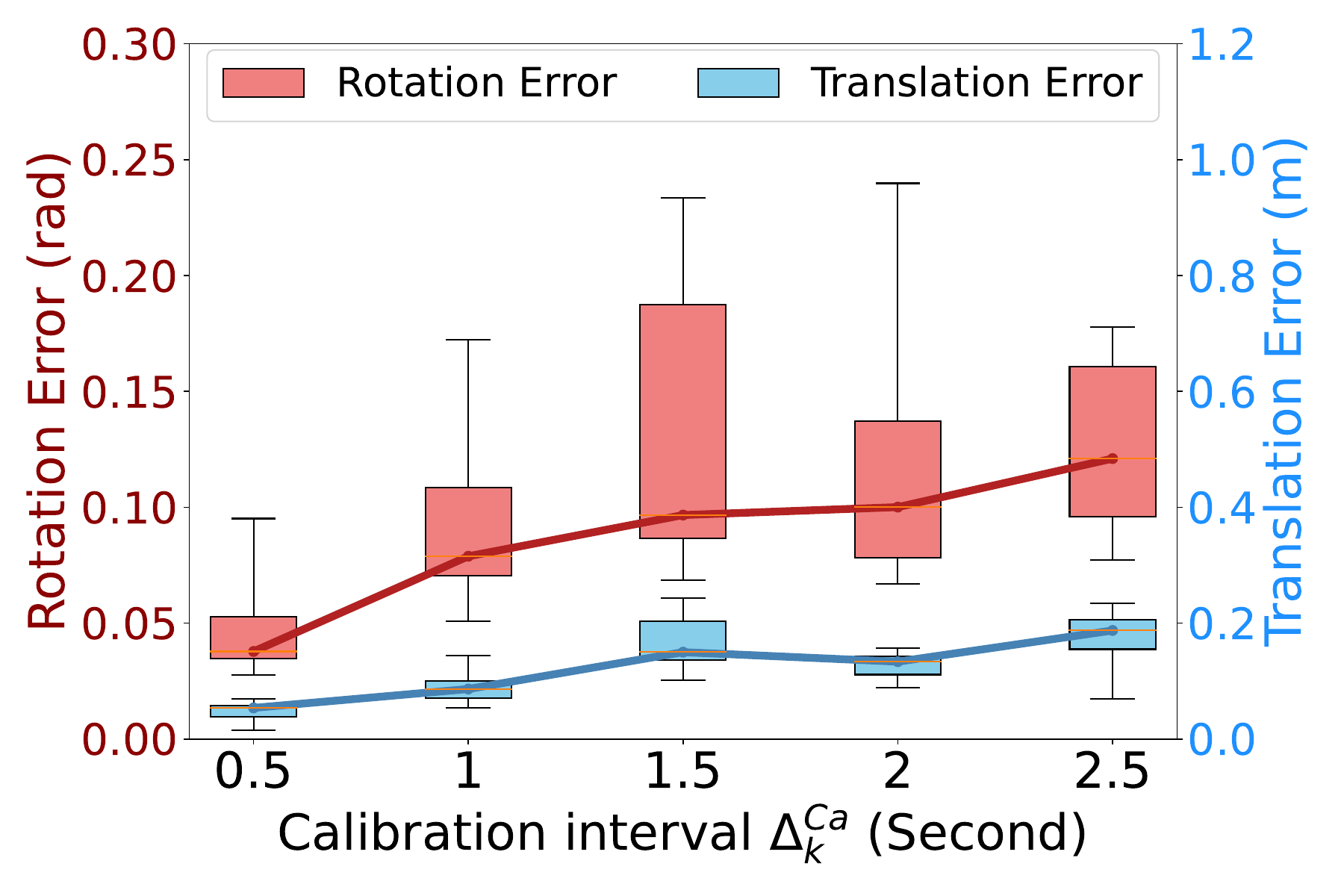}\label{fig:error_10kb}
  }
  \hspace{-0.5cm}  
  \subfigure[Error vs.\ \protect$\Delta _{{{k}}}^{\text{Ca}}$\protect\ for 30kb.]{
    \includegraphics[width=0.60\textwidth]{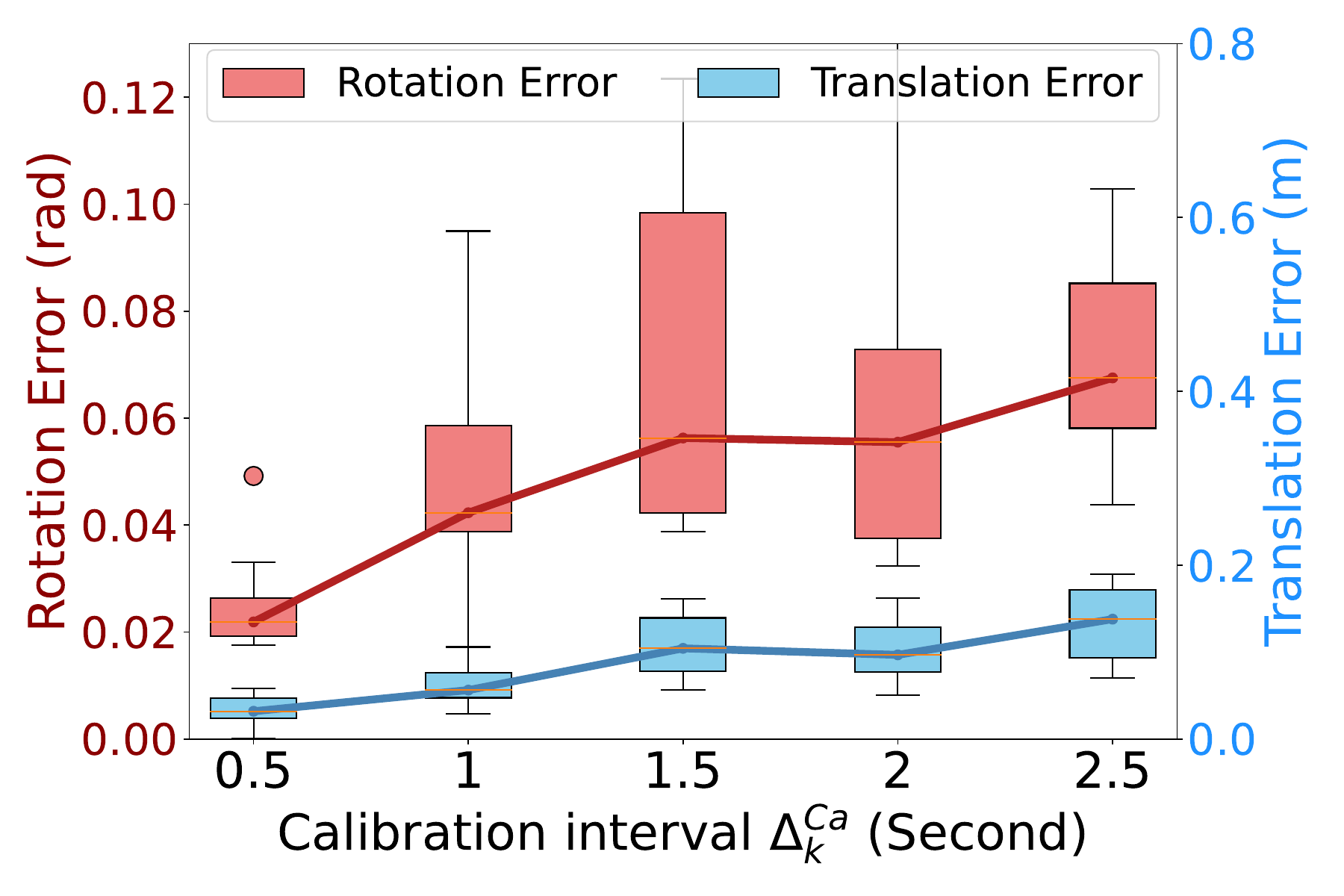}\label{fig:error_30kb}
  }
  \caption{Error vs.\ calibration interval \protect$\Delta _{{{k}}}^{\text{Ca}}$\protect\ for different data sizes.}
  \label{fig:error_comparison}
  \vspace{-3mm}
\end{figure}

\begin{table}[t]
\centering
\caption{Latency of Re-ID calibration pipeline on the UGV platform with Nvidia Jetson unit.}
\label{tab:latency_analysis}
\renewcommand{\arraystretch}{1.2}
\begin{tabular}{|c|c|c|}
\hline
\textbf{Operation} & \textbf{Description} & \textbf{Latency} \\
\hline
Pedestrian Detection & YOLOv5s inference & $10\pm2$ ms \\
\hline
Feature Extraction & OSNet-x1.0  & $60\pm15$ ms\\
\hline
Feature Matching & Euclidean distance matching & $3\pm1$ ms\\
\hline
\textbf{Total Latency} & Detection + Extraction + Matching & ${73\pm18}$ ms\\
\hline
\end{tabular}
\end{table}

\begin{figure}[htbp]
  \centering
  \subfigure[Rotation Error vs. MODA.]{
    \includegraphics[width=0.60\textwidth]{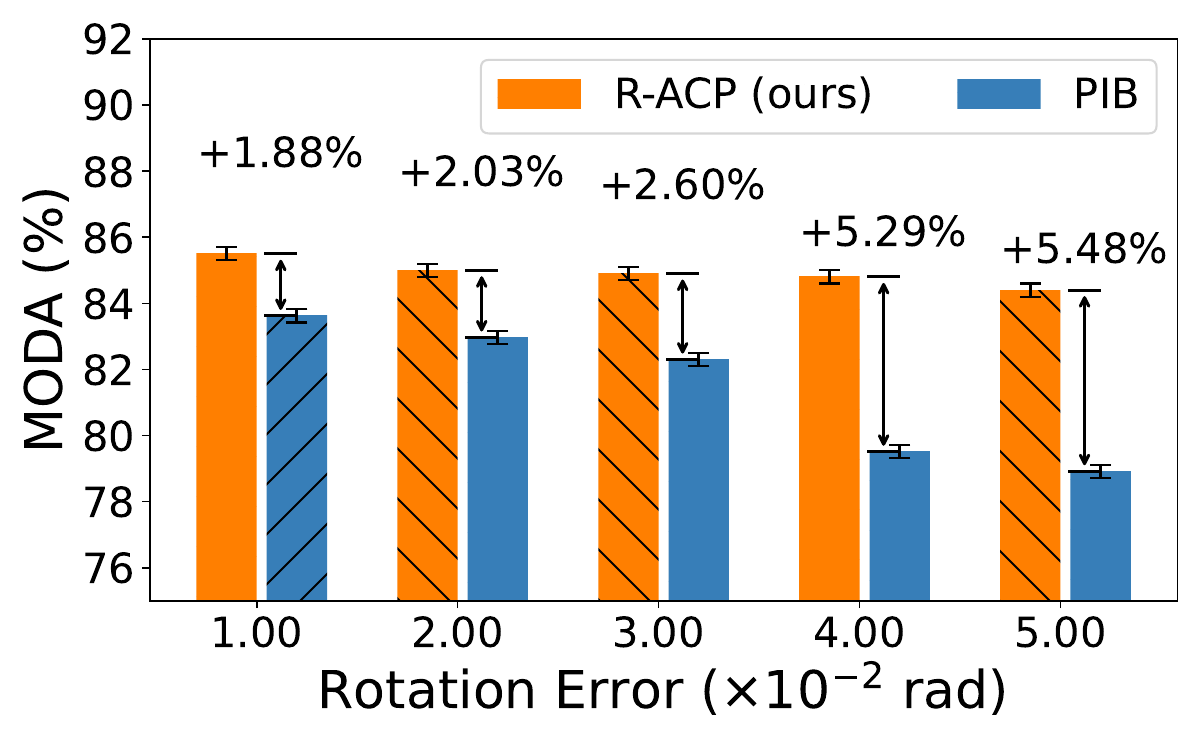}
    \label{fig:rotation_error_moda}
  }
  \hspace{-0.5cm}  
  \subfigure[Translation Error vs. MODA.]{
    \includegraphics[width=0.60\textwidth]{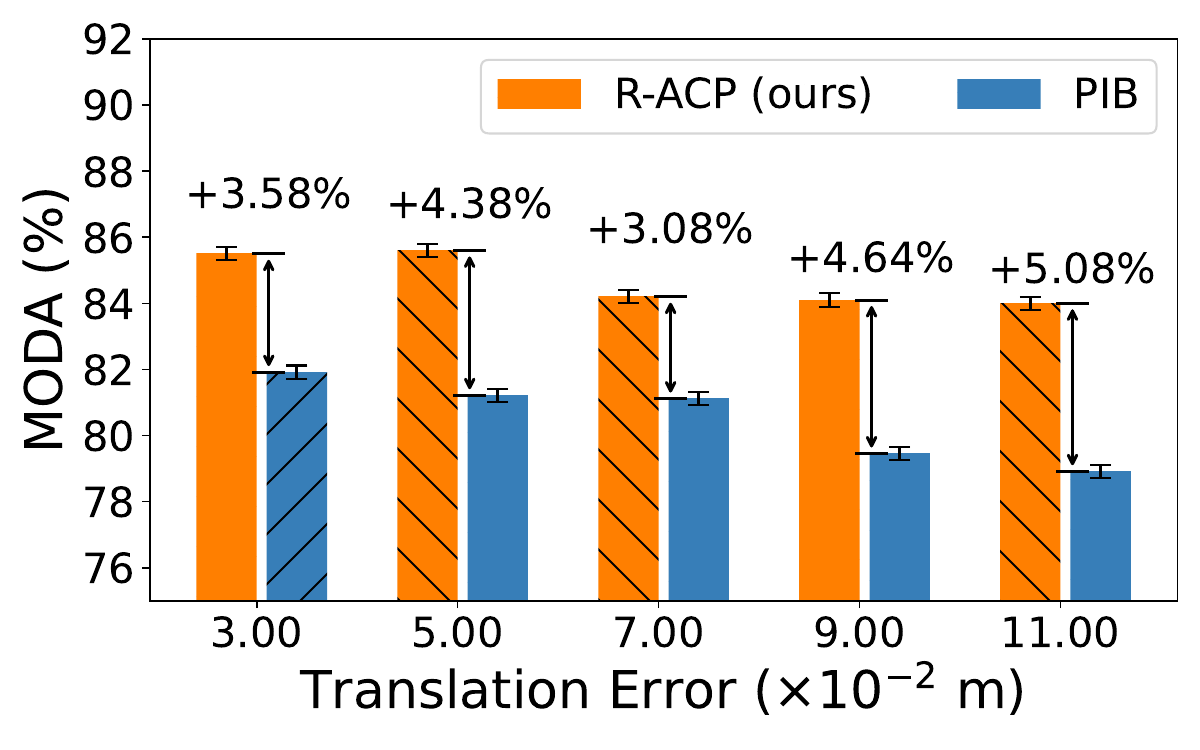}
    \label{fig:translation_error_moda}
  }
  \caption{Comparison of MODA performance with respect to rotation and translation errors.}
  \label{fig:moda_error_comparison}
  \vspace{-3mm}
\end{figure}

\begin{figure}[htbp]
  \centering
  \subfigure[Cameras 0-3.]{
    \includegraphics[width=0.60\textwidth]{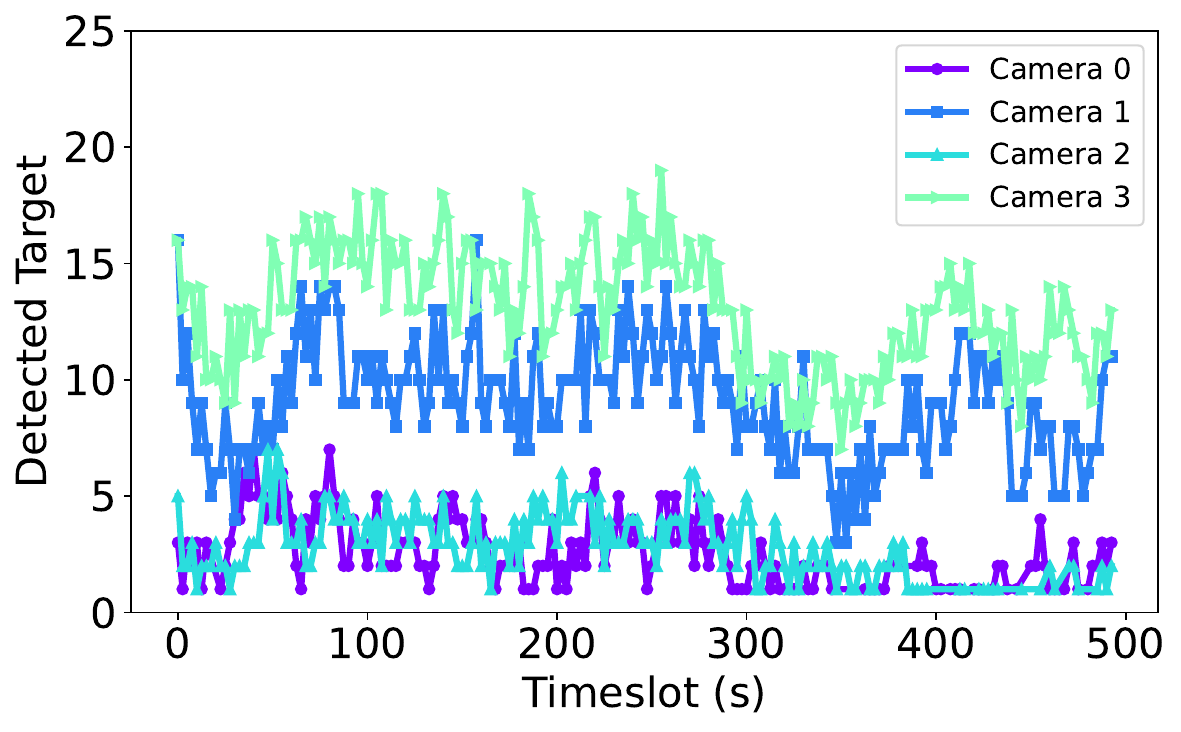}\label{fig:detected_targets_camera_0_1_2_3}
  }
  \hspace{-0.5cm}  
  \subfigure[Cameras 4-6.]{
    \includegraphics[width=0.60\textwidth]{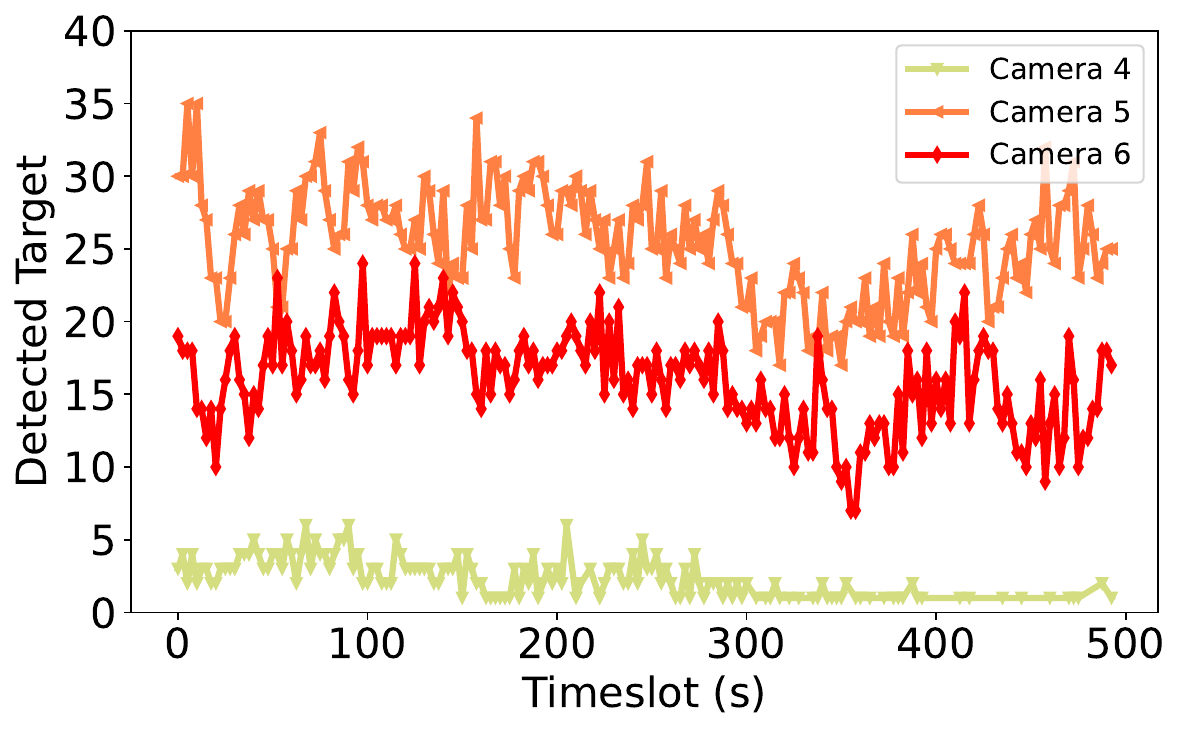}\label{fig:detected_targets_camera_4_5_6}
  }
  \caption{Detected targets over time for different cameras.}
  \label{fig:detected_targets_comparison}
  \vspace{-3mm}
\end{figure}

\begin{figure}[htbp]
  \centering
  \includegraphics[width=0.90\textwidth]{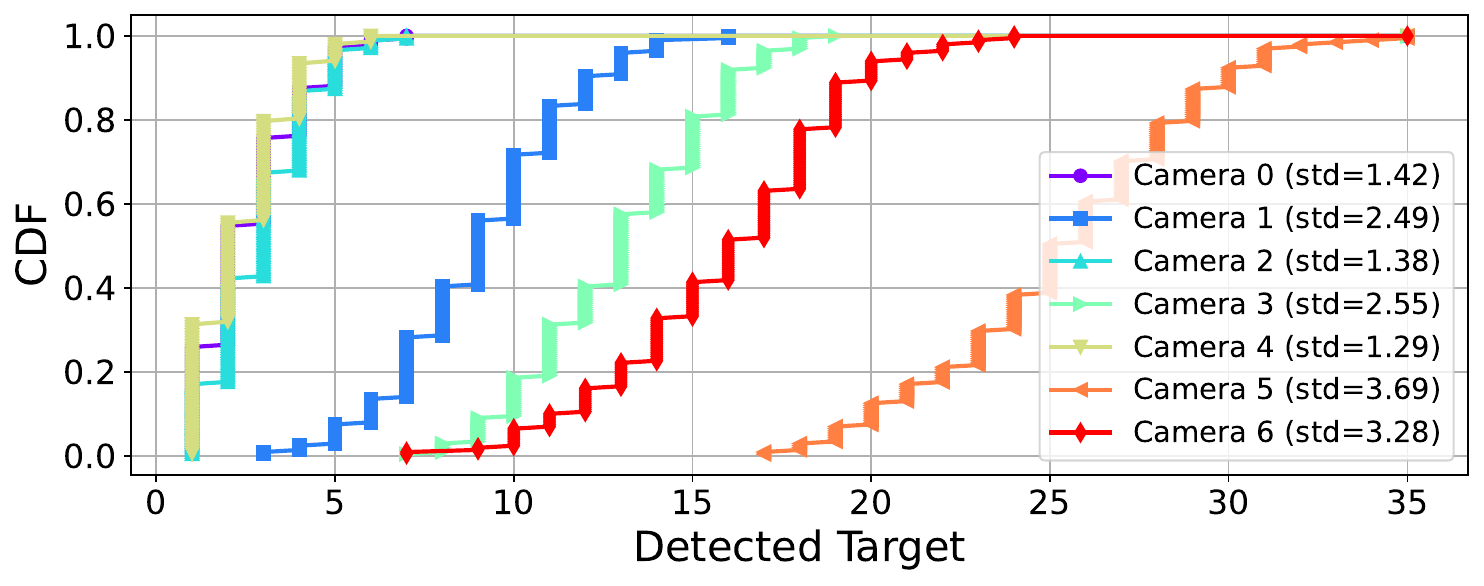}
  \caption{Cumulative distribution function (CDF) of detected targets per camera.}
  \label{fig:cdf_detected_target_per_camera}
  \vspace{-3mm}
\end{figure}

\begin{figure}[htbp]
  \centering
  \subfigure[Camera 2]{
    \includegraphics[width=0.45\textwidth]{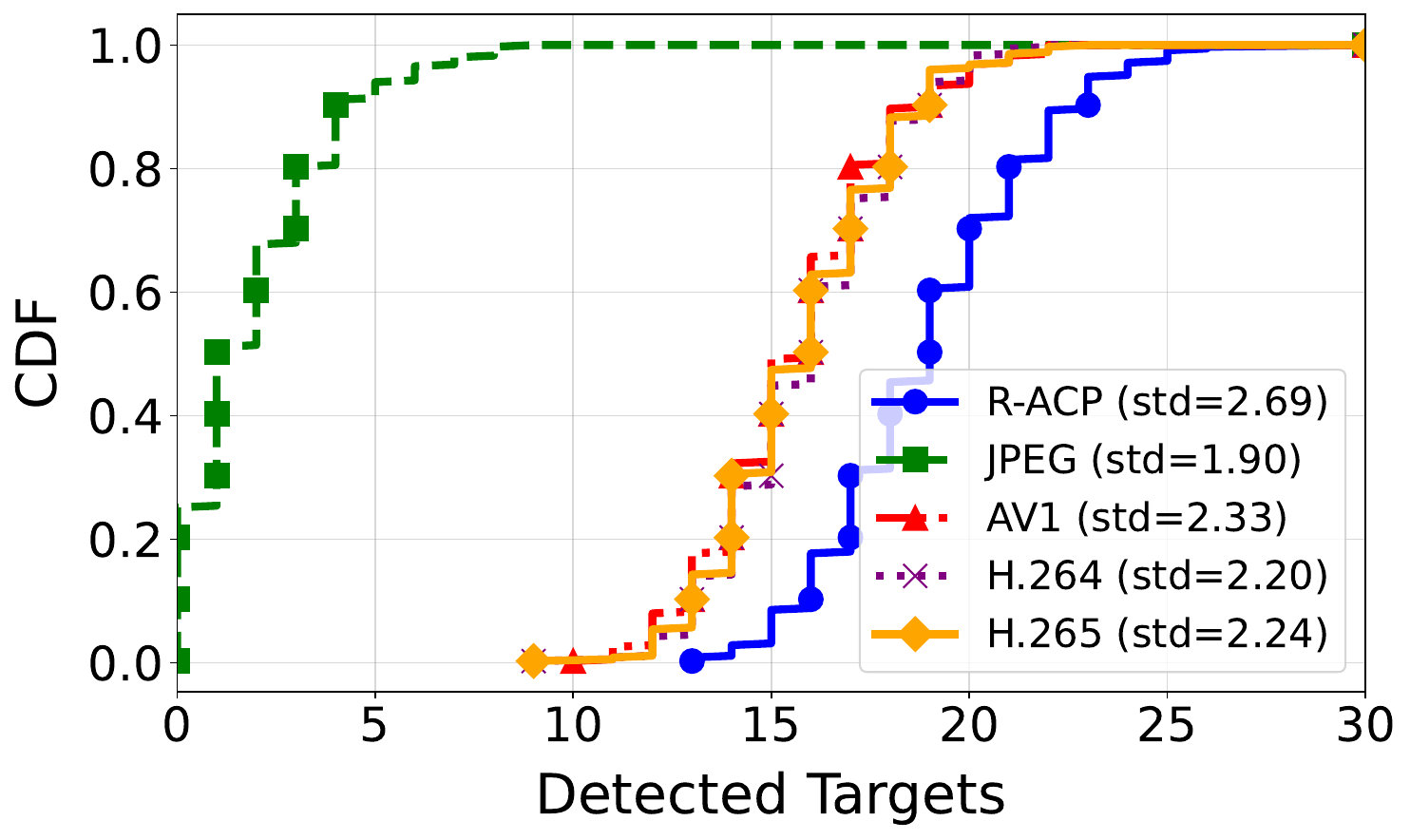}
    \label{fig:cdf_c2}
  }
  \hspace{-0.3cm}
  \subfigure[Camera 5]{
    \includegraphics[width=0.45\textwidth]{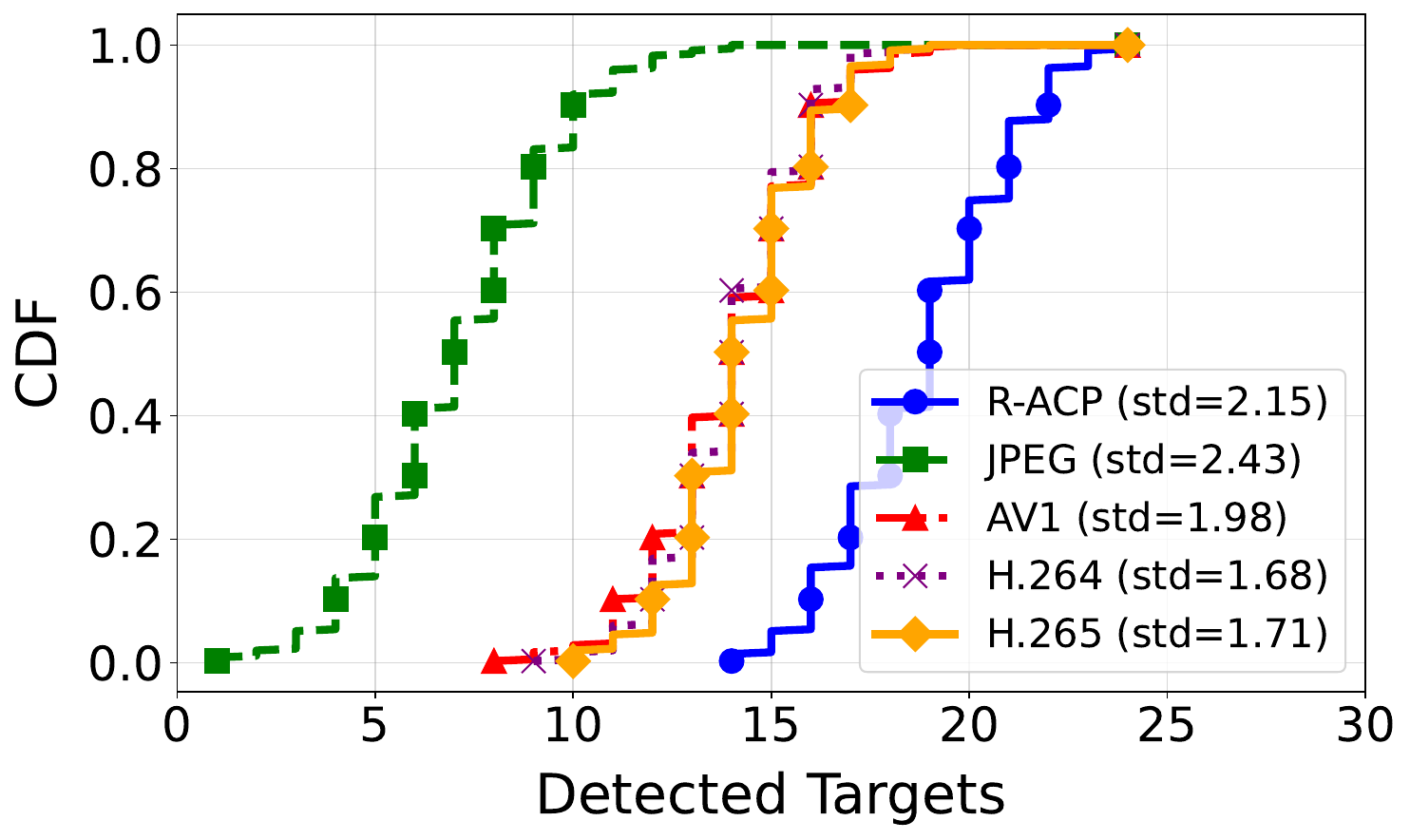}
    \label{fig:cdf_c5}
  }
  \vspace{-3mm}
  
  \subfigure[Camera 6]{
    \includegraphics[width=0.45\textwidth]{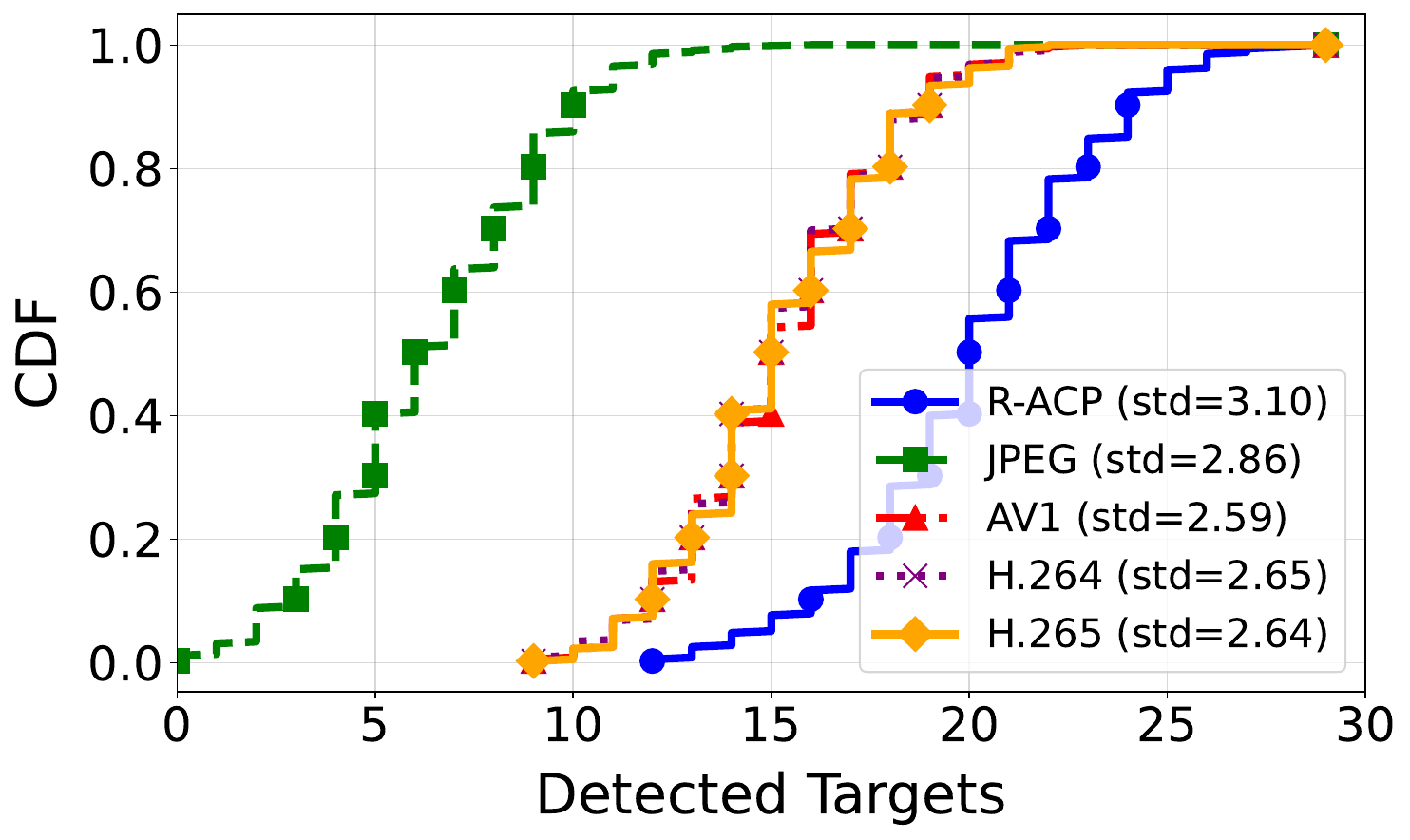}
    \label{fig:cdf_c6}
  }
  \hspace{-0.3cm}
  \subfigure[Camera 7]{
    \includegraphics[width=0.45\textwidth]{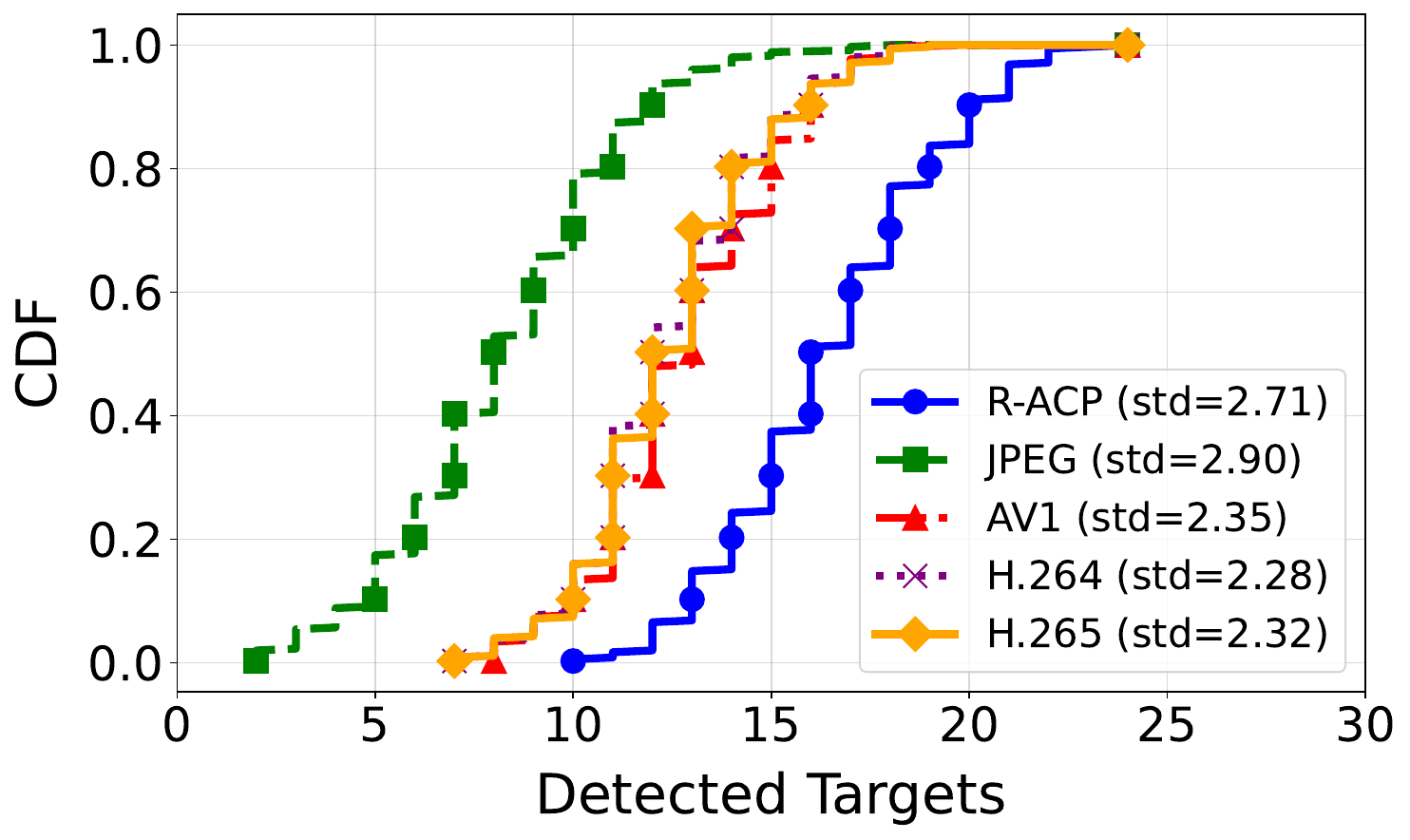}
    \label{fig:cdf_c7}
  }
  \caption{{\color{black}CDF of detected targets under different compression methods for cameras 2, 5, 6, and 7.}}
  \label{fig:cdf_all_cams}
  \vspace{-3mm}
\end{figure}

\subsection{Simulation Setup}
We set up simulations to evaluate our R-ACP framework, aimed at predicting pedestrian occupancy in urban settings using multiple cameras. These simulations replicate a city environment with variables like signal frequency and device density affecting the outcomes. We simulate a communication system operating at a 2.4 GHz frequency with path loss exponent of 3.5, and an 8 dB shadowing deviation to model wireless conditions. To assess congestion levels, devices emitting 0.1 Watts interfere at densities of 10 to 100 per 100 square meters. The bandwidth is set to 2 MHz. We use the \textit{Wildtrack} dataset from EPFL, featuring high-resolution images from seven cameras capturing pedestrian movements in a public area\cite{chavdarova2018wildtrack}. Each camera provides 400 frames at 2 frames per second, totaling over 40,000 bounding boxes for more than 300 pedestrians. In our simulations, the positions of these cameras correspond to the positions of UGVs. {\color{black}Moreover, we also evaluate the R-ACP framework in our hardware platform. As shown in Fig.~\ref{fig:hardware_platform}, the platform consists of a UGV node equipped with an RGB camera and a Jetson Orin NX 8G module for local feature encoding. The extracted features are transmitted over Wi-Fi to an edge server node with a Jetson Orin NX Super 16G for feature aggregation and inference. This setup enables efficient multi-agent collaborative perception under communication constraints.}

The primary metric of inference performance is MODA, which assesses the system’s ability to accurately detect pedestrians based on missed and false detections. We also examine the rate-performance tradeoff to understand how communication overhead affects calibration and multi-view perception. For comparative analysis, we consider five baselines, including video coding and image coding, as follows. 
\begin{itemize}
    \item \textbf{PIB}\cite{fang2025ton}:  A collaborative perception framework that enhances detection accuracy and reduces communication costs by prioritizing and transmitting only useful features.
    \item \textbf{JPEG}\cite{wallace1992jpeg}: A widely used image compression standard employing lossy compression algorithms to reduce image data size, commonly used to decrease communication load in networked camera systems.
    \item \textbf{H.264}\cite{H264}: Known as Advanced Video Coding (AVC) or MPEG-4 Part 10, the standard that significantly enhances video compression efficiency, allowing high-quality video transmission at lower bit rates.
    \item \textbf{H.265}\cite{bossen2012hevc}: Also known as High Efficiency Video Coding (HEVC), the standard that offers up to 50\% better data compression than its predecessor H.264 (MPEG-4 Part 10), while maintaining the same video quality.
    \item \textbf{AV1}\cite{han2021technical}: AOMedia Video 1 (AV1), an open, royalty-free video coding format developed by the Alliance for Open Media (AOMedia), and designed to succeed VP9 with improved compression efficiency.
\end{itemize}

\FloatBarrier  

In Fig. \ref{fig:error_10kb}, the effect of varying calibration intervals \( \Delta _{\mathrm{AoPT}}^{\mathrm{ca}} \) on rotation and translation errors under a 10KB key-point feature constraint is shown. As the calibration interval increases, both errors rise. Similarly, Fig. \ref{fig:error_30kb} shows error trends for a 30KB key-point feature size, where increasing \( \Delta _{\mathrm{AoPT}}^{\mathrm{ca}} \) also results in higher errors. Comparing the two figures, a larger communication bottleneck (30KB) yields more granular features and significantly improves calibration accuracy compared to the smaller 10KB bottleneck. {\color{black}As shown in Table \ref{tab:latency_analysis}, our numerical results show that the average per-frame latency is approximately $73\pm18$ ms when processing frames with detected pedestrians. Specifically, pedestrian detection consumes $10\pm2$ ms, total feature extraction takes $60\pm15$ ms, and feature matching adds $3\pm1$ ms overhead. These results demonstrate that our Re-ID module is capable of operating at approximately $14$ frames per second (FPS) on the Jetson Orin, even without aggressive optimization (e.g., TensorRT or quantization). Therefore, the proposed method remains feasible for real-time deployment in dynamic edge environments.}

In Fig. \ref{fig:rotation_error_moda}, the relationship between rotation error and MODA is presented, showing that as rotation error increases, the accuracy of multi-UGV collaborative perception improves. R-ACP achieves up to 5.48\% better MODA than the PIB baseline for the highest rotation error. Similarly, Fig. \ref{fig:translation_error_moda} shows that larger translation errors result in higher MODA scores, with R-ACP outperforming PIB by up to 5.08\%. Both figures indicate that R-ACP maintains superior calibration and perception accuracy under larger errors, enhancing collaborative multi-UGV perception.

In Fig. \ref{fig:detected_targets_comparison}, the detected target counts are plotted over time for different cameras. In Fig. \ref{fig:detected_targets_camera_0_1_2_3}, cameras 0 to 3 detect a moderate number of targets, with cameras 2 and 3 identifying significantly more targets than others. Fig. \ref{fig:detected_targets_camera_4_5_6} shows that cameras 4, 5, and 6 detect a higher number of targets overall, respectively, with camera 5 detecting the most, followed by camera 6. These variations highlight that UGVs equipped with cameras and with more detected targets, such as UGVs 3, 5, and 6, have a higher priority in calculating AoPT. Fig. \ref{fig:cdf_detected_target_per_camera} shows the cumulative distribution function (CDF) of detected targets across 500 time slots for each camera employing H.265 compression. The results indicate considerable variations in the number of detected targets across UGVs, with UGVs 5 and 6 capturing the most targets within their FOVs, further confirming their higher priority in terms of data timeliness when computing AoPT. {\color{black}Under a constrained channel condition of 30KB/s, as shown in Fig.~\ref{fig:cdf_all_cams}, R-ACP consistently yields higher detection rates than traditional codecs.
This suggests that R-ACP is better suited for preserving occupancy-critical visual information in bandwidth-limited edge deployments.}

\FloatBarrier  

\begin{figure*}[t]
  \centering
  \subfigure[Perception result from \textbf{FOV 1}.]{
    \includegraphics[width=0.48\textwidth]{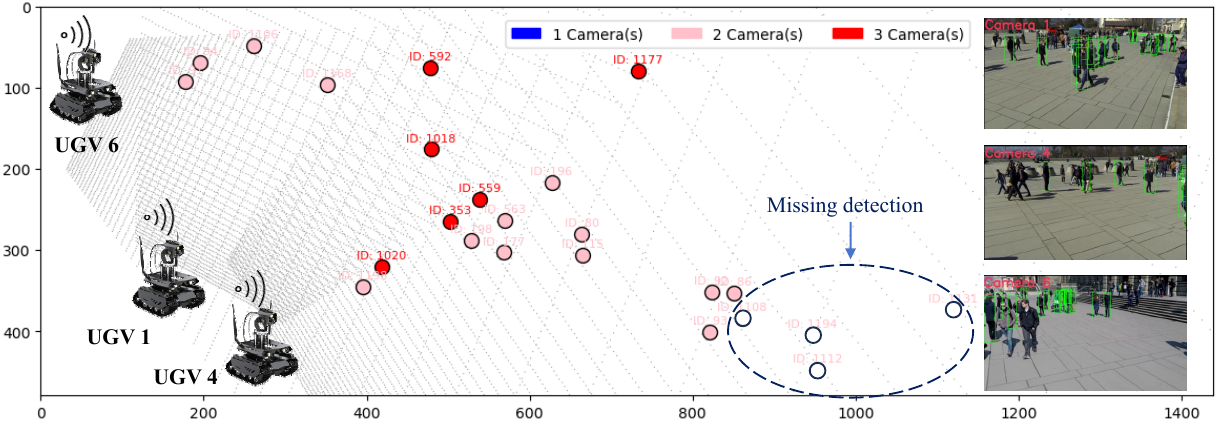}
    \label{fig:roi_1}
  }
  \hspace{-0.2cm}  
  \subfigure[Perception result from \textbf{FOV 2}.]{
    \includegraphics[width=0.48\textwidth]{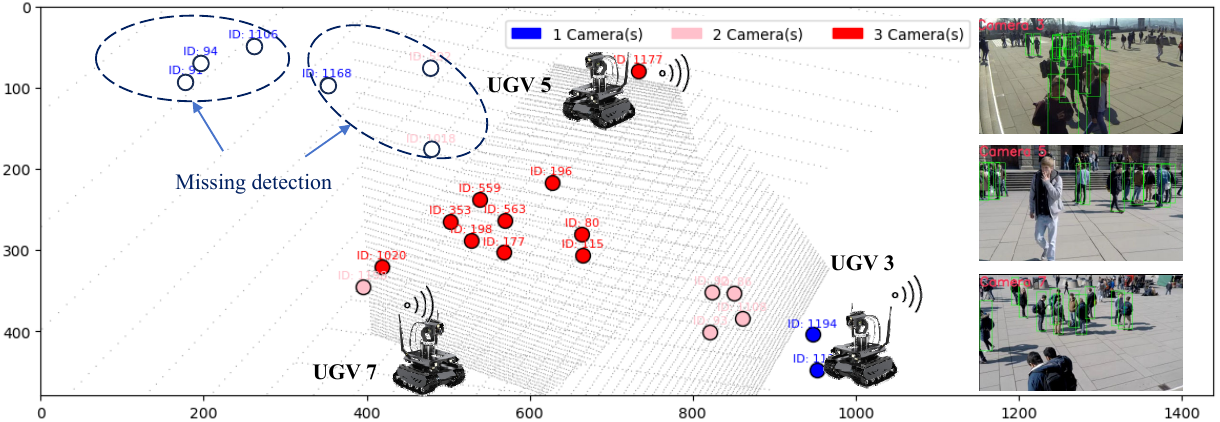}
    \label{fig:roi_2}
  }
  \subfigure[Perception result from \textbf{FOV 3}.]{
    \includegraphics[width=0.48\textwidth]{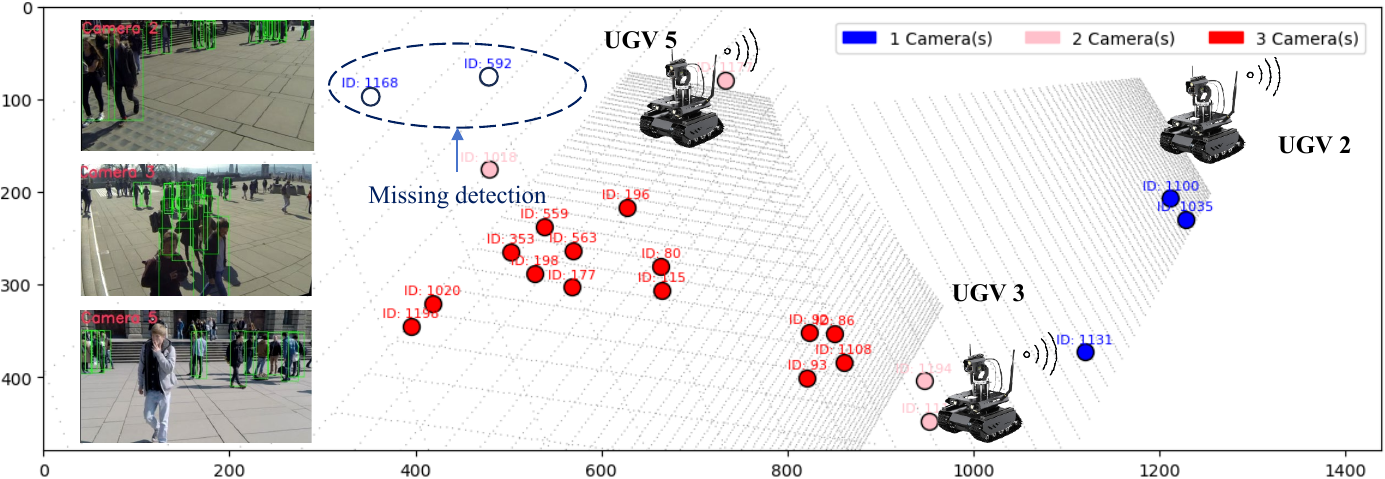}
    \label{fig:roi_3}
  }
  \hspace{-0.2cm}  
  \subfigure[Perception result from \textbf{all UGV cameras}.]{
    \includegraphics[width=0.48\textwidth]{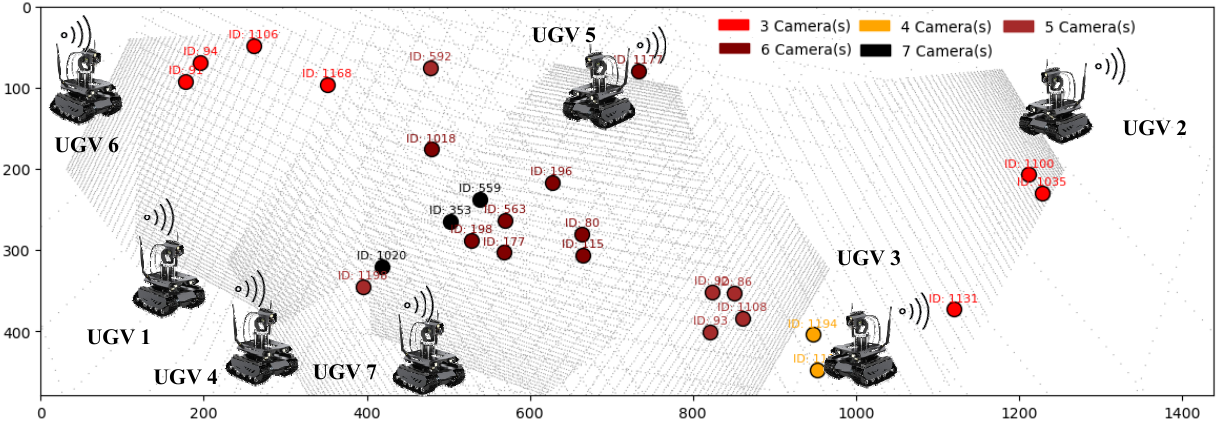}
    \label{fig:roi_all}
  }
  \caption{Comparison of perception results from different FOVs using all UGV cameras. Figs. \ref{fig:roi_1} to \ref{fig:roi_3} show the results for individual FOVs, while Fig. \ref{fig:roi_all} shows the result from using all UGV cameras collaboratively.}
  \label{fig:roi_comparison}
  \vspace{-3mm}
\end{figure*}

Fig. \ref{fig:roi_comparison} visualizes the results of collaborative perception by multiple UGVs within a 12m×36m area, represented as a 480×1440 grid with a resolution of 2.5 cm\(^2\). In this experimental setup, seven wireless edge cameras work together to perceive the area, and contour lines are used to represent the perception range of each camera. The denser the contour lines, the closer the target is to the camera, which correlates with higher perception accuracy. The comparison between individual FOVs in Figs. \ref{fig:roi_1}, \ref{fig:roi_2}, and \ref{fig:roi_3} illustrates the variability in pedestrian detection when only one or a few UGVs contribute to perception. In these figures, certain areas show missing detections due to limited coverage, with only one or two cameras detecting some targets. In contrast, Fig. \ref{fig:roi_all} demonstrates the advantage of using all UGVs collaboratively, covering a larger FOV and significantly reducing missed detections. Pedestrians are detected more accurately and with better resolution when multiple cameras provide complementary perspectives, leading to improved overall system performance. Additionally, the perception accuracy depends on the proximity of the cameras to the targets, as indicated by the density of the contour lines. The closer a target is to the cameras, the higher the resolution and accuracy of its detection, emphasizing the importance of strategic UGV positioning and multi-UGV collaboration for real-time monitoring tasks.

\begin{figure}[htbp]
  \centering
  \subfigure[Detected targets across FOVs.]{
    \includegraphics[width=0.60\textwidth]{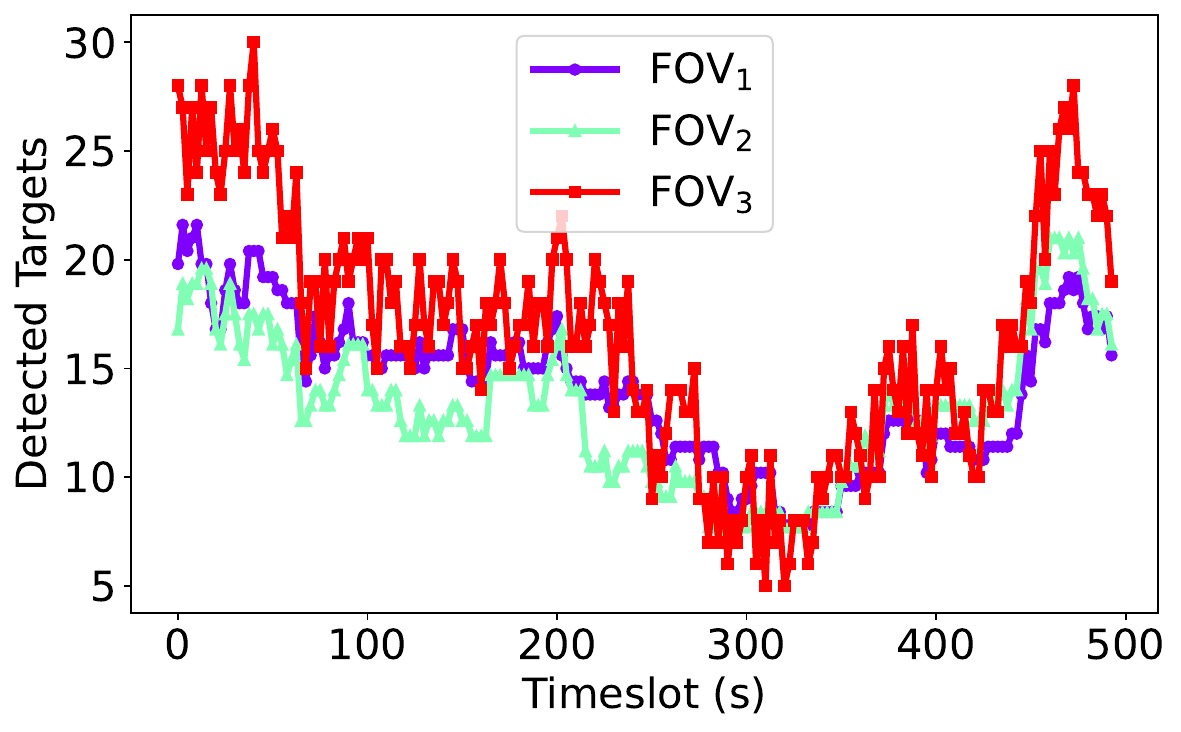}
    \label{fig:detected_targets}
  }
  \hspace{-0.5cm}  
  \subfigure[AoPT across FOVs.]{
    \includegraphics[width=0.60\textwidth]{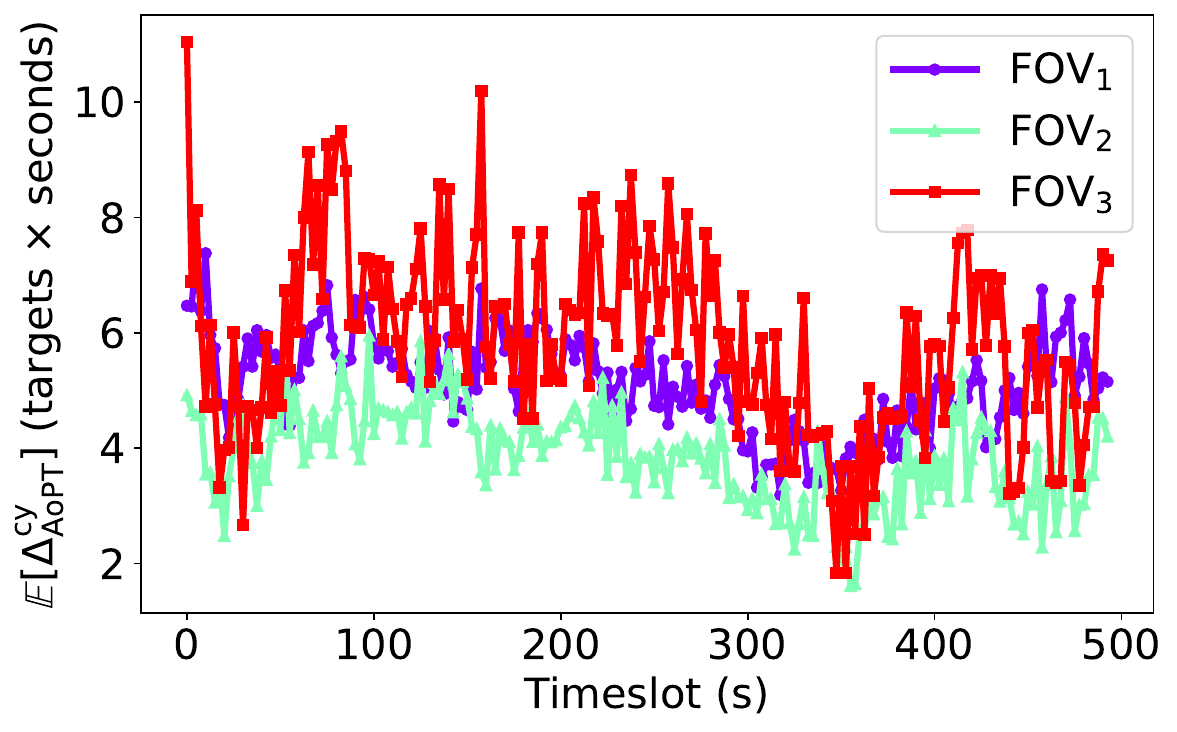}
    \label{fig:aopt_fovs}
  }
  \caption{Comparison of detected targets and AoPT for different FOVs over time. Fig. \ref{fig:detected_targets} shows the detected targets for FOVs 1-3, while Fig. \ref{fig:aopt_fovs} illustrates the AoPT values.}
  \label{fig:fov_comparison}
  \vspace{-3mm}
\end{figure}

\begin{table}[t]
    \centering
    \caption{Impact of varying FOVs and communication costs on AoPT and collaborative perception accuracy.}
    \begin{tabular}{@{}>{\centering\arraybackslash}p{2.5cm} >{\centering\arraybackslash}p{2.8cm} >{\centering\arraybackslash}p{3.3cm} >{\centering\arraybackslash}p{3.0cm}@{}}
        \toprule
        \textbf{FOV Num.} & \textbf{Comm. Cost} & \textbf{AoPT (Target $\times$ s)} & \textbf{MODA (\%)} \\ 
        \midrule
        \textbf{FOV 1} & 15.36 KB & 6.53±0.64  & 63.15 \\
        \textbf{FOV 1} & 18.69 KB & 8.13±1.02  & 64.90 \\
        \midrule
        \textbf{FOV 2} & 14.81 KB & 7.14±0.95 & 52.34\\
        \textbf{FOV 2} & 18.69 KB & 8.01±1.04 & 56.49 \\
        \midrule
        \textbf{FOV 3} & 15.47 KB & 6.91±0.86 & 66.46 \\
        \textbf{FOV 3} & 18.73 KB & 8.31±1.26 & 67.09 \\     
        \midrule
        \textbf{FOVs 1-3} & 17.07 KB & 9.27±1.15 & 84.14 \\
        \textbf{FOVs 1-3} & 26.62 KB & 10.13±1.40 & 85.86 \\       
        \bottomrule
    \end{tabular}
    \label{tab:fusion_camera}
    \vspace{-3mm}
\end{table}

Table \ref{tab:fusion_camera} illustrates the impact of different FOVs and communication costs on AoPT and collaborative perception accuracy. As communication costs increase, the amount of feature data transmitted between UGVs rises, leading to more accurate target detection and higher numbers of detected targets. Consequently, both AoPT and MODA values improve, highlighting that the network should allocate more resources to UGVs associated with these FOVs to enhance the timeliness and precision of perception data. The table also demonstrates that different FOVs capture varying numbers of targets, which suggests that optimizing resource distribution should prioritize nodes with higher AoPT values to maximize system performance. Additionally, when data from multiple FOVs is combined, the system achieves its highest MODA scores, but this also leads to increased communication costs and higher AoPT values. This indicates that while multi-FOV collaboration improves overall perception accuracy, it also necessitates a careful balance of resource allocations to manage the increased communication demands efficiently.

\FloatBarrier  

Fig. \ref{fig:fov_comparison} illustrates the dynamic variations in detected targets and AoPT across different FOVs over time. In Fig. \ref{fig:detected_targets}, we observe the fluctuation of the detected target counts in FOVs 1, 2, and 3 as targets move within and out of the cameras' fields of view. Fig. \ref{fig:aopt_fovs} shows the corresponding AoPT values, where higher detected target counts result in increased AoPT, indicating the system’s need for more channel resources to maintain data timeliness. Since the targets are continuously moving, both the number of detected targets and AoPT are dynamic over time. As the communication constraint and camera sampling interval remain fixed, the larger the number of detected targets, the greater the AoPT becomes, indicating that the system will require more resources to ensure timely transmission. This illustrates the relationship between the dynamic nature of target movement and the system’s resource allocation strategy for maintaining efficient data timeliness.

\begin{figure}[htbp]
  \centering
  \subfigure[AoPT vs. Comm. Bottleneck.]{
    \includegraphics[width=0.60\textwidth]{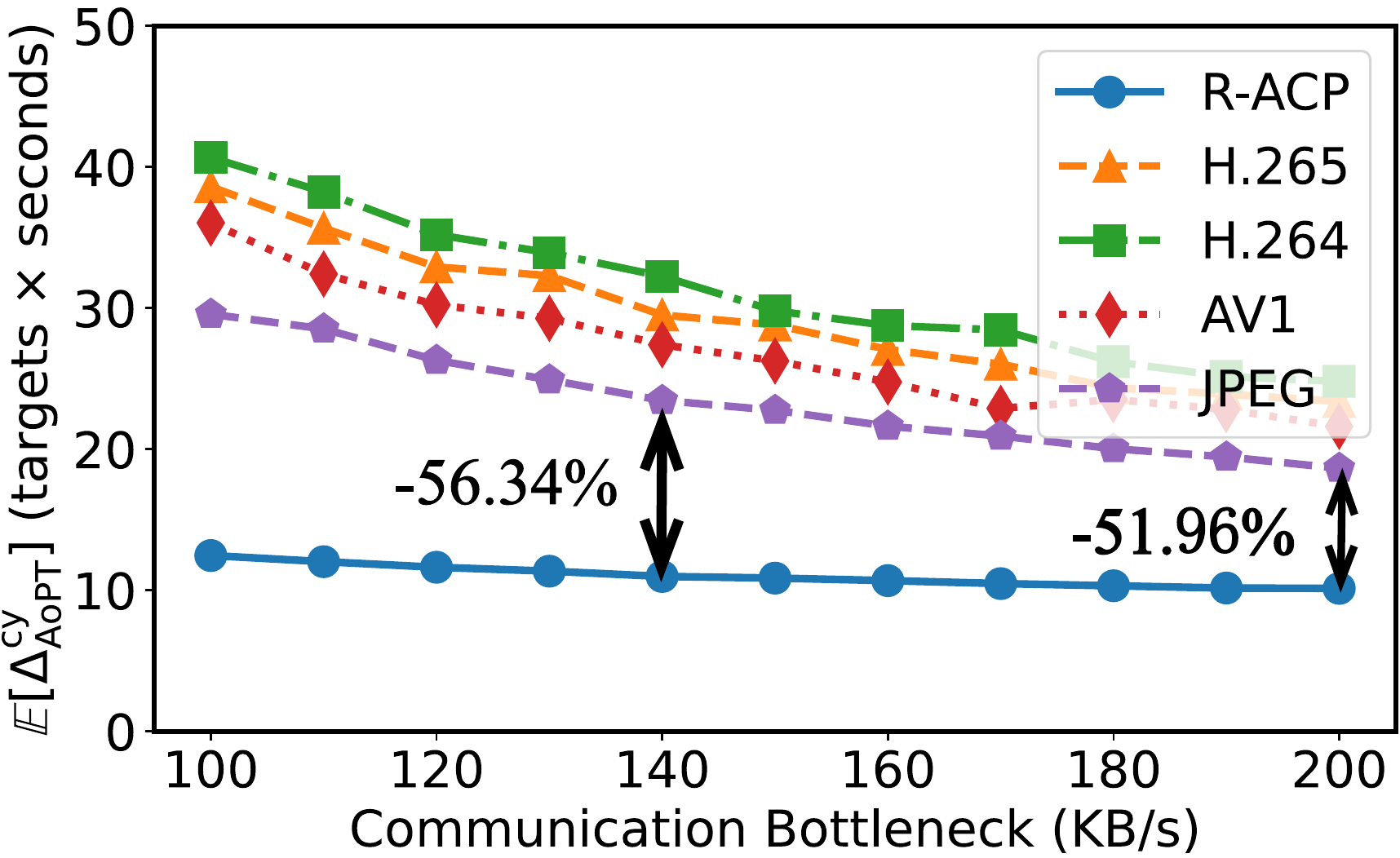}\label{fig:aopt_vs_capacity}
  }
  \hspace{-0.5cm}  
  \subfigure[AoPT vs. Sampling Interval.]{
    \includegraphics[width=0.60\textwidth]{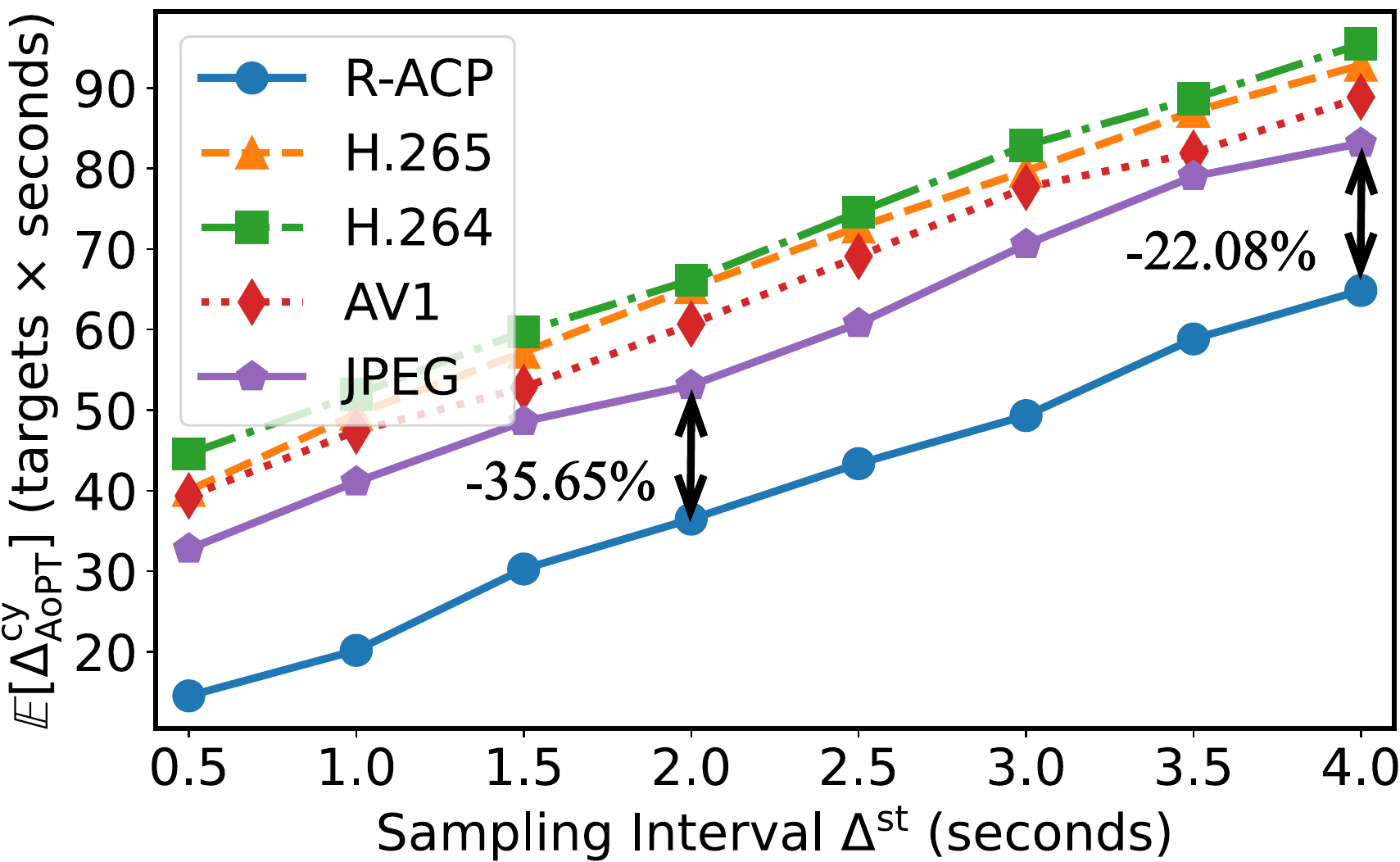}\label{fig:aopt_vs_sampling_interval}
  }
  \caption{AoPT vs. different parameters. Fig. \ref{fig:aopt_vs_capacity} shows the relationship between AoPT and capacity. Fig. \ref{fig:aopt_vs_sampling_interval} demonstrates the relationship between AoPT and sampling interval.}
  \label{fig:aopt_comparison}
  \vspace{-3mm}
\end{figure}

Fig. \ref{fig:aopt_comparison} shows the relationship between AoPT and different system parameters, i.e., communication bottleneck and sampling interval. In Fig. \ref{fig:aopt_vs_capacity}, as the communication bottleneck increases, AoPT decreases due to reduced transmission latency, improving data timeliness across all methods. R-ACP achieves up to 51.96\% lower AoPT compared to H.265, H.264, and AV1. With larger communication capacity, R-ACP enhances data freshness. Fig. \ref{fig:aopt_vs_sampling_interval} shows AoPT increasing with longer sampling intervals due to less frequent data updates. R-ACP consistently maintains lower AoPT across different sampling intervals, reducing it by up to 22.08\% compared to baselines, demonstrating its effectiveness in minimizing AoPT even with lower sampling frequencies.

\FloatBarrier  

\begin{figure}[htbp]
  \centering
  \subfigure[Packet loss rate 0.1.]{
    \includegraphics[width=0.45\textwidth]{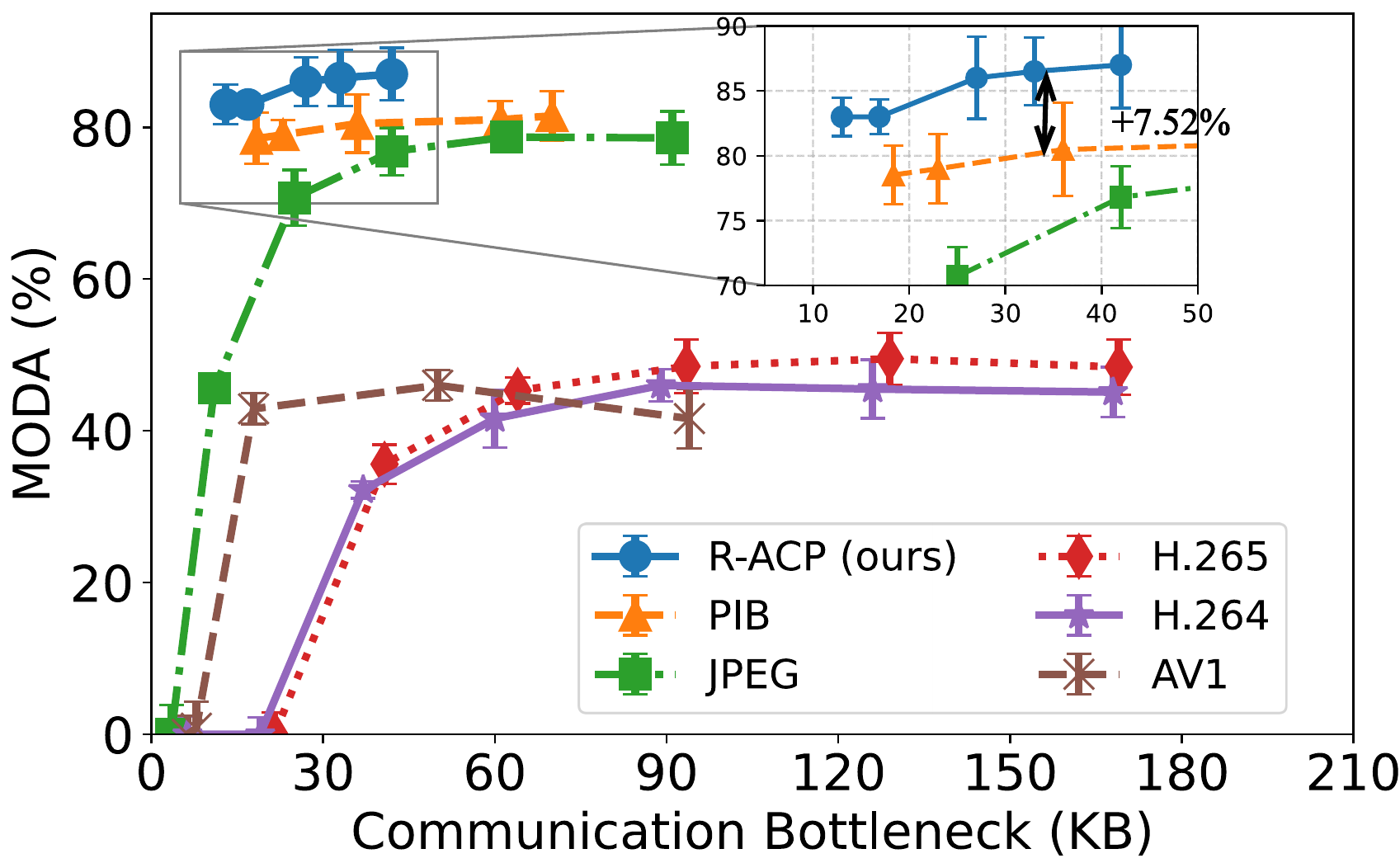}
    \label{fig:dropout_0_1}
  }
  \hspace{-0.5cm}  
  \subfigure[Packet loss rate 0.2.]{
    \includegraphics[width=0.45\textwidth]{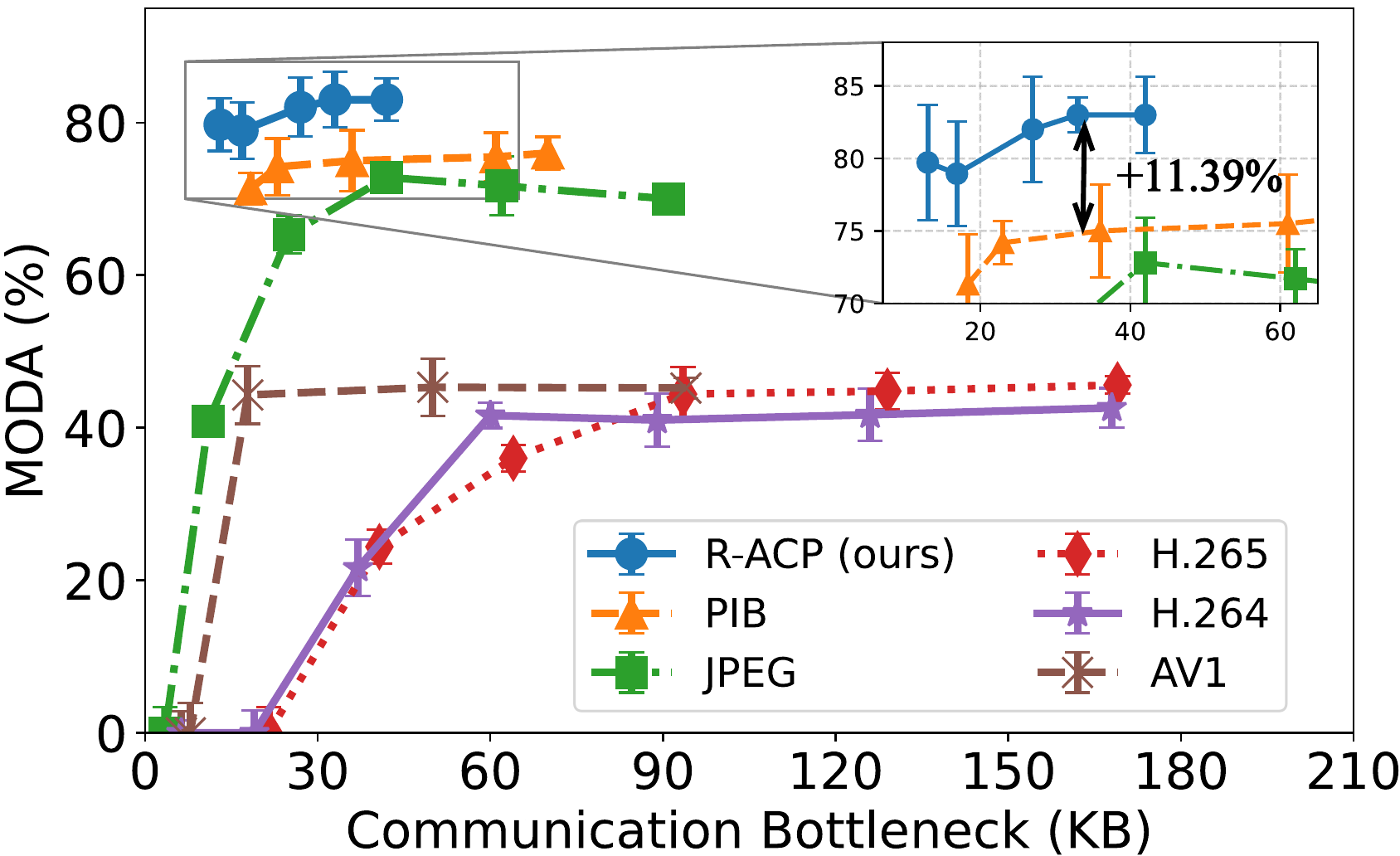}
    \label{fig:dropout_0_2}
  }
  \subfigure[Packet loss rate 0.3.]{
    \includegraphics[width=0.45\textwidth]{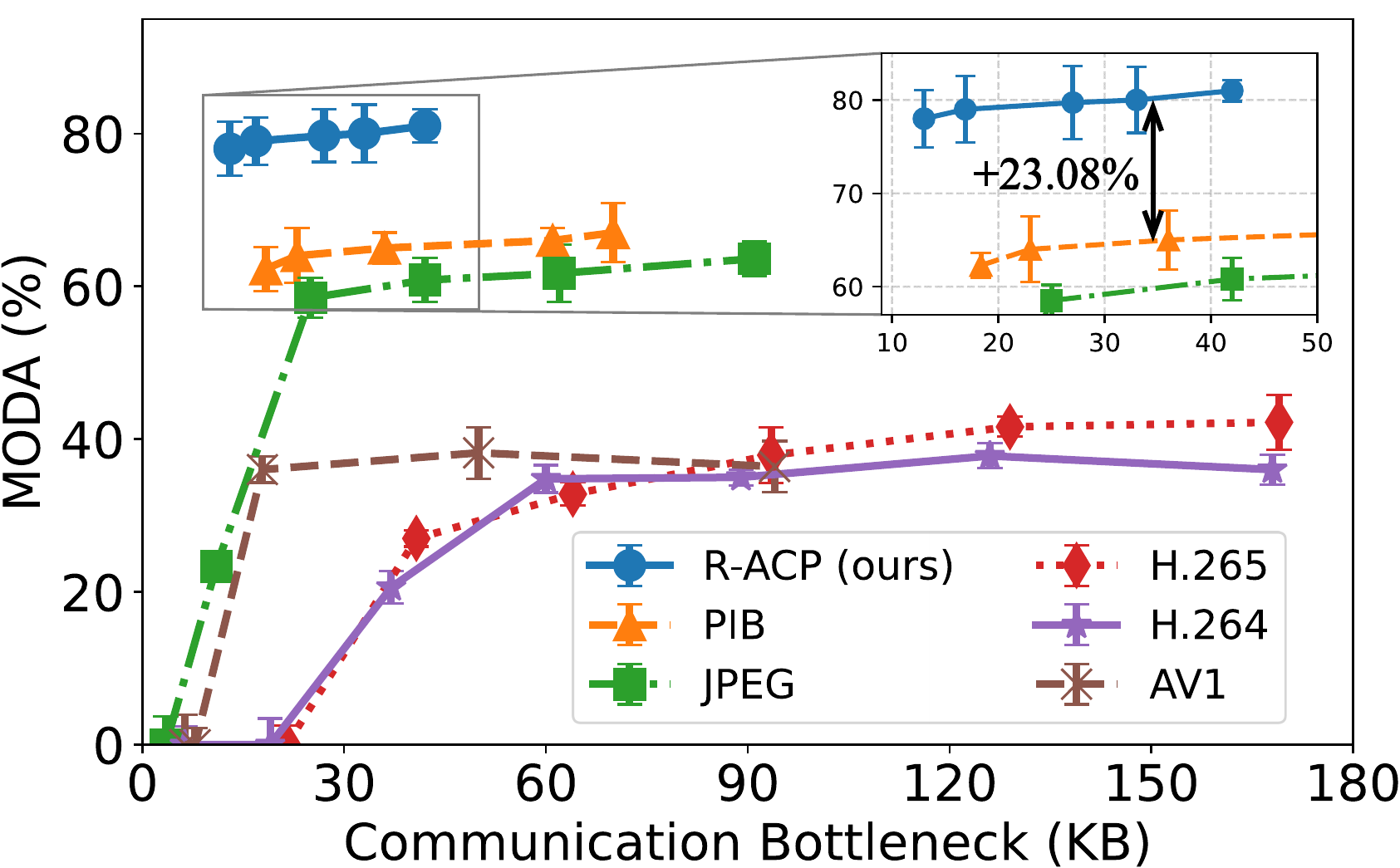}
    \label{fig:dropout_0_3}
  }
  \hspace{-0.5cm}  
  \subfigure[Packet loss rate 0.4.]{
    \includegraphics[width=0.45\textwidth]{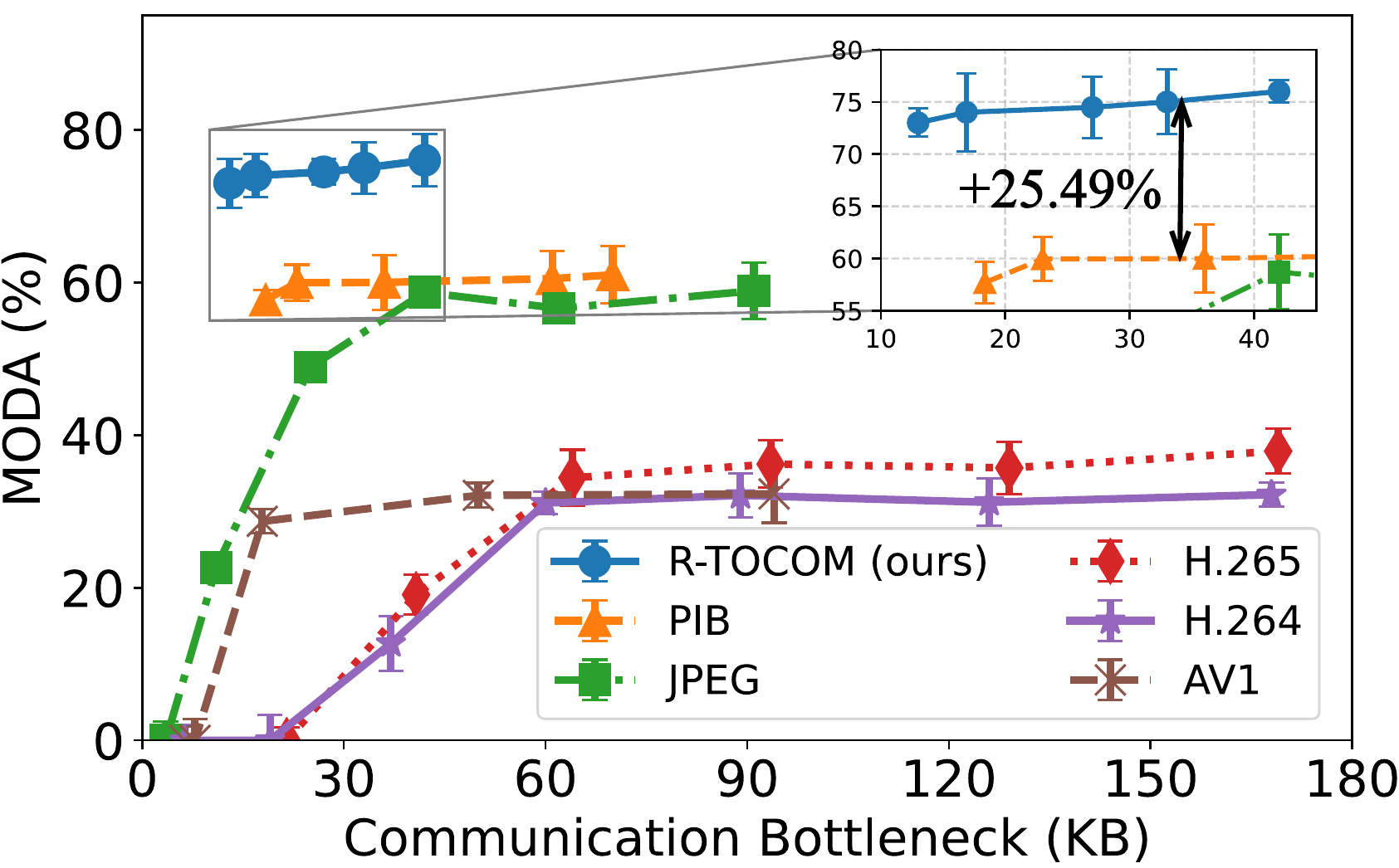}
    \label{fig:dropout_0_4}
  }
  \caption{Comparison of MODA vs. Communication Bottleneck across different packet loss rates. }
  \label{fig:dropout_comparison}
  \vspace{-3mm}
\end{figure}
Fig. \ref{fig:dropout_comparison} shows how packet loss and communication bottlenecks affect MODA. As the bottleneck increases, MODA improves across all packet loss rates, indicating higher transmission capacity enhances perception. For lower packet loss rates (0.1 and 0.2), the improvement is gradual, while at a packet loss rate of 0.3, R-ACP significantly outperforms other baselines like PIB, with at least a 23.08\% improvement. Even under severe packet loss (0.4), R-ACP maintains a notable advantage over H.265, H.264, AV1, and JPEG, achieving up to 25.49\% improvement in MODA, demonstrating robustness against high packet loss scenarios. These results highlight R-ACP's efficiency in maintaining data integrity and accuracy across various conditions.


\section{Conclusion}
\label{sec:racp-conclusion}
In this chapter, we have proposed the Real-time Adaptive Collaborative Perception (R-ACP) framework by leveraging robust task-oriented communication strategies to enhance real-time multi-view collaborative perception under constrained network conditions. Our contributions are twofold. First, we have introduced a channel-aware self-calibration technique utilizing Re-ID-based feature extraction and adaptive key-point compression, which significantly improves extrinsic calibration accuracy by up to 89.39\%, even with limited FOV overlap. Second, we have leveraged an Information Bottleneck (IB)-based encoding method augmented with the Age of Perceived Targets metric to optimize feature transmission and sharing, ensuring data timeliness while reducing communication overhead. By intelligently compressing data and employing a priority-based scheduling mechanism resilient to severe packet loss, R-ACP reduces AoPT and retains perception accuracy under various channel conditions. Extensive simulation results show that R-ACP significantly outperforms traditional methods like PIB, H.265, H.264, and AV1, improving multiple object detection accuracy (MODA) by 25.49\% and decreasing communication costs by 51.36\%, particularly in high packet loss scenarios (up to 40\% packet loss rate).

Together with PACP and PIB, R-ACP completes the who-what-when framework for ground-based collaborative perception systems. However, the emergence of the low-altitude economy introduces even more stringent constraints that existing frameworks cannot address. Aerial platforms such as UAVs face extreme bandwidth limitations (often below 10 KB/s for multi-camera streams), severe onboard computational constraints that prohibit heavy neural encoders, and GPS-denied urban environments requiring precise visual localization. Furthermore, multi-camera UAV systems exhibit substantial cross-view redundancy due to overlapping fields of view during coordinated flight, creating opportunities for compression that R-ACP's per-camera encoding does not exploit. Chapter~\ref{chapter:paperthree} extends task-oriented communications to this aerial domain, introducing orthogonally-constrained variational information bottleneck that simultaneously addresses bandwidth scarcity, computational limitations, and cross-view redundancy through edge-aerial collaborative architectures.

\cleardoublepage
\chapter{Task-Oriented Communications for Visual Navigation with Edge-Aerial Collaboration}
\label{chapter:paperthree}

\newcommand{\posgt}[1]{\mathbf{Y}_{#1}}
\newcommand{\posest}[1]{\hat{\mathbf{Y}}_{#1}}

This chapter presents our fourth major contribution: a task-oriented communication framework for visual navigation in GPS-denied environments, addressing the unique challenges of precise UAV localization in low-altitude economy applications. Building upon the comprehensive who-what-when framework established in previous chapters, this work extends task-oriented communications from ground-based platforms to aerial systems operating under extreme resource constraints.

The progression from PACP (Chapter~\ref{chapter:pacp}) through PIB (Chapter~\ref{chapter:pib}) and R-ACP (Chapter~\ref{chapter:racp}) has systematically addressed collaborative perception for connected vehicles, stationary multi-camera networks, and mobile ground robots. However, the emergence of urban air mobility and the low-altitude economy introduces fundamentally different constraints that necessitate new solutions. UAVs conducting cargo delivery, infrastructure inspection, and disaster response in GPS-denied urban corridors face three critical challenges beyond those addressed by ground-based frameworks: (1) \textbf{Extreme bandwidth scarcity}---aerial platforms operating on power- and spectrum-constrained radios must transmit multi-camera streams within budgets often below 10 KB/s, orders of magnitude tighter than vehicular or edge analytics scenarios; (2) \textbf{Severe computational limitations}---lightweight flight controllers lack the capacity to execute heavy neural encoders at video rates, demanding split computing architectures that balance onboard encoding cost against transmission overhead; (3) \textbf{Substantial cross-view redundancy}---coordinated multi-camera UAV systems capture overlapping structures (building facades, road markings) that per-camera compression strategies waste bandwidth re-encoding, creating opportunities for joint optimization absent in ground scenarios.

To address these aerial-specific challenges, this chapter introduces the Orthogonally-constrained Variational Information Bottleneck (O-VIB) encoder that advances beyond previous information bottleneck formulations through two key innovations. First, automatic relevance determination (ARD) prunes non-informative feature dimensions to achieve the extreme compression ratios necessary for bandwidth-constrained aerial platforms while preserving localization-critical geometric cues. Second, orthogonality constraints enforced during training minimize cross-view redundancy by encouraging feature independence across cameras, eliminating the repeated encoding of overlapping content that traditional per-camera approaches suffer. Combined with edge-aerial split computing that partitions lightweight encoders on resource-limited UAVs from heavyweight localization models at edge servers, O-VIB enables precise visual navigation under constraints that prohibit existing collaborative perception frameworks.

The chapter is organized as follows: Section~\ref{sec:p3-system} presents the system overview, including the edge-aerial architecture and wireless communication model. Section~\ref{sec:p3-method} details our methodology, introducing the O-VIB encoder with automatic relevance determination and orthogonality constraints. Section~\ref{sec:p3-evaluation} provides comprehensive experimental evaluation on a dedicated UAV dataset with 357,690 multi-view frames and physical hardware testbeds, demonstrating that O-VIB achieves sub-10 meter localization under extreme bandwidth constraints below 10 KB/s, reducing localization error by 42.1\% versus vanilla VIB and 62.6\% versus WebP codec while achieving 95\% latency reduction compared to traditional image codecs. Section~\ref{sec:p3-conclusion} concludes the chapter with implications for mission-critical UAV applications in the low-altitude economy.

\section{System Overview}
\label{sec:p3-system}

\subsection{System Architecture and Problem Formulation}

\begin{figure}[t]
  \centering
  \includegraphics[width=0.85\textwidth]{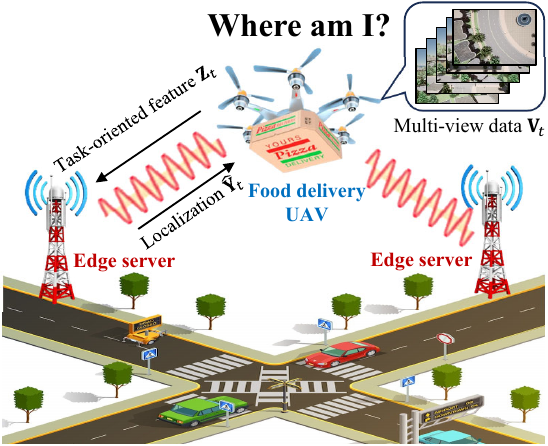}
  \caption{The system model of Edge-aerial collaboration.}
  \label{fig:p3-architecture}
\end{figure}

Consider a UAV-edge collaborative system operating in a GPS-denied urban environment, as illustrated in Fig.~\ref{fig:p3-architecture}. We denote by $\mathcal{U}$ the multi-camera UAV that captures multi-directional view $\mathcal{V} = \{v_1, v_2, \ldots, v_M\}$ where $M=5$ indicates our five-camera configuration (Front, Back, Left, Right, Down). The edge server, denoted by $\mathcal{E}$, maintains a geo-tagged feature database $\mathcal{D} = \{(f_i, l_i)\}_{i=1}^N$, where $f_i$ represents the visual features and $l_i = (x_i, y_i, z_i)$ denotes the corresponding 3D position.

The UAV captures multi-view images at time step $t$, represented as $\mathbf{V}_t = \{V_t^{(1)}, V_t^{(2)}, \ldots, V_t^{(M)}\}$. For each view $m \in \{1,2,\ldots,M\}$, a feature extractor $\Phi(\cdot)$ generates high-dimensional features $\mathbf{X}_t^{(m)} = \Phi(V_t^{(m)}) \in \mathbb{R}^d$, where $d=512$ in our implementation. The concatenated multi-view features are denoted as $\mathbf{X}_t = [\mathbf{X}_t^{(1)}, \mathbf{X}_t^{(2)}, \ldots, \mathbf{X}_t^{(M)}] \in \mathbb{R}^{M \times d}$.

Our objective is to accurately localize the UAV while minimizing communication overhead. Let \(\Theta_E\) and \(\Theta_F\) denote the trainable parameters of the onboard feature-compression encoder and the edge-side localization module, respectively. Formally, we consider the following constrained optimization problem:
\begin{equation}
\begin{aligned}
\min_{\Theta_E,\Theta_F}\quad
& \mathbb{E}\!\bigl[\|\posest{t}-\posgt{t}\|_2^2\bigr] \\
\text{s.t.}\quad
& \mathcal{C}(\mathbf Z_t)\le C_{\max}, \\
& \mathbf Z_t = \mathcal{E}(\mathbf X_t;\Theta_E), \\
& \posest{t} = \mathcal{F}(\mathbf Z_t;\Theta_F,\mathcal D),
\end{aligned}
\end{equation}
where \(\posest{t}\) and \(\posgt{t}\) denote the estimated and ground-truth UAV positions, respectively; \(\mathbf Z_t\) is the compressed representation transmitted from the UAV to the edge server; \(\mathcal{C}(\cdot)\) is the communication-cost function; and \(C_{\max}\) is the maximum allowable communication budget. The feature tensor \(\mathbf X_t\), compressed representation \(\mathbf Z_t\), and target position \(\mathbf Y_t\) are treated as random variables induced by the data distribution.

\subsection{Wireless Communication Model}

For the wireless link between the UAV and an edge server, we adopt the Shannon capacity model. Thus, the achievable data rate $R$ (in bits/s) can be expressed as
\begin{equation}
R = B \log_2 \left(1 + \frac{P \cdot g}{N_0 \cdot B} \right),
\end{equation}
where $B$ is the channel bandwidth, $P$ is the transmit power, $g$ is the channel gain incorporating path loss, shadowing, and fading effects, while $N_0$ is the noise power spectral density. The channel gain $g$ is modeled as
\begin{equation}
g = g_0 \cdot \left(\frac{d_0}{d}\right)^\alpha \cdot 10^{\frac{\xi}{10}} \cdot |h|^2,
\end{equation}
where $g_0$ is the reference channel gain at distance $d_0$, $d$ is the distance between UAV and edge server, $\alpha$ is the path loss exponent (typically 2-4 in urban environments), $\xi \sim \mathcal{N}(0, \sigma^2)$ represents log-normal shadowing with standard deviation $\sigma$, and $h$ accounts for small-scale fading. The transmission delay for sending compressed features $\mathbf{Z}_t$ is given by $\tau = \frac{|\mathbf{Z}_t|}{R}$, where $|\mathbf{Z}_t|$ denotes the bit-size of the compressed representation.

\subsection{Multi-View Visual Localization Pipeline}

Our multi-view visual localization pipeline comprises three main components: Feature Extraction, Task-Oriented Feature Compression, and Edge-Based Position Inference.

In the \textbf{Feature Extraction} stage, each camera view is processed through a CLIP-based visual encoder $\Phi(\cdot)$ to extract discriminative features. For every view $m \in \{1,2,\ldots,M\}$ at time $t$, the encoded feature is computed as
\begin{equation}
\mathbf{X}_t^{(m)} = \Phi(V_t^{(m)}).
\end{equation}

\begin{figure*}[t]
    \centering

    \begin{minipage}[t]{0.46\textwidth}
        \centering
        \includegraphics[width=\linewidth]{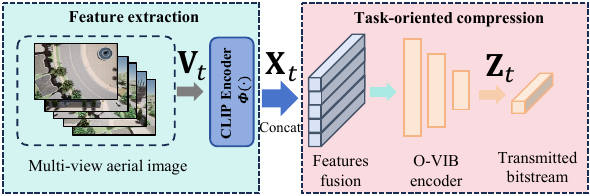}
        \caption{Feature-extraction and task-oriented compression pipeline executed on board the UAV.}
        \label{fig:p3-encoder}
    \end{minipage}
    \hfill
    \begin{minipage}[t]{0.46\textwidth}
        \centering
        \includegraphics[width=\linewidth]{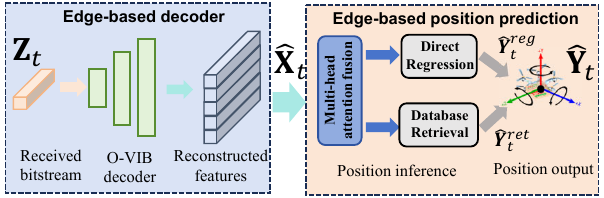}
        \caption{Edge-side decoding and position-prediction pipeline running on RSU servers.}
        \label{fig:p3-decoder}
    \end{minipage}
\end{figure*}

As shown in Fig.~\ref{fig:p3-encoder}, during the \textbf{Task-Oriented Feature Compression} phase, the extracted multi-view features $\mathbf{X}_t$ are compressed into a task-relevant representation $\mathbf{Z}_t$ using a VIB-based encoder with orthogonality constraints, i.e.
\begin{equation}
\mathbf{Z}_t = \mathcal{E}(\mathbf{X}_t; \Theta_E),
\end{equation}
where $\mathcal{E}(\cdot)$ denotes our proposed encoding function parameterized by $\Theta_E$.

As shown in Fig.~\ref{fig:p3-decoder}, in the \textbf{Edge-Based Position Inference} stage, the compressed representation is transmitted to the edge server, which applies multi-view attention fusion to estimate the UAV's position
\begin{equation}
\posest{t} = \mathcal{F}(\mathbf{Z}_t; \Theta_F, \mathcal{D}).
\end{equation}
In this equation, $\mathcal{F}(\cdot)$ represents the fusion and localization function with parameters $\Theta_F$, and $\mathcal{D}$ refers to a geo-tagged database used for querying position information. The position estimation integrates a hybrid method that combines direct regression and retrieval-based inference
\begin{equation}
\posest{t} = \eta \cdot \posest{t}^{reg} + (1-\eta) \cdot \posest{t}^{ret},
\end{equation}
where $\posest{t}^{reg}$ is the regressed position, $\posest{t}^{ret}$ is the retrieved position from the database, and $\eta \in [0,1]$ is an adaptive weight that balances the two estimates based on confidence scores. It is noted that the above end-to-end pipeline is designed to optimize the trade-off between localization accuracy and communication efficiency, thereby enabling precise UAV navigation in GPS-denied environments with constrained wireless bandwidth.

\section{Methodology}\label{sec:p3-method}

\subsection{Task-Oriented Feature Extraction}

To enable discriminative localization under limited bandwidth, we employ a CLIP-based vision backbone for robust multi-view feature extraction. Each image $V_t^{(m)}$ is processed via a shared feature extractor $\Phi(\cdot)$ implemented using the CLIP Vision Transformer (ViT-B/32), pretrained on large-scale natural image-text pairs. The encoder $\Phi(\cdot)$ first applies a learned preprocessing function $\psi(\cdot)$ that resizes, normalizes, and tokenizes the image into a sequence of visual patches. The feature encoding is obtained as:
\begin{equation}
\mathbf{X}_t^{(m)} = \Phi(V_t^{(m)}) = f_{\text{CLIP}}\left(\psi(V_t^{(m)}); \theta_\Phi \right) \in \mathbb{R}^{d},
\end{equation}
where $f_{\text{CLIP}}(\cdot)$ denotes the CLIP image encoder, parameterized by $\theta_\Phi$, while $d = 512$ is the dimensionality of the output embedding space for ViT-B/32.

We normalize the extracted features to lie on the unit hypersphere to improve numerical stability and facilitate cosine similarity-based downstream retrieval, which yields
\begin{equation}
\tilde{\mathbf{X}}_t^{(m)} = \frac{\mathbf{X}_t^{(m)}}{\|\mathbf{X}_t^{(m)}\|_2}, \quad \forall m \in \{1, \ldots, M\}.
\end{equation}
Besides, the final multi-view feature tensor is constructed by concatenating view-wise embeddings
\begin{equation}
\mathbf{X}_t = \left[\tilde{\mathbf{X}}_t^{(1)}; \tilde{\mathbf{X}}_t^{(2)}; \ldots; \tilde{\mathbf{X}}_t^{(M)}\right] \in \mathbb{R}^{M \times d}.
\end{equation}
This high-dimensional, view-aligned descriptor $\mathbf{X}_t$ captures a rich, panoramic representation of the UAV's surroundings.

\subsection{Task–Oriented Feature Compression}\label{subsec:p3-compression}

The high-dimensional multi-view descriptor $\mathbf{X}_t \in \mathbb{R}^{M \times d}$ provides comprehensive visual information about the UAV's surroundings. However, due to stringent communication constraints in UAV-edge collaborative systems, it is necessary to compress this descriptor into a compact task-relevant representation~\cite{fang2025ton}. The IB principle provides an effective theoretical framework for addressing this challenge. Specifically, IB seeks an optimal stochastic encoder $q_{\phi}(\mathbf{z}|\mathbf{x})$ that generates a latent representation $\mathbf{z}$ by achieving two conflicting goals: minimizing the mutual information $I(\mathbf{x};\mathbf{z})$ to ensure compactness, while maximizing the mutual information $I(\mathbf{z};\mathbf{y})$ to retain task-relevant information about the UAV's position $\mathbf{y}$. The IB optimization problem can thus be formulated as
\begin{equation} \label{eq:p3-OP-IB}
  \min_{\phi}\;
  \underbrace{\beta\,I(\mathbf x;\mathbf z)}_{\text{Transmission}}-
  \underbrace{I(\mathbf z;\mathbf y)}_{\text{Accuracy}},
\end{equation}
where the non-negative hyperparameter $\beta$ controls the trade-off between feature compression (transmission efficiency) and localization accuracy.

\subsubsection{Why Automatic Relevance Determination (ARD)?}

The optimization problem in \eqref{eq:p3-OP-IB} already performs task-oriented rate–relevance trade-off, yet it counts every latent dimension equally. In practice, many coordinates are dispensable. We impose an \emph{ARD sparsifier} by choosing for each $z_i$ the \emph{log-uniform} prior
$p(z_i)\propto |z_i|^{-1}$~\cite{molchanov2017variational}.
Its scale-invariant form induces sparsity through the associated variational KL regularization, thereby encouraging uninformative coordinates to be pruned automatically.

Let $\mathbf x\in\mathbb R^{M\times d}$ be the concatenated view features of one frame. The encoder is a diagonal Gaussian, which is formulated as
\begin{equation}
q_{\phi}(\mathbf z\mid\mathbf x)=
  \mathcal N\!\bigl(\boldsymbol\mu_{\phi}(\mathbf x),
          \operatorname{diag}\boldsymbol\sigma^{2}_{\phi}(\mathbf x)\bigr),
\end{equation}
where $\mathbf z=\boldsymbol\mu+\boldsymbol\sigma\odot\boldsymbol\epsilon$, and $\boldsymbol\epsilon\sim\mathcal N(\mathbf 0,\mathbf I)$.

The KL divergence between a univariate Gaussian posterior and the log-uniform prior admits an accurate analytic fit:
\begin{equation}
\begin{aligned}
  \mathcal D_{\textsc{ard}}\!
  \bigl(\boldsymbol\mu_{\phi},\log\boldsymbol\sigma^{2}_{\phi}\bigr)
  &= \frac1B\sum_{i=1}^{k}\!
  \Bigl[
      k_{1}\,\sigma\!\bigl(k_{2}+k_{3}\log\alpha_{i}\bigr)\\
      &\quad-{\frac{1}{2}}\log\!\bigl(1+e^{-\log\alpha_{i}}\bigr)
  \Bigr] \\
  &\approx \mathrm{KL}\!\bigl(q_{\phi}(\mathbf z\mid\mathbf x)\,\|\,p(\mathbf z)\bigr),
  \label{eq:p3-ardkl}
\end{aligned}
\end{equation}
where $\alpha_i:=\sigma_i^{2}/\mu_i^{2}$, and the predetermined coefficients are $(k_{1},k_{2},k_{3})=(0.63576,\,1.87320,\,1.48695)$. $B$ represents the minibatch size. According to Theorem~\ref{thm:p3-ib-ard}, the traditional IB objective~\eqref{eq:p3-OP-IB} admits a tractable ARD-regularized surrogate upper bound, given in~\eqref{eq:p3-vib-obj}, up to the ARD KL approximation in~\eqref{eq:p3-ardkl}.

\begin{lemma}
\label{lem:p3-chain-rule}
Let $q_{\phi}(\mathbf z\mid\mathbf x)$ be any encoder and let $p(\mathbf z)$ be an arbitrary prior. Define the variational mutual information
\begin{equation}
I_{q_{\phi}}(\mathbf x;\mathbf z)
 :=\mathrm{KL}\!\bigl(q_{\phi}(\mathbf x,\mathbf z)\,
      \Vert\,q_{\phi}(\mathbf x)\,q_{\phi}(\mathbf z)\bigr)
\end{equation}
and the marginal
$q_{\phi}(\mathbf z)=\int q_{\phi}(\mathbf z\mid\mathbf x)p(\mathbf x)\mathrm{d}\mathbf x$.
Then
\begin{align}
 I_{q_{\phi}}(\mathbf x;\mathbf z)
 &=\mathbb E_{\mathbf x}\!
    \Bigl[\mathrm{KL}\bigl(q_{\phi}(\mathbf z\mid\mathbf x)\,\Vert\,p(\mathbf z)\bigr)\Bigr]
   -\mathrm{KL}\bigl(q_{\phi}(\mathbf z)\,\Vert\,p(\mathbf z)\bigr)
   \label{eq:p3-chain-rule-exact}\\
 &\le \mathbb E_{\mathbf x}\!
    \Bigl[\mathrm{KL}\bigl(q_{\phi}(\mathbf z\mid\mathbf x)\,\Vert\,p(\mathbf z)\bigr)\Bigr].
   \nonumber
\end{align}
If $p(\mathbf z)$ is chosen coordinate-wise log-uniform ($p(z_i)\propto|z_i|^{-1}$) and $q_{\phi}$ is diagonal Gaussian, the inner KL admits the accurate analytic fit
$\mathcal D_{\textsc{ard}}\bigl(
     \boldsymbol\mu_{\!\phi}(\mathbf x),
     \log\boldsymbol\sigma^{2}_{\!\phi}(\mathbf x)\bigr)$
of~\cite{molchanov2017variational}. Hence, using this approximation, we obtain the tractable surrogate bound
\begin{equation}
  I_{q_{\phi}}(\mathbf x;\mathbf z)
  \;\lesssim\;
  \mathbb E_{\mathbf x}\bigl[\mathcal D_{\textsc{ard}}(\mathbf x)\bigr],
  \label{eq:p3-rate-upper}
\end{equation}
where \(\lesssim\) indicates that the inequality is understood up to the approximation error of the ARD KL fit.
\end{lemma}

\begin{proof}
Eq.~\eqref{eq:p3-chain-rule-exact} follows from the classical chain rule for KL divergence; dropping the second (non-negative) term yields the exact upper bound in terms of the conditional KL. Moreover, $\mathcal D_{\textsc{ard}}(\mu_i,\log\sigma_i^2)\approx\mathrm{KL}\!\bigl(q_{\phi}(\mathbf z\mid\mathbf x)\,\|\,p(\mathbf z)\bigr)$, and Molchanov \emph{et al.} report that this fit has a maximum absolute error below $10^{-3}$ for $\alpha_i\in[10^{-4},10^4]$~\cite{molchanov2017variational}. Replacing the conditional KL by its ARD fit therefore yields the surrogate bound in Eq.~\eqref{eq:p3-rate-upper}.
\end{proof}

\begin{lemma}\label{lem:p3-izy-bound}
For any decoder $p_{\theta}(\mathbf{y}|\mathbf{z})$ and joint distribution $p(\mathbf{z},\mathbf{y})$, the mutual information between latent representation $\mathbf{z}$ and task variable $\mathbf{y}$ is lower-bounded by
\begin{equation}\label{eq:p3-izy-bound}
  I(\mathbf{z};\mathbf{y})
  \ge
  \mathbb{E}_{\mathbf{z},\mathbf{y}}\!\left[\log p_{\theta}(\mathbf{y}|\mathbf{z})\right]
  + \mathrm{H}(\mathbf{y}),
\end{equation}
where $\mathrm{H}(\mathbf{y}) = -\mathbb{E}_{\mathbf{y}}[\log p(\mathbf{y})]$ is the entropy of $\mathbf{y}$, which is constant with respect to the model parameters $(\phi,\theta)$.
\end{lemma}

\begin{proof}
By definition,
\begin{equation}
I(\mathbf{z};\mathbf{y}) = \mathrm{H}(\mathbf{y}) - \mathrm{H}(\mathbf{y}|\mathbf{z}).
\end{equation}
Moreover,
\begin{equation}
\mathbb{E}_{p(\mathbf z)}\!\Bigl[\mathrm{KL}\!\bigl(p(\mathbf y|\mathbf z)\,\|\,p_\theta(\mathbf y|\mathbf z)\bigr)\Bigr] \ge 0,
\end{equation}
which implies
\begin{equation}
\mathbb{E}_{\mathbf{z},\mathbf{y}}\!\left[\log p(\mathbf{y}|\mathbf{z})\right]
\ge
\mathbb{E}_{\mathbf{z},\mathbf{y}}\!\left[\log p_\theta(\mathbf{y}|\mathbf{z})\right].
\end{equation}
Since
\begin{equation}
\mathbb{E}_{\mathbf{z},\mathbf{y}}\!\left[\log p(\mathbf{y}|\mathbf{z})\right]
= -\mathrm{H}(\mathbf{y}|\mathbf{z}),
\end{equation}
we obtain
\begin{equation}
-\mathrm{H}(\mathbf{y}|\mathbf{z})
\ge
\mathbb{E}_{\mathbf{z},\mathbf{y}}\!\left[\log p_\theta(\mathbf{y}|\mathbf{z})\right].
\end{equation}
Substituting this into $I(\mathbf z;\mathbf y)=\mathrm H(\mathbf y)-\mathrm H(\mathbf y|\mathbf z)$ yields
\begin{equation}
I(\mathbf{z};\mathbf{y})
\ge
\mathbb{E}_{\mathbf{z},\mathbf{y}}\!\left[\log p_\theta(\mathbf{y}|\mathbf{z})\right]
+ \mathrm{H}(\mathbf{y}),
\end{equation}
which proves the claim.
\end{proof}

\begin{theorem}\label{thm:p3-ib-ard}
Using the ARD KL approximation in~\eqref{eq:p3-ardkl}, the traditional IB objective in~\eqref{eq:p3-OP-IB} admits the following tractable surrogate upper bound:
\begin{equation}
\mathcal{L}_{\text{IB}}
\;\lesssim\;
\beta\,\mathbb E_{\mathbf x}\bigl[\mathcal D_{\textsc{ard}}(\mathbf x)\bigr]
-\mathbb E_{\mathbf z,\mathbf y}\bigl[\log p_{\theta}(\mathbf y\mid\mathbf z)\bigr]
-\mathrm H(\mathbf y).
\label{eq:p3-vib-upper}
\end{equation}
Since $-\mathrm H(\mathbf y)$ is constant with respect to $(\phi,\theta)$, minimizing the surrogate upper bound in~\eqref{eq:p3-vib-upper} is equivalent to minimizing the surrogate objective
\begin{equation}
  \min_{\phi,\theta}\;
  \beta\,\mathbb E_{\mathbf x}\bigl[\mathcal D_{\textsc{ard}}(\mathbf x)\bigr]
  -\mathbb E_{\mathbf z,\mathbf y}
      \bigl[\log p_{\theta}(\mathbf y\mid\mathbf z)\bigr].
  \label{eq:p3-vib-obj}
\end{equation}
\end{theorem}

\begin{proof}
We derive a tractable upper bound on the traditional IB objective in~\eqref{eq:p3-OP-IB} by applying Lemmas~\ref{lem:p3-chain-rule} and~\ref{lem:p3-izy-bound}.

\textbf{Step 1: Starting from the original IB objective.}
The traditional information bottleneck objective is
\begin{equation}
  \mathcal{L}_{\text{IB}} = \beta\,I(\mathbf{x};\mathbf{z}) - I(\mathbf{z};\mathbf{y}).
  \label{eq:p3-proof-ib-start}
\end{equation}

\textbf{Step 2: Upper-bounding the compression term $I(\mathbf{x};\mathbf{z})$.}
By Lemma~\ref{lem:p3-chain-rule}, specifically Eq.~\eqref{eq:p3-rate-upper}, using the ARD KL approximation we have the surrogate bound
\begin{equation}
  I(\mathbf{x};\mathbf{z})
  \;\lesssim\;
  \mathbb{E}_{\mathbf{x}}\bigl[\mathcal{D}_{\textsc{ard}}(\mathbf{x})\bigr].
  \label{eq:p3-proof-ixz-bound}
\end{equation}

\textbf{Step 3: Lower-bounding the relevance term $I(\mathbf{z};\mathbf{y})$.}
By Lemma~\ref{lem:p3-izy-bound}, we have
\begin{equation}
  I(\mathbf{z};\mathbf{y})
  \ge
  \mathbb{E}_{\mathbf{z},\mathbf{y}}\!\left[\log p_{\theta}(\mathbf{y}|\mathbf{z})\right]
  + \mathrm{H}(\mathbf{y}).
  \label{eq:p3-proof-izy-bound}
\end{equation}
Equivalently,
\begin{equation}
  -I(\mathbf{z};\mathbf{y})
  \le
  -\mathbb{E}_{\mathbf{z},\mathbf{y}}\!\left[\log p_{\theta}(\mathbf{y}|\mathbf{z})\right]
  - \mathrm{H}(\mathbf{y}).
  \label{eq:p3-proof-neg-izy}
\end{equation}

\textbf{Step 4: Combining the bounds.}
Substituting Eqs.~\eqref{eq:p3-proof-ixz-bound} and~\eqref{eq:p3-proof-neg-izy} into Eq.~\eqref{eq:p3-proof-ib-start} gives the surrogate upper bound
\begin{equation}
\begin{aligned}
  \mathcal{L}_{\text{IB}}
  &= \beta\,I(\mathbf{x};\mathbf{z}) - I(\mathbf{z};\mathbf{y}) \\
  &\lesssim
  \beta\,\mathbb{E}_{\mathbf{x}}\bigl[\mathcal{D}_{\textsc{ard}}(\mathbf{x})\bigr]
  - \mathbb{E}_{\mathbf{z},\mathbf{y}}\!\left[\log p_{\theta}(\mathbf{y}|\mathbf{z})\right]
  - \mathrm{H}(\mathbf{y}),
\end{aligned}
\label{eq:p3-proof-combined}
\end{equation}
which yields Eq.~\eqref{eq:p3-vib-upper}.

\textbf{Step 5: Removing the parameter-independent constant.}
The term $-\mathrm H(\mathbf y)$ is constant with respect to $(\phi,\theta)$. Therefore, within the surrogate upper bound in Eq.~\eqref{eq:p3-vib-upper}, minimizing with or without this constant is equivalent, which leads to the surrogate objective
\begin{equation}
  \min_{\phi,\theta}\;
  \beta\,\mathbb E_{\mathbf x}\bigl[\mathcal D_{\textsc{ard}}(\mathbf x)\bigr]
  -\mathbb E_{\mathbf z,\mathbf y}
      \bigl[\log p_{\theta}(\mathbf y\mid\mathbf z)\bigr].
\end{equation}
This completes the proof.
\end{proof}

In practice, we optimize the tractable surrogate objective in Eq.~\eqref{eq:p3-vib-obj}. More explicitly, the first term is computed using the ARD-KL approximation~\eqref{eq:p3-ardkl}, while the second term is induced by the variational decoder $p_{\theta}(\mathbf{y}\mid\mathbf{z})$ through Lemma~\ref{lem:p3-izy-bound}. Assuming a Gaussian conditional decoder for localization, the negative log-likelihood term $-\mathbb{E}[\log p_{\theta}(\mathbf{y}\mid\mathbf{z})]$ is equivalent, up to additive and multiplicative constants, to an $\ell_2$ regression loss. We additionally include a reconstruction term as an auxiliary regularizer to stabilize training.

\subsubsection{Orthogonality Under the IB Objective}\label{subsubsec:p3-orthogonal-ib}

In our VIB-based encoder design, we compress the multi-view feature $\mathbf{x}\in \mathbb{R}^{M\times d}$ into a low-dimensional latent representation $\mathbf{z} \in \mathbb{R}^k$. Following the IB principle, we maintain a small mutual information $\beta I(\mathbf{x};\mathbf{z})$ to limit bandwidth usage while retaining sufficient information about $\mathbf{x}$ for accurate prediction of $\mathbf{y}$. To optimize the utilization of the limited information budget, we impose approximate row-orthogonality on the encoder's weight matrix $\mathbf{W}$. Proposition~\ref{prop:p3-vib-orthogonal} shows that if $\mathbf{W}\mathbf{W}^\top$ is close to an identity matrix, then all singular values of $\mathbf{W}$ remain bounded away from zero. Consequently, the encoder avoids rank collapse and preserves $k$ effective latent directions, thereby improving the utilization of the limited latent budget.

\begin{proposition}\label{prop:p3-vib-orthogonal}
Let $\mathbf{W}\in\mathbb{R}^{k\times d}$ denote the weight matrix of the Variational Information Bottleneck (VIB) encoder layer. Assume the approximate orthogonality condition
\begin{equation}
\mathbf{W}\mathbf{W}^\top = \mathbf{I}_k + \boldsymbol{\Delta},
\end{equation}
where $\boldsymbol{\Delta}$ is a symmetric perturbation matrix satisfying $\|\boldsymbol{\Delta}\|_2 \le \varepsilon$ for some $0<\varepsilon<1$. Then all singular values of $\mathbf{W}$ are bounded as
\begin{equation}
\sqrt{1-\varepsilon}\;\le\;\sigma_i(\mathbf{W})\;\le\;\sqrt{1+\varepsilon},
\qquad i=1,\ldots,k.
\end{equation}
In particular,
\begin{equation}
\sigma_{\min}(\mathbf{W}) \ge \sqrt{1-\varepsilon},
\end{equation}
so $\mathbf{W}$ has full row rank and the encoder avoids rank collapse of latent directions.
\end{proposition}

\begin{proof}
The nonzero singular values of $\mathbf{W}$ are the square roots of the eigenvalues of $\mathbf{W}\mathbf{W}^\top$. Since
\begin{equation}
\mathbf{W}\mathbf{W}^\top = \mathbf{I}_k + \boldsymbol{\Delta}
\quad \text{with} \quad \|\boldsymbol{\Delta}\|_2 \le \varepsilon,
\end{equation}
every eigenvalue of $\mathbf{W}\mathbf{W}^\top$ lies in the interval $[1-\varepsilon,\,1+\varepsilon]$. Therefore, for each singular value $\sigma_i(\mathbf{W})$,
\begin{equation}
1-\varepsilon \le \sigma_i^2(\mathbf{W}) \le 1+\varepsilon.
\end{equation}
Taking square roots gives
\begin{equation}
\sqrt{1-\varepsilon}\le \sigma_i(\mathbf{W}) \le \sqrt{1+\varepsilon},
\end{equation}
which proves the claim.
\end{proof}

According to Proposition~\ref{prop:p3-vib-orthogonal}, the approximate orthogonality of the encoder weights prevents rank collapse by keeping the projection matrix well-conditioned. Under tight information bottleneck constraints, this property encourages the limited latent budget to be distributed across complementary directions rather than degenerate or highly correlated projections, thereby improving the efficiency of task-oriented feature compression for localization.

\subsubsection{Joint Encoding for Reducing Multi-View Redundancy}\label{subsec:p3-joint-enc}

Rather than compressing each camera stream in isolation, we concatenate the $M$ view-wise embeddings into a single vector and pass it through one VIB–ARD encoder. This strategy exploits inter–view correlations so that the latent code stores only complementary information.

\subsubsection{Overall Training Objective}

Combining reconstruction fidelity, localization accuracy, ARD-based rate control, and orthogonality regularization yields the composite loss
\begin{equation}
\begin{aligned}
\mathcal L(\phi,\theta)= &\;
\underbrace{\mathbb E\bigl[\lVert\mathbf x-\hat{\mathbf x}\rVert^{2}\bigr]}_{\text{Reconstruction}}
+ \alpha\underbrace{\mathbb E\bigl[\lVert{\mathbf y-\hat{\mathbf y}}\rVert^{2}\bigr]}_{\text{Localization}} \\[2pt]
&+ \beta\underbrace{\mathbb E_{\mathbf x}\!\bigl[\mathcal D_{\textsc{ard}}(\mathbf x)\bigr]}_{\text{Information bottleneck}}
+ \gamma\underbrace{\lVert\mathbf W\mathbf W^{\top}-\mathbf I\rVert^{2}_{F}}_{\text{Orthogonality}},
\end{aligned}
\end{equation}
where $\mathbf x$ and $\hat{\mathbf x}$ are respectively the input and reconstructed multi-view features, $\mathbf y$ and $\hat{\mathbf y}$ are respectively the ground-truth and predicted UAV positions. Furthermore, $\mathcal D_{\textsc{ard}}$ is the closed-form KL term in~\eqref{eq:p3-ardkl} that promotes sparsity of the latent code, while $\mathbf W$ denotes the weight matrix of the encoder projection. The coefficients $\alpha,\beta,\gamma>0$ balance the four competing objectives. Orthogonality encourages a well-conditioned, non-collapsed latent projection, whereas the ARD penalty drives superfluous coordinates toward zero variance, thereby enabling hard pruning after training.

\section{Performance Evaluation}
\label{sec:p3-evaluation}

\begin{figure*}[t]
    \centering

    \begin{minipage}[t]{0.41\textwidth}
        \centering
        \includegraphics[width=\linewidth]{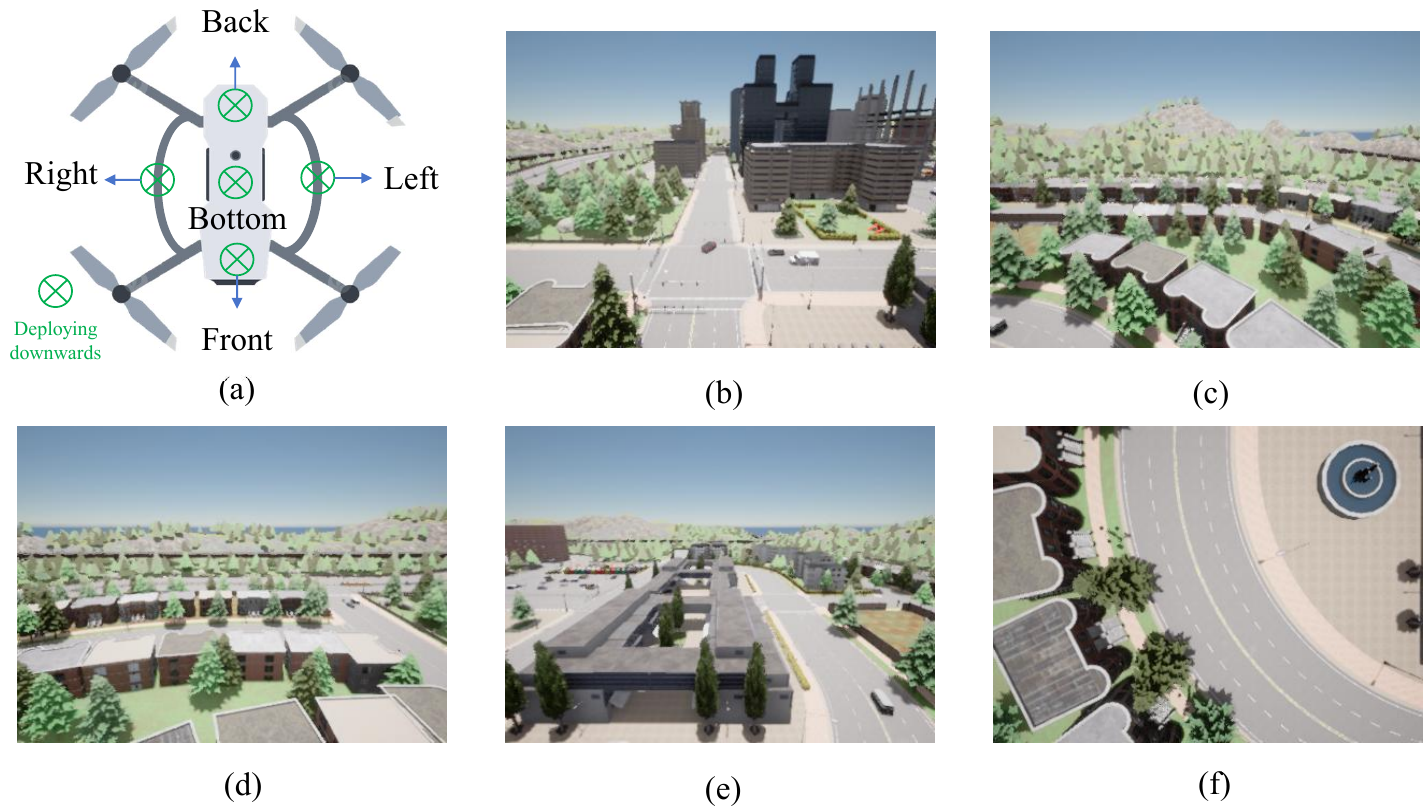}
        \caption{Multi-camera UAV perception system and corresponding visual observations.}
        \label{fig:p3-drone-camera-views}
    \end{minipage}
    \hfill
    \begin{minipage}[t]{0.48\textwidth}
        \centering
        \includegraphics[width=\linewidth]{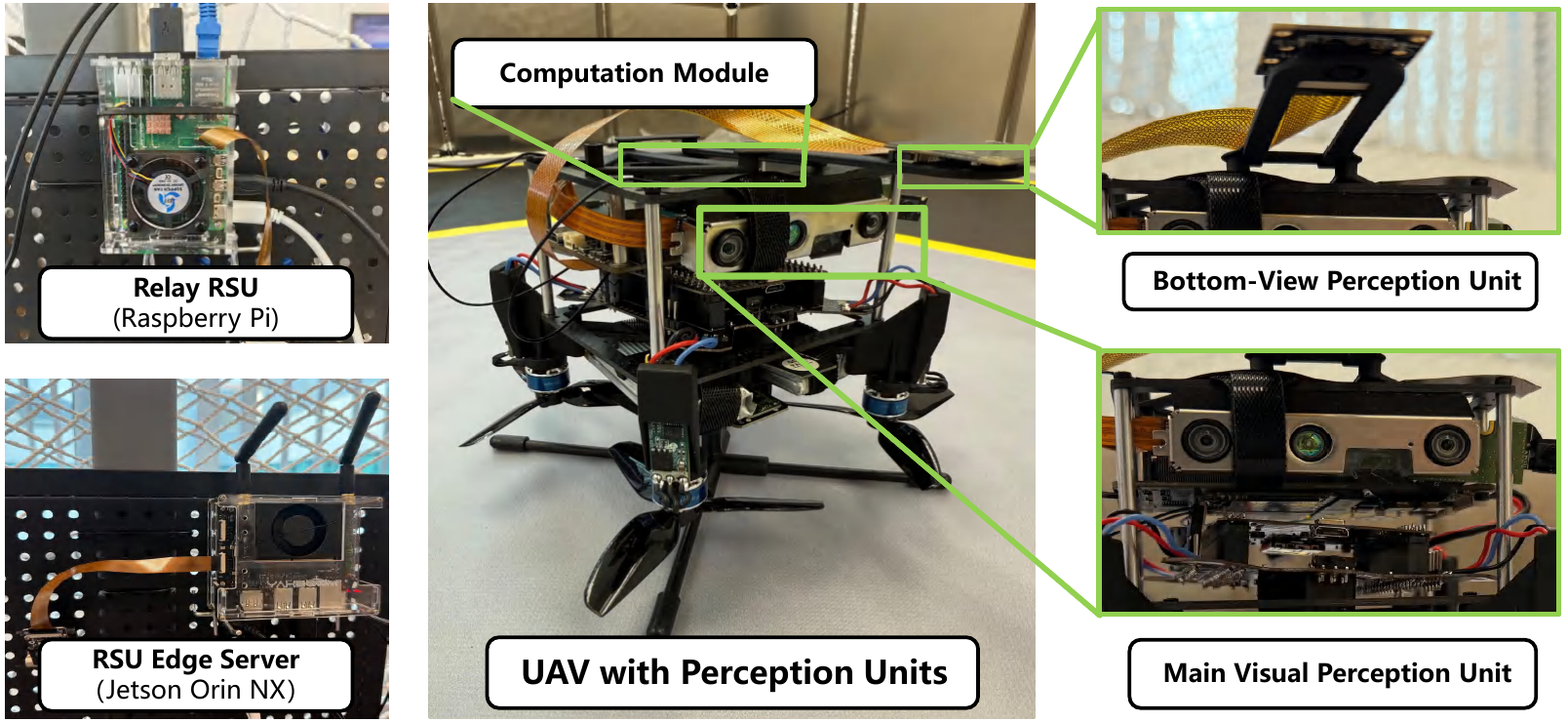}
        \caption{Edge-enhanced UAV platform with integrated multiview perception and computing modules.}
        \label{fig:p3-hardware}
    \end{minipage}
\end{figure*}

As shown in Fig.~\ref{fig:p3-drone-camera-views}, we collect a new dataset for visual navigation of UAVs in the CARLA simulator that mimics GNSS-denied flight over eight representative maps in cities. A UAV flies at a constant height following waypoints aligned with the road, changing direction randomly. Five onboard cameras capture images from different angles and directions, recording RGB, semantic, and depth images at a 400 × 300 pixel resolution. A total of 357,690 multi-view frames are recorded, each labeled with the precise localization and rotation.

As shown in Fig.~\ref{fig:p3-hardware}, the framework is deployed on real hardware devices to evaluate the computation and communication latency of our proposed methods. Each UAV carries a Jetson Orin NX 8GB that encodes five camera streams and transmits compressed features to the nearby roadside units (RSUs) through wireless channels (IEEE 802.11). Two classes of RSU are deployed: (i) \emph{Relay RSU}: Raspberry Pi 5 16 GB that forward data by Gigabit Ethernet to a cloud edge server when overloaded; (ii) \emph{Edge RSU}: Jetson Orin NX Super 16 GB that performs on-board inference.

Our primary metric is localization error (Euclidean distance to ground-truth pose). We additionally report the entropy–performance trade-off, i.e., how latent entropy after pruning correlates with accuracy, and measure end-to-end latency (UAV capture $\rightarrow$ position estimation in edge server). Moreover, we compare our orthogonal VIB encoder to five advanced codecs: vanilla VIB~\cite{furutanpey2024frankensplit}, JPEG~\cite{wallace1992jpeg}, H.264~\cite{H264}, H.265/HEVC~\cite{bossen2012hevc}, and WebP~\cite{li2024webp}. All baselines are tuned to match our bitrate range for fair comparison.

\begin{figure}[t]
  \centering
  \includegraphics[width=0.85\textwidth]{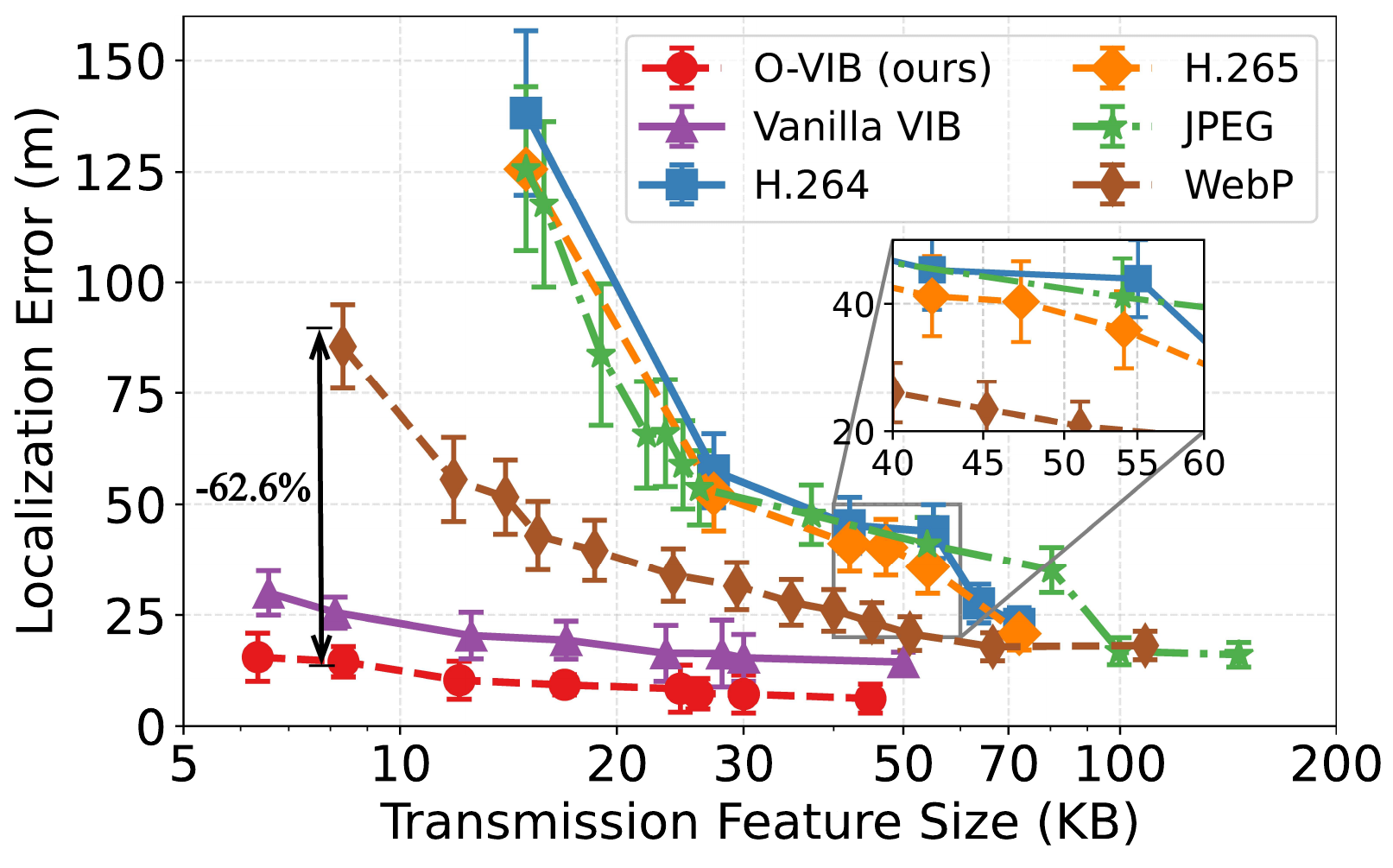}
  \caption{Transmission feature size vs localization error.}
  \label{fig:p3-CM}
\end{figure}

Fig.~\ref{fig:p3-CM} shows localization accuracy as the UAV–RSU link budget (in KB/s) is varied. Each scheme's parameter set (e.g., latent dimension for VIB; quality factor for JPEG/H.264/H.265/WebP) is swept to identify Pareto optimal points—minimizing error per KB/s. Features are encoded onboard, sent over IEEE 802.11, decoded at the RSU, and matched to a geo-tagged database; the nearest neighbor index yields the pose estimate. When network throughputs are above 50 KB/s, all methods converge to a mean error of 10 m. When the bottleneck falls below 10 KB/s, O-VIB degrades most gracefully: at 8 KB/s it still achieves less than 10 m error, representing a 42.1\% reduction versus vanilla VIB and a 62.6\% reduction versus WebP. Embedding orthogonality thus prunes redundant latent dimensions while preserving task-critical information, making O-VIB far more robust under severe bandwidth constraints.

\begin{figure}[t]
  \centering
  \includegraphics[width=0.85\textwidth]{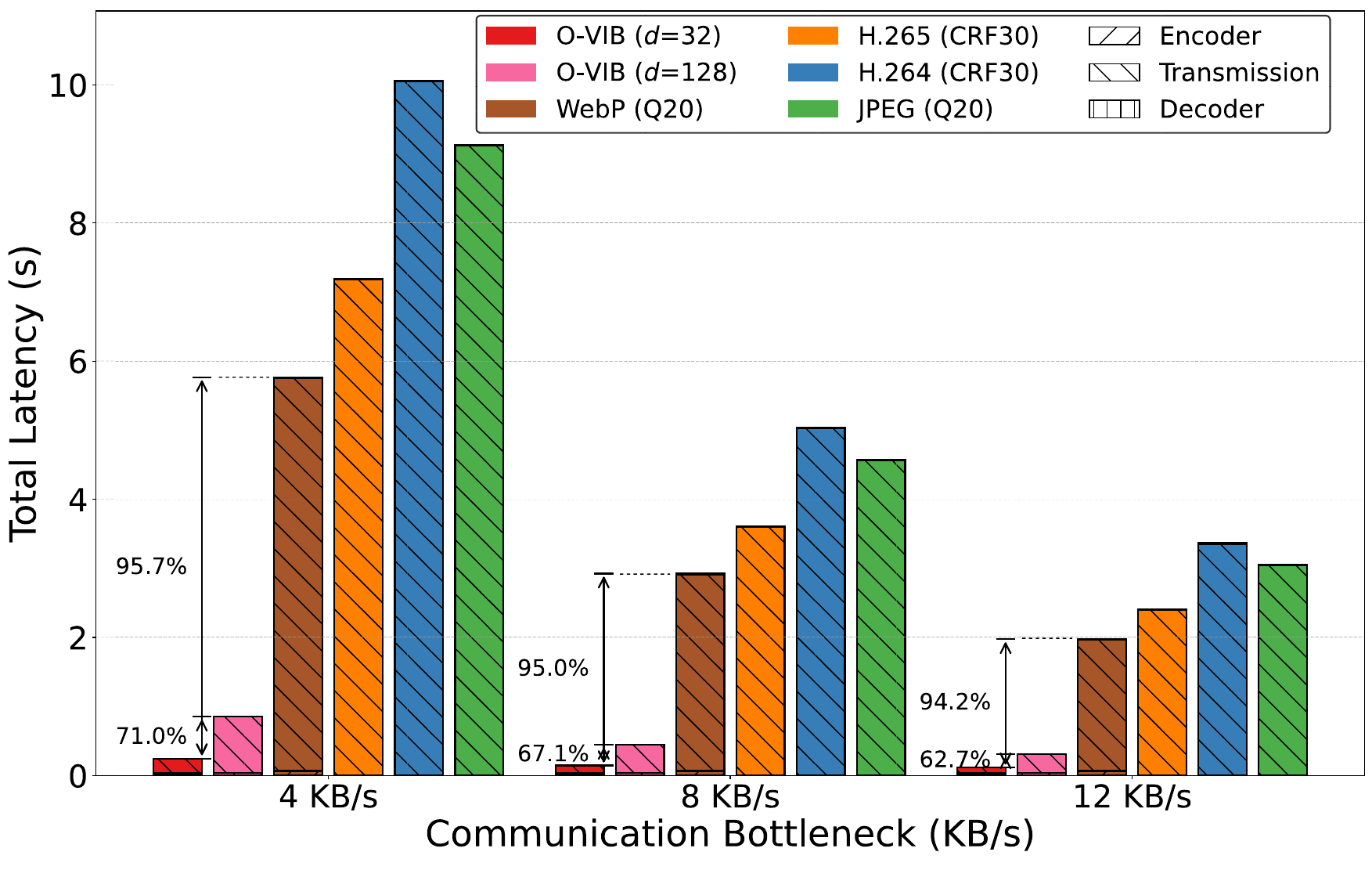}
  \caption{Communication bottleneck vs latency.}
  \label{fig:p3-latency}
\end{figure}

Fig.~\ref{fig:p3-latency} shows end-to-end latency (encoding, transmission, decoding) under 4, 8, and 12 KB/s bottlenecks (poor channel conditions). At 4 KB/s, O-VIB achieves 0.24 s ($d=32$) and 0.85 s ($d=128$), while WebP, H.265, H.264, and JPEG incur 5.7 s, 7.1 s, 10.9 s, and 9.1 s. Compared to WebP, O-VIB reduces latency by 95.7\%. At 8 KB/s, O-VIB drops to 0.15 s ($d=32$) and 0.44 s ($d=128$), while WebP remains at 2.9 s, achieving a 95.0\% reduction. At 12 KB/s, O-VIB further lowers latency to 114.0 ms and 0.31 s, compared to WebP's 1.9 s, realizing a 94.2\% reduction. These results confirm that O-VIB maintains sub-second latency and achieves over an order of magnitude improvement under stringent bottlenecks.

\begin{figure}[t]
  \centering
  \subfigure[Localization Error vs $\beta$.]{
    \includegraphics[width=0.43\textwidth]{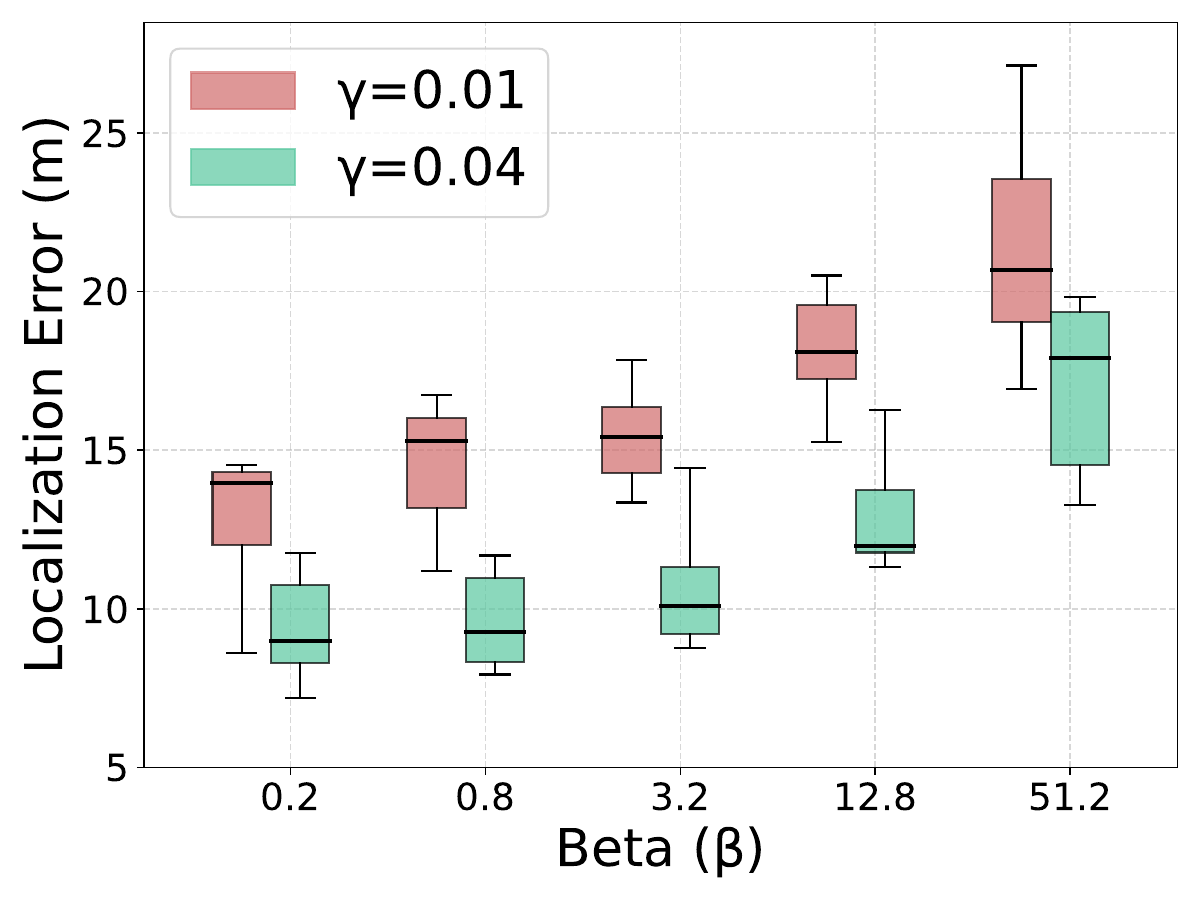}
  }
  \subfigure[Latent Entropy vs $\beta$.]{
    \includegraphics[width=0.43\textwidth]{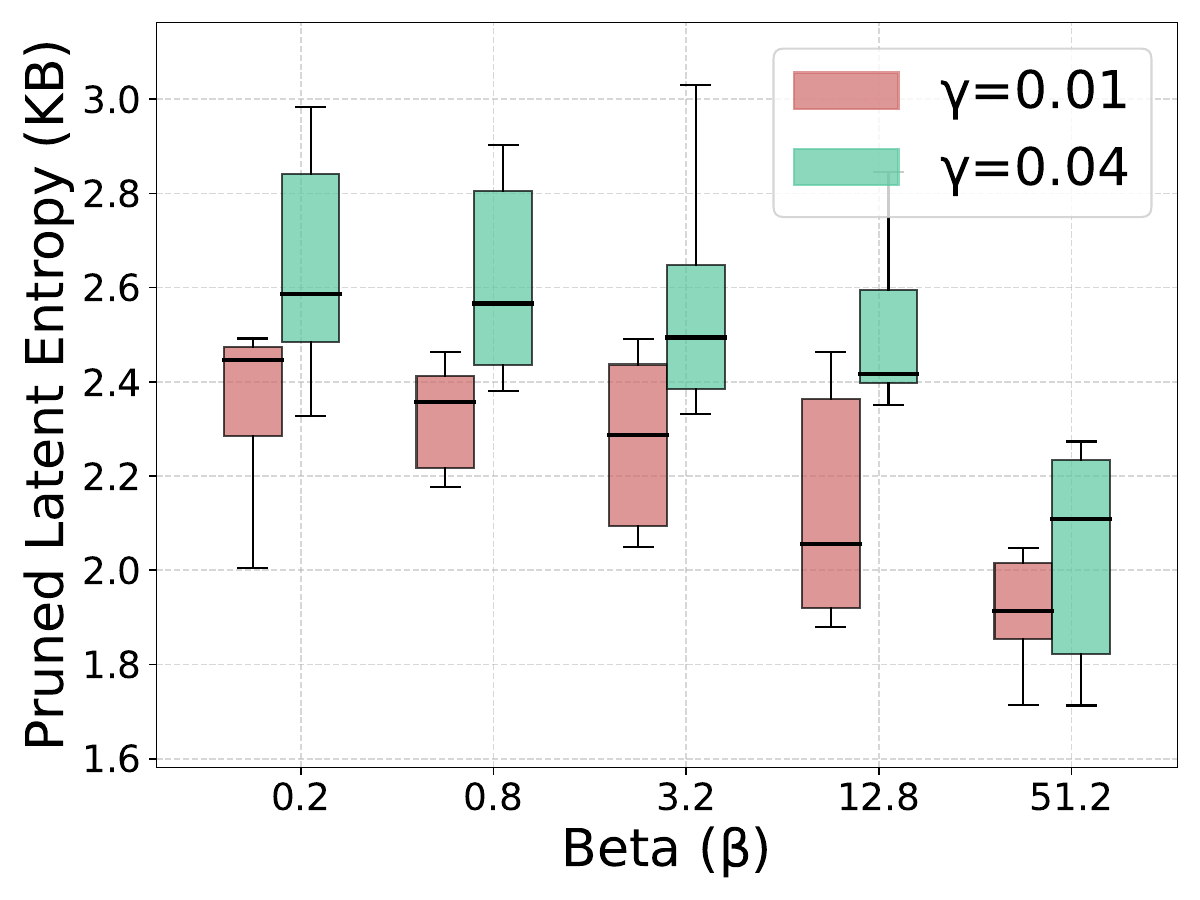}
  }
  \caption{Localization error and latent entropy vs $\beta$.}
  \label{fig:p3-loc-entropy}
\end{figure}

Fig.~\ref{fig:p3-loc-entropy} explores how the information bottleneck weight $\beta$ shapes the trade-off between compression and localization under two orthogonality strengths ($\gamma = 0.01, 0.04$). In Fig.~\ref{fig:p3-loc-entropy}(a), increasing $\beta$ steadily reduces pruned latent entropy, confirming that the ARD term drives superfluous dimensions toward zero variance. At the same time, localization error rises from about 12 m to over 20 m for $\gamma = 0.01$ and from 9 m to 19 m for $\gamma = 0.04$, demonstrating the expected accuracy penalty of tighter compression. The $\gamma = 0.04$ curves consistently lie below $\gamma = 0.01$ in Fig.~\ref{fig:p3-loc-entropy}(a) while exhibiting higher entropy in Fig.~\ref{fig:p3-loc-entropy}(b), validating that stronger orthogonality preserves task-critical information and yields better localization at equivalent rates.

\section{Conclusion}
\label{sec:p3-conclusion}

In this chapter, we have proposed a task-oriented communication framework for visual navigation with edge-aerial collaboration, addressing the extreme resource constraints of low-altitude economy applications. Our contributions are twofold. First, we have developed a multi-camera variational information bottleneck encoder augmented with orthogonality constraints and automatic relevance determination, which extracts ultra-compact, task-relevant features from five camera views while eliminating cross-view redundancy. Second, we have deployed and evaluated the complete system on both a large-scale CARLA-derived dataset with 357,690 multi-view frames and physical Jetson Orin NX/Raspberry Pi hardware testbeds, quantifying localization accuracy, latent-entropy trade-offs, and end-to-end latency under realistic conditions. Extensive experiments demonstrate that O-VIB maintains sub-10 meter localization error at throughputs below 10 KB/s---reducing error by 42.1\% versus vanilla VIB and 62.6\% versus WebP codec---and achieves over 95\% latency reduction compared to JPEG, H.264, and H.265. The dataset and code have been released to accelerate future research in task-oriented aerial communications.

The O-VIB framework completes our systematic investigation of task-oriented communications across the full spectrum of collaborative perception scenarios. From PACP's priority-aware collaborator selection for connected vehicles (Chapter~\ref{chapter:pacp}), through PIB's information-theoretic compression for multi-camera edge analytics (Chapter~\ref{chapter:pib}), to R-ACP's robust adaptive mechanisms for mobile ground systems (Chapter~\ref{chapter:racp}), and finally O-VIB's extreme compression for aerial platforms (Chapter~\ref{chapter:paperthree}), this dissertation has established a coherent framework addressing \textit{who} should collaborate, \textit{what} to transmit, and \textit{when} to transmit across diverse intelligent systems. The consistent performance gains observed---from ground vehicles to stationary cameras to mobile robots to aerial UAVs---demonstrate that task-oriented communications represents a paradigm shift rather than incremental improvement, enabling collaborative perception systems to operate reliably under severe resource constraints by prioritizing task success over bit-level fidelity. Chapter~\ref{chapter:conclusion} synthesizes these contributions and identifies promising directions for extending task-oriented communications to broader collaborative intelligence applications.

\cleardoublepage
\chapter{Conclusion and Future Work}
\label{chapter:conclusion}

This dissertation has established task-oriented communications as a systematic framework for enabling robust collaborative perception across diverse intelligent systems operating under severe resource constraints. Through comprehensive investigation spanning connected vehicles, multi-camera edge analytics, mobile multi-agent systems, and UAV visual navigation in GPS-denied environments, this work demonstrates that fundamentally rethinking the communication pipeline---shifting from bit-level fidelity to task-oriented compression---can simultaneously improve perception accuracy while drastically reducing bandwidth requirements. By addressing the fundamental questions of \textit{who} should collaborate, \textit{what} data to transmit, and \textit{when} to transmit, we provide a coherent framework that scales from vehicular networks to low-altitude aerial platforms.

\section{Conclusion}

This dissertation addresses four critical challenges that fundamentally limit real-world deployment of collaborative perception systems: collaborator selection under bandwidth scarcity, communication bottlenecks in multi-camera networks, robustness against dynamic environments and wireless impairments, and extreme resource constraints in aerial collaborative systems.

\textbf{First}, we developed the Priority-Aware Collaborative Perception (PACP) framework that addresses the \textit{who-to-collaborate} problem in connected autonomous vehicles. Through the BEV-match metric that quantifies spatial coverage overlap between collaborating agents, PACP establishes perception-aware priority assignment that identifies which collaborators provide the most valuable complementary viewpoints. The framework integrates priority-aware bandwidth allocation with submodular collaborator selection, jointly optimizing communication resource distribution and link scheduling decisions. Adaptive compression mechanisms further tailor encoding fidelity to individual collaborator priorities and instantaneous channel conditions. Extensive validation on real-world vehicular datasets demonstrates that PACP achieves up to 41.5\% improvement in detection accuracy compared to uniform resource allocation strategies, while reducing communication overhead by prioritizing high-value collaborators and filtering redundant transmissions.

\textbf{Second}, we developed the Prioritized Information Bottleneck (PIB) framework that addresses the \textit{what-to-transmit} question through information-theoretic compression augmented with priority-aware resource allocation. By incorporating sensing coverage and channel quality-derived priority weights into the information bottleneck objective, PIB ensures critical cameras transmit higher-fidelity features while aggressively compressing less important views. The framework exploits spatial redundancy across overlapping camera fields of view and temporal redundancy across video sequences through multi-frame correlation modeling. Distributed online learning based on combinatorial multi-armed bandits enables dynamic server selection adapted to time-varying network conditions. Extensive experiments demonstrate over 82\% bandwidth reduction while improving detection accuracy by up to 17.8\% compared to traditional video codecs, validating that task-oriented compression preserves perception-critical information while eliminating reconstruction-focused details.

\textbf{Third}, we introduced Robust Adaptive Collaborative Perception (R-ACP) that addresses the \textit{when-to-transmit} question by ensuring robustness of mobile multi-agent systems under dynamic wireless channels, physical perturbations, and information staleness. The Age of Perceived Targets metric captures the joint impact of data freshness and sensing quality for perception-specific resource allocation, recognizing that a slightly stale but unobstructed observation may outweigh a fresh but heavily occluded view. Channel-aware self-calibration leveraging re-identification enables accurate online calibration without predefined targets or bandwidth-hungry pattern exchanges, improving accuracy by 89.39\% while adapting compression to available bandwidth. Priority-aware fusion networks gracefully degrade under packet loss by selectively discarding corrupted features based on learned importance weights. Under severe channel conditions with 30\% packet loss, R-ACP achieves 25.49\% accuracy improvement and 51.36\% communication cost reduction compared to baseline approaches that treat all packets uniformly.

\textbf{Fourth}, we established edge-aerial collaborative visual navigation for UAVs in GPS-denied environments through the Orthogonally-constrained Variational Information Bottleneck (O-VIB) framework. By integrating automatic relevance determination to prune non-informative feature dimensions with orthogonality constraints that minimize cross-view redundancy, O-VIB achieves the extreme compression ratios necessary for bandwidth-constrained aerial platforms while preserving localization-critical geometric cues. A split computing architecture partitions lightweight encoders on resource-limited UAVs from heavyweight localization models at edge servers, balancing onboard computation constraints against transmission costs. Validated on a large-scale custom UAV dataset with 357,690 multi-view frames and physical hardware testbeds, O-VIB enables sub-10-meter localization accuracy under extreme bandwidth constraints below 10 KB/s for five-camera streams, reducing localization error by 42.1\% versus vanilla VIB and 62.6\% versus traditional codecs while achieving 95\% latency reduction.

The consistent benefits observed across diverse scenarios---connected vehicles, static multi-camera networks, mobile multi-robot systems, and aerial platforms---establish task-oriented communications as a paradigm shift rather than incremental improvement. The key insight unifying PACP, PIB, R-ACP, and O-VIB is that perception tasks require extracting semantic structure (object locations, identities, motions, geometric landmarks) rather than reconstructing appearance details, enabling compression that severely degrades visual quality yet preserves task-critical information. Joint optimization across perception pipeline stages through differentiable frameworks enables learning complex interdependencies, discovering compression-fusion co-designs and priority-aware resource allocation policies that isolated optimization cannot find. By explicitly addressing who collaborates, what they transmit, and when transmission occurs, this dissertation provides a comprehensive framework for deploying collaborative perception systems in communication-constrained real-world environments.

\section{Future Work}

Building upon the foundations established in this dissertation, we identify several promising directions that could extend task-oriented communications to broader domains and strengthen deployment readiness:

\textbf{Heterogeneous Sensor Fusion Beyond Vision}. Current work focuses primarily on camera-based perception. Extending the task-oriented framework to multi-modal fusion incorporating LiDAR, radar, thermal imaging, and acoustic sensors would enhance robustness and enable operation in challenging conditions such as nighttime, fog, smoke, and adverse weather where vision alone struggles. The fundamental challenge lies in developing unified information bottleneck formulations that handle heterogeneous data types with drastically different bandwidth requirements, information characteristics, and complementarity patterns. Priority assignment mechanisms must evaluate cross-modal redundancy and determine when expensive LiDAR transmissions provide marginal gains over compressed vision features, requiring perception-aware metrics that quantify multi-modal information gain.

\textbf{Semantic Communications Foundations}. While this work demonstrates empirical success using learned representations, formal characterization of semantic information content remains an open theoretical challenge. Developing rigorous semantic information measures that quantify task-relevant content independent of specific encodings, semantic rate-distortion theory that establishes fundamental compression limits for task-driven communication, and semantic channel coding strategies that protect meaning rather than bits would provide principled foundations for next-generation communication systems. Such theory could guide architecture design, predict performance bounds, and enable cross-system semantic interoperability where agents trained on different datasets can still exchange meaningful representations.

\textbf{Adversarial Robustness and Security}. Deploying learned perception systems in safety-critical applications such as autonomous driving and infrastructure monitoring requires addressing security threats that could compromise task-oriented encoders and fusion networks. Research directions include: adversarially robust encoders that maintain compression efficiency while resisting input perturbations designed to corrupt transmitted features; Byzantine-resilient fusion algorithms that can detect and exclude malicious agents injecting misleading observations, while operating without the need for trusted authentication infrastructure; privacy-preserving feature extraction through differential privacy or homomorphic encryption that prevents reconstruction of sensitive raw imagery from compressed representations; and certified robustness guarantees that provide formal bounds on worst-case performance degradation under attacks. Balancing security overhead against already tight communication budgets presents a fundamental challenge.

\textbf{Scalability to Large-Scale Networks}. Our experiments validated systems with 5-7 cameras or collaborative agents. Practical smart city deployments may involve dozens of roadside units monitoring urban corridors, while aerial swarms could coordinate hundreds of UAVs for disaster response. Such massive networks introduce new challenges: coordination overhead for distributed scheduling may overwhelm bandwidth savings; convergence time for online learning algorithms may lag behind rapid topology changes; and edge server capacity planning must handle bursty aggregation loads when many agents simultaneously transmit. Hierarchical architectures that organize cameras into local clusters with tiered fusion could mitigate these issues, but designing priority propagation and compression strategies across hierarchy levels requires further investigation. Large-scale validation in real urban deployments would reveal practical bottlenecks invisible in controlled testbeds.

\textbf{Energy-Aware Joint Optimization}. For battery-powered platforms like UAVs and mobile robots, communication and computation energy consumption often dominates sensing energy and directly limits mission duration. Current frameworks optimize bandwidth and accuracy but treat energy as a separate constraint. Developing holistic optimization that jointly minimizes transmission energy, encoding/decoding energy, and inference energy while meeting perception accuracy requirements could enable substantially longer autonomous operation. The challenge lies in modeling complex energy trade-offs: aggressive compression reduces transmission energy but increases encoder computation; edge offloading saves onboard processing but consumes uplink bandwidth; and dynamic voltage-frequency scaling couples computation latency with power draw. Energy-aware priority assignment must further account for remaining battery levels and mission criticality, potentially sacrificing perception quality to ensure completion of essential tasks.

\textbf{Foundation Models and Transfer Learning}. The rise of vision-language foundation models such as CLIP and SAM suggests opportunities for zero-shot collaborative perception where agents pre-trained on massive datasets could generalize to novel environments and object categories without task-specific fine-tuning. Adapting task-oriented compression for foundation model features presents unique challenges: their high-dimensional embeddings may contain rich semantic information but also significant redundancy across modalities; priority assignment must account for multi-task generalization rather than single-task optimization; and compression techniques should preserve the semantic structure that enables downstream reasoning. Investigating whether task-oriented communications can leverage foundation models' transferability while maintaining bandwidth efficiency would bridge two influential paradigms.

\textbf{Human-AI Collaborative Perception}. Beyond machine-to-machine coordination, integrating human operators into collaborative perception loops could combine autonomous systems' sensing coverage with human judgment for ambiguous situations. Task-oriented compression should adapt to human information needs, potentially transmitting interpretable attention maps or uncertainty indicators alongside compressed features. Designing interfaces where humans efficiently correct or validate collaborative perception outputs, and learning priority mechanisms that balance autonomous confidence with human oversight availability, would enhance safety for semi-autonomous deployments in logistics, search-and-rescue, and teleoperation.

The vision of collaborative intelligent systems that seamlessly share perception, reason collectively, and coordinate actions to achieve objectives beyond individual capabilities is both compelling and increasingly within reach. By continuing to advance task-oriented communications, develop robust and efficient algorithms, conduct rigorous real-world validation at scale, and maintain focus on practical deployment challenges including energy constraints and security threats, the research community can transform this vision into reality. The frameworks established in this dissertation---PACP's priority-aware collaborator selection, PIB's information-theoretic compression, R-ACP's robustness against channel impairments and calibration drift, and O-VIB's cross-view redundancy elimination---provide building blocks for the next generation of autonomous vehicles, smart cities, robotic systems, and aerial platforms that improve quality of life while operating safely and reliably in complex, dynamic environments. As we advance toward this future, the fundamental who-what-when framework offers a systematic lens for analyzing and optimizing any collaborative perception system, regardless of sensing modality, application domain, or network topology.

\cleardoublepage
\appendix

\chapter{The Network Architecture of PIB}
\label{appendix:pib-architecture}

The PIB framework is designed with efficient computational distribution across the camera and edge server to achieve low latency and high accuracy. As illustrated in Figs.~\ref{fig:pib-encoder} and~\ref{fig:pib-decoder}, the detailed network architecture is given as follows:

\textbf{Camera:} The camera executes the first two stages of the pipeline: (i) \emph{Feature Extraction} and (ii) \emph{Hyper Encoder}. These stages preprocess the raw video data into a compressed intermediate representation suitable for transmission to the edge server.

\textbf{Edge Server:} Upon receiving the compressed bitstream, the edge server executes (iii) \emph{Hyper Decoder}, (iv) \emph{Projection and Multiview Aggregation}, and (v) \emph{Spatial Aggregation and Classification}. These stages reconstruct the feature maps, fuse multiview information, and generate the pedestrian occupancy map. Below is the detailed breakdown of each stage:

\textbf{(i) Feature Extraction (ResNet-18 Backbone)}:
The feature extraction employs a modified ResNet-18 backbone to retain spatial resolution critical for subsequent projection and fusion, where \(B\) denotes the batch size, \(H\) and \(W\) are the height and width of the input image.
\[
\begin{array}{|c|c|c|}
\hline
\text{Layer Name} & \text{Input Dimensions} & \text{Output Dimensions} \\
\hline
\text{Input Image} & [B, 3, H, W] & [B, 3, 720, 1280] \\
\text{ResNet-18 (Part 1)} & [B, 3, 720, 1280] & [B, 64, 180, 320] \\
\text{ResNet-18 (Part 2)} & [B, 64, 180, 320] & [B, 512, 90, 160] \\
\text{Feature Extraction} & [B, 512, 90, 160] & [B, 8, 90, 160] \\
\hline
\end{array}
\]

\textbf{(ii) Hyper Encoder and (iii) Decoder for Compression}:
The Hyper Encoder compresses the extracted features at the camera, while the Hyper Decoder reconstructs them at the edge server.
\[
\begin{array}{|c|c|c|}
\hline
\text{Layer Name} & \text{Input Dimensions} & \text{Output Dimensions} \\
\hline
\text{Hyper Encoder} & [B, 8, 90, 160] & [B, 4, 30, 40] \\
\text{Hyper Decoder} & [B, 4, 30, 40] & [B, 8, 90, 160] \\
\hline
\end{array}
\]

\textbf{(iv) Projection and Multiview Aggregation}:
Feature maps are projected onto a common ground plane and aggregated with coordinate maps for multiview fusion. \(H_g\) and \(W_g\) are the height and width of the projected ground plane grid.
\[
\begin{array}{|c|c|c|}
\hline
\text{Layer Name} & \text{Input Dimensions} & \text{Output Dimensions} \\
\hline
\text{Projection} & [B, 8, 90, 160] & [B, 8, H_g, W_g] \\
\text{Concatenation} & [B, 8, H_g, W_g] & [B, N \times 8 + 2, H_g, W_g] \\
\hline
\end{array}
\]

\textbf{(v) Spatial Aggregation and Classification}:
The aggregated features are processed to produce the final pedestrian occupancy map.
\[
\begin{array}{|c|c|c|}
\hline
\text{Layer Name} & \text{Input Dimensions} & \text{Output Dimensions} \\
\hline
\text{Map Classifier} & [B, N \times 8 + 2, H_g, W_g] & [B, 1, H_g, W_g] \\
\hline
\end{array}
\]

\cleardoublepage
\phantomsection
\printbibliography[heading=bibintoc,title=References]

\chapter*{List of Publications}
\addcontentsline{toc}{chapter}{List of Publications}



\begin{enumerate}

\item \textbf{Zhengru Fang}, Senkang Hu, Jingjing Wang, Yiqin Deng, Xianhao Chen, Yuguang Fang, ``Prioritized information bottleneck theoretic framework with distributed online learning for edge video analytics,'' \textit{IEEE Transactions on Networking}, vol. 33, no. 3, pp. 1203--1219, Jun. 2025.

\item \textbf{Zhengru Fang}, Jingjing Wang, Yanan Ma, Yihang Tao, Yiqin Deng, Xianhao Chen, Yuguang Fang, ``Robust Task-Oriented communication framework for Real-Time collaborative vision perception,'' \textit{IEEE Journal on Selected Areas in Communications}, 2025, (Accepted).

\item \textbf{Zhengru Fang}, Senkang Hu, Haonan An, Yuang Zhang, Jingjing Wang, Hangcheng Cao, Xianhao Chen, Yuguang Fang, ``PACP: Priority-Aware collaborative perception for connected and autonomous vehicles,'' \textit{IEEE Transactions on Mobile Computing}, vol. 23, no. 12, pp. 15003--15018, Dec. 2024.

\item \textbf{Zhengru Fang}, Zhenghao Liu, Jingjing Wang, Senkang Hu, Yu Guo, Yiqin Deng, Yuguang Fang, ``Task-oriented communications for visual navigation with edge-aerial collaboration in low altitude economy,'' in \textit{IEEE Global Communications Conference (GLOBECOM)}, Taipei, Taiwan, Dec. 2025.

\item \textbf{Zhengru Fang}, Senkang Hu, Liyan Yang, Yiqin Deng, Xianhao Chen, Yuguang Fang, ``PIB: Prioritized information bottleneck framework for collaborative edge video analytics,'' in \textit{IEEE Global Communications Conference (GLOBECOM)}, Cape Town, South Africa, Dec. 2024, pp. 1--6.

\item Senkang Hu, \textbf{Zhengru Fang}, Yiqin Deng, Xianhao Chen, Yuguang Fang, ``Collaborative perception for connected and autonomous driving: Challenges, possible solutions and opportunities,'' \textit{IEEE Wireless Communications}, vol. 32, no. 5, pp. 228--234, Oct. 2025.

\item Senkang Hu, \textbf{Zhengru Fang}, Yiqin Deng, Xianhao Chen, Yuguang Fang, Sam Kwong, ``Towards Full-Scene domain generalization in Multi-Agent collaborative bird's eye view segmentation for connected and autonomous driving,'' \textit{IEEE Transactions on Intelligent Transportation Systems}, vol. 26, no. 2, pp. 1783--1796, Feb. 2025.

\item Senkang Hu, \textbf{Zhengru Fang}, Zihan Fang, Yiqin Deng, Xianhao Chen, Yuguang Fang, Sam Kwong, ``AgentsCoMerge: Large language model empowered collaborative decision making for ramp merging,'' \textit{IEEE Transactions on Mobile Computing}, vol. 24, no. 10, pp. 9791--9805, Oct. 2025.

\item Haonan An, Guang Hua, Hangcheng Cao, \textbf{Zhengru Fang}, Guowen Xu, Susanto Rahardja, Yuguang Fang, ``Removing box-free watermarks for image-to-image models via query-based reverse engineering,'' in \textit{Proceedings of the AAAI Conference on Artificial Intelligence (AAAI)}, Singapore, Jan. 2026.

\item Haonan An, Guang Hua, \textbf{Zhengru Fang}, Guowen Xu, Susanto Rahardja, Yuguang Fang, ``Decoder gradient shield: Provable and high-fidelity prevention of gradient-based box-free watermark removal,'' in \textit{IEEE/CVF Conference on Computer Vision and Pattern Recognition (CVPR)}, Nashville, TN, USA, Jun. 2025, pp. 1--10.

\item Yiqin Deng, \textbf{Zhengru Fang}, Senkang Hu, Yanan Ma, Haotian Zhang, Yuguang Fang, ``UAV-Enabled computing power networks: Task completion probability analysis,'' in \textit{IEEE Global Communications Conference (GLOBECOM)}, Taipei, Taiwan, Dec. 2025.

\item Senkang Hu, Yanan Ma, Yihang Tao, \textbf{Zhengru Fang}, Zihan Fang, Yiqin Deng, Sam Kwong, Yuguang Fang, ``Task-aware parameter-efficient fine-tuning of large pre-trained models at the edge,'' in \textit{IEEE Global Communications Conference (GLOBECOM)}, Taipei, Taiwan, Dec. 2025.

\item Yihang Tao, Senkang Hu, \textbf{Zhengru Fang}, Yuguang Fang, ``Direct-CP: Directed collaborative perception for connected and autonomous vehicles via proactive attention,'' in \textit{IEEE International Conference on Robotics and Automation (ICRA)}, Atlanta, GA, USA, May 2025, pp. 1--7.

\item Senkang Hu, \textbf{Zhengru Fang}, Haonan An, Guowen Xu, Yuan Zhou, Xianhao Chen, Yuguang Fang, ``Adaptive communications in collaborative perception with domain alignment for autonomous driving,'' in \textit{IEEE Global Communications Conference (GLOBECOM)}, Cape Town, South Africa, Dec. 2024, pp. 1--6.

\item Yuang Zhang, Haonan An, \textbf{Zhengru Fang}, Guowen Xu, Yuan Zhou, Xianhao Chen, Yuguang Fang, ``SmartCooper: Vehicle collaborative perception under adaptive fusion and judger mechanism,'' in \textit{IEEE International Conference on Robotics and Automation (ICRA)}, Yokohama, Japan, May 2024, pp. 1--7.

\end{enumerate}

\section*{Papers Under Review (* indicates co-first author)}

\begin{enumerate}[resume]

\item \textbf{Zhengru Fang*}, Yanan Ma, Yu Guo, Senkang Hu, Xianyi Zhang, Hangcheng Cao, Wenbo Ding, Yuguang Fang, “CXR-ContraBench: Benchmarking negated-option attraction in medical VLMs,” 2026. (Submission to \textit{NeurIPS 2026})

\item \textbf{Zhengru Fang*}, Yu Guo*, Senkang Hu, Yihang Tao, Yuguang Fang, ``Image restoration for representation world model under dynamic perturbations,'' 2026. (Submission to \textit{ECCV 2026})

\item  Yu Guo*, \textbf{Zhengru Fang*}, Shengfeng He, Senkang Hu, Yihang Tao, Yuguang Fang, ``Rethinking
chain-of-thought reasoning for universal restoration,'' 2025. (Submission to \textit{ICML 2026})

\item \textbf{Zhengru Fang*}, Yu Guo*, Jingjing Wang, Yuang Zhang, Haonan An, Yinhai Wang, Yuguang Fang, ``Shared spatial memory through predictive coding,'' arXiv preprint arXiv:2511.04235, 2025. (Submission to \textit{Nature Communications})

\item Yanan Ma, Yihang Tao, \textbf{Zhengru Fang}, Senkang Hu, Xianhao Chen, Yuguang Fang, ``Learning by moving closer: Fine-Tuning vision models on movable agents without labels,'' 2025, (Submitted to \textit{IEEE Transactions on Mobile Computing}).

\item Haonan An, \textbf{Zhengru Fang}, Yuang Zhang, Senkang Hu, Xianhao Chen, Guowen Xu, Yuguang Fang, ``Channel-Aware throughput maximization for cooperative data fusion in CAV,'' arXiv preprint arXiv:2410.04320, 2024.

\item Hangcheng Cao, Longzhi Yuan, Guowen Xu, Ziyang He, \textbf{Zhengru Fang}, Yuguang Fang, ``Secure traffic sign recognition: An attention-enabled universal image inpainting mechanism against light patch attacks,'' arXiv preprint arXiv:2409.04133, 2024, (Submitted to \textit{IEEE Transactions on Information Forensics and Security}).

\item Senkang Hu, \textbf{Zhengru Fang}, Zihan Fang, Yiqin Deng, Xianhao Chen, Yuguang Fang, ``AgentsCoDriver: Large language model empowered collaborative driving with lifelong learning,'' arXiv preprint arXiv:2404.06345, 2024, (Submitted to \textit{IEEE Transactions on Intelligent Transportation Systems}).

\item Yanan Ma, Senkang Hu, \textbf{Zhengru Fang}, Yun Ji, Yiqin Deng, Yuguang Fang, ``Sense4FL: Vehicular crowdsensing enhanced federated learning for autonomous driving,'' arXiv preprint arXiv:2503.17697, 2024, (Submitted to \textit{IEEE Transactions on Mobile Computing}).

\end{enumerate}

\end{document}